\documentclass[a5paper,10pt,twoside]{book}
\usepackage{tocloft}
\usepackage{titlesec}
\usepackage{fancyhdr}
\usepackage{scrextend}
\RequirePackage[english]{babel}
\RequirePackage[latin1]{inputenc}
\usepackage[T1]{fontenc}
\usepackage{times}
\RequirePackage{mathrsfs}
\RequirePackage{amsmath}
\RequirePackage{amssymb}
\RequirePackage{amsbsy}
\RequirePackage{color}
\RequirePackage{bm}
\usepackage[flushmargin]{footmisc}
\usepackage{fmtcount}
\usepackage{xpatch}
\usepackage{etoolbox}
\usepackage{makeidx}
\fancypagestyle{toc}{\fancyhf{}
\fancyhead[LE]{\thepage}
\fancyhead[CE]{\nouppercase{Table of Contents}}
\fancyhead[CO]{\nouppercase{Geometrical Matter}}
\fancyhead[RO]{\thepage}}
\addto\captionsenglish{}
\fancypagestyle{pre}{\fancyhf{}
\fancyhead[LE]{\thepage}
\fancyhead[CE]{\nouppercase{Preface}}
\fancyhead[CO]{\nouppercase{Foreword}}
\fancyhead[RO]{\thepage}}
\titleformat{\part}[display]{\center\fontsize{16pt}{0pt}\selectfont\bfseries\scshape}
{\partname\ \ \roman{part}}{10pt}{}
\titleformat{\chapter}[display]{\center\fontsize{16pt}{0pt}\selectfont\scshape}
{\chaptername\ \ \Numberstring{chapter}}{10pt}{}
\titleformat{\section}[block]{\center\fontsize{12pt}{0pt}\selectfont\bfseries}
{\thesection}{8pt}{}
\titleformat{\subsection}[block]{\center\fontsize{11pt}{0pt}\selectfont\bfseries}
{\thesubsection}{5pt}{}
\fancypagestyle{body}{\fancyhf{}
\fancyhead[LE]{\thepage}
\fancyhead[CE]{\nouppercase{\chaptername\ \ \Numberstring{chapter}}}

\fancyhead[CO]{\nouppercase{\leftmark}}
\fancyhead[RO]{\thepage}}
\patchcmd{\part}{plain}{empty}{}{}
\patchcmd{\chapter}{plain}{empty}{}{}
\makeatletter
\let\ps@plain\ps@empty
\makeatother
\fancypagestyle{index}{\fancyhf{}
\fancyhead[LE]{\thepage}
\fancyhead[CE]{\nouppercase{Index}}
\fancyhead[CO]{\nouppercase{Geometrical Matter}}
\fancyhead[RO]{\thepage}}
\makeindex
\begin{document}
\frontmatter
\date{\empty}
\author{\textsc{Luca Fabbri}}
\title{\LARGE{\textbf{\textsc{GEOMETRICAL\\ MATTER}}}}
\maketitle
\begin{flushright}
\textit{To Marie-H\'{e}l\`{e}ne}
\end{flushright}
\thispagestyle{empty}
\newpage
\pagestyle{toc}
\tableofcontents
\chapter{Preface}
\pagestyle{pre}
This book is based on a series of lectures, given in 2024 at the Genoa University, for Ph.D. students in Mathematical Physics.

There are two reasons that pushed me to make these notes available: the first, about content, is that there are few books about spinors in curved spacetimes especially when torsion is considered. However, being torsion an integral part of differential geometry, and in the idea of coupling torsion to the spin of matter in the same way in which curvature is coupled to the energy of matter, a material field that has both spin and energy, hence a spinor field, is necessary. On the other hand, in recent developments about new materials, like graphene, nanotubes or fullerenes, the electronic clouds is described as a quasiparticle, solution to the spinor equations in curved spaces. Therefore, developing a theory of a generally curved background hosting spinors is not only a matter of geometrical generality, but also of technological interest: in this book, then, we develop the theory of spinor fields in a general geometry. For completeness, electrodynamics will also be included.

This theory can be presented in a way heavily based on geometrical grounds, shifting the content of this book very much into the domain of differential geometry. And this leads to the second reason to write these notes: this second reason, about form, is that the subjects I will present, while belonging to differential geometry, will be exposed in a way that is more suitable for the eye of physicists. Books about the differential geometry of physical fields, presenting the concepts from a formal perspective and using the most advanced mathematical tools, are masterpieces of generality and rigour, that must be read by anyone interested in this subject. Still, the visualization of concepts, or the justification of certain definitions, are examples of important aspects of a presentation, but which are frequently left out. For example, in differential geometry, tensors are defined as multi-linear forms on a given manifold; in physics, they are defined as objects that transform in a certain manner according to coordinate transformations: while the two definitions are equivalent, and the first is the best-adapted to prove theorems in differential geometry, a physicist feels that such a definition leaves out an important feature of tensors, captured instead by their second definition, and that is their capacity to ensure that the physical laws remain the same in different coordinates. The physicist looking at tensors through the second definition immediately sees that they have been defined in this way to implement the principle of covariance, but no such implementation would be manifest via the first definition. In general, both types of definitions must be given, covering the highly formal details and the basic understanding. And because most of the books about differential geometry opt for the first type of definitions, I think that at least some of the books have to cover the second type of definitions as well.

A feature I tried to exacerbate is to make it self-contained as much as I could. So most of the derivations are explicitly given, unless the computation is a barren technicality, or unless it is very well known already. In this case, references will be provided.
\mainmatter
\pagestyle{body}
\part{(1+3)-DIMENSIONS}
\chapter{Kinematics: Algebra}
\section{Passive transformations}\label{transformations}
The construction of a given geometry describing certain properties of a space, or a theory describing physical characters of a phenomenon, consists in writing the equations that encode those properties, or those characters. In order to do that, we need to pick a specific system of coordinates, and this enriches those equations with features that do not necessarily belong to that space, or to that phenomenon, but are only accidental features of the system of coordinates. Even worse, such accidental features may differ for different systems of coordinates.

For example, to write the Laplacian of a function, as we would need to do when studying the Newton gravitational field equation, the choice of spherical coordinates seems appropriate, due to the spherical symmetry of the central potential. But this choice would also make a singularity appear in the origin of the coordinates. This singularity would not be present in rectilinear coordinates, so we know that such a singularity is not real. Yet, it is there, if the spherical coordinates are used. If the cylindrical coordinates were used instead, the singularity would again be there, but it would have a different nature since it would no longer be localized into a point but it would be a full line. These singularities, unreal and different for various coordinates, are accidental details that entered our writing of the basic equations: any objective description would be polluted with irrelevant details.

To ensure objectivity, we must find a way to write equations in a form that is transparent to the accidental details of the systems of coordinates, or that is invariant under whatever transformation between systems of coordinates. In a finer language, we may say that an equation is to be written as the equivalence class of its expressions in all the systems of coordinates. The name for such a geometric property is Covariance. As a consequence of the fact that the transformations of coordinates are the most general possible, it is customary to specify that the above principle is in fact the principle of General Covariance.\footnote{Physicists would refer to Covariance as Relativity; also, when we will talk about General Relativity we will mean the kinematics, while Einstein Gravity is the dynamics.}

So we have the \emph{Principle of Covariance: geometry is given with equations whose form is invariant for transformations of coordinates}.\index{Principle of Covariance}

To see in what manner we could transcribe this principle into its mathematical form, we split the work in two steps: the first step consist in assessing in what way an equation might change when a transformation between different systems of coordinates is performed; the second step consists in seeing how we may consider only the part that does not change for such a coordinate transformation.

To comply with the first step, we may start by recalling a general result of calculus. Take into account a function $\phi$ that does not change for the transformation between systems of coordinates $x'^{\alpha}\!=\!x'^{\alpha}(x)$ and compute its derivative $\partial\phi/\partial x^{\alpha}$ obtaining that
\begin{eqnarray}
\nonumber
\left(\frac{\partial \phi}{\partial x^{\alpha}}\right)'
\!=\!\frac{\partial \phi'}{\partial x'^{\alpha}}\!=\!\frac{\partial \phi}{\partial x'^{\alpha}}
\!=\!\frac{\partial x^{\rho}}{\partial x'^{\alpha}}\frac{\partial \phi}{\partial x^{\rho}}
\end{eqnarray}
where in the last passage we have used the rule of derivative of composite functions and in which we have used the transformation law $x^{\rho}\!=\!x^{\rho}(x')$ (which can always be obtained since transformations between systems of coordinates are always invertible). Albeit this was obtained for the derivative of an invariant function, we may still require that also for an object of the type $T_{\alpha}$ it be
\begin{eqnarray}
\nonumber
T_{\alpha}'\!=\!\frac{\partial x^{\rho}}{\partial x'^{\alpha}}T_{\rho}
\end{eqnarray}
in the most general case where only one index is present.

Products of two such objects would then transform according to
\begin{eqnarray}
\nonumber
\left(T_{\alpha}U_{\nu}\right)'\!=\!T_{\alpha}'U_{\nu}'\!=\!
\frac{\partial x^{\rho}}{\partial x'^{\alpha}}
\frac{\partial x^{\mu}}{\partial x'^{\nu}}T_{\rho}U_{\mu}\!=\!
\frac{\partial x^{\rho}}{\partial x'^{\alpha}}
\frac{\partial x^{\mu}}{\partial x'^{\nu}}(T_{\rho}U_{\mu})
\end{eqnarray}
as it is straightforward to see. Again, whether it is the product of two objects or a non-factorizable object $T_{\alpha\nu}$, we may write
\begin{eqnarray}
\nonumber
T_{\alpha\nu}'\!=\!\frac{\partial x^{\rho}}{\partial x'^{\alpha}}
\frac{\partial x^{\mu}}{\partial x'^{\nu}}T_{\rho\mu}
\end{eqnarray}
in the most general case with two indices.

The reader should now expect that this can be further extended to the transformation law of an even more general object $T_{\beta_{1}...\beta_{n}}$ as
\begin{eqnarray}
\nonumber
T_{\beta_{1}...\beta_{n}}'\!=\!\frac{\partial x^{\rho_{1}}}{\partial x'^{\beta_{1}}}
\frac{\partial x^{\rho_{2}}}{\partial x'^{\beta_{2}}}
...\frac{\partial x^{\rho_{n}}}{\partial x'^{\beta_{n}}}T_{\rho_{1}...\rho_{n}}
\end{eqnarray}
in the most general case of objects with however many lower indices.

The above transformation law can be used not only in its inverse form but also in its direct form. In this case, we may write the transformation law for an object of the type $T^{\beta_{1}...\beta_{n}}$ as
\begin{eqnarray}
\nonumber
T'^{\beta_{1}...\beta_{n}}\!=\!\frac{\partial x'^{\beta_{1}}}{\partial x^{\rho_{1}}}
\frac{\partial x'^{\beta_{2}}}{\partial x^{\rho_{2}}}
...\frac{\partial x'^{\beta_{n}}}{\partial x^{\rho_{n}}}T^{\rho_{1}...\rho_{n}}
\end{eqnarray}
in the most general case of objects with all upper indices.

Obviously, we may have objects like $T^{\alpha...\sigma}_{\rho...\zeta}$ having both types of indices and thus such that
\begin{eqnarray}
\nonumber
T'^{\alpha...\sigma}_{\rho...\zeta}\!=\!\!\frac{\partial x^{\beta}}{\partial x'^{\rho}}... \frac{\partial x^{\theta}}{\partial x'^{\zeta}}
\frac{\partial x'^{\alpha}}{\partial x^{\nu}}...
\frac{\partial x'^{\sigma}}{\partial x^{\tau}}
T^{\nu...\tau}_{\beta...\theta}
\end{eqnarray}
which is almost the most general case of transformation of all.

To complete matters it is necessary to introduce the possibility to have also discrete transformations flipping the sign of some coordinate, and in this case we have that
\begin{eqnarray}
\nonumber
T'^{\alpha...\sigma}_{\rho...\zeta}
\!=\!\mathrm{sign}\ \mathrm{det}\left(\frac{\partial x'}{\partial x}\right)
\!\frac{\partial x^{\beta}}{\partial x'^{\rho}}... \frac{\partial x^{\theta}}{\partial x'^{\zeta}}
\frac{\partial x'^{\alpha}}{\partial x^{\nu}}... \frac{\partial x'^{\sigma}}{\partial x^{\tau}}
T^{\nu...\tau}_{\beta...\theta}
\end{eqnarray}
is the transformation law in the most general case that is possible.

Objects that transform in this way for a general transformation of coordinates are called tensors, or tensors fields. The name is reminiscent of the fact that the first instances of tensors were used to describe the tensions inside an elastic continuum. Nowadays, the vast majority of tensors has nothing to do with tensions in general.

Now that we have defined tensors, we can proceed to the second step and see what we can do with tensorial equations. Because tensors verify the usual rules of linear algebra, a tensorial equation can always be written in the form
\begin{eqnarray}
\nonumber
E^{\alpha...\sigma}_{\rho...\zeta}\!=\!0
\end{eqnarray}
where $E^{\alpha...\sigma}_{\rho...\zeta}$ is a tensor describing a given phenomenon. As a consequence, we can say that when $E^{\alpha...\sigma}_{\rho...\zeta}\!=\!0$ that phenomenon occurs in that system of coordinates. When we change system of coordinates
\begin{eqnarray}
\nonumber
E'^{\alpha...\sigma}_{\rho...\zeta}
\!=\!\mathrm{sign}\ \mathrm{det}\left(\frac{\partial x'}{\partial x}\right)
\!\frac{\partial x^{\beta}}{\partial x'^{\rho}}... \frac{\partial x^{\theta}}{\partial x'^{\zeta}}
\frac{\partial x'^{\alpha}}{\partial x^{\nu}}... \frac{\partial x'^{\sigma}}{\partial x^{\tau}}
E^{\nu...\tau}_{\beta...\theta}
\end{eqnarray}
but because $E^{\alpha...\sigma}_{\rho...\zeta}\!=\!0$ then also $E'^{\alpha...\sigma}_{\rho...\zeta}\!=\!0$. This means that that phenomenon occurring in one system of coordinates also occurs in any other system of coordinates. And this means that we have mathematically encoded the principle of covariance.

Thus \emph{the principle of covariance can be mathematically expressed by saying that physical laws are expressed by equations written with tensors}\index{Principle of Covariance}. In making the principle of covariance mathematized in this manner, tensors are the most fundamental object we will encounter.

So let it be given two systems of coordinates $x$ and $x'$ related by the coordinate transformation $x'\!=\!x'(x)$ in the most general case possible: the set of functions of these coordinates written with respect to the first system of coordinates as $T(x)$ and with respect to the second system of coordinates as $T'(x')$ and such that for a coordinate transformation $x'\!=\!x'(x)$ it transforms according to
\begin{eqnarray}
\begin{tabular}{|c|}
\hline\\
\ \ $T'^{\alpha...\sigma}_{\rho...\zeta}
\!=\!\mathrm{sign}\ \mathrm{det}\!\left(\!\frac{\partial x'}{\partial x}\!\right)
\frac{\partial x^{\beta}}{\partial x'^{\rho}}... \frac{\partial x^{\theta}}{\partial x'^{\zeta}}
\frac{\partial x'^{\alpha}}{\partial x^{\nu}}... \frac{\partial x'^{\sigma}}{\partial x^{\tau}}
T^{\nu...\tau}_{\beta...\theta}$\ \ \ \ \\ \\
\hline
\end{tabular}
\end{eqnarray}
is called \emph{tensor or pseudo-tensor}\index{Tensor} according to whether the sign of the determinant of the transformation is positive or negative, respectively.

It is important to specify that \emph{not} everything is a tensor. One fundamental example is the position $x^{\alpha}$ of a given point, which does not transform with the most general transformation law of a tensor. This comment is essential, because it means that in the most general situation of curvilinear coordinates, with or without curved spacetimes, the position cannot explicitly appear in the tensorial equations.

We will see, instead, the first example of tensor very shortly.

For tensors with at least two upper or two lower indices, we may switch any two indices getting a tensor called \emph{transposition in those two indices}. If some tensor is equal to plus or minus its transposition in two indices than such a tensor is said to be \emph{symmetric or antisymmetric in those two indices}, respectively. Tensors that are symmetric or antisymmetric in every pair of indices are called \emph{completely symmetric or antisymmetric}, respectively. Given a tensor with at least one upper and one lower index, we can consider one of the upper and one of the lower indices forcing them to have the same value and perform the sum over all possible values of those two indices, thus obtaining a tensor called \emph{contraction in those indices}. This process can be repeated until we reach a tensor equal to zero called \emph{irreducible}.

Symmetries and contractions are only possible for tensors that have at least two indices. A tensor that has only one index, whether it is upper or lower, is called \emph{vector}. A tensor with no indices is called \emph{scalar}. The constants are the simplest instance of scalars.

Tensors with the same index configuration can be \emph{added} and the result is a tensor with the same index configuration
\begin{eqnarray}
(A\!+\!B)^{\mu...\lambda}_{\eta...\zeta}\!=\!A^{\mu...\lambda}_{\eta...\zeta}
\!+\!B^{\mu...\lambda}_{\eta...\zeta}
\end{eqnarray}
and any two tensors can be \emph{multiplied} and the result is the tensor
\begin{eqnarray}
(AB)^{\nu...\tau\mu...\lambda}_{\beta...\theta\eta...\zeta}
\!=\!A^{\nu...\tau}_{\beta...\theta}B^{\mu...\lambda}_{\eta...\zeta}
\end{eqnarray}
in which care must be used to keep the order of the indices.

A first, simple but important result is that the product of a symmetric and an antisymmetric tensor in which we perform the contraction of the symmetric and antisymmetric indices is always zero. That is given $S^{\nu\theta}\!=\!S^{\theta\nu}$ and $A_{\nu\theta}\!=\!-A_{\theta\nu}$ we have that
\begin{eqnarray}
&S^{\nu\theta}A_{\nu\theta}\!=\!0
\end{eqnarray}
is valid as a geometric identity.

Notice that the general coordinate transformations are what in literature can sometimes be called \emph{passive transformations}.\footnote{In Differential Geometry, they are called diffeomorphisms.}
\section{Metric spacetime}\label{metric}
For any given tensor, there can be either upper or lower indices, and such a vertical disposition cannot be changed in general. However, one can ask if a vertical re-positioning of indices, while not possible in general, could still be introduced in specific circumstances.

More precisely, in the introduction of tensors we paid close attention in defining them in the most general case, where the transformation law can be either direct or inverse, and this is the reason why we found two types of indices, as either upper or lower. Because there can be no more than these two types of transformation, we expect there to be no more than these two types of indices, but on the other hand the two transformations are basically two aspects of the same transformation and hence we may wonder if the two types of indices could be two different ways of writing what is in fact the same index.

Or equivalently, we can wonder whether there exists a covariant procedure that can transmute one type of index into the other type of index. Therefore, we have to find a way to define a covariant procedure for raising/lowering indices so to have a vertical reconfiguration of such indices, without changing the information content of tensors.

As a first step, we need to introduce a specific object $\delta_{\nu}^{\alpha}$ defined to be equal to unity if the two indices have the same value and zero otherwise. To see that this is a tensor, let us compute its transformation law, which must be in this case of the type
\begin{eqnarray}
\nonumber
\delta'^{\alpha}_{\rho}\!=\!\frac{\partial x^{\beta}}{\partial x'^{\rho}}
\frac{\partial x'^{\alpha}}{\partial x^{\nu}}\delta^{\nu}_{\beta}
\end{eqnarray}
by definition of tensor with one upper and one lower index. Because of the definition of the unity tensor, the right-hand side reduces to the product of the two Jacobian matrices
\begin{eqnarray}
\nonumber
\frac{\partial x^{\beta}}{\partial x'^{\rho}}
\frac{\partial x'^{\alpha}}{\partial x^{\nu}}\delta^{\nu}_{\beta}\!=\!
\frac{\partial x^{\beta}}{\partial x'^{\rho}}
\frac{\partial x'^{\alpha}}{\partial x^{\beta}}\!=\!
\frac{\partial x'^{\alpha}}{\partial x'^{\rho}}
\end{eqnarray}
where we used the chain rule for derivatives of the composition of functions. The derivative of a coordinate with respect to coordinates is just zero if they are different and unity if they are equal, and thus we have reconstructed the unity tensor of the primed coordinates
\begin{eqnarray}
\nonumber
\frac{\partial x'^{\alpha}}{\partial x'^{\rho}}\!=\!\delta'^{\alpha}_{\rho}
\end{eqnarray}
so that combining all elements gives us
\begin{eqnarray}
\nonumber
\frac{\partial x^{\beta}}{\partial x'^{\rho}}
\frac{\partial x'^{\alpha}}{\partial x^{\nu}}\delta^{\nu}_{\beta}\!=\!\delta'^{\alpha}_{\rho}
\end{eqnarray}
which is precisely the transformation law of a tensor. It is called unity tensor, or more commonly Kronecker delta tensor. Its importance is in the fact that with it we can re-name indices as
\begin{eqnarray}
\nonumber
\delta^{\alpha}_{\rho}T^{\rho}\!=\!T^{\alpha}
\end{eqnarray}
as is straightforward to see.

Notice that for it to be a tensor, it is necessary that, of its two indices, one be upper and the other be lower, or the proof would simply fail. However, tensors with both lower or upper indices
$g_{\alpha\nu}$ and $g^{\alpha\nu}$ can always be postulated to exist. Now take, for example, a vector $A^{\pi}$ totally general. By employing the $g_{\alpha\nu}$ tensor, one can construct the object $A^{\pi}g_{\pi\nu}$ again in general. Being the product of two tensors followed by a contraction, it is still a tensor with one index, that is a vector. Because we have no information on $g_{\alpha\nu}$ the vector $A^{\pi}g_{\pi\nu}$ is not related to the initial vector $A^{\pi}$ in general. But if we assume that $g_{\alpha\nu}$ be somehow universally fixed by the geometry, then vectors $A^{\pi}$ and $A^{\pi}g_{\pi\nu}$ will always have the same relationship, in that geometry, and so they will be bi-univocally related, in that geometric background: therefore we have to pay close attention in making sure that $g_{\alpha\nu}$ be indeed fixed by the geometrical environment once and for all. If this is possible, then $A^{\pi}$ and $A^{\pi}g_{\pi\nu}$ have a content of information that is equivalent, and therefore we have no loss of generality in calling the latter $A_{\nu}$, that is with the same name of the former, although with the index in the lower position. As a consequence, we would indeed manage to lower the index of the initial tensor without changing the information content, and in an ambiguous manner, provided, again, that $g_{\alpha\nu}$ be universally tied to the background. To see this is the case, let us first point out that in exactly the same way, we might have used the $g^{\alpha\nu}$ tensor to define $A_{\pi}g^{\pi\nu}\!=\!A^{\nu}$ also in general. This would have let us define the inverse procedure of raising indices in tensors without changing the information content, once again provided that $g_{\alpha\nu}$ is universal. This would not only give us the complete procedure, but in addition it would help us solving the problem of the universality of $g_{\alpha\nu}$ and $g^{\alpha\nu}$ at the same time. To see how, we may decide to chain the two procedures on the same vector. We may, for instance, take a vector with an upper index and lower it down and then take this vector with a lowered index and raise it up again, and the result must be the initial tensor itself. This procedure has an ambiguity given by the fact that $g_{\pi\nu}$ and $g^{\pi\nu}$ have two indices, so that both $A_{\pi}g^{\pi\nu}$ and $A_{\pi}g^{\nu\pi}$ have the same right of being called $A^{\nu}$ like both $A^{\pi}g_{\pi\nu}$ and $A^{\pi}g_{\nu\pi}$ have the same right of being called $A_{\nu}$ and, in principle, nothing tells us that, despite all possibilities being equally possible, they should be the same indeed. Raising an index up and then lowering it down will give us back the vector with which we have initially started, and so $A_{\pi}g^{\pi\nu}g_{\sigma\nu}$ and $A_{\pi}g^{\nu\pi}g_{\sigma\nu}$ with $A_{\pi}g^{\pi\nu} g_{\nu\sigma}$ and $A_{\pi}g^{\nu\pi}g_{\nu\sigma}$ are equal to $A_{\sigma}$: because $A_{\pi}g^{\nu\pi}g_{\nu\sigma}\!=\!A_{\sigma}\!=\!A_{\pi}\delta^{\pi}_{\sigma}$ we get
\begin{eqnarray}
\nonumber
&A_{\mu}(g^{\mu\sigma}g_{\sigma\kappa}-\delta^{\mu}_{\kappa})=0\ \ \ \ \ \ \ \
A_{\mu}(g^{\sigma\mu}g_{\sigma\kappa}-\delta^{\mu}_{\kappa})=0\\
\nonumber
&A_{\mu}(g^{\mu\sigma}g_{\kappa\sigma}-\delta^{\mu}_{\kappa})=0\ \ \ \ \ \ \ \
A_{\mu}(g^{\sigma\mu}g_{\kappa\sigma}-\delta^{\mu}_{\kappa})=0
\end{eqnarray}
which is to be valid for any vector $A_{\mu}$ in general. Therefore
\begin{eqnarray}
\nonumber
g^{\mu\sigma}g_{\sigma\kappa}-\delta^{\mu}_{\kappa}=0\ \ \ \ \ \ \ \ 
g^{\sigma\mu}g_{\sigma\kappa}-\delta^{\mu}_{\kappa}=0\\
\nonumber
g^{\mu\sigma}g_{\kappa\sigma}-\delta^{\mu}_{\kappa}=0\ \ \ \ \ \ \ \
g^{\sigma\mu}g_{\kappa\sigma}-\delta^{\mu}_{\kappa}=0
\end{eqnarray}
identically. Taking the differences, after some work we arrive at
\begin{eqnarray}
\nonumber
&g_{\alpha \kappa}\!=\!g_{\kappa \alpha}\\
\nonumber
&g^{\alpha \kappa}\!=\!g^{\kappa \alpha}
\end{eqnarray}
together with the condition 
\begin{eqnarray}
\nonumber
&g^{\sigma\mu}g_{\kappa\sigma}\!=\!\delta^{\mu}_{\kappa}
\end{eqnarray}
valid in general. These relationships means that the tensors $g^{\nu\pi}$ and $g_{\nu\sigma}$ are symmetric and, seen as matrices, they are one the inverse of the other. Hence, raising and lowering indices are indeed inverse procedures, and because this also means that their determinant cannot vanish then they are not singular. The symmetry implies that the procedures of raising and lowering indices are in fact unambiguously defined. Non-singularity and symmetry together mean that the $g^{\nu\pi}$ or equivalently the $g_{\nu\sigma}$ tensors have all features defining the metric properties of a given geometry, so that these two tensors can be identified with the metrics of that geometry. And eventually this means that they are, in fact, universally tied to geometry, as required.

From the unity tensor we can form the quantity
\begin{eqnarray}
\nonumber
&\delta^{i_{0}i_{1}i_{2}i_{3}}_{j_{0}j_{1}j_{2}j_{3}}=\\
\nonumber
&=\delta^{i_{0}}_{j_{0}}\delta^{i_{1}}_{j_{1}}\delta^{i_{2}}_{j_{2}}\delta^{i_{3}}_{j_{3}}
\!-\!\delta^{i_{0}}_{j_{1}}\delta^{i_{1}}_{j_{0}}\delta^{i_{2}}_{j_{2}}\delta^{i_{3}}_{j_{3}}
\!+\!\delta^{i_{0}}_{j_{2}}\delta^{i_{1}}_{j_{0}}\delta^{i_{2}}_{j_{1}}\delta^{i_{3}}_{j_{3}}
\!-\!\delta^{i_{0}}_{j_{3}}\delta^{i_{1}}_{j_{0}}\delta^{i_{2}}_{j_{1}}\delta^{i_{3}}_{j_{2}}-\\
\nonumber
&-\delta^{i_{0}}_{j_{0}}\delta^{i_{1}}_{j_{2}}\delta^{i_{2}}_{j_{1}}\delta^{i_{3}}_{j_{3}}
\!+\!\delta^{i_{0}}_{j_{1}}\delta^{i_{1}}_{j_{2}}\delta^{i_{2}}_{j_{0}}\delta^{i_{3}}_{j_{3}}
\!-\!\delta^{i_{0}}_{j_{2}}\delta^{i_{1}}_{j_{1}}\delta^{i_{2}}_{j_{0}}\delta^{i_{3}}_{j_{3}}
\!+\!\delta^{i_{0}}_{j_{3}}\delta^{i_{1}}_{j_{1}}\delta^{i_{2}}_{j_{0}}\delta^{i_{3}}_{j_{2}}+\\
\nonumber
&+\delta^{i_{0}}_{j_{0}}\delta^{i_{1}}_{j_{3}}\delta^{i_{2}}_{j_{1}}\delta^{i_{3}}_{j_{2}}
\!-\!\delta^{i_{0}}_{j_{1}}\delta^{i_{1}}_{j_{3}}\delta^{i_{2}}_{j_{0}}\delta^{i_{3}}_{j_{2}}
\!+\!\delta^{i_{0}}_{j_{2}}\delta^{i_{1}}_{j_{3}}\delta^{i_{2}}_{j_{0}}\delta^{i_{3}}_{j_{1}}
\!-\!\delta^{i_{0}}_{j_{3}}\delta^{i_{1}}_{j_{2}}\delta^{i_{2}}_{j_{0}}\delta^{i_{3}}_{j_{1}}-\\
\nonumber
&-\delta^{i_{0}}_{j_{0}}\delta^{i_{1}}_{j_{1}}\delta^{i_{2}}_{j_{3}}\delta^{i_{3}}_{j_{2}}
\!+\!\delta^{i_{0}}_{j_{1}}\delta^{i_{1}}_{j_{0}}\delta^{i_{2}}_{j_{3}}\delta^{i_{3}}_{j_{2}}
\!-\!\delta^{i_{0}}_{j_{2}}\delta^{i_{1}}_{j_{0}}\delta^{i_{2}}_{j_{3}}\delta^{i_{3}}_{j_{1}}
\!+\!\delta^{i_{0}}_{j_{3}}\delta^{i_{1}}_{j_{0}}\delta^{i_{2}}_{j_{2}}\delta^{i_{3}}_{j_{1}}+\\
\nonumber
&+\delta^{i_{0}}_{j_{0}}\delta^{i_{1}}_{j_{2}}\delta^{i_{2}}_{j_{3}}\delta^{i_{3}}_{j_{1}}
\!-\!\delta^{i_{0}}_{j_{1}}\delta^{i_{1}}_{j_{2}}\delta^{i_{2}}_{j_{3}}\delta^{i_{3}}_{j_{0}}
\!+\!\delta^{i_{0}}_{j_{2}}\delta^{i_{1}}_{j_{1}}\delta^{i_{2}}_{j_{3}}\delta^{i_{3}}_{j_{0}}
\!-\!\delta^{i_{0}}_{j_{3}}\delta^{i_{1}}_{j_{1}}\delta^{i_{2}}_{j_{2}}\delta^{i_{3}}_{j_{0}}-\\
\nonumber
&-\delta^{i_{0}}_{j_{0}}\delta^{i_{1}}_{j_{3}}\delta^{i_{2}}_{j_{2}}\delta^{i_{3}}_{j_{1}}
\!+\!\delta^{i_{0}}_{j_{1}}\delta^{i_{1}}_{j_{3}}\delta^{i_{2}}_{j_{2}}\delta^{i_{3}}_{j_{0}}
\!-\!\delta^{i_{0}}_{j_{2}}\delta^{i_{1}}_{j_{3}}\delta^{i_{2}}_{j_{1}}\delta^{i_{3}}_{j_{0}}
\!+\!\delta^{i_{0}}_{j_{3}}\delta^{i_{1}}_{j_{2}}\delta^{i_{2}}_{j_{1}}\delta^{i_{3}}_{j_{0}}
\end{eqnarray}
which is a tensor and it is antisymmetric in each pair of indices.

The determinant of the metric tensor is always different from zero, so let us call $\mathrm{det}(g_{\mu \nu})\!=\!g$ (with $\mathrm{sign}\ g\!=\!-1$ because in the spacetime the signature is negative). The determinant transforms as
\begin{eqnarray}
\nonumber
g'=\mathrm{det}\left|\frac{\partial x}{\partial x'}\right|^{2}g
\end{eqnarray}
which is not the transformation law of a tensor (although the signature of the metric tensor is indeed a true scalar).

On the other hand, it is also possible to define the non-tensorial quantity given by $\epsilon_{i_{0}i_{1}i_{2}i_{3}}$ such that it is equal to the unity for an even permutation of $(0123)$ and minus the unity for an odd permutation of $(0123)$, and that is zero otherwise. As this set of coefficients is completely antisymmetric and with a number of indices that is equal to the dimension, it follows that it has only one independent component, which then must transform as
\begin{eqnarray}
\nonumber
\frac{\partial x^{i_{0}}}{\partial x'^{i'_{0}}}\frac{\partial x^{i_{1}}}{\partial x'^{i'_{1}}}
\frac{\partial x^{i_{2}}}{\partial x'^{i'_{2}}}\frac{\partial x^{i_{3}}}{\partial x'^{i'_{3}}} \epsilon_{i_{0}i_{1}i_{2}i_{3}}=\epsilon_{i'_{0}i'_{1}i'_{2}i'_{3}}\alpha
\end{eqnarray}
for a given $\alpha$ as a function to be determined. To determine it, consider that the determinant of any generic matrix can always be written in terms of these coefficients according to
\begin{eqnarray}
\nonumber
\mathrm{det}M=\Sigma_{i_{j}}
\epsilon_{i_{0}i_{1}i_{2}i_{3}}M^{0 i_{0}}M^{1 i_{1}}M^{2 i_{2}}M^{3 i_{3}}
\end{eqnarray}
so that in particular
\begin{eqnarray}
\nonumber
\mathrm{det}\frac{\partial x}{\partial x'}
=\frac{\partial x^{i_{0}}}{\partial x'^{0}}\frac{\partial x^{i_{1}}}{\partial x'^{1}}
\frac{\partial x^{i_{2}}}{\partial x'^{2}}\frac{\partial x^{i_{3}}}{\partial x'^{3}}
\epsilon_{i_{0}i_{1}i_{2}i_{3}}=\epsilon_{0123}\alpha=\alpha
\end{eqnarray}
furnishing the $\alpha$ function. Joining results gives that
\begin{eqnarray}
\nonumber
\epsilon_{i'_{0}i'_{1}i'_{2}i'_{3}}
=\mathrm{det}\frac{\partial x'}{\partial x}\cdot
\frac{\partial x^{i_{0}}}{\partial x'^{i'_{0}}} \frac{\partial x^{i_{1}}}{\partial x'^{i'_{1}}}\frac{\partial x^{i_{2}}}{\partial x'^{i'_{2}}}\frac{\partial x^{i_{3}}}{\partial x'^{i'_{3}}}
\epsilon_{i_{0}i_{1}i_{2}i_{3}}
\end{eqnarray}
which is non-tensorial. However, we already know that
\begin{eqnarray}
\nonumber
g'=\left|\mathrm{det}\frac{\partial x}{\partial x'}\right|^{2}g
\end{eqnarray}
so that the two can be combined together to give 
\begin{eqnarray}
\nonumber
(g^{\frac{1}{2}}\epsilon_{\alpha\nu\sigma\tau})'
\!\!=\!\mathrm{sign}\ \mathrm{det}\frac{\partial x'}{\partial x}
\cdot\frac{\partial x^{\beta}}{\partial x'^{\alpha}}\frac{\partial x^{\mu}}{\partial x'^{\nu}}
\frac{\partial x^{\theta}}{\partial x'^{\sigma}}\frac{\partial x^{\rho}}{\partial x'^{\tau}}
\ (g^{\frac{1}{2}}\epsilon_{\beta\mu\theta\rho})
\end{eqnarray}
which is tensorial. To be more precise, the above is the transformation law of a pseudo-tensorial object. Therefore we may define
\begin{eqnarray}
\nonumber
\varepsilon_{\alpha\nu\sigma\tau}=\epsilon_{\alpha\nu\sigma\tau}|g|^{\frac{1}{2}}
\end{eqnarray}
which is a pseudo-tensor and which is completely antisymmetric.

The corresponding object with all upper indices would be given according to the analogous (though not identical) expression
\begin{eqnarray}
\nonumber
\varepsilon^{\alpha\nu\sigma\tau}=\epsilon^{\alpha\nu\sigma\tau}|g|^{-\frac{1}{2}}
\end{eqnarray}
as readers can see by themselves, repeating the proof in this case.

Finally, we have that 
\begin{eqnarray}
\nonumber
\varepsilon^{\alpha\beta\sigma\rho}\varepsilon_{\mu\nu\eta\pi}
=-\delta^{\alpha\beta\sigma\rho}_{\mu\nu\eta\pi}
\end{eqnarray}
as is easy to check. In fact one can very easily see that this is the case for one component, say
\begin{eqnarray}
\nonumber
-\varepsilon^{0123}\varepsilon_{0123}\!=\!|\varepsilon_{0123}|^{2}\!=\!1\!=\!\delta^{0123}_{0123}
\end{eqnarray}
and then one can finally notice that this is in fact the only independent component, all others being permutations of this one.

By employing these identities for the product of two completely antisymmetric pseudo-tensors, it is possible to see that for any antisymmetric tensor $A_{\eta\pi}\!=\!-A_{\pi\eta}$ we have
\begin{eqnarray}
\nonumber
&-\frac{1}{4}A_{\mu\nu}\varepsilon^{\mu\nu\eta\xi}\varepsilon_{\eta\xi\alpha\beta}
\!=\!\frac{1}{2}A_{\mu\nu}(\delta^{\mu}_{\alpha}\delta^{\nu}_{\beta}
\!-\!\delta^{\mu}_{\beta}\delta^{\nu}_{\alpha})\!=\!A_{\alpha\beta}
\end{eqnarray}
and that is
\begin{eqnarray}
\nonumber
&A_{\alpha\beta}\!=\!
-\frac{1}{4}A_{\mu\nu}\varepsilon^{\mu\nu\eta\xi}\varepsilon_{\eta\xi\alpha\beta}
\end{eqnarray}
identically. Always employing these identities for the product of two completely antisymmetric pseudo-tensors, it is also possible to see that for any antisymmetric tensor we have
\begin{eqnarray}
\nonumber
&(A_{\pi\eta}A_{\mu\nu}\varepsilon^{\mu\nu\eta\iota}
\!+\!\frac{1}{4}\delta_{\pi}^{\iota}A_{\mu\nu}A_{\alpha\beta}\varepsilon^{\mu\nu\alpha\beta})
\varepsilon_{\sigma\rho\iota\kappa}=\\
\nonumber
&=2A_{\pi\eta}A_{\mu\nu}(\delta^{\mu}_{\sigma}\delta^{\nu}_{\rho}\delta^{\eta}_{\kappa}
\!+\!\delta^{\nu}_{\sigma}\delta^{\mu}_{\kappa}\delta^{\eta}_{\rho}
\!+\!\delta^{\nu}_{\kappa}\delta^{\mu}_{\rho}\delta^{\eta}_{\sigma})+\\
\nonumber
&+\delta_{\pi}^{\iota}A_{\mu\nu}A_{\alpha\beta}(\delta^{\alpha}_{\rho}\delta^{\beta}_{\sigma}\delta^{\mu}_{\iota}\delta^{\nu}_{\kappa}
\!+\!\delta^{\alpha}_{\kappa}\delta^{\beta}_{\sigma}\delta^{\mu}_{\rho}\delta^{\nu}_{\iota}
\!+\!\delta^{\alpha}_{\sigma}\delta^{\beta}_{\iota}\delta^{\mu}_{\rho}\delta^{\nu}_{\kappa}+\\
\nonumber
&+\delta^{\alpha}_{\iota}\delta^{\beta}_{\rho}\delta^{\mu}_{\sigma}\delta^{\nu}_{\kappa}
\!+\!\delta^{\alpha}_{\rho}\delta^{\beta}_{\kappa}\delta^{\mu}_{\sigma}\delta^{\nu}_{\iota}
\!+\!\delta^{\alpha}_{\kappa}\delta^{\beta}_{\iota}\delta^{\mu}_{\sigma}\delta^{\nu}_{\rho})=\\
\nonumber
&=2A_{\pi\kappa}A_{\sigma\rho}\!+\!2A_{\pi\rho}A_{\kappa\sigma}\!+\!2A_{\pi\sigma}A_{\rho\kappa}+\\
\nonumber
&+A_{\pi\kappa}A_{\rho\sigma}
\!+\!A_{\rho\pi}A_{\kappa\sigma}
\!+\!A_{\rho\kappa}A_{\sigma\pi}+\\
\nonumber
&+A_{\sigma\kappa}A_{\pi\rho}
\!+\!A_{\sigma\pi}A_{\rho\kappa}
\!+\!A_{\sigma\rho}A_{\kappa\pi}\!\equiv\!0
\end{eqnarray}
and multiplying by $\varepsilon^{\sigma\rho\beta\kappa}$
\begin{eqnarray}
\nonumber
&0\!=\!(A_{\pi\eta}A_{\mu\nu}\varepsilon^{\mu\nu\eta\iota}
\!+\!\frac{1}{4}\delta_{\pi}^{\iota}A_{\mu\nu}A_{\alpha\beta}\varepsilon^{\mu\nu\alpha\beta})
\varepsilon_{\sigma\rho\iota\kappa}\varepsilon^{\sigma\rho\xi\kappa}=\\
\nonumber
&=-6(A_{\pi\eta}A_{\mu\nu}\varepsilon^{\mu\nu\eta\iota}
\!+\!\frac{1}{4}\delta_{\pi}^{\iota}A_{\mu\nu}A_{\alpha\beta}\varepsilon^{\mu\nu\alpha\beta})
\delta_{\iota}^{\xi}=\\
\nonumber
&=-6(A_{\pi\eta}A_{\mu\nu}\varepsilon^{\mu\nu\eta\xi}
\!+\!\frac{1}{4}\delta_{\pi}^{\xi}A_{\mu\nu}A_{\alpha\beta}\varepsilon^{\mu\nu\alpha\beta})
\end{eqnarray}
so that
\begin{eqnarray}
\nonumber
&A_{\pi\eta}A_{\mu\nu}\varepsilon^{\mu\nu\eta\xi}
\!=\!-\frac{1}{4}\delta_{\pi}^{\xi}A_{\mu\nu}A_{\alpha\beta}\varepsilon^{\mu\nu\alpha\beta}
\end{eqnarray}
as a general identity. Of course, we could increase even more the number of antisymmetric tensors and, always using the product of two completely antisymmetric pseudo-tensors, we could demonstrate higher-order identities. For our goals, however, the above are enough.

To summarize, the object $\delta_{\alpha}^{\nu}$ that is one or zero whether its indices are equal or different is a tensor called \emph{unity tensor}\index{Unity Tensor}. Then
\begin{eqnarray}
\begin{tabular}{|c|}
\hline\\
\ \ $\delta^{\alpha\beta\sigma\rho}_{\mu\nu\eta\pi}=$\\
$=\delta^{\alpha}_{\mu}\delta^{\beta}_{\nu}\delta^{\sigma}_{\eta}\delta^{\rho}_{\pi}
\!-\!\delta^{\alpha}_{\nu}\delta^{\beta}_{\mu}\delta^{\sigma}_{\eta}\delta^{\rho}_{\pi}
\!+\!\delta^{\alpha}_{\eta}\delta^{\beta}_{\mu}\delta^{\sigma}_{\nu}\delta^{\rho}_{\pi}
\!-\!\delta^{\alpha}_{\pi}\delta^{\beta}_{\mu}\delta^{\sigma}_{\nu}\delta^{\rho}_{\eta}-$\\
$-\delta^{\alpha}_{\mu}\delta^{\beta}_{\eta}\delta^{\sigma}_{\nu}\delta^{\rho}_{\pi}
\!+\!\delta^{\alpha}_{\nu}\delta^{\beta}_{\eta}\delta^{\sigma}_{\mu}\delta^{\rho}_{\pi}
\!-\!\delta^{\alpha}_{\eta}\delta^{\beta}_{\nu}\delta^{\sigma}_{\mu}\delta^{\rho}_{\pi}
\!+\!\delta^{\alpha}_{\pi}\delta^{\beta}_{\nu}\delta^{\sigma}_{\mu}\delta^{\rho}_{\eta}+$\\
$+\delta^{\alpha}_{\mu}\delta^{\beta}_{\pi}\delta^{\sigma}_{\nu}\delta^{\rho}_{\eta}
\!-\!\delta^{\alpha}_{\nu}\delta^{\beta}_{\pi}\delta^{\sigma}_{\mu}\delta^{\rho}_{\eta}
\!+\!\delta^{\alpha}_{\eta}\delta^{\beta}_{\pi}\delta^{\sigma}_{\mu}\delta^{\rho}_{\nu}
\!-\!\delta^{\alpha}_{\pi}\delta^{\beta}_{\eta}\delta^{\sigma}_{\mu}\delta^{\rho}_{\nu}-$\\
$-\delta^{\alpha}_{\mu}\delta^{\beta}_{\nu}\delta^{\sigma}_{\pi}\delta^{\rho}_{\eta}
\!+\!\delta^{\alpha}_{\nu}\delta^{\beta}_{\mu}\delta^{\sigma}_{\pi}\delta^{\rho}_{\eta}
\!-\!\delta^{\alpha}_{\eta}\delta^{\beta}_{\mu}\delta^{\sigma}_{\pi}\delta^{\rho}_{\nu}
\!+\!\delta^{\alpha}_{\pi}\delta^{\beta}_{\mu}\delta^{\sigma}_{\eta}\delta^{\rho}_{\nu}+$\\
$+\delta^{\alpha}_{\mu}\delta^{\beta}_{\eta}\delta^{\sigma}_{\pi}\delta^{\rho}_{\nu}
\!-\!\delta^{\alpha}_{\nu}\delta^{\beta}_{\eta}\delta^{\sigma}_{\pi}\delta^{\rho}_{\mu}
\!+\!\delta^{\alpha}_{\eta}\delta^{\beta}_{\nu}\delta^{\sigma}_{\pi}\delta^{\rho}_{\mu}
\!-\!\delta^{\alpha}_{\pi}\delta^{\beta}_{\nu}\delta^{\sigma}_{\eta}\delta^{\rho}_{\mu}-$\\
$-\delta^{\alpha}_{\mu}\delta^{\beta}_{\pi}\delta^{\sigma}_{\eta}\delta^{\rho}_{\nu}
\!+\!\delta^{\alpha}_{\nu}\delta^{\beta}_{\pi}\delta^{\sigma}_{\eta}\delta^{\rho}_{\mu}
\!-\!\delta^{\alpha}_{\eta}\delta^{\beta}_{\pi}\delta^{\sigma}_{\nu}\delta^{\rho}_{\mu}
\!+\!\delta^{\alpha}_{\pi}\delta^{\beta}_{\eta}\delta^{\sigma}_{\nu}\delta^{\rho}_{\mu}$\ \ \ \
\\ \\
\hline
\end{tabular}
\end{eqnarray}
is called \emph{antisymmetric unity tensor}\index{Antisymmetric Unity Tensor}. It is postulated that there exist two tensors that are symmetric $g_{\alpha\kappa}\!=\!g_{\kappa\alpha}$ and $g^{\alpha\kappa}\!=\!g^{\kappa\alpha}$ such that
\begin{eqnarray}
\begin{tabular}{|c|}
\hline\\
\ \ $g^{\sigma\mu}g_{\kappa\sigma}\!=\!\delta^{\mu}_{\kappa}$\ \ \ \ \\ \\
\hline
\end{tabular}
\end{eqnarray}
called \emph{metric tensors}\index{Metric Tensor}. We define $\mathrm{det}(g_{\mu \nu})\!=\!g$ and we introduce the quantity $\epsilon_{i_{0}i_{1}i_{2}i_{3}}$ that is equal to the unity, minus unity, or zero according to whether the array $(i_{0}i_{1}i_{2}i_{3})$ is an even, odd, or no permutation of the array $(0123)$, and then we define
\begin{eqnarray}
\begin{tabular}{|c|}
\hline\\
\ \ $\varepsilon^{\alpha\nu\sigma\tau}
\!=\!\epsilon^{\alpha\nu\sigma\tau}|g|^{-\frac{1}{2}}$\ \ \ \ \\ \\
\hline
\end{tabular}\\
\begin{tabular}{|c|}
\hline\\
\ \ $\varepsilon_{\alpha\nu\sigma\tau}
\!=\!\epsilon_{\alpha\nu\sigma\tau}|g|^{\frac{1}{2}}$\ \ \ \ \\ \\
\hline
\end{tabular}
\end{eqnarray}
which are pseudo-tensors that are completely antisymmetric such that
\begin{eqnarray}
\begin{tabular}{|c|}
\hline\\
\ \ $\varepsilon^{\alpha\beta\sigma\rho}\varepsilon_{\mu\nu\eta\pi}
=-\delta^{\alpha\beta\sigma\rho}_{\mu\nu\eta\pi}\label{ee}$\ \ \ \ \\ \\
\hline
\end{tabular}
\end{eqnarray}
called \emph{completely antisymmetric pseudo-tensors}\index{Completely Antisymmetric Pseudo-\\ Tensor}.

If a tensor is multiplied by the metric tensor and an index of the tensor is contracted with an index of the metric tensor, the result is another tensor with that index vertically moved, and this procedure is a covariant \emph{vertical reconfiguration}\index{Vertical Reconfiguration} of indices. If a tensor that is antisymmetric in $k$ indices is multiplied by the completely antisymmetric pseudo-tensors and the $k$ indices of the tensor are contracted with $k$ indices of the completely antisymmetric pseudo-tensors the result is a pseudo-tensor that is antisymmetric in $(4\!-\!k)$ of its indices, and which is called \emph{dual}\index{Dual} of the initial antisymmetric tensor.

So, for example, $T_{\alpha\beta}g^{\beta\rho}\!=\!T_{\alpha}^{\phantom{\alpha}\rho}$ is the definition of $T_{\alpha\beta}$ in which the second index has been raised. The same is true for the lowering procedure. The same can be done for any index of the initial tensor in general. Also, if $A_{\alpha\beta\iota}\!=\!-A_{\beta\alpha\iota}$ then $A_{\alpha\beta\iota}\varepsilon^{\alpha\beta\sigma\rho}\!=\!\ast A^{\sigma\rho}_{\phantom{\sigma\rho}\iota}$ is the dual of the initial tensor in the first two indices. And the same can be done for any string of antisymmetric indices of the initial tensor in general.

Notice that, according to this definition, then, the unity tensor can simply be seen as the metric tensor in which one index has been raised or equivalently as the inverse metric tensor in which one index has been lowered. That is $g^{\mu}_{\phantom{\mu}\kappa}\!=\!
g_{\kappa}^{\phantom{\kappa}\mu}\!=\!\delta^{\mu}_{\kappa}$ in general. Notice also that, according to this definition, the dual of the completely antisymmetric pseudo-tensor is just a combinations of unity tensors.

Given the antisymmetric tensor $A_{\nu\theta}\!=\!-A_{\theta\nu}$ we have that
\begin{eqnarray}
&A_{\nu}^{\nu}\!=\!g^{\nu\theta}A_{\nu\theta}\!=\!0
\end{eqnarray}
showing that an antisymmetric tensor is always irreducible. Also
\begin{eqnarray}
&A_{\alpha\beta}\!=\!
-\frac{1}{4}A_{\mu\nu}\varepsilon^{\mu\nu\eta\xi}\varepsilon_{\eta\xi\alpha\beta}
\end{eqnarray}
as well as
\begin{eqnarray}
&A_{\pi\eta}A_{\mu\nu}\varepsilon^{\mu\nu\eta\xi}
\!=\!-\frac{1}{4}\delta_{\pi}^{\xi}A_{\mu\nu}A_{\alpha\beta}\varepsilon^{\mu\nu\alpha\beta}
\label{aae}
\end{eqnarray}
which are valid as geometric identities. We remark that it is then possible to give a covariant definition of the trace of a matrix according to
\begin{eqnarray}
&\mathrm{tr}\ T\!:=\!T_{\alpha\beta}g^{\alpha\beta}
\end{eqnarray}
as well known. The covariant definition of determinant of a matrix is
\begin{eqnarray}
&\mathrm{det}\ T\!:=\!\frac{1}{24}T_{\alpha\mu}T_{\beta\nu}T_{\sigma\eta}T_{\rho\pi} \varepsilon^{\alpha\beta\sigma\rho}\varepsilon^{\mu\nu\eta\pi}
\end{eqnarray}
and expanding the product of two Levi-Civita pseudo-tensors we get
\begin{eqnarray}
\nonumber
&\mathrm{det}\ T\!\equiv\!-\frac{1}{24}(\mathrm{tr}\ T)^{4}
\!-\!\frac{1}{8}(\mathrm{tr}\ T^{2})^{2}+\\
&+\frac{1}{4}(\mathrm{tr}\ T)^{2}(\mathrm{tr}\ T^{2})
\!-\!\frac{1}{3}(\mathrm{tr}\ T)(\mathrm{tr}\ T^{3})
\!+\!\frac{1}{4}(\mathrm{tr}\ T^{4})
\end{eqnarray}
expressing the determinant in terms of the trace of the initial matrix.

We notice the fundamental fact that now that we have a procedure of vertical reconfiguration of indices, any tensor can be brought to the form in which all indices are either in the upper or in the lower position. Therefore, in the following it will no longer matter that we specify the vertical configuration of indices in tensors. Also, the completely antisymmetric tensors display some additional interesting features. Because completely antisymmetric tensors cannot have more than $4$ indices and because the dualization always brings this number from $k$ to $(4\!-\!k)$ then completely antisymmetric tensors can always be written in a form with no more than $2$ indices, simplifying them.
\section{Tetradic structure}\label{tetrads}
The concepts introduced so far are very general in the way they have been mathematically defined. However, this does not mean that they perfectly recover the physical meaning of the objects that we intend to study. The mismatch has to do with dimensional arguments.

For example, consider, one more time, the gradient of a scalar, and two different sets of coordinates, for instance the rectilinear coordinates $(t,x,y,z)$ and the spherical coordinates $(t,r,\theta,\varphi)$, to compute its components. The scalars do not change in structure for a change of coordinates, so in the gradient the only thing we need to calculate are the expressions of the derivatives. In the rectilinear coordinates
\begin{eqnarray}
\nonumber
\frac{\partial \phi}{\partial x^{\alpha}}\!=\!\left(\frac{\partial \phi}{\partial t}\ \ \ \frac{\partial \phi}{\partial x}\ \ \ \frac{\partial \phi}{\partial y}\ \ \
\frac{\partial \phi}{\partial z}\right)
\end{eqnarray}
as very well known. In spherical coordinates however
\begin{eqnarray}
\nonumber
\frac{\partial \phi}{\partial x^{\alpha}}\!=\!\left(\frac{\partial \phi}{\partial t}\ \ \ \frac{\partial \phi}{\partial r}\ \ \ \frac{\partial \phi}{\partial \theta}\ \ \
\frac{\partial \phi}{\partial \varphi}\right)
\end{eqnarray}
and now something odd can be seen. Supposing for simplicity that the scalar does not have a physical dimension, the gradient would turn out to have the dimension of a inverse length. Indeed, so is the dimension of each component in rectilinear coordinates. But in spherical coordinates two components have the right dimension whereas two components do not: the two derivatives with respect to the two angles are dimensionless. This fact suggests that the mathematical formalism is to be enriched so to ensure that the physical meaning be preserved.

To do that we borrow from what has been done in the case of the vertical reconfiguration of indices. The idea now would be to introduce a basis of vectors $\xi^{\alpha}_{a}$ having two types of indices: one type is the usual coordinate index (written in Greek), referring to the component of the vector we are considering; the other type is a new physical index (written in Latin), referring to which vector of the basis we are taking into account. This basis of vectors can now be used as follows.

Consider a generic tensor $T_{\sigma\pi}$ and multiply it by a basis vector $\xi^{\sigma}_{s}$ so that we can contract two Greek indices together. The result will be an object of the type $T_{\sigma\pi}\xi^{\sigma}_{s}\!=\!T_{s\pi}$ in which the first Greek index has been converted into a Latin index. The same can be done for the other index, so that $T_{s \pi}\xi^{\pi}_{p}\!=\!T_{sp}$ in general. Putting things together gives $T_{\sigma\pi}\xi^{\sigma}_{s}\xi^{\pi}_{p}\!=\!T_{sp}$ also in general. In particular, we can take this in the case of the metric tensor $g_{\sigma\pi}\xi^{\sigma}_{s}\xi^{\pi}_{p}\!=\!g_{sp}$ where now $g_{sp}$ has a very special meaning. It is in fact the matrix whose component $ap$ assigns the results of the scalar product between the basis vectors $s$ and $p$ for all pairs of scalar products. Because it is always possible via an orthonormalization procedure to have the basis vectors orthogonal to one another and with unitary length, then it is always possible to reduce to the case in which $g_{sp}\!=\!\eta_{sp}$ for all components. Therefore, it is possible to write $g_{\sigma\pi}\xi^{\sigma}_{s}\xi^{\pi}_{p}\!=\!\eta_{sp}$ with no loss of generality.

By introducing a basis vector $\xi_{\alpha}^{a}$ the same procedure can be defined also in the case the indices are in the upper position. Of course in this case we would have that $g^{\sigma\pi}\xi_{\sigma}^{s}\xi_{\pi}^{p}\!=\!\eta^{sp}$ as expected.

With an argument completely analogous to the one used for the vertical movement of indices, converting a coordinate index to a physical index and then back requires that the two bases be related by the relationships $\xi^{\alpha}_{b}\xi_{\alpha}^{c}
\!=\!\delta^{c}_{b}$ and $\xi^{\alpha}_{k}\xi_{\sigma}^{k} \!=\!\delta^{\alpha}_{\sigma}$ for consistency.

It is now possible to put things together to invert the orthonormality relationships. We have in fact that
\begin{eqnarray}
\nonumber
&\eta_{sp}\xi_{\alpha}^{s}\xi_{\nu}^{p}
\!=\!(g_{\sigma\pi}\xi^{\sigma}_{s}\xi^{\pi}_{p})\xi_{\alpha}^{s}\xi_{\nu}^{p}
\!=\!g_{\sigma\pi}(\xi^{\sigma}_{s}\xi_{\alpha}^{s})(\xi^{\pi}_{p}\xi_{\nu}^{p})=\\
\nonumber
&=g_{\sigma\pi}\delta^{\sigma}_{\alpha}\delta^{\pi}_{\nu}\!=\!g_{\alpha\nu}
\end{eqnarray}
which shows that given the metric one can always extract the tetrads.

Let us now put this condition to work. In the example above, the metric in spherical coordinates is given with components
\begin{eqnarray}
\nonumber
&g_{tt}\!=\!1\\
\nonumber
&g_{rr}\!=\!-1\\
\nonumber
&g_{\theta\theta}\!=\!-r^{2}\\
\nonumber
&g_{\varphi\varphi}\!=\!-r^{2}|\!\sin{\theta}|^{2}
\end{eqnarray}
and therefore
\begin{eqnarray}
\nonumber
&\eta_{sp}\xi_{t}^{s}\xi_{t}^{p}\!=\!1\\
\nonumber
&\eta_{sp}\xi_{r}^{s}\xi_{r}^{p}\!=\!-1\\
\nonumber
&\eta_{sp}\xi_{\theta}^{s}\xi_{\theta}^{p}\!=\!-r^{2}\\
\nonumber
&\eta_{sp}\xi_{\varphi}^{s}\xi_{\varphi}^{p}\!=\!-r^{2}|\!\sin{\theta}|^{2}
\end{eqnarray}
suggesting
\begin{eqnarray}
\nonumber
&\xi_{t}^{0}\!=\!1\ \ \ \ \ \ \ \
\xi_{r}^{1}\!=\!1\ \ \ \ \ \ \ \
\xi_{\theta}^{2}\!=\!r\ \ \ \ \ \ \ \
\xi_{\varphi}^{3}\!=\!r\sin{\theta}
\end{eqnarray}
for the basis. The dual basis would then be
\begin{eqnarray}
\nonumber
&\xi^{t}_{0}\!=\!1\ \ \ \ \ \ \ \
\xi^{r}_{1}\!=\!1\ \ \ \ \ \ \ \
\xi^{\theta}_{2}\!=\!\frac{1}{r}\ \ \ \ \ \ \ \
\xi^{\varphi}_{3}\!=\!\frac{1}{r\sin{\theta}}
\end{eqnarray}
and now one can employ such a basis to re-name the gradient of the scalar field above. Once this is done we have
\begin{align}
\nonumber
\xi^{\alpha}_{j}\frac{\partial \phi}{\partial x^{\alpha}}
\!=\!\left(\xi^{t}_{0}\frac{\partial \phi}{\partial t}\ \ \
\xi^{r}_{1}\frac{\partial \phi}{\partial r}\ \ \
\xi^{\theta}_{2}\frac{\partial \phi}{\partial \theta}\ \ \
\xi^{\varphi}_{3}\frac{\partial \phi}{\partial \varphi}\right)=\\
\nonumber
=\left(\frac{\partial \phi}{\partial t}\ \ \
\frac{\partial \phi}{\partial r}\ \ \
\frac{1}{r}\frac{\partial \phi}{\partial \theta}\ \ \
\frac{1}{r\sin{\theta}}\frac{\partial \phi}{\partial \varphi}\right)
\end{align}
where all problems raised above have disappeared. In fact, all components are now dimensionally homogeneous, and all of them have the right dimension of inverse of length. And these ones are the physically meaningful components of the gradient of the scalar field.

This discussion might look like a simple exercise of dimensional analysis, but it reveals that to become capable of describing physical quantities in a meaningful manner the underlying mathematical setting must be improved. The additional tools are the bases of tetrads.

So let us summarize the main conclusions by saying that one can always introduce two bases of vectors $\xi^{a}_{\sigma}$ and $\xi_{a}^{\sigma}$ dual of one another
\begin{eqnarray}
\begin{tabular}{|c|}
\hline\\
\ \ $\xi^{a}_{\mu}\xi_{r}^{\mu}=\delta_{r}^{a}$\ \ \ \ \\
\ \ $\xi^{a}_{\mu}\xi_{a}^{\rho}=\delta^{\rho}_{\mu}$\ \ \ \ \\ \\
\hline
\end{tabular}
\label{dual}
\end{eqnarray}
and verifying the orthonormality conditions
\begin{eqnarray}
\begin{tabular}{|c|}
\hline\\
\ \ $g^{\alpha\beta}\xi_{\alpha}^{a}\xi_{\beta}^{b}=\eta^{ab}$\ \ \ \ \\
\ \ $g_{\alpha\beta}\xi^{\alpha}_{a}\xi^{\beta}_{b}=\eta_{ab}$\ \ \ \ \\ \\
\hline
\end{tabular}
\label{gee}
\end{eqnarray}
with
\begin{eqnarray}
\begin{tabular}{|c|}
\hline\\
\ \ $\eta\!=\!\eta^{T}\!=\!\eta^{-1}\!=\!\left(\begin{array}{c|ccc}
\!1&0\!&\!0\!&\!0\!\\
\hline
\!0&-1\!&\!0\!&\!0\!\\
\!0&0\!&\!-1\!&\!0\!\\
\!0&0\!&\!0\!&\!-1\!\\
\end{array}\right)$\ \ \ \ \\ \\
\hline
\end{tabular}
\end{eqnarray}
where $\xi^{a}_{\sigma}$ and $\xi_{a}^{\sigma}$ are called \emph{tetrads}\index{Tetrads} and $\eta$ is the \emph{Minkowski matrix}\index{Minkowskian Metric}.

Taking a tensor with at least one Greek index, multiplying it by the tetrad and contracting one of the Greek indices of the tensor with the Greek index of the tetrad, we obtain a tensor with a Latin index, and in doing this we have defined a procedure of \emph{conversion to physical components} for tensors. The \emph{vertical reconfiguration}\index{Vertical Reconfiguration} of indices for physical components is done in terms of the Minkowski matrix.

So for instance $V_{\alpha}\xi^{\alpha}_{i}\!=\!V_{i}$ is just the initial tensor in physical components. And clearly $V^{j}\!=\!V_{i}\eta^{ij}$ is just the definition of the tensor $V^{j}$ in which the index has been raised. The same can be done for the lowering procedure. Hence, the passage to physical components can occur regardless of the vertical position of the index. And of course the same procedure can be done on any index of the initial tensor.

We remark that the Minkowski matrix gives to the temporal component a privileged role. We will comment about this in the following.
\section{Active transformations in real representation}\label{real}
The discussion above has shown how the introduction of orthonormal tetrads can solve the problem of the dimensional consistency of tensorial components. However, it produces another problem of its own: we have to find what is the transformation of the tetrads.

Under a coordinate transformation, the Greek index ensures the transformation law of a vector, exactly as seen above. However, we now have to find the transformation related to Latin indices.

Although choosing the bases to be orthonormal is in general always possible, we still have to ensure that all transformations between bases maintain such a structure. Going from the basis $\xi^{\sigma}_{a}$ to another basis $\xi'^{\sigma}_{a}$ in terms of the transformation $\xi'^{\sigma}_{a}\!=\!\Lambda^{b}_{a}\xi^{\sigma}_{b}$ is always possible but it has to be done taking care that the transformation $\Lambda^{b}_{a}$ preserve the structure of the Minkowskian background. Mathematically
\begin{eqnarray}
\nonumber
\eta_{jk}(\Lambda^{-1})^{j}_{\phantom{j}a}(\Lambda^{-1})^{k}_{\phantom{k}b}
\!=\!\eta'_{ab}\!=\!\eta_{ab}
\end{eqnarray}
or equivalently
\begin{eqnarray}
\nonumber
\Lambda^{T}\eta\Lambda\!=\!\eta
\end{eqnarray}
which means that $\Lambda$ is a Lorentz transformation.

In trading coordinate transformations for Lorentz transformations, we have renounced to a general transformation in favour of a transformation with a specific structure, which can therefore be made explicit.

In fact, we know from the theory of Lie groups that any continuous transformation is writable according to a perturbative expansion in products of the infinitesimal parameters times their generators. So
\begin{eqnarray}
\nonumber
\Lambda\!=\!e^{\frac{1}{2}\sigma^{ab}\theta_{ab}}
\!=\!\sum_{k}\frac{1}{k!}\left(\frac{1}{2}\sigma^{ab}\theta_{ab}\right)^{k}
\end{eqnarray}
in general. For infinitesimal parameters, this becomes
\begin{eqnarray}
\nonumber
\Lambda\!\approx\!\mathbb{I}\!+\!\frac{1}{2}\sigma^{ab}\delta\theta_{ab}
\end{eqnarray}
so that in the case of Lorentz transformations we must have
\begin{eqnarray}
\nonumber
&\eta\!\approx\!(\mathbb{I}+\frac{1}{2}\sigma^{ab}\delta\theta_{ab})
\eta(\mathbb{I}+\frac{1}{2}\sigma^{cd}\delta\theta_{cd})^{T}\approx\\
\nonumber
&\approx\eta\!+\!\frac{1}{2}\eta\sigma_{cd}^{T}\delta\theta^{cd}
+\frac{1}{2}\sigma^{ab}\eta\delta\theta_{ab}
\end{eqnarray}
up to higher-order terms. Consequently
\begin{eqnarray}
\nonumber
(\sigma_{ab}\eta)^{T}\!+\!\sigma_{ab}\eta\!=\!0
\end{eqnarray}
which means that $\sigma_{ab}\eta$ must be antisymmetric. It is very easy to see that $4$-dimensional matrices that are antisymmetric amount to a total of $6$, they can be chosen as
\begin{eqnarray}
\nonumber
&B^{1}\!=\!\left(\begin{array}{c|ccc}
\!0&1\!&\!0\!&\!0\!\\
\hline
\!1&0\!&\!0\!&\!0\!\\
\!0&0\!&\!0\!&\!0\!\\
\!0&0\!&\!0\!&\!0\!\\
\end{array}\right)\\
\nonumber
&B^{2}\!=\!\left(\begin{array}{c|ccc}
\!0&0\!&\!1\!&\!0\!\\
\hline
\!0&0\!&\!0\!&\!0\!\\
\!1&0\!&\!0\!&\!0\!\\
\!0&0\!&\!0\!&\!0\!\\
\end{array}\right)\\
\nonumber
&B^{3}\!=\!\left(\begin{array}{c|ccc}
\!0&0\!&\!0\!&\!1\!\\
\hline
\!0&0\!&\!0\!&\!0\!\\
\!0&0\!&\!0\!&\!0\!\\
\!1&0\!&\!0\!&\!0\!\\
\end{array}\right)
\end{eqnarray}
as the generators of the boosts and
\begin{eqnarray}
\nonumber
&R^{1}\!=\!\!\left(\!\begin{array}{c|ccc}
\!0&0\!&\!0\!&\!0\!\\
\hline
\!0&0\!&\!0\!&\!0\!\\
\!0&0\!&\!0\!&\!1\!\\
\!0&0\!&\!-1\!&\!0\!\\
\end{array}\!\right)\ \ \ \ \ \ \ \
\nonumber
R^{2}\!=\!\!\left(\!\begin{array}{c|ccc}
\!0&0\!&\!0\!&\!0\!\\
\hline
\!0&0\!&\!0\!&\!-1\!\\
\!0&0\!&\!0\!&\!0\!\\
\!0&1\!&\!0\!&\!0\!\\
\end{array}\!\right)\\
\nonumber
&R^{3}\!=\!\!\left(\!\begin{array}{c|ccc}
\!0&0\!&\!0\!&\!0\!\\
\hline
\!0&0\!&\!1\!&\!0\!\\
\!0&-1\!&\!0\!&\!0\!\\
\!0&0\!&\!0\!&\!0\!\\
\end{array}\!\right)
\end{eqnarray}
as the generators of the rotations. It is possible, by a straightforward calculation, to see that they verify all the commutation relationships given by
\begin{eqnarray}
\nonumber
&[B^{1},B^{2}]\!=\!R^{3}\\
\nonumber
&[B^{2},B^{3}]\!=\!R^{1}\\
\nonumber
&[B^{3},B^{1}]\!=\!R^{2}
\end{eqnarray}
among boosts with
\begin{eqnarray}
\nonumber
&[R^{1},R^{2}]=-R^{3}\\
\nonumber
&[R^{2},R^{3}]=-R^{1}\\
\nonumber
&[R^{3},R^{1}]=-R^{2}
\end{eqnarray}
among rotations and with
\begin{eqnarray}
\nonumber
&[B^{1},R^{2}]=-B^{3}\ \ \ \ \ \ \ \
\ \ \ \ \ \ \ \ [B^{2},R^{1}]=B^{3}\\
\nonumber
&[B^{2},R^{3}]=-B^{1}\ \ \ \ \ \ \ \
\ \ \ \ \ \ \ \ [B^{3},R^{2}]=B^{1}\\
\nonumber
&[B^{3},R^{1}]=-B^{2}\ \ \ \ \ \ \ \
\ \ \ \ \ \ \ \ [B^{1},R^{3}]=B^{2}
\end{eqnarray}
between different boosts and rotations. In a more compact manner
\begin{eqnarray}
\nonumber
&[B_{A},B_{B}]\!=\!\varepsilon_{ABC}R^{C}
\end{eqnarray}
among boosts and
\begin{eqnarray}
\nonumber
&[R_{A},R_{B}]=-\varepsilon_{ABC}R^{C}
\end{eqnarray}
among rotations and
\begin{eqnarray}
\nonumber
&[B_{A},R_{B}]=-\varepsilon_{ABC}B^{C}
\end{eqnarray}
between boosts and rotations. Capital letters indicate that indices run over the values $1$, $2$, $3$, following the rule of being raised/lowered by changing sign, while $\varepsilon_{ABC}$ is the completely antisymmetric pseudo-tensor such that $\varepsilon_{123} \!=\!1$ and $\varepsilon^{123} \!=\!-1$ exactly as it has been defined in the section above, but in the three-dimensional case.

Let us now compact this time-and-space way of writing generators into a unique spacetime representation. To do that we re-name
\begin{eqnarray}
\nonumber
B^{A}\!=\!\sigma^{0A}\!=\!-\sigma^{A0}\\
\nonumber
-R^{A}\varepsilon_{ABC}\!=\!\sigma_{BC}\!=\!-\sigma_{CB}
\end{eqnarray}
where, as above, capital letters indicate that indices run over the numerals $1$, $2$, $3$, following the rule of being raised/lowered by changing sign while the value $0$ follows the rule of being raised/lowered without changing sing. With this notation, all generators can be written in terms of the single spacetime expression
\begin{eqnarray}
\nonumber
(\sigma_{ab})^{i}_{\phantom{i}j}\!=\!\delta^{i}_{a}\eta_{jb} \!-\!\delta^{i}_{b}\eta_{ja}
\end{eqnarray}
which is in fact quite compact.

Their commutation relationships are
\begin{eqnarray}
\nonumber
[\sigma_{ab},\sigma_{cd}]\!=\!\eta_{ad}\sigma_{bc}\!-\!\eta_{ac}\sigma_{bd}
\!+\!\eta_{bc}\sigma_{ad}\!-\!\eta_{bd}\sigma_{ac}
\end{eqnarray}
as the reader can easily check with a direct substitution.

The above expression for the generators is that of the real representation, but it is a general result of the theory of Lie algebras that the commutation relationships will be the same for every representation.

As for the $6$ parameters, they are given by $\varphi_{1}$, $\varphi_{2}$, $\varphi_{3}$ for the three rapidities and $\theta_{1}$, $\theta_{2}$, $\theta_{3}$ for the three Euler angles.

With a similar re-naming of indices, we get
\begin{eqnarray}
\nonumber
\varphi_{A}\!=\!\theta_{0A}\!=\!-\theta_{A0}\\
\nonumber
\theta^{A}\varepsilon_{ABC}\!=\!\theta_{BC}\!=\!-\theta_{CB}
\end{eqnarray}
so to have rapidities and Euler angles in one spacetime expression.

The full Lorentz transformation $\Lambda\!=\!\exp{(\sigma^{ab}\theta_{ab}/2)}$ is given, one-by-one, by the following
\begin{eqnarray}
\nonumber
\Lambda_{B1}\!=\!\left(\begin{array}{c|ccc}
\!\cosh{\varphi_{1}}&\sinh{\varphi_{1}}\!&\!0\!&\!0\!\\
\hline
\!\sinh{\varphi_{1}}&\cosh{\varphi_{1}}\!&\!0\!&\!0\!\\
\!0&0\!&\!1\!&\!0\!\\
\!0&0\!&\!0\!&\!1\!\\
\end{array}\right)
\end{eqnarray}
\begin{eqnarray}
\nonumber
\Lambda_{B2}\!=\!\left(\begin{array}{c|ccc}
\!\cosh{\varphi_{2}}&0\!&\!\sinh{\varphi_{2}}\!&\!0\!\\
\hline
\!0&1\!&\!0\!&\!0\!\\
\!\sinh{\varphi_{2}}&0\!&\!\cosh{\varphi_{2}}\!&\!0\!\\
\!0&0\!&\!0\!&\!1\!\\
\end{array}\right)
\end{eqnarray}
\begin{eqnarray}
\nonumber
\Lambda_{B3}\!=\!\left(\begin{array}{c|ccc}
\!\cosh{\varphi_{3}}&0\!&\!0\!&\!\sinh{\varphi_{3}}\!\\
\hline
\!0&1\!&\!0\!&\!0\!\\
\!0&0\!&\!1\!&\!0\!\\
\!\sinh{\varphi_{3}}&0\!&\!0\!&\!\cosh{\varphi_{3}}\!\\
\end{array}\right)
\end{eqnarray}
as the expressions for the boosts, with
\begin{eqnarray}
\nonumber
\Lambda_{R1}\!=\!\left(\begin{array}{c|ccc}
\!1&0\!&\!0\!&\!0\!\\
\hline
\!0&1\!&\!0\!&\!0\!\\
\!0&0\!&\!\cos{\theta_{1}}\!&\!\sin{\theta_{1}}\!\\
\!0&0\!&\!-\sin{\theta_{1}}\!&\!\cos{\theta_{1}}\!\\
\end{array}\right)
\end{eqnarray}
\begin{eqnarray}
\nonumber
\Lambda_{R2}\!=\!\left(\begin{array}{c|ccc}
\!1&0\!&\!0\!&\!0\!\\
\hline
\!0&\cos{\theta_{2}}\!&\!0\!&\!-\sin{\theta_{2}}\!\\
\!0&0\!&\!1\!&\!0\!\\
\!0&\sin{\theta_{2}}\!&\!0\!&\!\cos{\theta_{2}}\!\\
\end{array}\right)
\end{eqnarray}
\begin{eqnarray}
\nonumber
\Lambda_{R3}\!=\!\left(\begin{array}{c|ccc}
\!1&0\!&\!0\!&\!0\!\\
\hline
\!0&\cos{\theta_{3}}\!&\!\sin{\theta_{3}}\!&\!0\!\\
\!0&-\sin{\theta_{3}}\!&\!\cos{\theta_{3}}\!&\!0\!\\
\!0&0\!&\!0\!&\!1\!\\
\end{array}\right)
\end{eqnarray}
as the expressions for the rotations.

We notice that while the rotations are described in terms of circular trigonometric functions, the boosts are described by hyperbolic trigonometric functions, which means that the boosts are a type of rotation of complex angle. We will see that a very precise meaning can be attributed to this situation when talking about spinors.

Alternatively, one can also think that boosts are a type of rotation in the plane with one temporal and one spatial axis like rotations are rotations in the plane with two spatial axes. Hence, one might think at Lorentz transformations as generalized rotations in the spacetime.

The various rotations and boosts can be collected together into the single expression
\begin{eqnarray}
\nonumber
&(\Lambda)^{a}_{\phantom{a}b}\!=\!
\left(X^{2}\!+\!Y^{2}\!+\!\frac{1}{8}Z^{ij}Z_{ij}\right)\delta^{a}_{b}
\!-\!\frac{1}{2}Z^{ak}Z_{bk}+\\
\nonumber
&+\left(\frac{1}{2}YZ^{ij}\varepsilon_{ijbk}\!-\!XZ_{bk}\right)\eta^{ka}
\end{eqnarray}
where
\begin{eqnarray}
\nonumber
&\cos{y}\cosh{x}\!=\!X\ \ \ \ \mathrm{and} \ \ \ \ \sin{y}\sinh{x}\!=\!Y
\end{eqnarray}
with
\begin{eqnarray}
\nonumber
&\left(\frac{x\sinh{x}\cos{y}
+y\sin{y}\cosh{x}}{x^{2}+y^{2}}\right)\theta^{ab}+\\
\nonumber
&+\left(\frac{x\cosh{x}\sin{y}
-y\cos{y}\sinh{x}}{x^{2}+y^{2}}\right)\frac{1}{2}\theta_{ij}\varepsilon^{ijab}\!=\!Z^{ab}
\end{eqnarray}
in which
\begin{eqnarray}
\nonumber
&2x^{2}\!=\!a\!+\!\sqrt{a^{2}\!+\!b^{2}}\ \ \ \ \ \ \ \
\ \ \ \ \ \ \ \ 2y^{2}\!=\!-a\!+\!\sqrt{a^{2}\!+\!b^{2}}
\end{eqnarray}
in terms of
\begin{eqnarray}
\nonumber
&a\!=\!-\frac{1}{8}\theta_{ij}\theta^{ij}\ \ \ \ \ \ \ \
\ \ \ \ \ \ \ \ b\!=\!\frac{1}{16}\theta_{ij}\theta_{ab}\varepsilon^{ijab}
\end{eqnarray}
with $\theta_{ij}$ the parameters of the real Lorentz transformation.

To see that this expression actually contains all real Lorentz transformations, let us take the case of a single rotation, for $\theta_{12}\!=\!-\theta$, and notice that then $x\!=\!0$ and $y\!=\!\left|\theta/2\right|$, so that
\begin{eqnarray}
\nonumber
\cos{\left(\theta/2\right)}\!=\!X\\
\nonumber
-2\sin{\left(\theta/2\right)}\!=\!Z_{12}
\end{eqnarray}
as the explicit expression of the coefficients. The rotation is thus
\begin{eqnarray}
\nonumber
&(\Lambda)^{a}_{\phantom{a}b}\!=\!\delta^{a}_{b}
\!-\!(\delta^{a}_{1}\delta^{1}_{b}\!+\!\delta^{a}_{2}\delta^{2}_{b})(1-\cos{\theta})
\!-\!(\delta^{a}_{2}\delta^{1}_{b}-\delta^{a}_{1}\delta^{2}_{b})\sin{\theta}
\end{eqnarray}
or explicitly
\begin{eqnarray}
\nonumber
\Lambda\!=\!\left(\begin{array}{c|ccc}
\!1&0\!&\!0\!&\!0\!\\
\hline
\!0&\cos{\theta}\!&\!\sin{\theta}\!&\!0\!\\
\!0&-\sin{\theta}\!&\!\cos{\theta}\!&\!0\!\\
\!0&0\!&\!0\!&\!1\!\\
\end{array}\right)
\end{eqnarray}
which is exactly the $\Lambda_{R3}$ above. The same for each rotation. For one single boost, $\theta_{03}\!=\!\varphi$, so that $y\!=\!0$ and $x\!=\!\left|\varphi/2\right|$, and eventually
\begin{eqnarray}
\nonumber
\cosh{\left(\varphi/2\right)}\!=\!X\\
\nonumber
2\sinh{\left(\varphi/2\right)}\!=\!Z_{03}
\end{eqnarray}
as the explicit expression of the coefficients. The boosts is then
\begin{eqnarray}
\nonumber
&(\Lambda)^{a}_{\phantom{a}b}\!=\!\delta^{a}_{b}
\!-\!(\delta^{a}_{3}\delta^{3}_{b}\!+\!\delta^{a}_{0}\delta^{0}_{b})(1-\cosh{\varphi})
\!+\!(\delta^{a}_{3}\delta^{0}_{b}+\delta^{a}_{0}\delta^{3}_{b})\sinh{\varphi}
\end{eqnarray}
or explicitly
\begin{eqnarray}
\nonumber
\Lambda\!=\!\left(\begin{array}{c|ccc}
\!\cosh{\varphi}&0\!&\!0\!&\!\sinh{\varphi}\!\\
\hline
\!0&1\!&\!0\!&\!0\!\\
\!0&0\!&\!1\!&\!0\!\\
\!\sinh{\varphi}&0\!&\!0\!&\!\cosh{\varphi}\!\\
\end{array}\right)
\end{eqnarray}
which is exactly the $\Lambda_{B3}$ above. The same can be checked for every boost. Therefore the above formula does indeed recover each one of the individual real Lorentz transformations seen before.

Notice that by changing sign of the parameters we obtain the inverse transformation, which verifies
\begin{eqnarray}
\nonumber
&(\Lambda^{-1})^{i}_{\phantom{i}j}\!=\!\left(X^{2}\!+\!Y^{2}\!+\!\frac{1}{8}Z^{cd}Z_{cd}\right) \delta^{i}_{j}\!-\!\frac{1}{2}Z_{jc}Z^{ic}-\\
\nonumber
&-\left(\frac{1}{2}YZ^{cd}\varepsilon_{cdjq}\!-\!XZ_{jq}\right)\eta^{qi}=\\
\nonumber
&=\eta^{ib}[\left(X^{2}\!+\!Y^{2}\!+\!\frac{1}{8}Z^{cd}Z_{cd}\right)\delta^{a}_{b}
\!-\!\frac{1}{2}Z^{ac}Z_{bc}+\\
\nonumber
&+\left(\frac{1}{2}YZ^{cd}\varepsilon_{cdbp}\!-\!XZ_{bp}\right)\eta^{pa}]\eta_{aj}
\!=\!\eta^{ib}(\Lambda^{T})_{b}^{\phantom{b}a}\eta_{aj}
\end{eqnarray}
or in matricial form $\Lambda^{-1}\!=\!\eta^{-1}\Lambda^{T}\eta$ which is the same as $\eta\!=\!\Lambda^{T}\eta\Lambda$ given that $\eta^{-1}\!\equiv\!\eta$. This means that
\begin{eqnarray}
\nonumber
&(\Lambda)^{a}_{\phantom{a}b}\!=\!
\left(X^{2}\!+\!Y^{2}\!+\!\frac{1}{8}Z^{ij}Z_{ij}\right)\delta^{a}_{b}
\!-\!\frac{1}{2}Z^{ak}Z_{bk}+\\
\nonumber
&+\left(\frac{1}{2}YZ^{ij}\varepsilon_{ijbk}\!-\!XZ_{bk}\right)\eta^{ka}
\end{eqnarray}
is in fact a general way to write the real Lorentz transformations.

So, in terms of the parameters $\theta_{ij}$ and $\theta^{ij}\!=\!\eta^{ia}\eta^{jb}\theta_{ab}$ we define
\begin{eqnarray}
\begin{tabular}{|c|}
\hline\\
\ \ $a\!=\!-\frac{1}{8}\theta_{ij}\theta^{ij}$\ \ \ \ \\
\ \ $b\!=\!\frac{1}{16}\theta_{ij}\theta_{ab}\varepsilon^{ijab}$\ \ \ \ \\ \\
\hline
\end{tabular}
\end{eqnarray}
and then
\begin{eqnarray}
\begin{tabular}{|c|}
\hline\\
\ \ $2x^{2}\!=\!a\!+\!\sqrt{a^{2}\!+\!b^{2}}$\ \ \ \ \\
\ \ $2y^{2}\!=\!-a\!+\!\sqrt{a^{2}\!+\!b^{2}}$\ \ \ \ \\ \\
\hline
\end{tabular}
\end{eqnarray}
so to finally have
\begin{eqnarray}
\begin{tabular}{|c|}
\hline\\
\ \ $\cos{y}\cosh{x}\!=\!X$\ \ \ \ \\
\ \ $\sin{y}\sinh{x}\!=\!Y$\ \ \ \ \\
\ \ $\left(\frac{x\sinh{x}\cos{y}
+y\sin{y}\cosh{x}}{x^{2}+y^{2}}\right)\theta^{ab}+$\\
$+\left(\frac{x\cosh{x}\sin{y}
-y\cos{y}\sinh{x}}{x^{2}+y^{2}}\right)\frac{1}{2}\theta_{ij}\varepsilon^{ijab}\!=\!Z^{ab}$\ \ \ \ \\ \\
\hline
\end{tabular}
\end{eqnarray}
which can be proven to verify
\begin{eqnarray}
\begin{tabular}{|c|}
\hline\\
\ \ $X^{2}\!-\!Y^{2}\!+\!\frac{1}{8}Z^{ab}Z_{ab}\!=\!1$\ \ \ \ \\
\ \ $2XY\!-\!\frac{1}{16}Z^{ij}Z^{ab}\varepsilon_{ijab}\!=\!0$\ \ \ \ \\ \\
\hline
\end{tabular}
\end{eqnarray}
as general identities. With these coefficients, we can eventually write
\begin{eqnarray}
\begin{tabular}{|c|}
\hline\\
\ \ $(\Lambda)^{a}_{\phantom{a}b}\!=\!
\left(X^{2}\!+\!Y^{2}\!+\!\frac{1}{8}Z^{ij}Z_{ij}\right)\delta^{a}_{b}
\!-\!\frac{1}{2}Z^{ak}Z_{bk}+$\\
$+\left(\frac{1}{2}YZ^{ij}\varepsilon_{ijbk}\!-\!XZ_{bk}\right)\eta^{ka}
\label{rL}$\ \ \ \ \\ \\
\hline
\end{tabular}
\end{eqnarray}
as the general form of the \emph{real Lorentz transformation}\index{$\mathbb{R}$ represent. of Lorentz Transformation}.

Given a Lorentz transformation $\Lambda$, the set of functions $T$ and $T'$ transforming as
\begin{eqnarray}
\begin{tabular}{|c|}
\hline\\
\ \ $T'^{a'_{1}...a'_{m}}_{r'_{1}...r'_{n}}
\!=\!(\Lambda^{-1})^{r_{1}}_{\phantom{r_{1}}r'_{1}}...
(\Lambda^{-1})^{r_{n}}_{\phantom{r_{n}}r'_{n}}\cdot$\\
$\cdot (\Lambda)^{a'_{1}}_{\phantom{a'_{1}}a_{1}}...
(\Lambda)^{a'_{m}}_{\phantom{a'_{m}}a_{m}}T^{a_{1}...a_{m}}_{r_{1}...r_{n}}$\ \ \ \ \\ \\
\hline
\end{tabular}
\end{eqnarray}
are a \emph{physical tensor}\index{Physical Tensor} (we remark that there would now be no possibility for pseudo-tensors, since $\Lambda$ must be a \emph{special} Lorentz transformation, due to the fact that for local Lie transformations, all matrices are continuously connected to the identity matrix).

Symmetry properties and contractions are as they were given for the coordinate tensors in the previous section. Algebraic properties of sum and product are also given as above.

The \emph{real} Lorentz transformations are \emph{active transformations}.

A question that now naturally arises is whether it is possible to have other types of representation, for example a complex representation. Also, while we have proven that (\ref{rL}) is indeed a real Lorentz transformation, it would be interesting to see how one can obtain it in the first place. We will answer both these question in the following.
\section{Active transformations in complex representation}\label{complex}
In the previous two sections we have seen that, very generally, coordinate tensors are defined under coordinate transformations, known as passive transformations because the use of a particular coordinate system is a choice of the physicist. We have also seen that, quite naturally, we acquired the possibility to introduce physical tensors defined under real Lorentz transformations, known as active transformations because they entail an actual movement of the reference frame. The difference between the two can be made clearest at a conceptual level by considering that it is inconceivable that the choice of the variables used to write a physical problem might affect the problem itself, while an absolute movement or direction might happen to occur (even if so far we have no experimental evidence suggesting that some phenomena could have a dependence of this type). Na\"{\i}vely, nobody expects gravity to be attractive in spherical and repulsive in rectilinear coordinates, although the fact that gravitation might be different along a given direction of the universe is not unthinkable (although, again, never observed up to this moment). However, although passive transformations have a stronger sense of inevitability than active transformations, we will still retain active transformations as actual symmetries of the physical universe. Just above, we have seen that the active transformations can be described by the real representation of Lorentz transformations (\ref{rL}). Now we might ask whether other representations are possible. We will look for complex representations.

To find the Lorentz transformation in complex representation, we have to look for generators of the Lorentz algebra given in terms of complex matrices. The Lorentz algebra is defined as the one whose generators $\boldsymbol{\sigma}_{ab}\!=\!-\boldsymbol{\sigma}_{ba}$ must verify
\begin{eqnarray}
\nonumber
[\boldsymbol{\sigma}_{ab},\boldsymbol{\sigma}_{cd}]
\!=\!\eta_{ad}\boldsymbol{\sigma}_{bc}\!-\!\eta_{ac}\boldsymbol{\sigma}_{bd}
\!+\!\eta_{bc}\boldsymbol{\sigma}_{ad}\!-\!\eta_{bd}\boldsymbol{\sigma}_{ac}
\end{eqnarray}
as commutation relationships. And as we have already said, the specific generators that we want to find have to be complex-valued.

To actually find them, we write the commutation relationships in terms of the time and space projections
\begin{eqnarray}
\nonumber
&\boldsymbol{B}^{K}\!=\!\boldsymbol{\sigma}^{0K}\\
\nonumber
&\boldsymbol{R}^{K}\!=\!\frac{1}{2}\varepsilon^{KAB}\boldsymbol{\sigma}_{AB}
\end{eqnarray}
so that
\begin{eqnarray}
\nonumber
&[\boldsymbol{B}_{A},\boldsymbol{B}_{B}]=\varepsilon_{ABK}\boldsymbol{R}^{K}\\
\nonumber
&[\boldsymbol{R}_{A},\boldsymbol{R}_{B}]=-\varepsilon_{ABK}\boldsymbol{R}^{K}\\
\nonumber
&[\boldsymbol{B}_{A},\boldsymbol{R}_{B}]=-\varepsilon_{ABK}\boldsymbol{B}^{K}
\end{eqnarray}
with $\boldsymbol{B}_{A}$ and $\boldsymbol{R}_{A}$ representing boosts and rotations. Calling also
\begin{eqnarray}
\nonumber
&\frac{1}{2}(\boldsymbol{R}_{A}\!\pm\!i\boldsymbol{B}_{A})\!=\!\boldsymbol{A}^{\pm}_{A}
\end{eqnarray}
we get
\begin{eqnarray}
\nonumber
&[\boldsymbol{A}^{+}_{A},\boldsymbol{A}^{+}_{B}]=-\varepsilon_{ABK}\boldsymbol{A}^{+K}\\
\nonumber
&[\boldsymbol{A}^{-}_{A},\boldsymbol{A}^{-}_{B}]=-\varepsilon_{ABK}\boldsymbol{A}^{-K}\\
\nonumber
&[\boldsymbol{A}^{+}_{A},\boldsymbol{A}^{-}_{B}]=0
\end{eqnarray}
as two independent three-dimensional rotations. The problem is now to find at least one pair of complex three-dimensional rotations.

The solution depends on the dimension $d$ of the matrix, labelling the complex representation to have $(d\!-\!1)/2$-spin: the simplest case is given by the $1/2$-spin complex representation, and therefore we will look for $2\!\times\!2$ complex generators.

Looking for complex $2\!\times\!2$ matrices representing $3$-dimensional rotations, we have the solution of the problem already at hand. They are the Pauli matrices. Conventionally, they are given according to
\begin{eqnarray}
\nonumber
&\boldsymbol{\sigma}^{1}\!=\!\left(\begin{array}{cc}
\!0 \!&\! 1\!\\
\!1\!&\! 0\!
\end{array}\right)\ \ \ \ \ \ \ \
\nonumber
\boldsymbol{\sigma}^{2}\!=\!\left(\begin{array}{cc}
\!0 \!&\! -i\!\\
\!i\!&\! 0\!
\end{array}\right)\ \ \ \ \ \ \ \
\nonumber
\boldsymbol{\sigma}^{3}\!=\!\left(\begin{array}{cc}
\!1 \!&\! 0\!\\
\!0\!&\! -1\!
\end{array}\right)
\end{eqnarray}
and we can now track our steps back to the full transformation.

To do this, first notice that we can solve either for
\begin{eqnarray}
\nonumber
&\boldsymbol{A}^{+}_{A}\!=\!0\ \ \ \ \ \ \ \
\ \ \ \ \ \ \ \ \boldsymbol{A}^{-}_{A}\!=\!\frac{i}{2}\boldsymbol{\sigma}_{A}
\end{eqnarray}
or for
\begin{eqnarray}
\nonumber
&\boldsymbol{A}^{+}_{A}\!=\!\frac{i}{2}\boldsymbol{\sigma}_{A}\ \ \ \ \ \ \ \
\ \ \ \ \ \ \ \ \boldsymbol{A}^{-}_{A}\!=\!0:
\end{eqnarray}
recombining these matrices into the generators, we get
\begin{eqnarray}
\nonumber
&\boldsymbol{B}_{A}^{\pm}\!=\!\pm\frac{1}{2}\boldsymbol{\sigma}_{A}\\
\nonumber
&\boldsymbol{R}_{A}\!=\!\frac{i}{2}\boldsymbol{\sigma}_{A}
\end{eqnarray}
and in spacetime form
\begin{eqnarray}
\nonumber
&\boldsymbol{\sigma}^{0A}_{\pm}\!=\!\pm\frac{1}{2}\boldsymbol{\sigma}^{A}\\
\nonumber
&\boldsymbol{\sigma}_{AB}\!=\!-\frac{i}{2}\varepsilon_{ABC}\boldsymbol{\sigma}^{C}
\end{eqnarray}
as the $2$-dimensional complex generators of the Lorentz algebra.

As the reader may have noticed, the passage to the complex representation has generated a duplicity for the boosts. Such an ambiguity can be managed by having both $2$-dimensional forms merged into a single $4$-dimensional form according to
\begin{eqnarray}
\nonumber
&\boldsymbol{\sigma}^{0A}\!=\!\frac{1}{2}\!\left(\begin{array}{cc}
\!-\boldsymbol{\sigma}^{A} \!&\! 0\!\\
\!0 \!&\! \boldsymbol{\sigma}^{A}\!\\
\end{array}\right)\\
\nonumber
&\boldsymbol{\sigma}_{AB}\!=\!-\frac{i}{2}\varepsilon_{ABC}\!\left(\begin{array}{cc}
\!\boldsymbol{\sigma}^{C} \!&\! 0\!\\
\!0 \!&\! \boldsymbol{\sigma}^{C}\!\\
\end{array}\right)
\end{eqnarray}
encompassing both possibilities in a single generator. As a last step, we can see that upon introduction of the matrices
\begin{eqnarray}
\nonumber
&\left(\begin{array}{cc}
\!0 \!&\! \mathbb{I}\!\\
\!\mathbb{I} \!&\! 0\!\\
\end{array}\right)\!=\!\boldsymbol{\gamma}^{0}\\
\nonumber
&\left(\begin{array}{cc}
\!0 \!&\! \boldsymbol{\sigma}^{K}\!\\
\!-\boldsymbol{\sigma}^{K} \!&\! 0\!\\
\end{array}\right)\!=\!\boldsymbol{\gamma}^{K}
\end{eqnarray}
the above generators can be written according to
\begin{eqnarray}
\nonumber
&\boldsymbol{\sigma}^{ab}\!=\!
\frac{1}{4}\!\left[\boldsymbol{\gamma}^{a}\!,\!\boldsymbol{\gamma}^{b}\right]
\end{eqnarray}
in a purely $(1\!+\!3)$-dimensional spacetime form. The $\boldsymbol{\gamma}^{a}$ verify
\begin{eqnarray}
\nonumber
\{\boldsymbol{\gamma}^{a}\!,\!\boldsymbol{\gamma}^{b}\}\!=\!2\eta^{ab}\mathbb{I}
\end{eqnarray}
in terms of the Minkowskian matrix, which is a $(1\!+\!3)$-dimensional object. For completeness, we also have to write the relationship
\begin{eqnarray}
\nonumber
\boldsymbol{\sigma}_{ab}=-\frac{i}{2}\varepsilon_{abcd}\boldsymbol{\pi}\boldsymbol{\sigma}^{cd}
\end{eqnarray}
implicitly defining the parity-odd $\boldsymbol{\pi}$ matrix.\footnote{This matrix is what in literature is written as gamma with an index five for traditional reasons, but because nowadays there is no purpose for the index five we prefer to use an index-free notation. The chosen letter is for parity or projection as we will see later.}

One can prove by direct inspection that the $16$ matrices given by
\begin{eqnarray}
\nonumber
&\mathbb{I}\ \ \ \ \ \ \ \ \boldsymbol{\gamma}^{a}\ \ \ \ \ \ \ \ \boldsymbol{\sigma}^{ab}
\ \ \ \ \ \ \ \ \boldsymbol{\gamma}^{a}\boldsymbol{\pi}\ \ \ \ \ \ \ \ \boldsymbol{\pi}
\end{eqnarray}
are linearly independent and span the space of the $4\times4$-dimensional complex matrices, and so they form a basis for such a space.

Due to their importance, we will study more in detail the properties of these matrices. To begin, we have that they can be chosen with a normalization condition that will ensure the property
\begin{eqnarray}
\nonumber
\boldsymbol{\gamma}_{0} \boldsymbol{\gamma}_{a}^{\dagger} \boldsymbol{\gamma}_{0}
\!=\!\boldsymbol{\gamma}_{a}
\end{eqnarray}
implying
\begin{eqnarray}
\nonumber
\boldsymbol{\gamma}_{0} \boldsymbol{\sigma}_{ab}^{\dagger} \boldsymbol{\gamma}_{0}\!=\!-\boldsymbol{\sigma}_{ab}
\end{eqnarray}
as well as
\begin{eqnarray}
\nonumber
\boldsymbol{\pi}^{\dagger}\!=\!\boldsymbol{\pi}
\end{eqnarray}
specifying the behaviour of the gamma matrices under conjugation.

Again by direct inspection one can easily demonstrate that
\begin{eqnarray}
\nonumber
\boldsymbol{\gamma}_{a}\boldsymbol{\gamma}_{b}
\!=\!\eta_{ab} \mathbb{I}\!+\!2\boldsymbol{\sigma}_{ab}
\end{eqnarray}
for products of two gamma matrices. The products of three gamma matrices can also be computed and it results in
\begin{eqnarray}
\nonumber
\boldsymbol{\gamma}_{i}\boldsymbol{\gamma}_{j}\boldsymbol{\gamma}_{k}
=\boldsymbol{\gamma}_{i}\eta_{jk}-\boldsymbol{\gamma}_{j}\eta_{ik}+\boldsymbol{\gamma}_{k}\eta_{ij}
+i\varepsilon_{ijkq}\boldsymbol{\pi}\boldsymbol{\gamma}^{q}
\end{eqnarray}
showing that products of however many of these matrices can always be reduced to the product of at most two of them.

Because $\varepsilon_{0123}\!=\!1$ then $\boldsymbol{\pi}\!=\!i\boldsymbol{\gamma}^{0} \boldsymbol{\gamma}^{1} \boldsymbol{\gamma}^{2} \boldsymbol{\gamma}^{3}$ and hence
\begin{eqnarray}
\nonumber
\{\boldsymbol{\pi},\boldsymbol{\gamma}_{a}\}=0
\end{eqnarray}
as well as
\begin{eqnarray}
\nonumber
[\boldsymbol{\pi},\boldsymbol{\sigma}_{ab}]=0
\end{eqnarray}
as expected. In fact, this representation is reducible, and then Schur's lemma ensures us that there must exist a matrix different from the identity commuting with all of the generators of the group.

Consider now the above identity relating $3$ gamma matrices and compute the antisymmetrization of two indices, getting
\begin{eqnarray}
\nonumber
\boldsymbol{\gamma}_{i}[\boldsymbol{\gamma}_{j},\boldsymbol{\gamma}_{k}]
=2(-\boldsymbol{\gamma}_{j}\eta_{ik}+\boldsymbol{\gamma}_{k}\eta_{ij}
+i\varepsilon_{ijkq}\boldsymbol{\pi}\boldsymbol{\gamma}^{q})
\end{eqnarray}
as well as
\begin{eqnarray}
\nonumber
[\boldsymbol{\gamma}_{k},\boldsymbol{\gamma}_{j}]\boldsymbol{\gamma}_{i}
=2(\boldsymbol{\gamma}_{k}\eta_{ji}-\boldsymbol{\gamma}_{j}\eta_{ik}+
+i\varepsilon_{kjiq}\boldsymbol{\pi}\boldsymbol{\gamma}^{q})
\end{eqnarray}
which can now be summed and subtracted. Adding them gives
\begin{eqnarray}
\nonumber
[\boldsymbol{\gamma}_{i},[\boldsymbol{\gamma}_{j},\boldsymbol{\gamma}_{k}]]
=4(-\boldsymbol{\gamma}_{j}\eta_{ik}+\boldsymbol{\gamma}_{k}\eta_{ij})
\end{eqnarray}
or more compactly
\begin{eqnarray}
\nonumber
[\boldsymbol{\gamma}_{i},\boldsymbol{\sigma}_{jk}]
\!=\!\boldsymbol{\gamma}_{k}\eta_{ij}\!-\!\boldsymbol{\gamma}_{j}\eta_{ik}
\end{eqnarray}
while subtracting them would give
\begin{eqnarray}
\nonumber
\{\boldsymbol{\gamma}_{i},\boldsymbol{\sigma}_{jk}\}
\!=\!i\varepsilon_{ijkq}\boldsymbol{\pi}\boldsymbol{\gamma}^{q}
\end{eqnarray}
in a similar manner. These relationships will prove important later.

For the product of $4$ gamma matrices things get more complicated, but the above identities involving products of $2$ and $3$ gamma matrices come to help just as well. For instance, we have that
\begin{eqnarray}
\nonumber
&4[\boldsymbol{\sigma}_{ab},\boldsymbol{\sigma}_{cd}]\!=\!
[\boldsymbol{\gamma}_{a}\boldsymbol{\gamma}_{b}
\!-\!\eta_{ab}\mathbb{I},\boldsymbol{\gamma}_{c}\boldsymbol{\gamma}_{d}
\!-\!\eta_{cd}\mathbb{I}]\!\equiv\![\boldsymbol{\gamma}_{a}\boldsymbol{\gamma}_{b},\boldsymbol{\gamma}_{c}\boldsymbol{\gamma}_{d}]
\end{eqnarray}
because of the distributivity of the commutator and the fact that everything commutes with the identity. Then
\begin{eqnarray}
\nonumber
&4[\boldsymbol{\sigma}_{ab},\boldsymbol{\sigma}_{cd}]\!=\!
[\boldsymbol{\gamma}_{a}\boldsymbol{\gamma}_{b},\boldsymbol{\gamma}_{c}\boldsymbol{\gamma}_{d}]
\!=\!\boldsymbol{\gamma}_{a}\boldsymbol{\gamma}_{b}\boldsymbol{\gamma}_{c}\boldsymbol{\gamma}_{d}
\!-\boldsymbol{\gamma}_{c}\boldsymbol{\gamma}_{d}\boldsymbol{\gamma}_{a}\boldsymbol{\gamma}_{b}=\\
\nonumber
&=\boldsymbol{\gamma}_{a}\boldsymbol{\gamma}_{b}\boldsymbol{\gamma}_{c}\boldsymbol{\gamma}_{d}
-\boldsymbol{\gamma}_{c}\{\boldsymbol{\gamma}_{d},\boldsymbol{\gamma}_{a}\}\boldsymbol{\gamma}_{b}
+\{\boldsymbol{\gamma}_{c},\boldsymbol{\gamma}_{a}\}\boldsymbol{\gamma}_{d}\boldsymbol{\gamma}_{b}-\\
\nonumber
&-\boldsymbol{\gamma}_{a}\boldsymbol{\gamma}_{c}\{\boldsymbol{\gamma}_{d},\boldsymbol{\gamma}_{b}\}
+\boldsymbol{\gamma}_{a}\{\boldsymbol{\gamma}_{c},\boldsymbol{\gamma}_{b}\}\boldsymbol{\gamma}_{d}
-\boldsymbol{\gamma}_{a}\boldsymbol{\gamma}_{b}\boldsymbol{\gamma}_{c}\boldsymbol{\gamma}_{d}=\\
\nonumber
&=2(-\eta_{ad}\boldsymbol{\gamma}_{c}\boldsymbol{\gamma}_{b}
+\eta_{ac}\boldsymbol{\gamma}_{d}\boldsymbol{\gamma}_{b}
-\eta_{bd}\boldsymbol{\gamma}_{a}\boldsymbol{\gamma}_{c}
+\eta_{bc}\boldsymbol{\gamma}_{a}\boldsymbol{\gamma}_{d})
\end{eqnarray}
and using again the identity involving $2$ gamma matrices
\begin{eqnarray}
\nonumber
&\!\!\!\!\!\!\!\!4[\boldsymbol{\sigma}_{ab},\boldsymbol{\sigma}_{cd}]
\!=\!2(-\eta_{ad}\boldsymbol{\gamma}_{c}\boldsymbol{\gamma}_{b}
\!+\!\eta_{ac}\boldsymbol{\gamma}_{d}\boldsymbol{\gamma}_{b}
\!-\!\eta_{bd}\boldsymbol{\gamma}_{a}\boldsymbol{\gamma}_{c}
\!+\!\eta_{bc}\boldsymbol{\gamma}_{a}\boldsymbol{\gamma}_{d})=\\
\nonumber
&=2[-\eta_{ad}(\eta_{cb}\mathbb{I}\!+\!2\boldsymbol{\sigma}_{cb})
+\eta_{ac}(\eta_{db}\mathbb{I}\!+\!2\boldsymbol{\sigma}_{db})-\\
\nonumber
&-\eta_{bd}(\eta_{ac}\mathbb{I}\!+\!2\boldsymbol{\sigma}_{ac})
+\eta_{bc}(\eta_{ad}\mathbb{I}\!+\!2\boldsymbol{\sigma}_{ad})]:
\end{eqnarray}
all terms proportional to the identity cancel, leaving
\begin{eqnarray}
\nonumber
&[\boldsymbol{\sigma}_{ab},\boldsymbol{\sigma}_{cd}]
\!=\!\eta_{ad}\boldsymbol{\sigma}_{bc}-\eta_{ac}\boldsymbol{\sigma}_{bd}
-\eta_{bd}\boldsymbol{\sigma}_{ac}+\eta_{bc}\boldsymbol{\sigma}_{ad}
\end{eqnarray}
confirming indeed that the $\boldsymbol{\sigma}_{ab}$ matrices are the complex generators of the Lorentz algebra. Additionally, we have
\begin{eqnarray}
\nonumber
&4\{\boldsymbol{\sigma}_{ab},\boldsymbol{\sigma}_{cd}\}\!=\!
4\boldsymbol{\sigma}_{ab}\boldsymbol{\sigma}_{cd}\!+\!
4\boldsymbol{\sigma}_{cd}\boldsymbol{\sigma}_{ab}=\\
\nonumber
&=(\boldsymbol{\gamma}_{a}\boldsymbol{\gamma}_{b}\!-\!\eta_{ab}\mathbb{I})
(\boldsymbol{\gamma}_{c}\boldsymbol{\gamma}_{d}\!-\!\eta_{cd}\mathbb{I})
\!+\!(\boldsymbol{\gamma}_{c}\boldsymbol{\gamma}_{d}\!-\!\eta_{cd}\mathbb{I})
(\boldsymbol{\gamma}_{a}\boldsymbol{\gamma}_{b}\!-\!\eta_{ab}\mathbb{I})=\\
\nonumber
&=2\eta_{ab}\eta_{cd}\mathbb{I}
\!-\!2\eta_{ab}\boldsymbol{\gamma}_{c}\boldsymbol{\gamma}_{d}
\!-\!2\eta_{cd}\boldsymbol{\gamma}_{a}\boldsymbol{\gamma}_{b}+\\
\nonumber
&+\boldsymbol{\gamma}_{a}\boldsymbol{\gamma}_{b}\boldsymbol{\gamma}_{c}\boldsymbol{\gamma}_{d}
\!+\!\boldsymbol{\gamma}_{c}\boldsymbol{\gamma}_{d}\boldsymbol{\gamma}_{a}\boldsymbol{\gamma}_{b}
\end{eqnarray}
in which with a careful operation of addition and subtraction as done above, we can re-construct the anticommutators of gamma matrices: the result is the simpler
\begin{eqnarray}
\nonumber
&4\{\boldsymbol{\sigma}_{ab},\boldsymbol{\sigma}_{cd}\}\!=\!
2\eta_{ab}\eta_{cd}\mathbb{I}
\!-\!2\eta_{ab}\boldsymbol{\gamma}_{c}\boldsymbol{\gamma}_{d}
\!-\!2\eta_{cd}\boldsymbol{\gamma}_{a}\boldsymbol{\gamma}_{b}+\\
\nonumber
&+\boldsymbol{\gamma}_{a}\boldsymbol{\gamma}_{b}
\{\boldsymbol{\gamma}_{c},\boldsymbol{\gamma}_{d}\}
\!-\!\boldsymbol{\gamma}_{a}\boldsymbol{\gamma}_{b}
\boldsymbol{\gamma}_{d}\boldsymbol{\gamma}_{c}
\!+\!\boldsymbol{\gamma}_{c}\boldsymbol{\gamma}_{d}
\{\boldsymbol{\gamma}_{a},\boldsymbol{\gamma}_{b}\}
\!-\!\boldsymbol{\gamma}_{c}\boldsymbol{\gamma}_{d}
\boldsymbol{\gamma}_{b}\boldsymbol{\gamma}_{a}=\\
\nonumber
&=2\eta_{ab}\eta_{cd}\mathbb{I}\!-\!\boldsymbol{\gamma}_{a}\boldsymbol{\gamma}_{b}
\boldsymbol{\gamma}_{d}\boldsymbol{\gamma}_{c}
\!-\!\boldsymbol{\gamma}_{c}\boldsymbol{\gamma}_{d}
\boldsymbol{\gamma}_{b}\boldsymbol{\gamma}_{a}
\end{eqnarray}
where now we can repeatedly employ the identity involving $3$ gamma matrices. After doing this we get
\begin{eqnarray}
\nonumber
&4\{\boldsymbol{\sigma}_{ab},\boldsymbol{\sigma}_{cd}\}
\!=\!2\eta_{ab}\eta_{cd}\mathbb{I}\!-\!\boldsymbol{\gamma}_{a}\boldsymbol{\gamma}_{b}
\boldsymbol{\gamma}_{d}\boldsymbol{\gamma}_{c}
\!-\!\boldsymbol{\gamma}_{c}\boldsymbol{\gamma}_{d}
\boldsymbol{\gamma}_{b}\boldsymbol{\gamma}_{a}=\\
\nonumber
&=2\eta_{ab}\eta_{cd}\mathbb{I}
\!-\!\boldsymbol{\gamma}_{a}\boldsymbol{\gamma}_{b}\eta_{cd}
\!+\!\boldsymbol{\gamma}_{a}\boldsymbol{\gamma}_{d}\eta_{bc}
\!-\!\boldsymbol{\gamma}_{a}\boldsymbol{\gamma}_{c}\eta_{bd}
\!-\!i\varepsilon_{bdcq}\boldsymbol{\gamma}_{a}\boldsymbol{\pi}\boldsymbol{\gamma}^{q}-\\
\nonumber
&-\boldsymbol{\gamma}_{c}\boldsymbol{\gamma}_{a}\eta_{db}
\!+\!\boldsymbol{\gamma}_{d}\boldsymbol{\gamma}_{a}\eta_{cb}
\!-\!\boldsymbol{\gamma}_{b}\boldsymbol{\gamma}_{a}\eta_{cd}
\!-\!i\varepsilon_{cdbq}\boldsymbol{\pi}\boldsymbol{\gamma}^{q}\boldsymbol{\gamma}_{a}=\\
\nonumber
&=2(\eta_{ab}\eta_{cd}\mathbb{I}
\!-\!\eta_{ab}\eta_{cd}\mathbb{I}
\!+\!\eta_{ad}\eta_{bc}\mathbb{I}
\!-\!\eta_{ac}\eta_{bd}\mathbb{I}
\!-\!i\varepsilon_{bcdq}\delta_{a}^{q}\boldsymbol{\pi})
\end{eqnarray}
and finally
\begin{eqnarray}
\nonumber
&\{\boldsymbol{\sigma}_{ab},\boldsymbol{\sigma}_{cd}\}\!=\!\frac{1}{2}(\eta_{ad}\eta_{bc}\mathbb{I}
\!-\!\eta_{ac}\eta_{bd}\mathbb{I}\!+\!i\varepsilon_{abcd}\boldsymbol{\pi})
\end{eqnarray}
as a very important identity. The list may go on, but for our purposes there is no need to reach products of more gamma matrices.

The parameters are the same we had in the real case, so that
\begin{eqnarray}
\nonumber
&\varphi_{K}\!=\!\theta_{0K}\ \ \ \ \ \ \ \ \ \ \ \ \ \ \ \
\theta_{K}\!=\!-\frac{1}{2}\varepsilon_{KAB}\theta^{AB}
\end{eqnarray}
precisely as we have done above.

As is known from the Lie group theory, and similarly to what we have seen in the real case, also for the complex Lorentz transformation we can write
\begin{eqnarray}
\nonumber
\boldsymbol{\Lambda}\!=\!e^{\frac{1}{2}\boldsymbol{\sigma}^{ab}\theta_{ab}}
\end{eqnarray}
but now this transformation, with the help of the gamma matrices and their properties, can be made explicit. To see how, write it separating the sums over even and odd terms as
\begin{eqnarray}
\nonumber
e^{\frac{1}{2}\boldsymbol{\sigma}^{ab}\theta_{ab}}
\!=\!\sum_{k}\frac{1}{k!}\left(\frac{1}{2}\boldsymbol{\sigma}^{ab}\theta_{ab}\right)^{k}
\!=\!\sum_{k}\frac{1}{(2k)!}\left(\frac{1}{2}\boldsymbol{\sigma}^{ab}\theta_{ab}\right)^{2k}+\\
\nonumber
+\sum_{k}\frac{1}{(2k+1)!}\left(\frac{1}{2}\boldsymbol{\sigma}^{ab}\theta_{ab}\right)^{2k+1}
\end{eqnarray}
and by introducing the coefficients
\begin{eqnarray}
\nonumber
a\!=\!-\frac{1}{8}\theta_{ij}\theta^{ij}\\
\nonumber
b\!=\!\frac{1}{16}\theta_{ij}\theta_{ab}\varepsilon^{ijab}
\end{eqnarray}
we can define
\begin{eqnarray}
\nonumber
2x^{2}\!=\!a\!+\!\sqrt{a^{2}\!+\!b^{2}}\\
\nonumber
2y^{2}\!=\!-a\!+\!\sqrt{a^{2}\!+\!b^{2}}
\end{eqnarray}
so that
\begin{eqnarray}
\nonumber
e^{\frac{1}{2}\boldsymbol{\sigma}^{ab}\theta_{ab}}\!=\!
\sum_{k}\frac{\left(x\!+\!iy\boldsymbol{\pi}\right)^{2k}}{(2k)!}+\\
\nonumber
+\frac{1}{2}\boldsymbol{\sigma}^{ij}\theta_{ij}\frac{x\!-\!iy\boldsymbol{\pi}}{x^{2}+y^{2}}
\sum_{k}\frac{\left(x\!+\!iy\boldsymbol{\pi}\right)^{2k+1}}{(2k+1)!}:
\end{eqnarray}
with a careful operation of addition and subtraction, we get
\begin{eqnarray}
\nonumber
\ \sum_{k}\frac{\left(x\!+\!iy\boldsymbol{\pi}\right)^{2k}}{(2k)!}\!\equiv\!
\frac{1}{2}\!\sum_{k}\frac{\left(x\!+\!iy\boldsymbol{\pi}\right)^{2k}}{(2k)!}
\!+\!\frac{1}{2}\!\sum_{k}\frac{\left(x\!+\!iy\boldsymbol{\pi}\right)^{2k+1}}{(2k+1)!}+\\
\nonumber
+\frac{1}{2}\!\sum_{k}\frac{\left(x\!+\!iy\boldsymbol{\pi}\right)^{2k}}{(2k)!}
\!-\!\frac{1}{2}\!\sum_{k}\frac{\left(x\!+\!iy\boldsymbol{\pi}\right)^{2k+1}}{(2k+1)!}\equiv\\
\nonumber
\equiv\frac{1}{2}\!\sum_{k}\frac{\left(x\!+\!iy\boldsymbol{\pi}\right)^{k}}{k!}
\!+\!\frac{1}{2}\!\sum_{k}\frac{\left(-x\!-\!iy\boldsymbol{\pi}\right)^{k}}{k!}
\end{eqnarray}
where
\begin{eqnarray}
\nonumber
\sum_{k}\frac{\left(x\!+\!iy\boldsymbol{\pi}\right)^{k}}{k!}
\!=\!e^{x+iy\boldsymbol{\pi}}\!=\!e^{x}e^{iy\boldsymbol{\pi}}
\!\equiv\!e^{x}(\cos{y}\!+\!i\boldsymbol{\pi}\sin{y})
\end{eqnarray}
as is easy to see. Therefore
\begin{eqnarray}
\nonumber
\sum_{k}\frac{\left(x\!+\!iy\boldsymbol{\pi}\right)^{2k}}{(2k)!}=\cos{y}\cosh{x}
\!+\!i\boldsymbol{\pi}\sin{y}\sinh{x}
\end{eqnarray}
\begin{eqnarray}
\nonumber
\sum_{k}\frac{\left(x\!+\!iy\boldsymbol{\pi}\right)^{2k+1}}{(2k+1)!}=\cos{y}\sinh{x}
\!+\!i\boldsymbol{\pi}\sin{y}\cosh{x}:
\end{eqnarray}
collecting all results, we can write
\begin{eqnarray}
\nonumber
e^{\frac{1}{2}\boldsymbol{\sigma}^{ab}\theta_{ab}}
\!=\!(\cos{y}\cosh{x})\mathbb{I}\!+\!(\sin{y}\sinh{x})i\boldsymbol{\pi}+\\
\nonumber
+\frac{1}{2}\left[\left(\frac{x\sinh{x}\cos{y}+y\sin{y}\cosh{x}}{x^{2}+y^{2}}\right)\theta^{ab}+\right.\\
\nonumber
\left.+\left(\frac{x\cosh{x}\sin{y}-y\cos{y}\sinh{x}}{x^{2}+y^{2}}\right)
\frac{1}{2}\theta_{ij}\varepsilon^{ijab}\right]\boldsymbol{\sigma}_{ab}
\end{eqnarray}
and therefore, by calling
\begin{eqnarray}
\nonumber
\cos{y}\cosh{x}\!=\!X\\
\nonumber
\sin{y}\sinh{x}\!=\!Y\\
\nonumber
\left(\frac{x\sinh{x}\cos{y}
+y\sin{y}\cosh{x}}{x^{2}+y^{2}}\right)\theta^{ab}+\\
\nonumber
+\left(\frac{x\cosh{x}\sin{y}
-y\cos{y}\sinh{x}}{x^{2}+y^{2}}\right)\frac{1}{2}\theta_{ij}\varepsilon^{ijab}\!=\!Z^{ab},
\end{eqnarray}
which verify
\begin{eqnarray}
\nonumber
&X^{2}\!-\!Y^{2}\!+\!\frac{1}{8}Z^{ab}Z_{ab}\!=\!1\\
\nonumber
&2XY\!-\!\frac{1}{16}Z^{ij}Z^{ab}\varepsilon_{ijab}\!=\!0,
\end{eqnarray}
we can eventually write
\begin{eqnarray}
\nonumber
&\boldsymbol{\Lambda}=X\mathbb{I}\!+\!Yi\boldsymbol{\pi}+\frac{1}{2}Z^{ab}\boldsymbol{\sigma}_{ab}
\end{eqnarray}
in the most compact way that is possible.

As for the real representation, we can compute the various specific cases. When only rotations are present, so that
\begin{eqnarray}
\nonumber
&\theta_{23}\!=\!-\theta_{1}\ \ \ \ \ \ \ \
\theta_{31}\!=\!-\theta_{2}\ \ \ \ \ \ \ \
\theta_{12}\!=\!-\theta_{3},
\end{eqnarray}
we have $x\!=\!0$ and $y\!=\!|\vec{\theta}/2|$ having used the three-dimensional euclidean vector notation. Then
\begin{eqnarray}
\nonumber
\boldsymbol{\Lambda}\!=\!\mathbb{I}\cos{y}
\!+\!\frac{1}{2}\left(\frac{\sin{y}}{y}\right)\theta^{ab}\boldsymbol{\sigma}_{ab}
\end{eqnarray}
and therefore
\begin{eqnarray}
\nonumber
\boldsymbol{\Lambda}\!=\!\mathbb{I}\cos{\left|\vec{\theta}/2\right|}
\!-\!i\sin{\left|\vec{\theta}/2\right|}\frac{\vec{\theta}/2}{\left|\vec{\theta}/2\right|}
\!\cdot\!\left(\begin{array}{cc}
\!\vec{\boldsymbol{\sigma}} \!&\! 0\!\\
\!0 \!&\! \vec{\boldsymbol{\sigma}}\!\\
\end{array}\right)
\end{eqnarray}
expressing a general combination of all rotations: for the single rotation $\theta_{12}\!=\!-\theta$ we have
\begin{eqnarray}
\nonumber
\boldsymbol{\Lambda}\!=\!
\left(\begin{array}{cccc}
\!e^{i\theta/2} \!&\! 0 \!&\! 0 \!&\! 0\!\\
\!0 \!&\! e^{-i\theta/2} \!&\! 0 \!&\! 0 \!\\
\!0 \!&\! 0 \!&\! e^{i\theta/2} \!&\! 0\!\\
\!0 \!&\! 0 \!&\! 0 \!&\! e^{-i\theta/2}\!\\
\end{array}\right)
\end{eqnarray}
for the rotation around the third axis. Clearly the same holds for every rotation. When only boosts are present, with
\begin{eqnarray}
\nonumber
&\theta_{01}\!=\!\varphi_{1}\ \ \ \ \ \ \ \
\theta_{02}\!=\!\varphi_{2}\ \ \ \ \ \ \ \
\theta_{03}\!=\!\varphi_{3},
\end{eqnarray}
we have $y\!=\!0$ and $x\!=\!|\vec{\varphi}/2|$ in three-dimensional euclidean vector notation. Hence
\begin{eqnarray}
\nonumber
\boldsymbol{\Lambda}\!=\!\mathbb{I}\cosh{x}
\!+\!\frac{1}{2}\frac{\sinh{x}}{x}\theta^{ab}\boldsymbol{\sigma}_{ab}
\end{eqnarray}
and therefore
\begin{eqnarray}
\nonumber
\boldsymbol{\Lambda}
\!=\!\mathbb{I}\cosh{\left|\vec{\varphi}/2\right|}
\!-\!\sinh{\left|\vec{\varphi}/2\right|}\frac{\vec{\varphi}/2}{\left|\vec{\varphi}/2\right|}
\!\cdot\!\left(\begin{array}{cc}
\!-\vec{\boldsymbol{\sigma}} \!&\! 0\!\\
\!0 \!&\! \vec{\boldsymbol{\sigma}}\!\\
\end{array}\right)
\end{eqnarray}
expressing a general combination of all boosts: for the single boost $\theta_{03}\!=\!\varphi$ we have
\begin{eqnarray}
\nonumber
\boldsymbol{\Lambda}\!=\!
\left(\begin{array}{cccc}
\!e^{-\varphi/2} \!&\! 0 \!&\! 0 \!&\! 0\!\\
\!0 \!&\! e^{\varphi/2} \!&\! 0 \!&\! 0 \!\\
\!0 \!&\! 0 \!&\! e^{\varphi/2} \!&\! 0\!\\
\!0 \!&\! 0 \!&\! 0 \!&\! e^{-\varphi/2}\!\\
\end{array}\right)
\end{eqnarray}
for the boost along the third axis. The same holds for every one of the boost. The full list is
\begin{eqnarray}
\nonumber
&\boldsymbol{\Lambda}_{B1}=\left(\begin{array}{cccc}
\!\cosh{\frac{\varphi_{1}}{2}}\!&\!-\sinh{\frac{\varphi_{1}}{2}}\!&\!0\!&\!0\\
\!-\sinh{\frac{\varphi_{1}}{2}}\!&\!\cosh{\frac{\varphi_{1}}{2}}\!&\!0\!&\!0\\
\!0\!&\!0\!&\!\cosh{\frac{\varphi_{1}}{2}}\!&\!\sinh{\frac{\varphi_{1}}{2}}\\
\!0\!&\!0\!&\!\sinh{\frac{\varphi_{1}}{2}}\!&\!\cosh{\frac{\varphi_{1}}{2}}
\end{array}\right)
\end{eqnarray}
\begin{eqnarray}
\nonumber
&\boldsymbol{\Lambda}_{B2}=\left(\begin{array}{cccc}
\!\cosh{\frac{\varphi_{2}}{2}}\!&\!i\sinh{\frac{\varphi_{2}}{2}}\!&\!0\!&\!0\\
\!-i\sinh{\frac{\varphi_{2}}{2}}\!&\!\cosh{\frac{\varphi_{2}}{2}}\!&\!0\!&\!0\\
\!0\!&\!0\!&\!\cosh{\frac{\varphi_{2}}{2}}\!&\!-i\sinh{\frac{\varphi_{2}}{2}}\\
\!0\!&\!0\!&\!i\sinh{\frac{\varphi_{2}}{2}}\!&\!\cosh{\frac{\varphi_{2}}{2}}
\end{array}\right)
\end{eqnarray}
\begin{eqnarray}
\nonumber
&\boldsymbol{\Lambda}_{B3}=\left(\begin{array}{cccc}
\!e^{-\varphi_{3}/2}\!&\!0\!&\!0\!&\!0\\
\!0\!&\!e^{\varphi_{3}/2}\!&\!0\!&\!0\\
\!0\!&\!0\!&\!e^{\varphi_{3}/2}\!&\!0\\
\!0\!&\!0\!&\!0\!&\!e^{-\varphi_{3}/2}
\end{array}\right)
\end{eqnarray}
for boosts and
\begin{eqnarray}
\nonumber
&\boldsymbol{\Lambda}_{R1}=\left(\begin{array}{cccc}
\!\cos{\frac{\theta_{1}}{2}}\!&\!i\sin{\frac{\theta_{1}}{2}}\!&\!0\!&\!0\\
\!i\sin{\frac{\theta_{1}}{2}}\!&\!\cos{\frac{\theta_{1}}{2}}\!&\!0\!&\!0\\
\!0\!&\!0\!&\!\cos{\frac{\theta_{1}}{2}}\!&\!i\sin{\frac{\theta_{1}}{2}}\\
\!0\!&\!0\!&\!i\sin{\frac{\theta_{1}}{2}}\!&\!\cos{\frac{\theta_{1}}{2}}
\end{array}\right)
\end{eqnarray}
\begin{eqnarray}
\nonumber
&\boldsymbol{\Lambda}_{R2}=\left(\begin{array}{cccc}
\!\cos{\frac{\theta_{2}}{2}}\!&\!\sin{\frac{\theta_{2}}{2}}\!&\!0\!&\!0\\
\!-\sin{\frac{\theta_{2}}{2}}\!&\!\cos{\frac{\theta_{2}}{2}}\!&\!0\!&\!0\\
\!0\!&\!0\!&\!\cos{\frac{\theta_{2}}{2}}\!&\!\sin{\frac{\theta_{2}}{2}}\\
\!0\!&\!0\!&\!-\sin{\frac{\theta_{2}}{2}}\!&\!\cos{\frac{\theta_{2}}{2}}
\end{array}\right)
\end{eqnarray}
\begin{eqnarray}
\nonumber
&\boldsymbol{\Lambda}_{R3}=\left(\begin{array}{cccc}
\!e^{i\theta_{3}/2}\!&\!0\!&\!0\!&\!0\\
\!0\!&\!e^{-i\theta_{3}/2}\!&\!0\!&\!0\\
\!0\!&\!0\!&\!e^{i\theta_{3}/2}\!&\!0\\
\!0\!&\!0\!&\!0\!&\!e^{-i\theta_{3}/2}
\end{array}\right)
\end{eqnarray}
for rotations.

With each of the explicit forms of the complex Lorentz transformations and their inverse it is possible to see that interesting properties are found. For a boost along the third axis we have that
\begin{eqnarray}
\nonumber
&\boldsymbol{\Lambda}_{B3}\boldsymbol{\gamma}_{0}\boldsymbol{\Lambda}_{B3}^{-1}
\!=\!\left(\!\!\begin{array}{cccc}
\!e^{-\varphi/2}\!&\!0\!&\!0\!&\!0\\
\!0\!&\!e^{\varphi/2}\!&\!0\!&\!0\\
\!0\!&\!0\!&\!e^{\varphi/2}\!&\!0\\
\!0\!&\!0\!&\!0\!&\!e^{-\varphi/2}
\end{array}\!\!\right)\!\cdot\!\left(\!\!\begin{array}{cccc}
\!0\!&\!0\!&\!1\!&\!0\\
\!0\!&\!0\!&\!0\!&\!1\\
\!1\!&\!0\!&\!0\!&\!0\\
\!0\!&\!1\!&\!0\!&\!0
\end{array}\!\!\right)\cdot\\
\nonumber
&\cdot\left(\!\!\begin{array}{cccc}
\!e^{\varphi/2}\!&\!0\!&\!0\!&\!0\\
\!0\!&\!e^{-\varphi/2}\!&\!0\!&\!0\\
\!0\!&\!0\!&\!e^{-\varphi/2}\!&\!0\\
\!0\!&\!0\!&\!0\!&\!e^{\varphi/2}
\end{array}\!\!\right)\!=\!\left(\!\!\begin{array}{cccc}
\!0\!&\!0\!&\!e^{-\varphi}\!&\!0\\
\!0\!&\!0\!&\!0\!&\!e^{\varphi}\\
\!e^{\varphi}\!&\!0\!&\!0\!&\!0\\
\!0\!&\!e^{-\varphi}\!&\!0\!&\!0
\end{array}\!\!\right)
\end{eqnarray}
and in parallel recall that in real representation
\begin{eqnarray}
\nonumber
&\Lambda_{B3}\!=\!\left(\begin{array}{c|ccc}
\!\cosh{\varphi}&0\!&\!0\!&\!\sinh{\varphi}\!\\
\hline
\!0&1\!&\!0\!&\!0\!\\
\!0&0\!&\!1\!&\!0\!\\
\!\sinh{\varphi}&0\!&\!0\!&\!\cosh{\varphi}\!\\
\end{array}\right):
\end{eqnarray}
therefore
\begin{eqnarray}
\nonumber
&\boldsymbol{\gamma}_{b}(\Lambda_{B3})^{b}_{0}\!=\!
\boldsymbol{\gamma}_{0}(\Lambda_{B3})^{0}_{0}\!+\!
\boldsymbol{\gamma}_{1}(\Lambda_{B3})^{1}_{0}\!+\!
\boldsymbol{\gamma}_{2}(\Lambda_{B3})^{2}_{0}\!+\!
\boldsymbol{\gamma}_{3}(\Lambda_{B3})^{3}_{0}=\\
\nonumber
&=\boldsymbol{\gamma}^{0}\cosh{\varphi}\!-\!
\boldsymbol{\gamma}^{3}\sinh{\varphi}=\\
\nonumber
&=\left(\!\!\begin{array}{cccc}
\!0\!&\!0\!&\!1\!&\!0\\
\!0\!&\!0\!&\!0\!&\!1\\
\!1\!&\!0\!&\!0\!&\!0\\
\!0\!&\!1\!&\!0\!&\!0
\end{array}\!\!\right)\cosh{\varphi}
\!+\!\left(\!\!\begin{array}{cccc}
\!0\!&\!0\!&\!-1\!&\!0\\
\!0\!&\!0\!&\!0\!&\!1\\
\!1\!&\!0\!&\!0\!&\!0\\
\!0\!&\!-1\!&\!0\!&\!0
\end{array}\!\!\right)\sinh{\varphi}=\\
\nonumber
&=\left(\!\!\begin{array}{cccc}
\!0\!&\!0\!&\!e^{-\varphi}\!&\!0\\
\!0\!&\!0\!&\!0\!&\!e^{\varphi}\\
\!e^{\varphi}\!&\!0\!&\!0\!&\!0\\
\!0\!&\!e^{-\varphi}\!&\!0\!&\!0
\end{array}\!\!\right)
\end{eqnarray}
to be compared against the one we have obtained in complex representation. After comparison, we see that
\begin{eqnarray}
\nonumber
&\boldsymbol{\Lambda}_{B3}\boldsymbol{\gamma}_{0}\boldsymbol{\Lambda}_{B3}^{-1}
\!=\!\left(\!\!\begin{array}{cccc}
\!0\!&\!0\!&\!e^{-\varphi}\!&\!0\\
\!0\!&\!0\!&\!0\!&\!e^{\varphi}\\
\!e^{\varphi}\!&\!0\!&\!0\!&\!0\\
\!0\!&\!e^{-\varphi}\!&\!0\!&\!0
\end{array}\!\!\right)\!=\!\boldsymbol{\gamma}_{b}(\Lambda_{B3})^{b}_{0}
\end{eqnarray}
and so
\begin{eqnarray}
\nonumber
&\boldsymbol{\Lambda}_{B3}\boldsymbol{\gamma}_{0}\boldsymbol{\Lambda}_{B3}^{-1}
\!=\!\boldsymbol{\gamma}_{b}(\Lambda_{B3})^{b}_{0}
\end{eqnarray}
identically. This is just the $i\!=\!0$ component of
\begin{eqnarray}
\nonumber
&\boldsymbol{\Lambda}_{B3}\boldsymbol{\gamma}_{i}\boldsymbol{\Lambda}_{B3}^{-1}
\!=\!\boldsymbol{\gamma}_{b}(\Lambda_{B3})^{b}_{i}
\end{eqnarray}
and it is left to the reader to check all other components. Now take the rotation around the third axis and compute
\begin{eqnarray}
\nonumber
&\!\!\!\!\!\!\!\!\boldsymbol{\Lambda}_{R3}\boldsymbol{\gamma}_{1}\boldsymbol{\Lambda}_{R3}^{-1}
\!\!=\!\!\left(\!\!\begin{array}{cccc}
\!e^{i\theta/2}\!&\!0\!&\!0\!&\!0\\
\!0\!&\!e^{-i\theta/2}\!&\!0\!&\!0\\
\!0\!&\!0\!&\!e^{i\theta/2}\!&\!0\\
\!0\!&\!0\!&\!0\!&\!e^{-i\theta/2}
\end{array}\!\!\right)\!\!\cdot\!\!\left(\!\!\begin{array}{cccc}
\!0\!&\!0\!&\!0\!&\!-1\\
\!0\!&\!0\!&\!-1\!&\!0\\
\!0\!&\!1\!&\!0\!&\!0\\
\!1\!&\!0\!&\!0\!&\!0
\end{array}\!\!\right)\!\!\cdot\\
\nonumber
&\!\!\cdot\!\!\left(\!\!\begin{array}{cccc}
\!e^{-i\theta/2}\!&\!0\!&\!0\!&\!0\\
\!0\!&\!e^{i\theta/2}\!&\!0\!&\!0\\
\!0\!&\!0\!&\!e^{-i\theta/2}\!&\!0\\
\!0\!&\!0\!&\!0\!&\!e^{i\theta/2}
\end{array}\!\!\right)\!\!=\!\!\left(\!\!\begin{array}{cccc}
\!0\!&\!0\!&\!0\!&\!-e^{i\theta}\\
\!0\!&\!0\!&\!-e^{-i\theta}\!&\!0\\
\!0\!&\!e^{i\theta}\!&\!0\!&\!0\\
\!e^{-i\theta}\!&\!0\!&\!0\!&\!0
\end{array}\!\!\right)
\end{eqnarray}
and in parallel recall that in real representation
\begin{eqnarray}
\nonumber
&\Lambda_{R3}\!=\!\left(\begin{array}{c|ccc}
\!1&0\!&\!0\!&\!0\!\\
\hline
\!0&\cos{\theta}\!&\!\sin{\theta}\!&\!0\!\\
\!0&-\sin{\theta}\!&\!\cos{\theta}\!&\!0\!\\
\!0&0\!&\!0\!&\!1\!\\
\end{array}\right):
\end{eqnarray}
henceforth
\begin{eqnarray}
\nonumber
&\boldsymbol{\gamma}_{b}(\Lambda_{R3})^{b}_{1}\!=\!
\boldsymbol{\gamma}_{0}(\Lambda_{R3})^{0}_{1}\!+\!
\boldsymbol{\gamma}_{1}(\Lambda_{R3})^{1}_{1}\!+\!
\boldsymbol{\gamma}_{2}(\Lambda_{R3})^{2}_{1}\!+\!
\boldsymbol{\gamma}_{3}(\Lambda_{R3})^{3}_{1}=\\
\nonumber
&=-\boldsymbol{\gamma}^{1}\cos{\theta}\!+\!
\boldsymbol{\gamma}^{2}\sin{\theta}=\\
\nonumber
&=\left(\!\!\begin{array}{cccc}
\!0\!&\!0\!&\!0\!&\!-1\\
\!0\!&\!0\!&\!-1\!&\!0\\
\!0\!&\!1\!&\!0\!&\!0\\
\!1\!&\!0\!&\!0\!&\!0
\end{array}\!\!\right)\cos{\theta}
\!+\!\left(\!\!\begin{array}{cccc}
\!0\!&\!0\!&\!0\!&\!-i\\
\!0\!&\!0\!&\!i\!&\!0\\
\!0\!&\!i\!&\!0\!&\!0\\
\!-i\!&\!0\!&\!0\!&\!0
\end{array}\!\!\right)\sin{\theta}=\\
\nonumber
&=\left(\!\!\begin{array}{cccc}
\!0\!&\!0\!&\!0\!&\!-e^{i\theta}\\
\!0\!&\!0\!&\!-e^{-i\theta}\!&\!0\\
\!0\!&\!e^{i\theta}\!&\!0\!&\!0\\
\!e^{-i\theta}\!&\!0\!&\!0\!&\!0
\end{array}\!\!\right)
\end{eqnarray}
to be compared with the one in complex representation. After comparison we have
\begin{eqnarray}
\nonumber
&\boldsymbol{\Lambda}_{R3}\boldsymbol{\gamma}_{1}\boldsymbol{\Lambda}_{R3}^{-1}
\!=\!\left(\!\!\begin{array}{cccc}
\!0\!&\!0\!&\!0\!&\!-e^{i\theta}\\
\!0\!&\!0\!&\!-e^{-i\theta}\!&\!0\\
\!0\!&\!e^{i\theta}\!&\!0\!&\!0\\
\!e^{-i\theta}\!&\!0\!&\!0\!&\!0
\end{array}\!\!\right)\!=\!\boldsymbol{\gamma}_{b}(\Lambda_{R3})^{b}_{1}
\end{eqnarray}
and so
\begin{eqnarray}
\nonumber
&\boldsymbol{\Lambda}_{R3}\boldsymbol{\gamma}_{1}\boldsymbol{\Lambda}_{R3}^{-1}
\!=\!\boldsymbol{\gamma}_{b}(\Lambda_{R3})^{b}_{1}
\end{eqnarray}
identically. This is the $i\!=\!1$ component of
\begin{eqnarray}
\nonumber
&\boldsymbol{\Lambda}_{R3}\boldsymbol{\gamma}_{i}\boldsymbol{\Lambda}_{R3}^{-1}
\!=\!\boldsymbol{\gamma}_{b}(\Lambda_{R3})^{b}_{i}
\end{eqnarray}
and it is left to the reader to check all other components. Then
\begin{eqnarray}
\nonumber
&\boldsymbol{\Lambda}\boldsymbol{\gamma}_{i}\boldsymbol{\Lambda}^{-1}
\!=\!\boldsymbol{\gamma}_{b}(\Lambda)^{b}_{i}
\end{eqnarray}
for every complex Lorentz transformation.

This formula is in fact so important that we are now going to show it for the most general complex Lorentz transformation. To do so we first consider that the inverse is obtained by inverting the sign of the parameters, and thus
\begin{eqnarray}
\nonumber
&\boldsymbol{\Lambda}^{-1}\!=\!e^{-\frac{1}{2}\boldsymbol{\sigma}^{ab}\theta_{ab}}
\!=\!X\mathbb{I}\!+\!Yi\boldsymbol{\pi}-\frac{1}{2}Z^{ab}\boldsymbol{\sigma}_{ab}
\end{eqnarray}
(it could also be proven by considering that
\begin{eqnarray}
\nonumber
&X^{2}\!-\!Y^{2}\!+\!\frac{1}{8}Z^{ab}Z_{ab}\!=\!1\\
\nonumber
&2XY\!-\!\frac{1}{16}Z^{ij}Z^{ab}\varepsilon_{ijab}\!=\!0
\end{eqnarray}
and doing a direct computation). With the general complex Lorentz transformation and its inverse, we can now compute
\begin{eqnarray}
\nonumber
&\!\!\!\!\boldsymbol{\Lambda}\boldsymbol{\gamma}^{b}\boldsymbol{\Lambda}^{-1}
\!\equiv\!(X\mathbb{I}\!+\!Yi\boldsymbol{\pi}
\!+\!\frac{1}{2}Z^{pq}\boldsymbol{\sigma}_{pq})\boldsymbol{\gamma}^{b}
(X\mathbb{I}\!+\!Yi\boldsymbol{\pi}
\!-\!\frac{1}{2}Z^{ij}\boldsymbol{\sigma}_{ij})
\end{eqnarray}
and evaluate it by employing the identities of the gamma matrices provided above. With a small work one can see that this reduces to
\begin{eqnarray}
\nonumber
&\boldsymbol{\Lambda}\boldsymbol{\gamma}^{b}\boldsymbol{\Lambda}^{-1}
\!\equiv\!\left[(X^{2}\!+\!Y^{2}\!+\!\frac{1}{8}Z^{ij}Z_{ij})\delta_{a}^{b}
\!-\!\frac{1}{2}Z_{ak}Z^{bk}+\right.\\
\nonumber
&\left.+\left(\frac{1}{2}YZ_{ij}\varepsilon^{ijbk}\!-\!XZ^{bk}\right)\eta_{ka}\right]
\boldsymbol{\gamma}^{a}-\\
\nonumber
&-\frac{i}{4}(\frac{1}{4}Z_{ij}Z_{pq}\varepsilon^{ijpq}\delta^{b}_{a}
\!+\!Z_{ak}Z_{ij}\varepsilon^{ijkb})\boldsymbol{\gamma}^{a}\boldsymbol{\pi}\equiv\\
\nonumber
&\equiv\left[(X^{2}\!+\!Y^{2}\!+\!\frac{1}{8}Z^{ij}Z_{ij})\delta_{a}^{b}
\!-\!\frac{1}{2}Z_{ak}Z^{bk}-\right.\\
\nonumber
&\left.-\left(\frac{1}{2}YZ_{ij}\varepsilon^{ijkb}\!-\!XZ^{kb}\right)\eta_{ka}\right]
\boldsymbol{\gamma}^{a}
\end{eqnarray}
because of (\ref{aae}). And because of the explicit form of the most general real Lorentz transformation (\ref{rL}) we can finally write
\begin{eqnarray}
\nonumber
&\boldsymbol{\Lambda}\boldsymbol{\gamma}^{b}\boldsymbol{\Lambda}^{-1}
\!\equiv\!(\Lambda^{-1})_{a}^{b}\boldsymbol{\gamma}^{a}
\end{eqnarray}
which is exactly the identity above. Therefore, from the knowledge of the explicit form of a complex Lorentz transformation, we can deduce the explicit form of the corresponding real Lorentz transformation. Notice that the converse is also possible, although not univocally determined because of the quadratic complex Lorentz transformation.

Remark that the complex unitary phase transformation $e^{iq\alpha}$ does not appear among any of the complex Lorentz transformation, and so we have to introduce it as a supplementary transformation. When the complex Lorentz transformation $\boldsymbol{\Lambda}$ and the complex phase $e^{iq\alpha}$ are combined into
\begin{eqnarray}
\nonumber
&e^{iq\alpha}(X\mathbb{I}\!+\!Yi\boldsymbol{\pi}\!+\!\frac{1}{2}Z^{ab}\boldsymbol{\sigma}_{ab})
\!=\!e^{(\frac{1}{2}\boldsymbol{\sigma}^{ab}\theta_{ab}+iq\alpha\mathbb{I})}\!=\!\boldsymbol{S}
\end{eqnarray}
we have the most complete form of complex Lorentz-phase transformation, which is called spinorial transformation.

We define the \emph{Clifford algebra}\index{Clifford Algebra} as the set of matrices $\boldsymbol{\gamma}_{a}$ verifying
\begin{eqnarray}
&\begin{tabular}{|c|}
\hline\\
\ \ $\{\boldsymbol{\gamma}_{a},\boldsymbol{\gamma}_{b}\}\!=\!2\eta_{ab}\mathbb{I}$\ \ \ \ \\ \\
\hline
\end{tabular}
\end{eqnarray}
from which the matrices $\boldsymbol{\sigma}_{ab}$ are defined as
\begin{eqnarray}
&\begin{tabular}{|c|}
\hline\\
\ \ $\boldsymbol{\sigma}_{ab}\!=\!
\frac{1}{4}[\boldsymbol{\gamma}_{a},\boldsymbol{\gamma}_{b}]$\ \ \ \ \\ \\
\hline
\end{tabular}
\end{eqnarray}
and the matrix $\boldsymbol{\pi}$ is implicitly defined with
\begin{eqnarray}
&\begin{tabular}{|c|}
\hline\\
\ \ $\boldsymbol{\sigma}_{ab}\!=\!
-\frac{i}{2}\varepsilon_{abcd}\boldsymbol{\pi}\boldsymbol{\sigma}^{cd}
\label{pi}$\ \ \ \ \\ \\
\hline
\end{tabular}
\end{eqnarray}
so that $\mathbb{I}$, $\boldsymbol{\gamma}_{a}$, $\boldsymbol{\sigma}_{ab}$, $\boldsymbol{\gamma}_{a}\boldsymbol{\pi}$, $\boldsymbol{\pi}$ form a basis for the space of $4\!\times\!4$ complex matrices. We have the normalization conditions
\begin{eqnarray}
&\!\!\!\!\!\!\!\!\begin{tabular}{|c|}
\hline\\
\ \ $\boldsymbol{\gamma}_{0}\boldsymbol{\gamma}_{a}^{\dagger}\boldsymbol{\gamma}_{0}
\!=\!\boldsymbol{\gamma}_{a}$\ \ \\ \\
\hline
\end{tabular}\ \ \ \
\begin{tabular}{|c|}
\hline\\
\ \ $\boldsymbol{\gamma}_{0}\boldsymbol{\sigma}_{ab}^{\dagger}\boldsymbol{\gamma}_{0}
\!=\!-\boldsymbol{\sigma}_{ab}$\ \ \\ \\
\hline
\end{tabular}\ \ \ \
\begin{tabular}{|c|}
\hline\\
\ \ $\boldsymbol{\pi}^{\dagger}\!=\!\boldsymbol{\pi}$\ \ \\ \\
\hline
\end{tabular}
\end{eqnarray}
and the square properties
\begin{eqnarray}
&\!\!\!\!\begin{tabular}{|c|}
\hline\\
\ \ $\boldsymbol{\gamma}_{a}\boldsymbol{\gamma}^{a}\!=\!4\mathbb{I}$\ \ \ \ \\ \\
\hline
\end{tabular}\ \ \ \
\begin{tabular}{|c|}
\hline\\
\ \ $\boldsymbol{\sigma}_{ab}\boldsymbol{\sigma}^{ab}\!=\!-3\mathbb{I}$\ \ \ \ \\ \\
\hline
\end{tabular}\ \ \ \
\begin{tabular}{|c|}
\hline\\
\ \ $\boldsymbol{\pi}^{2}\!=\!\mathbb{I}$\ \ \ \ \\ \\
\hline
\end{tabular}
\end{eqnarray}
together with the commutation and anticommutation relations
\begin{eqnarray}
&\!\!\begin{tabular}{|c|}
\hline\\
\ \ $[\boldsymbol{\pi},\boldsymbol{\sigma}_{ab}]=0$\ \ \ \ \\ \\
\hline
\end{tabular}\ \ \ \
\begin{tabular}{|c|}
\hline\\
\ \ $\{\boldsymbol{\pi},\boldsymbol{\gamma}_{a}\}=0$\ \ \ \ \\ \\
\hline
\end{tabular}
\end{eqnarray}
alongside to
\begin{eqnarray}
&\!\begin{tabular}{|c|}
\hline\\
\ \ $[\boldsymbol{\gamma}_{a},\boldsymbol{\sigma}_{bc}]
=\eta_{ab}\boldsymbol{\gamma}_{c}\!-\!\eta_{ac}\boldsymbol{\gamma}_{b}\label{comm3}$\ \ \ \ \\ \\
\hline
\end{tabular}\\
&\begin{tabular}{|c|}
\hline\\
\ \ $\{\boldsymbol{\gamma}_{i},\boldsymbol{\sigma}_{jk}\}
=i\varepsilon_{ijkq}\boldsymbol{\pi}\boldsymbol{\gamma}^{q}\label{anticomm3}$\ \ \ \ \\ \\
\hline
\end{tabular}
\end{eqnarray}
\begin{eqnarray}
&\begin{tabular}{|c|}
\hline\\
\ \ $[\boldsymbol{\sigma}_{ab},\boldsymbol{\sigma}_{cd}]
=\eta_{ad}\boldsymbol{\sigma}_{bc}\!-\!\eta_{ac}\boldsymbol{\sigma}_{bd}
\!+\!\eta_{bc}\boldsymbol{\sigma}_{ad}\!-\!\eta_{bd}\boldsymbol{\sigma}_{ac}\label{comm4}$\ \ \ \ \\ \\
\hline
\end{tabular}\\
&\begin{tabular}{|c|}
\hline\\
\ \ $\{\boldsymbol{\sigma}_{ab},\boldsymbol{\sigma}_{cd}\}
=\frac{1}{2}[(\eta_{ad}\eta_{bc}\!-\!\eta_{ac}\eta_{bd})\mathbb{I}
\!+\!i\varepsilon_{abcd}\boldsymbol{\pi}]\label{anticomm4}$\ \ \ \ \\ \\
\hline
\end{tabular}
\end{eqnarray}
as well as the relations
\begin{eqnarray}
&\begin{tabular}{|c|}
\hline\\
\ \ $\boldsymbol{\gamma}_{a}\boldsymbol{\gamma}_{b}
\!=\!\eta_{ab} \mathbb{I}\!+\!2\boldsymbol{\sigma}_{ab}\label{gamma2}$\ \ \ \ \\ \\
\hline
\end{tabular}\\
&\begin{tabular}{|c|}
\hline\\
\ \ $\boldsymbol{\gamma}_{i}\boldsymbol{\gamma}_{j}\boldsymbol{\gamma}_{k}
=\boldsymbol{\gamma}_{i}\eta_{jk}-\boldsymbol{\gamma}_{j}\eta_{ik}+\boldsymbol{\gamma}_{k}\eta_{ij}
+i\varepsilon_{ijkq}\boldsymbol{\pi}\boldsymbol{\gamma}^{q}\label{gamma3}$\ \ \ \ \\ \\
\hline
\end{tabular}
\end{eqnarray}
showing that it is always possible to reduce products of gamma matrices to a product of no more than two gamma matrices.

In terms of the parameters $\theta_{ij}$ and $\theta^{ij}\!=\!\eta^{ia}\eta^{jb}\theta_{ab}$ we define
\begin{eqnarray}
\begin{tabular}{|c|}
\hline\\
\ \ $a\!=\!-\frac{1}{8}\theta_{ij}\theta^{ij}$\ \ \ \ \\
\ \ $b\!=\!\frac{1}{16}\theta_{ij}\theta_{ab}\varepsilon^{ijab}$\ \ \ \ \\ \\
\hline
\end{tabular}
\end{eqnarray}
in terms of which we define also
\begin{eqnarray}
\begin{tabular}{|c|}
\hline\\
\ \ $2x^{2}\!=\!a\!+\!\sqrt{a^{2}\!+\!b^{2}}$\ \ \ \ \\
\ \ $2y^{2}\!=\!-a\!+\!\sqrt{a^{2}\!+\!b^{2}}$\ \ \ \ \\ \\
\hline
\end{tabular}
\end{eqnarray}
so to finally have
\begin{eqnarray}
\begin{tabular}{|c|}
\hline\\
\ \ $X\!=\!\cos{y}\cosh{x}$\ \ \ \ \\
\ \ $Y\!=\!\sin{y}\sinh{x}$\ \ \ \ \\
\ \ $Z^{ab}\!=\!\left(\frac{x\sinh{x}\cos{y}
+y\sin{y}\cosh{x}}{x^{2}+y^{2}}\right)\theta^{ab}+$\\
$+\left(\frac{x\cosh{x}\sin{y}
-y\cos{y}\sinh{x}}{x^{2}+y^{2}}\right)\frac{1}{2}\theta_{ij}\varepsilon^{ijab}$\ \ \ \ \\ \\
\hline
\end{tabular}
\end{eqnarray}
verifying
\begin{eqnarray}
\begin{tabular}{|c|}
\hline\\
\ \ $X^{2}\!-\!Y^{2}\!+\!\frac{1}{8}Z^{ab}Z_{ab}\!=\!1$\ \ \ \ \\
\ \ $2XY\!-\!\frac{1}{16}Z^{ij}Z^{ab}\varepsilon_{ijab}\!=\!0$\ \ \ \ \\ \\
\hline
\end{tabular}
\end{eqnarray}
as general identities. With these coefficients, we can eventually write
\begin{eqnarray}
\begin{tabular}{|c|}
\hline\\
\ \ $\boldsymbol{\Lambda}\!=\!X\mathbb{I}\!+\!Yi\boldsymbol{\pi}
\!+\!\frac{1}{2}Z^{ab}\boldsymbol{\sigma}_{ab}
\label{cL}$\ \ \ \ \\ \\
\hline
\end{tabular}
\end{eqnarray}
as the general form of the \emph{complex Lorentz transformation}\index{$\mathbb{C}$ represent. of Lorentz Transformation}. Then
\begin{eqnarray}
\begin{tabular}{|c|}
\hline\\
\ \ $\boldsymbol{S}\!=\!e^{iq\alpha}(X\mathbb{I}\!+\!Yi\boldsymbol{\pi}
\!+\!\frac{1}{2}Z^{ab}\boldsymbol{\sigma}_{ab})
\label{Sgen}$\ \ \ \ \\ \\
\hline
\end{tabular}
\end{eqnarray}
is the complete \emph{spinorial transformation}\index{Spinorial Transformation}.

Given a spinorial transformation $\boldsymbol{S}$, a column and a row of $4$ complex fields, which are scalars under coordinate transformations, and that transform as
\begin{eqnarray}
\begin{tabular}{|c|}
\hline\\
\ \ $\psi'\!=\!\boldsymbol{S}\psi$\ \ \ \ \\ \\
\hline
\end{tabular}
\ \ \ \ \ \ \ \ \mathrm{and}\ \ \ \ \ \ \ \
\begin{tabular}{|c|}
\hline\\
\ \ $\overline{\psi}'\!=\!\overline{\psi}\boldsymbol{S}^{-1}$\ \ \ \ \\ \\
\hline
\end{tabular}
\end{eqnarray}
under spinorial transformations are a \emph{spinor field}. This definition can be extended to matrices of complex fields, which are scalars under coordinate transformations, and transforming as
\begin{eqnarray}
\begin{tabular}{|c|}
\hline\\
\ \ $\boldsymbol{M}'\!=\!\boldsymbol{S}\boldsymbol{M}\boldsymbol{S}^{-1}$\ \ \ \ \\ \\
\hline
\end{tabular}
\end{eqnarray}
under spinorial transformations, or also matrices of complex fields, vectors under coordinate transformations, which transform as
\begin{eqnarray}
\begin{tabular}{|c|}
\hline\\
\ \ $\boldsymbol{M}_{a}'
\!=\!(\Lambda^{-1})^{b}_{a}\boldsymbol{S}\boldsymbol{M}_{b}\boldsymbol{S}^{-1}$\ \ \ \ \\ \\
\hline
\end{tabular}
\end{eqnarray}
under spinor transformations. We could go on, but for our purposes these definitions will suffice, and if we do not introduce more general transformation laws then we can dispense with spinorial indices and employ an index-free notation based on bold-face symbols.

The last transformation is that of the gamma matrices: because
\begin{eqnarray}
\begin{tabular}{|c|}
\hline\\
\ \ $\boldsymbol{\gamma}_{a}
\!=\!(\Lambda^{-1})^{b}_{a}\boldsymbol{S}\boldsymbol{\gamma}_{b}\boldsymbol{S}^{-1}$\ \ \ \ \\ \\
\hline
\end{tabular}
\end{eqnarray}
then
\begin{eqnarray}
\begin{tabular}{|c|}
\hline\\
\ \ $\boldsymbol{\gamma}_{a}'\!=\!\boldsymbol{\gamma}_{a}$\ \ \ \ \\ \\
\hline
\end{tabular}
\end{eqnarray}
identically. This is expected for matrices that have constant entries.

The \emph{complex} Lorentz transformations, as well as the full form of \emph{spinorial} transformations, are \emph{active transformations}.
\section{Spinorial adjunction}\label{adjoint}
We will now define an operation analogous to the vertical reconfiguration of indices. Such an operation is also analogous to the transposition in the case of a vector. Complex vectors would also need to be conjugated after transposition. As a result, one should expect that the spinor adjunction be some form of Hermitian operation. Still, a pure Hermitian conjugation would not respect covariance, unless another operation is implemented. To see which, we set
\begin{eqnarray}
\nonumber
\overline{\psi}\!=\!\psi^{\dagger}\boldsymbol{A}
\end{eqnarray}
or, with no loss of generality,
\begin{eqnarray}
\nonumber
\overline{\psi}\!=\!\psi^{\dagger}\boldsymbol{\gamma}^{0}\boldsymbol{A}
\end{eqnarray}
to simplify computations. The spinorial matrix $\boldsymbol{A}$ should be chosen so that the transformation
\begin{eqnarray}
\nonumber
\psi'\!=\!\boldsymbol{S}\psi
\end{eqnarray}
would imply
\begin{eqnarray}
\nonumber
\overline{\psi}'\!=\!\overline{\psi}\boldsymbol{S}^{-1}:
\end{eqnarray}
putting things together gives
\begin{eqnarray}
\nonumber
\psi^{\dagger}\boldsymbol{\gamma}_{0}\boldsymbol{A}\boldsymbol{S}^{-1}
\!=\!\overline{\psi}\boldsymbol{S}^{-1}\!=\!\overline{\psi}'
\!=\!(\psi^{\dagger}\boldsymbol{\gamma}_{0}\boldsymbol{A})'
\!=\!\psi^{\dagger}\boldsymbol{S}^{\dagger}\boldsymbol{\gamma}_{0}\boldsymbol{A}'
\end{eqnarray}
for every spinors. Therefore
\begin{eqnarray}
\nonumber
\boldsymbol{\gamma}_{0}\boldsymbol{A}\boldsymbol{S}^{-1}
\!=\!\boldsymbol{S}^{\dagger}\boldsymbol{\gamma}_{0}\boldsymbol{A}'
\end{eqnarray}
or
\begin{eqnarray}
\nonumber
\boldsymbol{\gamma}_{0}\boldsymbol{A}\boldsymbol{\Lambda}^{-1}
\!=\!\boldsymbol{\Lambda}^{\dagger}\boldsymbol{\gamma}_{0}\boldsymbol{A}'
\end{eqnarray}
as the phase commutes. For a spinor transformation like
\begin{eqnarray}
\nonumber
&\boldsymbol{\Lambda}\!=\!
X\mathbb{I}\!+\!Yi\boldsymbol{\pi}+\frac{1}{2}Z^{ab}\boldsymbol{\sigma}_{ab}
\end{eqnarray}
we have already seen that
\begin{eqnarray}
\nonumber
&\boldsymbol{\Lambda}^{-1}\!=\!
X\mathbb{I}\!+\!Yi\boldsymbol{\pi}-\frac{1}{2}Z^{ab}\boldsymbol{\sigma}_{ab}
\end{eqnarray}
and it is easy to see that
\begin{eqnarray}
\nonumber
&\boldsymbol{\Lambda}^{\dagger}\!=\!
X\mathbb{I}\!-\!Yi\boldsymbol{\pi}+\frac{1}{2}Z^{ab}\boldsymbol{\sigma}_{ab}^{\dagger}
\end{eqnarray}
since $X$, $Y$ and $Z_{ij}$ are all real. Consequently
\begin{eqnarray}
\nonumber
&\boldsymbol{\gamma}^{0}\boldsymbol{\Lambda}^{\dagger}\boldsymbol{\gamma}^{0}\!=\!
\boldsymbol{\gamma}^{0}(X\mathbb{I}\!-\!Yi\boldsymbol{\pi}+\frac{1}{2}Z^{ab}\boldsymbol{\sigma}_{ab}^{\dagger})\boldsymbol{\gamma}^{0}=\\
\nonumber
&=X\mathbb{I}\!+\!Yi\boldsymbol{\pi}-\frac{1}{2}Z^{ab}\boldsymbol{\sigma}_{ab}
\end{eqnarray}
due to the $\boldsymbol{\gamma}_{0}\boldsymbol{\sigma}_{ab}^{\dagger}\boldsymbol{\gamma}_{0}
\!=\!-\boldsymbol{\sigma}_{ab}$ identity. Hence
\begin{eqnarray}
\nonumber
&\boldsymbol{\gamma}_{0}\boldsymbol{\Lambda}^{\dagger}\boldsymbol{\gamma}_{0}
\!=\!\boldsymbol{\Lambda}^{-1}
\end{eqnarray}
(this is the reason we had to introduce the $\boldsymbol{\gamma}_{0}$). Finally, we have
\begin{eqnarray}
\nonumber
\boldsymbol{\Lambda}\boldsymbol{A}\boldsymbol{\Lambda}^{-1}\!=\!\boldsymbol{A}'
\end{eqnarray}
telling us that $\boldsymbol{A}$ must be indeed a spinorial matrix, but with no index: this would mean that
\begin{eqnarray}
\nonumber
\boldsymbol{A}\!=\!a\mathbb{I}\!+\!b\boldsymbol{\pi}
\!+\!c_{i}\boldsymbol{\gamma}^{i}\!+\!d_{i}\boldsymbol{\gamma}^{i}\boldsymbol{\pi}
\!+\!e_{ij}\boldsymbol{\sigma}^{ij}
\end{eqnarray}
for some $a$, $b$, $c_{i}$, $d_{i}$, $e_{ij}$ in general. Without any universal way to find vectors or antisymmetric tensors $c_{i}$, $d_{i}$ or $e_{ij}$, we reduce to
\begin{eqnarray}
\nonumber
\boldsymbol{A}\!=\!a\mathbb{I}\!+\!b\boldsymbol{\pi}
\end{eqnarray}
with $a$ and $b$ some constants. Because $\boldsymbol{\pi}$ is parity-odd, using it would change the parity properties of the spinor after adjunction. So
\begin{eqnarray}
\nonumber
\boldsymbol{A}\!=\!\mathbb{I}
\end{eqnarray}
having normalized the constant away. As a consequence of this, then
\begin{eqnarray}
\nonumber
\overline{\psi}\!=\!\psi^{\dagger}\boldsymbol{\gamma}^{0}
\end{eqnarray}
will be the operation of spinor field adjunction we will use.

With such a pair of adjoint spinor fields, it is possible to define the following spinor bilinear quantities
\begin{eqnarray}
\nonumber
&\Sigma^{ab}\!=\!2\overline{\psi}\boldsymbol{\sigma}^{ab}\boldsymbol{\pi}\psi\ \ \ \
\ \ \ \ M^{ab}\!=\!2i\overline{\psi}\boldsymbol{\sigma}^{ab}\psi\\
\nonumber
&S^{a}\!=\!\overline{\psi}\boldsymbol{\gamma}^{a}\boldsymbol{\pi}\psi\ \ \ \
\ \ \ \ U^{a}\!=\!\overline{\psi}\boldsymbol{\gamma}^{a}\psi\\
\nonumber
&\Theta\!=\!i\overline{\psi}\boldsymbol{\pi}\psi\ \ \ \
\ \ \ \ \Phi\!=\!\overline{\psi}\psi
\end{eqnarray}
which are all real objects. Their transformation law is
\begin{eqnarray}
\nonumber
&\Sigma_{ab}'=(\Lambda^{-1})^{i}_{a}(\Lambda^{-1})^{j}_{b}\Sigma_{ij}\ \ \ \
\ \ \ \ M_{ab}'=(\Lambda^{-1})^{i}_{a}(\Lambda^{-1})^{j}_{b}M_{ij}\\
\nonumber
&S_{a}'=(\Lambda^{-1})^{i}_{a}S_{i}\ \ \ \
\ \ \ \ U_{a}'=(\Lambda^{-1})^{i}_{a}U_{i}\\
\nonumber
&\Theta'=\Theta\ \ \ \
\ \ \ \ \Phi'=\Phi
\end{eqnarray}
and that is they transform as real tensors. Additionally, those on the left are pseudo-tensors while those on the right are tensors.

Similarly, we have $(\psi\overline{\psi})'\!=\!\boldsymbol{S}(\psi\overline{\psi})\boldsymbol{S}^{-1}$ so that we might write it as linear combination of the basis of the space of the $4$-dimensional complex matrices. The general expression is
\begin{eqnarray}
\nonumber
\psi\overline{\psi}\!\equiv\!a\mathbb{I}\!+\!b_{a}\boldsymbol{\gamma}^{a}
\!+\!c_{ab}\boldsymbol{\sigma}^{ab}
\!+\!d_{a}\boldsymbol{\gamma}^{a}\boldsymbol{\pi}\!+\!e\boldsymbol{\pi}
\end{eqnarray}
in which we have to fix the coefficients. By repeatedly multiplying it by all of the matrices $\mathbb{I}$, $\boldsymbol{\gamma}^{a}$, $\boldsymbol{\sigma}^{ab}$, $\boldsymbol{\gamma}^{a}\boldsymbol{\pi}$, $\boldsymbol{\pi}$ and each time taking the trace, we obtain one-by-one the explicit coefficients. After computations are carried out, we will be left with
\begin{eqnarray}
\nonumber
&\psi\overline{\psi}\!\equiv\!\frac{1}{4}\Phi\mathbb{I}
\!+\!\frac{1}{4}U_{a}\boldsymbol{\gamma}^{a}
\!+\!\frac{i}{4}M_{ab}\boldsymbol{\sigma}^{ab}
\!-\!\frac{1}{4}S_{a}\boldsymbol{\gamma}^{a}\boldsymbol{\pi}
\!-\!\frac{i}{4}\Theta \boldsymbol{\pi}
\end{eqnarray}
as one could have also checked also by a direct substitution.

From this expression it is also possible to get other identities. For example, multiplying by $\boldsymbol{\pi}$ and contracting the result between two gamma matrices, and then between a spinor and its adjoint, yields
\begin{eqnarray}
\nonumber
&\overline{\psi}\boldsymbol{\gamma}_{k}\psi\overline{\psi}\boldsymbol{\pi}\boldsymbol{\gamma}^{k}\psi\!\equiv\!\frac{1}{4}\Phi\overline{\psi}\boldsymbol{\gamma}_{k}\boldsymbol{\pi}\boldsymbol{\gamma}^{k}\psi
\!+\!\frac{1}{4}U_{a}\overline{\psi}\boldsymbol{\gamma}_{k}\boldsymbol{\gamma}^{a}\boldsymbol{\pi}\boldsymbol{\gamma}^{k}\psi-\\
\nonumber
&-\frac{1}{4}S_{a}\overline{\psi}\boldsymbol{\gamma}_{k}\boldsymbol{\gamma}^{a}\boldsymbol{\gamma}^{k}\psi
\!-\!\frac{i}{4}\Theta\overline{\psi}\boldsymbol{\gamma}_{k}\boldsymbol{\gamma}^{k}\psi
\end{eqnarray}
having used the property $\boldsymbol{\gamma}_{k}\boldsymbol{\sigma}^{ab}\boldsymbol{\gamma}^{k}\!=\!0$ in two terms. Then
\begin{eqnarray}
\nonumber
&\overline{\psi}\boldsymbol{\gamma}_{k}\psi\overline{\psi}\boldsymbol{\pi}\boldsymbol{\gamma}^{k}\psi\!\equiv\!\frac{1}{4}U_{a}\overline{\psi}\boldsymbol{\gamma}_{k}\boldsymbol{\gamma}^{a}\boldsymbol{\pi}\boldsymbol{\gamma}^{k}\psi
\!-\!\frac{1}{4}S_{a}\overline{\psi}\boldsymbol{\gamma}_{k}\boldsymbol{\gamma}^{a}\boldsymbol{\gamma}^{k}\psi
\end{eqnarray}
having used $\boldsymbol{\gamma}_{k}\boldsymbol{\gamma}^{k}\!=\!4$ and the definitions of the scalar and pseudo-scalar bilinear spinors. Hence
\begin{eqnarray}
\nonumber
&\overline{\psi}\boldsymbol{\gamma}_{k}\psi\overline{\psi}\boldsymbol{\pi}\boldsymbol{\gamma}^{k}\psi\!\equiv\!\frac{1}{2}U_{a}S^{a}\!+\!\frac{1}{2}S_{a}U^{a}
\end{eqnarray}
having used $\boldsymbol{\gamma}_{k}\boldsymbol{\gamma}^{a}\boldsymbol{\gamma}^{k}\!=\!-2\boldsymbol{\gamma}^{a}$ in both terms and the definitions of vector and axial-vector bilinear spinors. Finally
\begin{eqnarray}
\nonumber
&-U_{k}S^{k}\!\equiv\!\frac{1}{2}2U_{a}S^{a}\!\equiv\!U_{a}S^{a}
\end{eqnarray}
and therefore
\begin{eqnarray}
\nonumber
&U_{a}S^{a}\!\equiv\!0
\end{eqnarray}
identically. Similarly, consider the contraction with $2i\overline{\psi}\boldsymbol{\sigma}_{cd}$ on the left and $\boldsymbol{\gamma}^{c}\psi$ on the right, which gives
\begin{eqnarray}
\nonumber
&M_{cd}U^{c}\!\equiv\!\frac{1}{2}M_{dc}U^{c}
\!+\!\frac{3}{2}\Theta S_{d}
\end{eqnarray}
where identities $-2\boldsymbol{\sigma}_{cd}\boldsymbol{\gamma}^{c}\!=\!3\boldsymbol{\gamma}_{d}$ and $2\boldsymbol{\sigma}_{cd}\boldsymbol{\gamma}_{a}\boldsymbol{\gamma}^{c}\!=\!
2\boldsymbol{\sigma}_{da}\!+\!3\eta_{da}$ as well as $4\boldsymbol{\sigma}_{cd}\boldsymbol{\sigma}_{ab}\boldsymbol{\gamma}^{c}\!=\!\boldsymbol{\gamma}_{a}\eta_{bd}
\!-\!\boldsymbol{\gamma}_{b}\eta_{ad}\!-\!i\varepsilon_{abdk}\boldsymbol{\gamma}^{k}\boldsymbol{\pi}$ were used. Then
\begin{eqnarray}
\nonumber
&M_{cd}U^{c}\!\equiv\!\Theta S_{d}
\end{eqnarray}
very straightforwardly. A list of such identities can be compiled as
\begin{eqnarray}
\nonumber
&2\boldsymbol{\sigma}^{\mu\nu}U_{\mu}S_{\nu}\boldsymbol{\pi}\psi\!+\!U^{2}\psi=0\\
\nonumber
&U_{\mu}\boldsymbol{\gamma}^{\mu}\psi
\!=\!-S_{\mu}\boldsymbol{\gamma}^{\mu}\boldsymbol{\pi}\psi
\!=\!(\Phi\!+\!i\Theta\boldsymbol{\pi})\psi
\end{eqnarray}
and also
\begin{eqnarray}
\nonumber
&M_{ab}\Phi\!-\!\Sigma_{ab}\Theta\!=\!U^{j}S^{k}\varepsilon_{jkab}\\
\nonumber
&M_{ab}\Theta\!+\!\Sigma_{ab}\Phi\!=\!U_{[a}S_{b]}
\end{eqnarray}
with
\begin{eqnarray}
\nonumber
&M_{ik}U^{i}=\Theta S_{k}\ \ \ \ \ \ \ \ \Sigma_{ik}U^{i}\!=\!\Phi S_{k}\\
\nonumber
&M_{ik}S^{i}=\Theta U_{k}\ \ \ \ \ \ \ \ \Sigma_{ik}S^{i}\!=\!\Phi U_{k}
\end{eqnarray}
as well as
\begin{eqnarray}
\nonumber
&\frac{1}{2}M_{ab}M^{ab}\!=\!-\frac{1}{2}\Sigma_{ab}\Sigma^{ab}\!=\!\Phi^{2}\!-\!\Theta^{2}\ \ \ \
\ \ \ \ \frac{1}{2}M_{ab}\Sigma^{ab}\!=\!-2\Theta\Phi\\
\nonumber
&U_{a}U^{a}\!=\!-S_{a}S^{a}\!=\!\Theta^{2}\!+\!\Phi^{2}\ \ \ \
\ \ \ \ U_{a}S^{a}=0
\end{eqnarray}
which can also be obtained with a straightforward calculation. These identities can be accompanied by others that can help reduce somehow their multiplicity. For example, because
\begin{eqnarray}
\nonumber
&\Sigma^{ab}\!=\!-\frac{1}{2}\varepsilon^{abij}M_{ij}
\end{eqnarray}
we know that the two tensors are just the dual of one another and, as such, they are two different ways to write the same object. Also
\begin{eqnarray}
\nonumber
&M_{ab}(\Phi^{2}\!+\!\Theta^{2})\!=\!\Phi U^{j}S^{k}\varepsilon_{jkab}\!+\!\Theta U_{[a}S_{b]}
\end{eqnarray}
telling that in fact both tensors are not necessary, once the two vectors and two scalars are assigned. Then, because
\begin{eqnarray}
\nonumber
&U_{a}U^{a}\!=\!-S_{a}S^{a}\!=\!|\Theta|^{2}\!+\!|\Phi|^{2}
\end{eqnarray}
the norms of the two vectors are fixed by the two scalars. And identity
\begin{eqnarray}
\nonumber
&U_{a}S^{a}\!=\!0
\end{eqnarray}
removes another degree of freedom. Hence, there are $7$ spinor bilinears that are independent. Spinor fields have $4$ complex components, and thus $8$ real components. That of these $8$ real components only $7$ are fixed by the spinor bilinears is due to the fact that no such bilinear can encode the global phase. We will be back to this point later.

For now we summarize what we have done so far. The spinor field and its spinor adjoint are linked by the \emph{spinor adjunction}\index{Spinor Adjunction}
\begin{eqnarray}
\begin{tabular}{|c|}
\hline\\
\ \ $\overline{\psi}\!=\!\psi^{\dagger}\boldsymbol{\gamma}_{0}$\ \ \ \ \\ \\
\hline
\end{tabular}\ \ \ \
\begin{tabular}{|c|}
\hline\\
\ \ $\boldsymbol{\gamma}_{0}\overline{\psi}^{\dagger}\!=\!\psi$\ \ \ \ \\ \\
\hline
\end{tabular}
\end{eqnarray}
and with the pair of adjoint spinors we form the \emph{spinor bilinears}\index{Spinor Bilinears}
\begin{eqnarray}
&\begin{tabular}{|c|}
\hline\\
\ \ $2\overline{\psi}\boldsymbol{\sigma}^{ab}\boldsymbol{\pi}\psi
\!=\!\Sigma^{ab}$\ \ \ \ \\ \\
\hline
\end{tabular}\ \ \ \
\begin{tabular}{|c|}
\hline\\
\ \ $2i\overline{\psi}\boldsymbol{\sigma}^{ab}\psi\!=\!M^{ab}$\ \ \ \ \\ \\
\hline
\end{tabular}\\
&\begin{tabular}{|c|}
\hline\\
\ \ $\overline{\psi}\boldsymbol{\gamma}^{a}\boldsymbol{\pi}\psi\!=\!S^{a}$\ \ \ \ \\ \\
\hline
\end{tabular}\ \ \ \
\begin{tabular}{|c|}
\hline\\
\ \ $\overline{\psi}\boldsymbol{\gamma}^{a}\psi\!=\!U^{a}$\ \ \ \ \\ \\
\hline
\end{tabular}\\
&\begin{tabular}{|c|}
\hline\\
\ \ $i\overline{\psi}\boldsymbol{\pi}\psi\!=\!\Theta$\ \ \ \ \\ \\
\hline
\end{tabular}\ \ \ \
\begin{tabular}{|c|}
\hline\\
\ \ $\overline{\psi}\psi\!=\!\Phi$\ \ \ \ \\ \\
\hline
\end{tabular}
\end{eqnarray}
which are all real pseudo-tensors and tensors such that
\begin{eqnarray}
\begin{tabular}{|c|}
\hline\\
\ \ $\psi\overline{\psi}\!\equiv\!\frac{1}{4}\Phi\mathbb{I}
\!+\!\frac{1}{4}U_{a}\boldsymbol{\gamma}^{a}
\!+\!\frac{i}{4}M_{ab}\boldsymbol{\sigma}^{ab}
\!-\!\frac{1}{4}S_{a}\boldsymbol{\gamma}^{a}\boldsymbol{\pi}
\!-\!\frac{i}{4}\Theta \boldsymbol{\pi}\label{Fierz}$\ \ \ \ \\ \\
\hline
\end{tabular}:
\end{eqnarray}
from this, we can deduce the spinor identities
\begin{eqnarray}
&\begin{tabular}{|c|}
\hline\\
\ \ $2U_{\mu}S_{\nu}\boldsymbol{\sigma}^{\mu\nu}\boldsymbol{\pi}\psi
\!+\!U^{2}\psi\!=\!0
\label{spid1}$\ \ \ \ \\ \\
\hline
\end{tabular}\\
&\begin{tabular}{|c|}
\hline\\
\ \ $i\Theta S_{\mu}\boldsymbol{\gamma}^{\mu}\psi
\!+\!\Phi S_{\mu}\boldsymbol{\gamma}^{\mu}\boldsymbol{\pi}\psi\!+\!U^{2}\psi\!=\!0
\label{spid2}$\ \ \ \ \\ \\
\hline
\end{tabular}\\
&\begin{tabular}{|c|}
\hline\\
\ \ $U_{a}\boldsymbol{\gamma}^{a}\psi\!=\!-S_{a}\boldsymbol{\gamma}^{a}\boldsymbol{\pi}\psi
\!=\!(\Phi\mathbb{I}\!+\!i\Theta\boldsymbol{\pi})\psi
\label{spid3}$\ \ \ \ \\ \\
\hline
\end{tabular}
\end{eqnarray}
alongside to the duality of the two antisymmetric tensors
\begin{eqnarray}
&\begin{tabular}{|c|}
\hline\\
\ \ $\Sigma^{ab}\!=\!-\frac{1}{2}\varepsilon^{abij}M_{ij}$\ \ \ \ \\ \\
\hline
\end{tabular}\ \ \ \
\begin{tabular}{|c|}
\hline\\
\ \ $M^{ab}\!=\!\frac{1}{2}\varepsilon^{abij}\Sigma_{ij}$\ \ \ \ \\ \\
\hline
\end{tabular}
\end{eqnarray}
their linear combinations
\begin{eqnarray}
&\begin{tabular}{|c|}
\hline\\
\ \ $M_{ab}\Phi\!-\!\Sigma_{ab}\Theta\!=\!U^{j}S^{k}\varepsilon_{jkab}$\ \ \ \ \\ \\
\hline
\end{tabular}\\
&\begin{tabular}{|c|}
\hline\\
\ \ $M_{ab}\Theta\!+\!\Sigma_{ab}\Phi\!=\!U_{[a}S_{b]}$\ \ \ \ \\ \\
\hline
\end{tabular}\label{dualcombinations}
\end{eqnarray}
their product rules
\begin{eqnarray}
&\begin{tabular}{|c|}
\hline\\
\ \ $M_{ik}U^{i}=\Theta S_{k}$\ \ \ \ \\ \\
\hline
\end{tabular}\ \ \ \
\begin{tabular}{|c|}
\hline\\
\ \ $\Sigma_{ik}U^{i}\!=\!\Phi S_{k}$\ \ \ \ \\ \\
\hline
\end{tabular}\label{products}\\
&\begin{tabular}{|c|}
\hline\\
\ \ $M_{ik}S^{i}=\Theta U_{k}$\ \ \ \ \\ \\
\hline
\end{tabular}\ \ \ \
\begin{tabular}{|c|}
\hline\\
\ \ $\Sigma_{ik}S^{i}\!=\!\Phi U_{k}$\ \ \ \ \\ \\
\hline
\end{tabular}
\end{eqnarray}
their orthonormality conditions
\begin{eqnarray}
&\begin{tabular}{|c|}
\hline\\
\ \ $\frac{1}{2}M_{ab}M^{ab}\!=\!-\frac{1}{2}\Sigma_{ab}\Sigma^{ab}
\!=\!\Phi^{2}\!-\!\Theta^{2}$\ \ \ \ \\ \\
\hline
\end{tabular}\\
&\begin{tabular}{|c|}
\hline\\
\ \ $\frac{1}{2}M_{ab}\Sigma^{ab}\!=\!-2\Theta\Phi$\ \ \ \ \\ \\
\hline
\end{tabular}
\end{eqnarray}
as well as the orthonormality conditions of the vectors
\begin{eqnarray}
&\begin{tabular}{|c|}
\hline\\
\ \ $U_{a}U^{a}\!=\!-S_{a}S^{a}
\!=\!\Theta^{2}\!+\!\Phi^{2}$\ \ \ \ \\ \\
\hline
\end{tabular}
\label{norm}\\
&\begin{tabular}{|c|}
\hline\\
\ \ $U_{a}S^{a}=0$\ \ \ \ \\ \\
\hline
\end{tabular}
\label{ortho}
\end{eqnarray}
all of which known as \emph{Fierz rearrangements}\index{Fierz Rearrangements}.

We have already commented about the privileged role of the time component when we introduced the Minkowskian metric, and now we witness such a privileged role also in the use of the temporal gamma matrix for the adjunction of spinor fields: time, which appears to have no privileged role in the metric theory, and which is only marginally present when the theory is converted into tetradic form, is instead very much privileged when matter is accounted for in full.
\section{Polar form}\label{polarform}
The polar decomposition of a complex function is the procedure with which such complex function is expressed as the product of a module times a phase. Such operation can always be done, albeit for spinors, which have $4$ complex components, mixing under spinor transformations, care must be taken if this splitting is to preserve covariance.

Let us take into account identity (\ref{norm}): in it, because the bilinears are real, we can see that $U_{a}U^{a}\!\geqslant\!0$ only. This splits the spinor fields in two classes, one given by the strict inequality and constituted by what are called \emph{regular} spinor fields, the other given by the exact equality and constituted by what are called \emph{singular} spinor fields.\footnote{P. Lounesto, \textit{Clifford Algebras and Spinors} (Cambridge University Press, 2001).}

In this book we will focus on regular spinors. In this case, either $\Theta$ or $\Phi$ or both are allowed to be non-zero in general, and we have that $|\Theta|^{2}\!+\!|\Phi|^{2}\!\neq\!0$, that is $U_{a}U^{a}\!>\!0$, spelling that the vector $U_{a}$ is time-like. Hence, we can always perform up to three boosts in terms of which we can bring all spatial components to zero.

In particular, this tells that $U_{a}$ is the velocity density of the spinor and when all its space components are null we are in the rest-frame.

By introducing the decomposition
\begin{eqnarray}
\nonumber
&\!\psi\!=\!\left(\!\begin{tabular}{c}
$ce^{i\gamma}$\\
$de^{i\delta}$\\
$ae^{i\alpha}$\\
$be^{i\beta}$
\end{tabular}\!\right)
\end{eqnarray}
the rest-frame conditions explicitly become
\begin{eqnarray}
\nonumber
&\left(\begin{array}{cc}\!ae^{-i\alpha} \!&\! be^{-i\beta}
\end{array}\right)\left(\begin{array}{cc}
\!0 \!&\! 1\!\\
\!1 \!&\! 0\!\\
\end{array}\right)\left(\begin{array}{c}ae^{i\alpha}\\be^{i\beta}\\\end{array}\right)-\\
\nonumber
&-\left(\begin{array}{cc}\!ce^{-i\gamma} \!&\! de^{-i\delta}
\end{array}\right)\left(\begin{array}{cc}
\!0 \!&\! 1\!\\
\!1 \!&\! 0\!\\
\end{array}\right)\left(\begin{array}{c}ce^{i\gamma}\\de^{i\delta}\\\end{array}\right)\!=\!0
\end{eqnarray}
\begin{eqnarray}
\nonumber
&\left(\begin{array}{cc}\!ae^{-i\alpha} \!&\! be^{-i\beta}
\end{array}\right)\left(\begin{array}{cc}
\!0 \!&\! -1\!\\
\!1 \!&\! 0\!\\
\end{array}\right)\left(\begin{array}{c}ae^{i\alpha}\\be^{i\beta}\\\end{array}\right)-\\
\nonumber
&-\left(\begin{array}{cc}\!ce^{-i\gamma} \!&\! de^{-i\delta}
\end{array}\right)\left(\begin{array}{cc}
\!0 \!&\! -1\!\\
\!1 \!&\! 0\!\\
\end{array}\right)\left(\begin{array}{c}ce^{i\gamma}\\de^{i\delta}\\\end{array}\right)\!=\!0
\end{eqnarray}
\begin{eqnarray}
\nonumber
&\left(\begin{array}{cc}\!ae^{-i\alpha} \!&\! be^{-i\beta}
\end{array}\right)\left(\begin{array}{cc}
\!1 \!&\! 0\!\\
\!0 \!&\! -1\!\\
\end{array}\right)\left(\begin{array}{c}ae^{i\alpha}\\be^{i\beta}\\\end{array}\right)-\\
\nonumber
&-\left(\begin{array}{cc}\!ce^{-i\gamma} \!&\! de^{-i\delta}
\end{array}\right)\left(\begin{array}{cc}
\!1 \!&\! 0\!\\
\!0 \!&\! -1\!\\
\end{array}\right)\left(\begin{array}{c}ce^{i\gamma}\\de^{i\delta}\\\end{array}\right)\!=\!0
\end{eqnarray}
which can be worked out to give
\begin{eqnarray}
\nonumber
&ab\cos{(\beta\!-\!\alpha)}\!=\!cd\cos{(\delta\!-\!\gamma)}\\
\nonumber
&ab\sin{(\beta\!-\!\alpha)}\!=\!cd\sin{(\delta\!-\!\gamma)}\\
\nonumber
&a^{2}\!+\!d^{2}\!=\!b^{2}\!+\!c^{2}:
\end{eqnarray}
re-parametrizing fields according to $a\!=\!\phi\cos{\lambda}$ and $d\!=\!\phi\sin{\lambda}$ with $b\!=\!\chi\sin{\omega}$ and $c\!=\!\chi\cos{\omega}$ gives
\begin{eqnarray}
\nonumber
&\cos{\lambda}\sin{\omega}\cos{(\beta\!-\!\alpha)}
\!=\!\cos{\omega}\sin{\lambda}\cos{(\delta\!-\!\gamma)}\\
\nonumber
&\cos{\lambda}\sin{\omega}\sin{(\beta\!-\!\alpha)}
\!=\!\cos{\omega}\sin{\lambda}\sin{(\delta\!-\!\gamma)}\\
\nonumber
&\phi^{2}\!=\!\chi^{2}
\end{eqnarray}
from which $\chi\!=\!\pm\phi$ in general. Combining instead the first two gives
\begin{eqnarray}
\nonumber
&\lambda\!=\!(-1)^{n}\omega\\
\nonumber
&\beta\!-\!\alpha\!=\!\delta\!-\!\gamma\!+\!n\pi
\end{eqnarray}
with $n$ integer but having no other constraint. The final form is
\begin{eqnarray}
\nonumber
&\!\psi\!=\!\left(\!\begin{tabular}{c}
$\pm\cos{\omega}e^{i\gamma}$\\
$(-1)^{n}\sin{\omega}e^{i\delta}$\\
$\cos{\omega}e^{i\alpha}$\\
$\pm (-1)^{n}\sin{\omega}e^{i\alpha}e^{i\delta}e^{-i\gamma}$
\end{tabular}\!\right)\!\phi
\end{eqnarray}
with some sign ambiguities that can be re-collected as
\begin{eqnarray}
\nonumber
&\!\psi\!=\!\left(\!\begin{tabular}{c}
$\pm\cos{\omega}e^{i\gamma}$\\
$\pm\sin{\omega}e^{i\delta}$\\
$\cos{\omega}e^{i\alpha}$\\
$\sin{\omega}e^{i\alpha}e^{i\delta}e^{-i\gamma}$
\end{tabular}\!\right)\!\phi
\end{eqnarray}
up to the sign of the $\omega$ function. Or equivalently as
\begin{eqnarray}
\nonumber
&\!\!\psi\!=\!\left(\!\begin{tabular}{c}
$\pm \cos{\omega}e^{\frac{i}{2}\zeta}e^{-\frac{i}{2}\varsigma}$\\
$\pm \sin{\omega}e^{\frac{i}{2}\zeta}e^{\frac{i}{2}\varsigma}$\\
$\cos{\omega}e^{-\frac{i}{2}\zeta}e^{-\frac{i}{2}\varsigma}$\\
$\sin{\omega}e^{-\frac{i}{2}\zeta}e^{\frac{i}{2}\varsigma}$
\end{tabular}\!\right)\!e^{i\varphi}\phi
\end{eqnarray}
after re-naming $\alpha$, $\gamma$, $\delta$, for a total of five independent fields.

However, we still have the freedom to perform all the three rotations. By using the rotation around first and second axis, we can bring the axial-vector to have its space part aligned with the third axis.

This form is an eigen-state for the rotation around the third axis.

It is immediate to see that
\begin{eqnarray}
\nonumber
&\omega\!=\!n\frac{\pi}{2}
\end{eqnarray}
so that the form of the spinor is either
\begin{eqnarray}
\nonumber
&\!\psi\!=\!\left(\!\begin{tabular}{c}
$\pm e^{\frac{i}{2}\zeta}$\\
$0$\\
$e^{-\frac{i}{2}\zeta}$\\
$0$
\end{tabular}\!\right)\!e^{i\varphi}\phi\ \ \ \ \mathrm{or}
\ \ \ \ \psi\!=\!\left(\!\begin{tabular}{c}
$0$\\
$\pm e^{\frac{i}{2}\zeta}$\\
$0$\\
$e^{-\frac{i}{2}\zeta}$
\end{tabular}\!\right)\!e^{i\varphi}\phi
\end{eqnarray}
according to whether the axial-vector is either aligned or anti-aligned with the third axis respectively, and with three independent fields.

We still have the freedom to do the rotation around the third axis.

When this is done, we can have the global phase shifted away, so that the final form of the spinor is given by either
\begin{eqnarray}
\nonumber
&\!\psi\!=\!\left(\!\begin{tabular}{c}
$\pm e^{\frac{i}{2}\beta}$\\
$0$\\
$e^{-\frac{i}{2}\beta}$\\
$0$
\end{tabular}\!\right)\!\phi\ \ \ \ \ \ \ \ \mathrm{or}
\ \ \ \ \ \ \ \ \psi\!=\!\left(\!\begin{tabular}{c}
$0$\\
$\pm e^{\frac{i}{2}\beta}$\\
$0$\\
$e^{-\frac{i}{2}\beta}$
\end{tabular}\!\right)\!\phi
\end{eqnarray}
up to the re-naming of the two independent fields, and which, therefore, are the only two truly independent fields.

We have obtained four forms, which are paired by a discrete transformation of the type $\psi\!\rightarrow\!\boldsymbol{\pi}\psi$ and by a reflection about the third axis: in terms of the discrete transformation, it is enough to take
\begin{eqnarray}
\nonumber
&\!\psi\!=\!\left(\!\begin{tabular}{c}
$e^{\frac{i}{2}\beta}$\\
$0$\\
$e^{-\frac{i}{2}\beta}$\\
$0$
\end{tabular}\!\right)\!\phi\ \ \ \ \ \ \ \ \mathrm{or}
\ \ \ \ \ \ \ \ \psi\!=\!\left(\!\begin{tabular}{c}
$0$\\
$e^{\frac{i}{2}\beta}$\\
$0$\\
$e^{-\frac{i}{2}\beta}$
\end{tabular}\!\right)\!\phi
\end{eqnarray}
and in terms of the third axis reversal it is enough to write
\begin{eqnarray}
\nonumber
&\!\psi\!=\!\left(\!\begin{tabular}{c}
$e^{\frac{i}{2}\beta}$\\
$0$\\
$e^{-\frac{i}{2}\beta}$\\
$0$
\end{tabular}\!\right)\!\phi
\end{eqnarray}
so that this last form is all we need, up to the inversion of the direction of the spin and up to the $\psi\!\rightarrow\!\boldsymbol{\pi}\psi$ transformation. The first duplicity is expected since spinors are naturally equipped to accommodate a two-fold multiplicity, related to the Pauli principle. The second duplicity is related to a symmetry of the field equations, as we will discuss later.

Notice we can write this expression equivalently as
\begin{eqnarray}
\nonumber
&\!\psi\!=\!\phi e^{-\frac{i}{2}\beta\boldsymbol{\pi}}
\!\left(\!\begin{tabular}{c}
$1$\\
$0$\\
$1$\\
$0$
\end{tabular}\!\right)
\end{eqnarray}
in terms of a constant spinor in rest-frame and spin-up eigen-state.

It might be instructive to actually write the transformations that bring about these simplifications. To begin, notice that if $a\!=\!d\!=\!0$ we would be in the case of spinors for which $|\Theta|^{2}\!+\!|\Phi|^{2}\!=\!0$ and because this was excluded we conclude that $a^{2}\!+\!d^{2}\!\neq\!0$ in every circumstance.

Now, take again the spinor as we have written above and perform a boost along the third axis
\begin{eqnarray}
\nonumber
&\boldsymbol{\Lambda}_{B3}=\left(\begin{array}{cccc}
\!e^{-\varphi/2}\!&\!0\!&\!0\!&\!0\\
\!0\!&\!e^{\varphi/2}\!&\!0\!&\!0\\
\!0\!&\!0\!&\!e^{\varphi/2}\!&\!0\\
\!0\!&\!0\!&\!0\!&\!e^{-\varphi/2}
\end{array}\right)
\end{eqnarray}
to get
\begin{eqnarray}
\nonumber
&\!\!\!\!\!\!\!\!\boldsymbol{\Lambda}_{B3}\psi\!=\!\!\left(\begin{array}{cccc}
\!e^{-\varphi/2}\!&\!0\!&\!0\!&\!0\\
\!0\!&\!e^{\varphi/2}\!&\!0\!&\!0\\
\!0\!&\!0\!&\!e^{\varphi/2}\!&\!0\\
\!0\!&\!0\!&\!0\!&\!e^{-\varphi/2}
\end{array}\!\!\right)\!\!\left(\!\!\begin{tabular}{c}
$ce^{i\gamma}$\\
$de^{i\delta}$\\
$ae^{i\alpha}$\\
$be^{i\beta}$
\end{tabular}\!\!\!\!\right)\!\!=\!\!\left(\!\!\begin{tabular}{c}
$e^{-\varphi/2}ce^{i\gamma}$\\
$e^{\varphi/2}de^{i\delta}$\\
$e^{\varphi/2}ae^{i\alpha}$\\
$e^{-\varphi/2}be^{i\beta}$
\end{tabular}\!\!\!\!\right)
\end{eqnarray}
showing that for such a transformation the phases do not change while the modules change according to
\begin{eqnarray}
\nonumber
&c\!\rightarrow\!e^{-\varphi/2}c\\
\nonumber
&d\!\rightarrow\!e^{\varphi/2}d\\
\nonumber
&a\!\rightarrow\!e^{\varphi/2}a\\
\nonumber
&b\!\rightarrow\!e^{-\varphi/2}b
\end{eqnarray}
and therefore the third component of the velocity changes as
\begin{eqnarray}
\nonumber
&U^{3}\!=\!a^{2}\!-\!b^{2}\!-\!c^{2}\!+\!d^{2}\!\rightarrow\!
e^{\varphi}(a^{2}\!+\!d^{2})\!-\!e^{-\varphi}(b^{2}\!+\!c^{2}):
\end{eqnarray}
consequently we can always pick $\varphi\!=\!\ln{\sqrt{\frac{b^{2}+c^{2}}{a^{2}+d^{2}}}}$ to get
\begin{eqnarray}
\nonumber
U^{3}\!\rightarrow\!\sqrt{\frac{b^{2}+c^{2}}{a^{2}+d^{2}}}(a^{2}+d^{2})
\!-\!\sqrt{\frac{a^{2}+d^{2}}{b^{2}+c^{2}}}(b^{2}+c^{2})\!\equiv\!0
\end{eqnarray}
showing that what we chose for the value of the third rapidity was exactly what was needed to vanish the third component of the velocity.

Always under the condition $|\Theta|^{2}\!+\!|\Phi|^{2}\!\neq\!0$ an identical argument would show that a proper choice for the second rapidity would vanish the second component of the velocity. We notice that this can be done without re-generating the already-vanished third component.

Repeating one last time for the first rapidity and the first component of the velocity, we remove all spatial components of the velocity.

After these transformations the spinor can be written as
\begin{eqnarray}
\nonumber
&\!\!\psi\!=\!\phi\ e^{i\eta}e^{-\frac{i}{2}\zeta\boldsymbol{\pi}}\left(\!\begin{tabular}{c}
$\pm \cos{\omega}e^{-\frac{i}{2}\varsigma}$\\
$\pm \sin{\omega}e^{\frac{i}{2}\varsigma}$\\
$\cos{\omega}e^{-\frac{i}{2}\varsigma}$\\
$\sin{\omega}e^{\frac{i}{2}\varsigma}$
\end{tabular}\!\right)
\end{eqnarray}
and the frame that allows this is the rest-frame.

Clearly, we can now take this form and consider the two rotations around two axes. Notice that the Lorentz transformation for the rotation is the same for the left-handed and right-handed components of the spinor and that these are equal, so that we need only apply the above product of two rotations to one chiral part being sure that the results will be identical for the other.

Therefore we can compute
\begin{eqnarray}
\nonumber
&\boldsymbol{\Lambda}_{R2}\boldsymbol{\Lambda}_{R3}L\!=\!\left(\!\!\begin{array}{cc}
\!\cos{\beta}\!&\!\sin{\beta}\!\\
\!-\sin{\beta}\!&\!\cos{\beta}\!
\end{array}\!\!\right)\!\!\left(\!\!\!\begin{array}{cc}
\!e^{i\theta/2}\!&\!0\!\\
\!0\!&\!e^{-i\theta/2}\!
\end{array}\!\!\!\!\right)\!\!\left(\!\!\!\!\begin{tabular}{c}
$\cos{\omega}e^{-\frac{i}{2}\varsigma}$\\
$\sin{\omega}e^{\frac{i}{2}\varsigma}$\\
\end{tabular}\!\!\!\!\right)=\\
\nonumber
&=\left(\!\!\begin{array}{cc}
\!\cos{\beta}\!&\!\sin{\beta}\!\\
\!-\sin{\beta}\!&\!\cos{\beta}\!
\end{array}\!\!\right)\!\!\left(\!\!\begin{tabular}{c}
$\cos{\omega}e^{i\theta/2}e^{-\frac{i}{2}\varsigma}$\\
$\sin{\omega}e^{-i\theta/2}e^{\frac{i}{2}\varsigma}$\\
\end{tabular}\!\!\right)
\end{eqnarray}
so that by choosing $\theta\!=\!\varsigma$ we have
\begin{eqnarray}
\nonumber
&\boldsymbol{\Lambda}_{R2}\boldsymbol{\Lambda}_{R3}L
\!=\!\left(\begin{array}{cc}
\!\cos{\beta}\cos{\omega}\!+\!\sin{\beta}\sin{\omega}\!\\
\!-\sin{\beta}\cos{\omega}\!+\!\cos{\beta}\sin{\omega}\!
\end{array}\right)
\end{eqnarray}
showing that for $\omega\!=\!\beta$ we also get
\begin{eqnarray}
\nonumber
&\boldsymbol{\Lambda}_{R2}\boldsymbol{\Lambda}_{R3}L
\!=\!\left(\begin{array}{cc}
\!1\!\\
\!0\!
\end{array}\right)
\end{eqnarray}
and the lower component is vanished. This rotation would act equally on the upper component, which then also vanishes. Therefore
\begin{eqnarray}
\nonumber
&\!\!\psi\!=\!\phi\ e^{i\rho}e^{-\frac{i}{2}\zeta\boldsymbol{\pi}}\left(\!\begin{tabular}{c}
$\pm1$\\
$0$\\
$1$\\
$0$
\end{tabular}\!\right)
\end{eqnarray}
in the form of an eigen-state of spin.

In this form, the rotation around the third axis acts like the phase transformation, so that we can also remove the global phase and
\begin{eqnarray}
\nonumber
&\!\!\psi\!=\!\phi e^{-\frac{i}{2}\zeta\boldsymbol{\pi}}\left(\!\begin{tabular}{c}
$\pm1$\\
$0$\\
$1$\\
$0$
\end{tabular}\!\right)
\end{eqnarray}
in the most general case.

Finally, we have to notice again that the above spinors are essentially the same field up to a transformation of the type $\psi\!\rightarrow\!\boldsymbol{\pi}\psi$ and up to the reversal of the third axis, so that we can always write the single
\begin{eqnarray}
\nonumber
&\!\!\psi\!=\!\phi e^{-\frac{i}{2}\beta\boldsymbol{\pi}}\left(\!\begin{tabular}{c}
$1$\\
$0$\\
$1$\\
$0$
\end{tabular}\!\right)
\end{eqnarray}
without any loss of generality.

This is exactly the form obtained above.

So, the constraints implemented as restrictions on the spinor components can also be implemented by explicitly performing all Lorentz transformations that lead to the final form.

We have thus proven, in two complementary ways, that it is possible possible to write the spinor in the form
\begin{eqnarray}
\nonumber
&\!\!\psi\!=\!\phi e^{-\frac{i}{2}\beta\boldsymbol{\pi}}\left(\!\begin{tabular}{c}
$1$\\
$0$\\
$1$\\
$0$
\end{tabular}\!\right)
\end{eqnarray}
up to a reversal of the spin and the $\psi\!\rightarrow\!\boldsymbol{\pi}\psi$ discrete transformation.

This form is known as polar form, which we may denote as $\psi_{\mathrm{polar}}$ in the following. So, collecting together all transformations that led to this final polar form, we can write the full transformation as $\boldsymbol{L}$ and
\begin{eqnarray}
\nonumber
&\psi_{\mathrm{polar}}\!=\!\boldsymbol{L}\psi:
\end{eqnarray}
equivalently
\begin{eqnarray}
\nonumber
&\psi\!=\!\boldsymbol{L}^{-1}\psi_{\mathrm{polar}}
\end{eqnarray}
after undoing the transformations that takes the general spinor into the polar form. Therefore, because $[\boldsymbol{L},\boldsymbol{\pi}]\!=\!0$, we can write
\begin{eqnarray}
\nonumber
&\!\psi\!=\!\phi e^{-\frac{i}{2}\beta\boldsymbol{\pi}}
\boldsymbol{L}^{-1}\!\left(\!\begin{tabular}{c}
$1$\\
$0$\\
$1$\\
$0$
\end{tabular}\!\right)
\end{eqnarray}
as the most general form the spinor can possibly have.

To summarize, we can always write the most general spinor as
\begin{eqnarray}
\begin{tabular}{|c|}
\hline\\
\ \ $\!\psi\!=\!\phi e^{-\frac{i}{2}\beta\boldsymbol{\pi}}
\boldsymbol{L}^{-1}
\!\left(\!\begin{tabular}{c}
$1$\\
$0$\\
$1$\\
$0$
\end{tabular}\!\right)
\label{polarspinor}$\ \ \ \ \\ \\
\hline
\end{tabular}
\end{eqnarray}
up to $\psi\!\rightarrow\!\boldsymbol{\pi}\psi$ and up to the reversal of the spin axis and which is said to be the \emph{polar form}\index{Polar Form} of the spinor field. In this form, we see that
\begin{eqnarray}
\begin{tabular}{|c|}
\hline\\
\ \ $\Sigma^{ab}\!=\!2\phi^{2}(\cos{\beta}u^{[a}s^{b]}
\!-\!\sin{\beta}u_{j}s_{k}\varepsilon^{jkab})$\ \ \ \ \\
\ \ $M^{ab}\!=\!2\phi^{2}(\cos{\beta}u_{j}s_{k}\varepsilon^{jkab}
\!+\!\sin{\beta}u^{[a}s^{b]})\label{M}$\ \ \ \ \\ \\
\hline
\end{tabular}
\end{eqnarray}
in terms of
\begin{eqnarray}
\begin{tabular}{|c|}
\hline\\
\ \ $S^{a}\!=\!2\phi^{2}s^{a}$\ \ \ \ \\
\ \ $U^{a}\!=\!2\phi^{2}u^{a}$\ \ \ \ \\ \\
\hline
\end{tabular}
\end{eqnarray}
known as \emph{velocity}\index{Velocity} vector and \emph{spin}\index{Spin} axial-vector and in terms of
\begin{eqnarray}
\begin{tabular}{|c|}
\hline\\
\ \ $\Theta\!=\!2\phi^{2}\sin{\beta}$\ \ \ \ \\
\ \ $\Phi\!=\!2\phi^{2}\cos{\beta}$\ \ \ \ \\ \\
\hline
\end{tabular}
\end{eqnarray}
known as \emph{module}\index{Module} scalar and \emph{chiral angle}\index{Chiral Angle} pseudo-scalar. The spinorial transformation $\boldsymbol{L}$ is the one that brings the spinor in its rest-frame and with spin aligned along the third axis. We have that
\begin{eqnarray}
\begin{tabular}{|c|}
\hline\\
\ \ $\psi\overline{\psi}\!=\!\frac{1}{2}\phi^{2}e^{-\frac{i}{2}\beta\boldsymbol{\pi}}
(\mathbb{I}\!+\!u_{a}\boldsymbol{\gamma}^{a})
(\mathbb{I}\!-\!s_{b}\boldsymbol{\gamma}^{b}\boldsymbol{\pi})e^{-\frac{i}{2}\beta\boldsymbol{\pi}}
\label{Fierzpolar}$\ \ \ \ \\ \\
\hline
\end{tabular}:
\end{eqnarray}
from this, we find the spinor identities
\begin{eqnarray}
\begin{tabular}{|c|}
\hline\\
\ $u_{[\mu}s_{\nu]}\boldsymbol{\sigma}^{\mu\nu}\boldsymbol{\pi}\psi\!+\!\psi=0$\ \ \\
\ $u_{\mu}\boldsymbol{\gamma}^{\mu}\psi
\!=\!-s_{\mu}\boldsymbol{\gamma}^{\mu}\boldsymbol{\pi}\psi
\!=\!e^{i\beta\boldsymbol{\pi}}\psi$\ \ \\ \\
\hline
\end{tabular}
\label{Fierzaux}
\end{eqnarray}
and the scalar identities as orthonormality conditions
\begin{eqnarray}
\begin{tabular}{|c|}
\hline\\
\ $u_{a}u^{a}\!=\!-s_{a}s^{a}\!=\!1$\ \ \\
\ $u_{a}s^{a}\!=\!0$\ \ \\ \\
\hline
\end{tabular}
\label{Fierzorthonormaux}
\end{eqnarray}
showing that the velocity $u^{a}$ has $3$ independent components, given by the $3$ components of its spatial part (indeed the constraint $u_{a}u^{a}\!=\!1$ fixes the temporal component), whereas the spin $s^{a}$ has $2$ independent components, assigned by the $2$ angles that, in the rest-frame, its spatial part forms with the third axis (in fact because of the $u_{a}s^{a}\!=\!0$ constraint the temporal component of the spin is zero in the rest-frame, and due to the constraint $s_{a}s^{a}\!=\!-1$ one of the spatial components is fixed). The physical interpretation of this mathematical fact is that, in the frame at rest, there remains no spatial component of the velocity and its temporal component is unity, and because this also implies the vanishing of the temporal component of the spin then its spatial component, when aligned along the third axis, selects this axis as the axis of symmetry of the system. Hence, any rotation around this axis would have to be an irrelevant rotation, as it would be unable to have any effect on the spinor field itself. In the following, we will still refer to rotations around the third axis because we have chosen this axis for all explicit computations, although it is clear that from a covariant perspective we would refer to them as rotations around the spin axis: these $3\!+\!2\!=\!5$ components are the $5$ parameters encoded within the Lorentz transformation, in addition to the $1$ parameter of the phase transformation, for a total of $5\!+\!1\!=\!6$ parameters of the spinor transformation. The parameters of $\boldsymbol{L}$ are called \emph{Goldstone fields}\index{Goldstone Fields}.

In alternative, one can count the $6$ parameters of the Lorentz transformation plus the $1$ of the phase totalling $7$ parameters, and then notice that they are effectively reduced to $6$ parameters only since $1$ of them is redundant (in fact, in rest-frame and spin eigen-state, rotations around the spin axis and phases have the same effect on the spinor, so that their action should only be counted once). Such a redundancy of Goldstone fields is not a surprise, and in fact it is rather common as is known for example in the standard model of particle physics. In such a model the $\mathrm{U(1)\!\times\!SU(2)}$ group has $4$ parameters, but the hypercharge and the third component of the isospin combine to form a single parameter, so that the entire group does not have $4$ but $3$ Goldstone bosons solely. We will be back to this later.

So in polar form the spinor $4$ complex components, or $8$ real functions, are rearranged in such a way that the $2$ true degrees of freedom (module and chiral angle) remain isolated from the $6$ parameters that can always be transferred into the frame (the Goldstone fields).

Therefore, any spinor can be seen as what results after applying onto an initial spinor in spin-eigentstate and rest-frame a succession of boosts and rotations given by the $\boldsymbol{L}^{-1}$ transformation. The $\boldsymbol{L}$ is the specific transformation that takes whatever general spinor into its rest frame with spin aligned along the third axis. As such $\boldsymbol{L}$ should not be confused with $\boldsymbol{S}$ because even if mathematically they are the same, and that is they are both a spinorial transformation, from a physical perspective they are very different, with $\boldsymbol{S}$ telling in what way spinors behave under transformations and $\boldsymbol{L}$ telling how any given spinor can always be seen as a suitable deformation of its simplest rest-frame spin-eigenstate form. If the spinor were a top spinning on a table then $\boldsymbol{S}$ would tell how to move, from the fixed system of reference in which the table is at rest to the rotating system of reference in which the top is at rest, while $\boldsymbol{L}$ would tell how the top is spinning.

There is one final, important point to clarify. Consider the rotation around the third axis of a spinor in the rest-frame and with spin aligned along the third axis. Despite the fact that these spinors are aligned along the axis around which the above rotation operates, that rotation does not leave them unchanged (as we would have for vectors). In addition we also have that when such a rotation is given for an angle $\theta\!=\!2\pi$ then $\boldsymbol{\Lambda}\!=\!-\mathbb{I}$ implying that the spinor goes back to the initial configuration only up to a sign (contrary as we would have if we performed passive rotations). Yet, we now present an intuitive circumstance in which common objects behave similarly. To start, we have to take into account the fact that the rotation is an active rotation, and therefore an operation that, keeping fixed the spacetime structure, moves the spinor. Further, we have to consider the fact that a spinor aligned along a given axis is changed by a rotation around that axis, a situation that forces us to picture the spinor as an object that, in addition to a direction, also has some structure that feels the rotations around that direction, as if spinors were more like flag-poles with a flag attached to them. A common images to picture spinors is that of a book with a pen that is kept orthogonal to the cover held by someone in her hands. We now ask the person to perform a rotation. This can be done in two ways, the first simply being that the person keeps the book fixed in her hand while rotating her body of $\theta\!=\!2\pi$ and in this case of course all would go back to the initial position. This corresponds to a passive transformation. The other way would instead be to keep standing still while rotating only the arm so to make the book alone go around of $\theta\!=\!2\pi$ and in this case the book would go back to the initial position but with a somewhat twist of the arm such that the pen will now point in the opposite direction. This corresponds to an active transformation. And with it the book-and-pen system would behave as a flag-and-pole system. In the metaphor, the book-and-pen system in someone's hand is like a spinor in the spacetime. Performing a passive rotation, that is rotating everything around, would have of course no effect. But performing an active transformation, that is moving only the spinor, does change the spinor, and for the inversion of a direction. A similar mechanism happens when going around a full tour along the M\"{o}bius strip. One other example is the well known belt trick. The tangloid is another case. All these metaphors suggest that spinors can indeed be interpreted figuratively as some type of object that possesses less symmetries than tensorial objects and which is somehow anchored to the spacetime. This anchoring is called \emph{orientation entanglement}, or \emph{soldering}\index{Soldering}, it is fundamental for spinors, and we will have more opportunity to talk about it later on in the book.

We recall also that the spinor is given in $4$ different forms, two of which related by the reversal of the spin axis and two related by the discrete transformation $\psi\!\rightarrow\!\boldsymbol{\pi}\psi$ or equivalently $\beta\!\rightarrow\!\beta\!+\!\pi$ as we have discussed above. The first duplicity is just the two-fold degeneracy of the helicity states, that is the spin-up/spin-down configuration that is at the basis of the Pauli exclusion principle\index{Pauli Exclusion Principle}. The second duplicity is related to a two-fold degeneracy that can be better understood only after we treat it at a dynamical level. We will be back on this later on.
\chapter{Kinematics: Differentiation}
\section{Torsion tensor}\label{torsiontens}
We started the first section by claiming that a theory consists in writing equations that encode a given phenomenon, and we discussed why this must be done in a covariant way\index{Principle of Covariance} by using tensor equations.

Now, because all phenomena are about shapes in space and evolutions in time, we should expect them to be described in terms of equations having differential structures. And these differential structures must of course be fully covariant and thus tensorial.

But we face now a problem. While the derivative of a scalar is a vector, this is not a general result since the derivative of a vector is not a tensor. And the situation does not improve when going to tensors with an even higher number of indices.

To construct an operation that generalizes as much as possible the derivative up to a derivative which respects the covariant structure, we begin by noticing that because a tensor is a set of fields, in general it will have two types of variations: the first is due to the fact that tensors fields are coordinate-dependent objects, and so a local structure must be present; the second is due to the fact that tensors are a system of components, so a re-shuffling of the different components may occur.

For the first, the variation is given by the usual partial derivative
\begin{eqnarray}
\nonumber
&{}_{\textrm{loc}}\Delta T^{\alpha_{1}...\alpha_{j}}_{\beta_{1}...\beta_{i}}=
T^{\alpha_{1}...\alpha_{j}}_{\beta_{1}...\beta_{i}}(x')- T^{\alpha_{1}...\alpha_{j}}_{\beta_{1}...\beta_{i}}(x)=\\
\nonumber
&=\partial_{\mu}T^{\alpha_{1}...\alpha_{j}}_{\beta_{1}...\beta_{i}}(x)\delta x^{\mu}
\end{eqnarray}
at the first-order infinitesimal. For the second, we have to pay attention to the fact that, in order to respect the differential structure, the variation must comply with linearity and the Leibniz rule, and the most general way in which this can be done is to built it according to
\begin{eqnarray}
\nonumber
&{}_{\textrm{comp}}\Delta T^{\alpha_{1}...\alpha_{j}}_{\beta_{1}...\beta_{i}}=
T'^{\alpha_{1}...\alpha_{j}}_{\beta_{1}...\beta_{i}}
-T^{\alpha_{1}...\alpha_{j}}_{\beta_{1}...\beta_{i}}=\\
\nonumber
&=[(\delta\Gamma^{\alpha_{1}}_{\theta}T^{\theta...\alpha_{j}}_{\beta_{1}...\beta_{i}}\!+\!...
\!+\!\delta\Gamma^{\alpha_{j}}_{\theta}T^{\alpha_{1}...\theta}_{\beta_{1}...\beta_{i}})-\\
\nonumber
&-(\delta\Gamma^{\theta}_{\beta_{1}}T^{\alpha_{1}...\alpha_{j}}_{\theta...\beta_{i}}\!+\!...
\!+\!\delta\Gamma^{\theta}_{\beta_{i}}T^{\alpha_{1}...\alpha_{j}}_{\beta_{1}...\theta})]
\end{eqnarray}
always at the first-order infinitesimal. Putting things together gives
\begin{eqnarray}
\nonumber
&\Delta T^{\alpha_{1}...\alpha_{j}}_{\beta_{1}...\beta_{i}}=
{}_{\textrm{loc}}\Delta T^{\alpha_{1}...\alpha_{j}}_{\beta_{1}...\beta_{i}}
+{}_{\textrm{comp}}\Delta T^{\alpha_{1}...\alpha_{j}}_{\beta_{1}...\beta_{i}}=\\
\nonumber
&=\partial_{\mu}T^{\alpha_{1}...\alpha_{j}}_{\beta_{1}...\beta_{i}}(x)\delta x^{\mu}+\\
\nonumber
&+[(\delta\Gamma^{\alpha_{1}}_{\theta}T^{\theta...\alpha_{j}}_{\beta_{1}...\beta_{i}}+...
+\delta\Gamma^{\alpha_{j}}_{\theta}T^{\alpha_{1}...\theta}_{\beta_{1}...\beta_{i}})-\\
\nonumber
&-(\delta\Gamma^{\theta}_{\beta_{1}}T^{\alpha_{1}...\alpha_{j}}_{\theta...\beta_{i}}+...
+\delta\Gamma^{\theta}_{\beta_{i}}T^{\alpha_{1}...\alpha_{j}}_{\beta_{1}...\theta})]
\end{eqnarray}
again at the first-order infinitesimal. We may define $\delta \Gamma^{\alpha}_{\beta}\!=\!\Gamma^{\alpha}_{\beta\mu}\delta x^{\mu}$ so that, dividing by $\delta x^{\mu}$, we obtain
\begin{eqnarray}
\nonumber
&D_{\mu}T^{\alpha_{1}...\alpha_{j}}_{\beta_{1}...\beta_{i}}\!=\!
\partial_{\mu}T^{\alpha_{1}...\alpha_{j}}_{\beta_{1}...\beta_{i}}
+(\Gamma^{\alpha_{1}}_{\theta\mu}T^{\theta...\alpha_{j}}_{\beta_{1}...\beta_{i}}+...
+\Gamma^{\alpha_{j}}_{\theta\mu}T^{\alpha_{1}...\theta}_{\beta_{1}...\beta_{i}})-\\
\nonumber
&-(\Gamma^{\theta}_{\beta_{1}\mu}T^{\alpha_{1}...\alpha_{j}}_{\theta...\beta_{i}}+...
+\Gamma^{\theta}_{\beta_{i}\mu}T^{\alpha_{1}...\alpha_{j}}_{\beta_{1}...\theta})
\end{eqnarray}
after taking the limit. This is the structure that the potential covariant derivative in its most general form must have. It is still a potential covariant derivative because covariance has not been implemented yet.

To do this, we start by specifying to the simplest non-trivial case, that is that of a vector. Here we have 
\begin{eqnarray}
\nonumber
D_{\iota}V^{\alpha}=\partial_{\iota}V^{\alpha}+V^{\beta}\Gamma^{\alpha}_{\beta\iota}
\end{eqnarray}
from the formula above. To impose the covariant structure we insist that this must transform with the transformation law of a tensor, and we require that $\Gamma^{\alpha}_{\beta\mu}$ transforms as well, thus obtaining in general
\begin{eqnarray}
\nonumber
&\frac{\partial x^{\beta}}{\partial x'^{\beta'}}
\frac{\partial x'^{\alpha'}}{\partial x^{\alpha}}
(\partial_{\beta}V^{\alpha}+V^{\rho}\Gamma^{\alpha}_{\rho \beta})=
\frac{\partial x^{\beta}}{\partial x'^{\beta'}}
\frac{\partial x'^{\alpha'}}{\partial x^{\alpha}}D_{\beta}V^{\alpha}=\\
\nonumber
&=(D_{\beta}V^{\alpha})'\!=\!(\partial_{\beta}V^{\alpha}\!+\!V^{\rho}\Gamma^{\alpha}_{\rho\beta})'
\!=\!\partial_{\beta'}V^{\alpha'}\!+\!V^{\rho'}\Gamma'^{\alpha'}_{\rho'\beta'}=\\
\nonumber
&=\frac{\partial x^{\theta}}{\partial x'^{\beta'}}
\frac{\partial}{\partial x^{\theta}}
\left(\frac{\partial x'^{\alpha'}}{\partial x^{\alpha}}V^{\alpha}\right)+
\frac{\partial x'^{\rho'}}{\partial x^{\rho}}V^{\rho}\Gamma'^{\alpha'}_{\rho'\beta'}=\\
\nonumber
&=\frac{\partial x^{\theta}}{\partial x'^{\beta'}}
\frac{\partial x'^{\alpha'}}{\partial x^{\alpha}}
\frac{\partial V^{\alpha}}{\partial x^{\theta}}+
\frac{\partial x^{\theta}}{\partial x'^{\beta'}}
\frac{\partial }{\partial x^{\theta}}
\frac{\partial x'^{\alpha'}}{\partial x^{\alpha}}V^{\alpha}
+\frac{\partial x'^{\rho'}}{\partial x^{\rho}}V^{\rho}\Gamma'^{\alpha'}_{\rho'\beta'}
\end{eqnarray}
in which we see that if $\Gamma^{\alpha}_{\beta\mu}$ were not present then the derivative of a vector would indeed be non-covariant. To make it covariant $\Gamma^{\alpha}_{\beta\mu}$ must be present and it must transforms with a specific non-tensorial transformation law such as to compensate for the non-tensorial transformation law of the partial derivative. To find what is this specific non-tensorial transformation, we may notice that in the above we have lost all terms containing the derivatives of the vector, so that
\begin{eqnarray}
\nonumber
\frac{\partial x^{\beta}}{\partial x'^{\beta'}}
\frac{\partial x'^{\alpha'}}{\partial x^{\alpha}}
V^{\rho}\Gamma^{\alpha}_{\rho \beta}=
\frac{\partial x^{\theta}}{\partial x'^{\beta'}}
\frac{\partial }{\partial x^{\theta}}
\frac{\partial x'^{\alpha'}}{\partial x^{\alpha}}V^{\alpha}
+\frac{\partial x'^{\rho'}}{\partial x^{\rho}}V^{\rho}\Gamma'^{\alpha'}_{\rho'\beta'}
\end{eqnarray}
which has to hold for any vector. Therefore we may simplify it to
\begin{eqnarray}
\nonumber
\frac{\partial x^{\beta}}{\partial x'^{\beta'}}
\frac{\partial x'^{\alpha'}}{\partial x^{\alpha}}\Gamma^{\alpha}_{\rho \beta}
=\frac{\partial x^{\theta}}{\partial x'^{\beta'}}
\frac{\partial }{\partial x^{\theta}}
\frac{\partial x'^{\alpha'}}{\partial x^{\rho}}
+\frac{\partial x'^{\rho'}}{\partial x^{\rho}}\Gamma'^{\alpha'}_{\rho'\beta'}
\end{eqnarray}
in general. This is the non-tensorial transformation law that $\Gamma^{\alpha}_{\rho\beta}$ must have to ensure the covariance of the derivative, at least for vectors.

Still, if we were to re-do the same derivation in the case of general tensors, we would observe that the very same non-tensorial transformation law for $\Gamma^{\alpha}_{\rho \beta}$ can also be used for all terms of the most general form of derivative of generic tensors. This result is therefore general.

Now, notice that this set of coefficients has three indices, one upper, one lower-left and one lower-right: the upper as well as the lower-left are those related to the shuffling of the components of tensors, while the lower-right is the one related to the coordinate with respect to which we calculate the derivative. Between the two lower indices there is therefore no reason to insist on the similarity of their roles. In this case, then, it is possible to take the difference
\begin{eqnarray}
\nonumber
Q^{\alpha}_{\phantom{\alpha}\mu\nu}\!=\!\Gamma^{\alpha}_{\mu\nu}\!-\!\Gamma^{\alpha}_{\nu\mu}
\end{eqnarray}
which turns out to be a tensor, in general non-zero, called torsion.

Because covariant derivatives of tensors are themselves tensors, they can be subject to yet another covariant derivation.

Consider, in the special case of vectors, two covariant derivatives, and then take their commutator
\begin{eqnarray}
\nonumber
&[D_{\alpha},D_{\beta}]T^{\sigma}
=(\Gamma^{\rho}_{\alpha\beta}-\Gamma^{\rho}_{\beta\alpha})D_{\rho}T^{\sigma}+\\
\nonumber
&+(\partial_{\alpha}\Gamma^{\sigma}_{\kappa \beta}-\partial_{\beta}\Gamma^{\sigma}_{\kappa \alpha}
+\Gamma^{\rho}_{\kappa \beta}\Gamma^{\sigma}_{\rho \alpha}-\Gamma^{\rho}_{\kappa \alpha}\Gamma^{\sigma}_{\rho \beta})T^{\kappa}
\end{eqnarray}
in which the second-order partial derivatives have disappeared. The only differential term that remains is proportional to the torsion tensor $Q^{\rho}_{\mu\alpha}$ plus another term given by
\begin{eqnarray}
\nonumber
G^{\sigma}_{\phantom{\sigma}\kappa\alpha\beta}
=\partial_{\alpha}\Gamma^{\sigma}_{\kappa \beta}-\partial_{\beta}\Gamma^{\sigma}_{\kappa \alpha}
+\Gamma^{\rho}_{\kappa \beta}\Gamma^{\sigma}_{\rho \alpha}
-\Gamma^{\rho}_{\kappa \alpha} \Gamma^{\sigma}_{\rho \beta}
\end{eqnarray}
which, although written in terms of the connection alone, is a true tensor. With these expressions we may write
\begin{eqnarray}
\nonumber
[D_{\alpha},D_{\beta}]T^{\sigma}\!=\!
Q^{\rho}_{\phantom{\rho}\alpha \beta}D_{\rho}T^{\sigma}
\!+\!G^{\sigma}_{\phantom{\sigma}\kappa\alpha\beta}T^{\kappa}
\end{eqnarray}
giving the commutator, for vectors.

However, interestingly, the very same definition of $G^{\sigma}_{\phantom{\sigma}\kappa\alpha\beta}$ can be used also in the definition of commutator of covariant derivatives for any tensor in general. In fact it is possible to see that the commutator of covariant derivatives for a generic tensor is given by
\begin{eqnarray}
\nonumber
&[D_{\mu},D_{\nu}]T^{\alpha_{1}...\alpha_{j}}_{\beta_{1}...\beta_{i}}
\!=\!Q^{\eta}_{\phantom{\eta}\mu\nu}D_{\eta}T^{\alpha_{1}...\alpha_{j}}_{\beta_{1}...\beta_{i}}+\\
\nonumber
&+\sum_{k=1}^{k=j}G^{\alpha_{k}}_{\phantom{\alpha_{k}}\sigma\mu\nu}
T^{\alpha_{1}...\sigma...\alpha_{j}}_{\beta_{1}...\beta_{i}}-\\
\nonumber
&-\sum_{k=1}^{k=i}G^{\sigma}_{\phantom{\sigma}\beta_{k}\mu\nu}
T^{\alpha_{1}...\alpha_{j}}_{\beta_{1}...\sigma...\beta_{i}}
\end{eqnarray}
and that is with $G^{\sigma}_{\phantom{\sigma}\kappa\alpha\beta}$ repeated once for each of the indices. Therefore we have that a single $G^{\sigma}_{\phantom{\sigma}\kappa\alpha\beta}$, together with $Q^{\rho}_{\mu\alpha}$, are enough to calculate the commutator of covariant derivatives for any tensor.

The last computation we perform is at the third order derivative.

In the special case of scalars, the commutator of commutators of covariant derivatives is
\begin{eqnarray}
\nonumber
&[D_{\alpha},[D_{\mu},D_{\nu}]]\phi\!=\!D_{\alpha}Q^{\eta}_{\phantom{\eta}\mu\nu}D_{\eta}\phi
\!+\!Q^{\eta}_{\phantom{\eta}\mu\nu}D_{\alpha}D_{\eta}\phi-\\
\nonumber
&-Q^{\eta}_{\phantom{\eta}\mu\nu}D_{\eta}D_{\alpha}\phi
\!+\!G^{\sigma}_{\phantom{\sigma}\alpha\mu\nu}D_{\sigma}\phi=\\
\nonumber
&=(D_{\alpha}Q^{\pi}_{\phantom{\eta}\mu\nu}\!+\!
Q^{\eta}_{\phantom{\eta}\mu\nu}Q^{\pi}_{\phantom{\pi}\alpha\eta}\!+\!
G^{\pi}_{\phantom{\pi}\alpha\mu\nu})D_{\pi}\phi
\end{eqnarray}
which, in cyclic permutation, yields
\begin{eqnarray}
\nonumber
&0\!\equiv\![D_{\alpha},[D_{\mu},D_{\nu}]]\phi\!+\![D_{\nu},[D_{\alpha},D_{\mu}]]\phi
\!+\![D_{\mu},[D_{\nu},D_{\alpha}]]\phi=\\
\nonumber
&=(D_{[\alpha}Q^{\pi}_{\phantom{\eta}\mu\nu]}\!+\!
Q^{\eta}_{\phantom{\eta}[\mu\nu}Q^{\pi}_{\phantom{\pi}\alpha]\eta}\!+\!
G^{\pi}_{\phantom{\pi}[\alpha\mu\nu]})D_{\pi}\phi
\end{eqnarray}
and because this has to be valid for any $D_{\pi}\phi$ we get
\begin{eqnarray}
\nonumber
D_{[\alpha}Q^{\pi}_{\phantom{\eta}\mu\nu]}\!+\!
Q^{\eta}_{\phantom{\eta}[\mu\nu}Q^{\pi}_{\phantom{\pi}\alpha]\eta}\!+\!
G^{\pi}_{\phantom{\pi}[\alpha\mu\nu]}\!=\!0\label{JBtorsionaux}
\end{eqnarray}
as an identity called Jacobi-Bianchi torsional identity.

By re-doing the same procedure for vectors, and employing the already obtained (\ref{JBtorsionaux}), we get the additional
\begin{eqnarray}
\nonumber
&D_{\mu}G^{\nu}_{\phantom{\nu}\iota \kappa \rho}
+D_{\kappa}G^{\nu}_{\phantom{\nu}\iota \rho \mu}
+D_{\rho}G^{\nu}_{\phantom{\nu}\iota \mu \kappa}+\\
\nonumber
&+G^{\nu}_{\phantom{\nu}\iota \beta \mu}Q^{\beta}_{\phantom{\beta}\rho \kappa}
+G^{\nu}_{\phantom{\nu}\iota \beta \kappa}Q^{\beta}_{\phantom{\beta}\mu \rho}
+G^{\nu}_{\phantom{\nu}\iota \beta \rho}Q^{\beta}_{\phantom{\beta}\kappa \mu}\equiv0
\end{eqnarray}
as an identity called Jacobi-Bianchi curvature identity.

Re-doing the same procedure for tensors with more indices would simply furnish the Jacobi-Bianchi curvature identity more times, so there is nothing more to be obtained other than what we have now.

In summary, given two systems of coordinates $x$ and $x'$ related by the coordinate transformation $x'\!=\!x'(x)$, a set of functions of these coordinates written with respect to the first system as $\Gamma(x)$ and with respect to the second system as $\Gamma'(x')$ and such that for a coordinate transformation $x'\!=\!x'(x)$ they transform according to
\begin{eqnarray}
\begin{tabular}{|c|}
\hline\\
\ \ $\Gamma'^{\rho}_{\sigma\tau}\!=\!\left(\Gamma^{\alpha}_{\mu\nu}
\!-\!\frac{\partial x^{\alpha}}{\partial x'^{\kappa}}
\frac{\partial^{2} x'^{\kappa}}{\partial x^{\nu}\partial x^{\mu}}\right)\!
\frac{\partial x'^{\rho}}{\partial x^{\alpha}}
\frac{\partial x^{\mu}}{\partial x'^{\sigma}}\frac{\partial x^{\nu}}{\partial x'^{\tau}}
\label{conn}$\ \ \ \ \\ \\
\hline
\end{tabular}
\end{eqnarray}
is called \emph{connection}\index{Connection}. From the connection alone we can define
\begin{eqnarray}
\begin{tabular}{|c|}
\hline\\
\ \ $Q^{\rho}_{\phantom{\rho}\alpha\beta}
=\Gamma^{\rho}_{\alpha\beta}\!-\!\Gamma^{\rho}_{\beta\alpha}\label{tor}$\ \ \ \ \\ \\
\hline
\end{tabular}
\end{eqnarray}
called \emph{torsion tensor} as well as
\begin{eqnarray}
\begin{tabular}{|c|}
\hline\\
\ \ $G^{\sigma}_{\phantom{\sigma}\kappa\alpha\beta}
=\partial_{\alpha}\Gamma^{\sigma}_{\kappa \beta}-\partial_{\beta}\Gamma^{\sigma}_{\kappa \alpha}
+\Gamma^{\sigma}_{\rho \alpha}\Gamma^{\rho}_{\kappa \beta}
- \Gamma^{\sigma}_{\rho \beta}\Gamma^{\rho}_{\kappa \alpha}$\ \ \ \ \\ \\
\hline
\end{tabular}
\end{eqnarray}
called \emph{curvature tensor} verifying
\begin{eqnarray}
\begin{tabular}{|c|}
\hline\\
\ \ $D_{\kappa}Q^{\rho}_{\phantom{\rho}\mu \nu}
\!+\!D_{\nu}Q^{\rho}_{\phantom{\rho} \kappa \mu}
\!+\!D_{\mu}Q^{\rho}_{\phantom{\rho} \nu \kappa}+$\\
$\ +Q^{\pi}_{\phantom{\pi} \nu \kappa}Q^{\rho}_{\phantom{\rho}\mu \pi}
+Q^{\pi}_{\phantom{\pi}\mu \nu}Q^{\rho}_{\phantom{\rho}\kappa \pi}
+Q^{\pi}_{\phantom{\pi}\kappa \mu}Q^{\rho}_{\phantom{\rho}\nu \pi}-$\\
$-\ G^{\rho}_{\phantom{\rho}\kappa \nu \mu}
-G^{\rho}_{\phantom{\rho}\mu \kappa \nu}
-G^{\rho}_{\phantom{\rho}\nu \mu \kappa}\equiv0
\label{JBtorsion}$\ \ \ \ \\ \\
\hline
\end{tabular}
\end{eqnarray}
called Jacobi-Bianchi torsional identity and
\begin{eqnarray}
\begin{tabular}{|c|}
\hline\\
\ \ $D_{\mu}G^{\nu}_{\phantom{\nu}\iota \kappa \rho}
+D_{\kappa}G^{\nu}_{\phantom{\nu}\iota \rho \mu}
+D_{\rho}G^{\nu}_{\phantom{\nu}\iota \mu \kappa}+$\\
$+\ G^{\nu}_{\phantom{\nu}\iota \pi \mu}Q^{\pi}_{\phantom{\pi}\rho \kappa}
+G^{\nu}_{\phantom{\nu}\iota \pi \kappa}Q^{\pi}_{\phantom{\pi}\mu \rho}
+G^{\nu}_{\phantom{\nu}\iota \pi \rho}Q^{\pi}_{\phantom{\pi}\kappa \mu}\equiv0
\label{JBcurvature}$\ \ \ \ \\ \\
\hline
\end{tabular}
\end{eqnarray}
called Jacobi-Bianchi curvature identity.

In terms of the connection, for any tensor we may write
\begin{eqnarray}
\begin{tabular}{|c|}
\hline\\
\ \ $D_{\mu}T^{\alpha_{1}...\alpha_{j}}_{\beta_{1}...\beta_{i}}
\!=\!\partial_{\mu}T^{\alpha_{1}...\alpha_{j}}_{\beta_{1}...\beta_{i}}
\!+\!\sum_{k=1}^{k=j}\Gamma^{\alpha_{k}}_{\sigma\mu}
T^{\alpha_{1}...\sigma...\alpha_{j}}_{\beta_{1}...\beta_{i}}-$\\
$-\sum_{k=1}^{k=i}\Gamma^{\sigma}_{\beta_{k}\mu}
T^{\alpha_{1}...\alpha_{j}}_{\beta_{1}...\sigma...\beta_{i}}
\label{der}$\ \ \ \ \\ \\
\hline
\end{tabular}
\end{eqnarray}
as the \emph{covariant derivative} of that tensor. And then
\begin{eqnarray}
\begin{tabular}{|c|}
\hline\\
\ \ $[D_{\mu},D_{\nu}]T^{\alpha_{1}...\alpha_{j}}_{\beta_{1}...\beta_{i}}
\!=\!Q^{\eta}_{\phantom{\eta}\mu\nu}D_{\eta}T^{\alpha_{1}...\alpha_{j}}_{\beta_{1}...\beta_{i}}+$\\
$+\sum_{k=1}^{k=j}G^{\alpha_{k}}_{\phantom{\alpha_{k}}\sigma\mu\nu}
T^{\alpha_{1}...\sigma...\alpha_{j}}_{\beta_{1}...\beta_{i}}-$\\
$-\sum_{k=1}^{k=i}G^{\sigma}_{\phantom{\sigma}\beta_{k}\mu\nu}
T^{\alpha_{1}...\alpha_{j}}_{\beta_{1}...\sigma...\beta_{i}}
\label{commutator}$\ \ \ \ \\ \\
\hline
\end{tabular}
\end{eqnarray}
is the \emph{commutator}\index{Commutator} of covariant derivatives of tensors.
\section{Metric connection}\label{metriccompat}
What we have obtained above is the differential geometry of spacetimes that have both curvature and torsion. Nevertheless, it is possible to achieve a decomposition of these two quantities, by employing the concept of metric-compatible connection.

In section (\ref{metric}) we introduced the tensor $g_{\alpha\beta}$ allowing us to define the procedure of vertical reconfiguration\index{Vertical Reconfiguration} of indices. Such procedure allowed us to define metric structure as well.

An important point is the fact that, if the vertical reconfiguration of indices cannot change the information content of a tensor, then this must be true for any tensor, and in particular also for tensors that are the covariant derivative of some other tensor. Much in the same way in which we would write $g^{\alpha\sigma} A_{\mu\sigma}\!=\!A_{\mu}^{\alpha}$ in general, it should also be possible to write $g^{\alpha\sigma} D_{\mu}V_{\sigma}\!=\!D_{\mu}V^{\alpha}$: a quick computation gives
\begin{eqnarray}
\nonumber
&D_{\mu}V^{\alpha}\!=\!D_{\mu}(g^{\alpha\beta}V_{\beta})
\!=\!D_{\mu}g^{\alpha\beta}V_{\beta}\!+\!g^{\alpha\beta}D_{\mu}V_{\beta}=\\
\nonumber
&=D_{\mu}g^{\alpha\beta}V_{\beta}\!+\!D_{\mu}V^{\alpha}
\end{eqnarray}
and thus
\begin{eqnarray}
\nonumber
D_{\mu}g^{\alpha\beta}V_{\beta}\!=\!0
\end{eqnarray}
which is to be valid for any vector. This implies that $D_{\mu}g^{\alpha\sigma}\!=\!0$ must be true in general circumstances. Similarly, we could have proven that $D_{\mu}g_{\alpha\sigma}\!=\!0$ also holds. And $D_{\mu}\delta^{\alpha}_{\sigma}\!=\!0$ is an identity. Therefore, this condition, which states that the procedure of differentiation and the vertical reconfiguration of indices in tensors do not interfere with one another, essentially states a sort of compatibility between the two operations, as we should have expected since they have been introduced as totally independent procedures. This means that the metric tensor is the constant of the covariant derivative. More specifically, this means that we cannot have situations where constant vectors have non-constant norms. As a consequence, the above compatibility condition can also be interpreted as the fact that the covariant derivation preserves the metric properties of a given geometry.

But there is more to say. It is known that any general connection, with torsion, can always be decomposed as
\begin{eqnarray}
\nonumber
\Gamma^{\alpha}_{\mu \nu}\!\equiv\!\Lambda^{\alpha}_{\mu\nu}\!+\!
\frac{1}{2}Q^{\alpha}_{\phantom{\alpha}\mu\nu}
\end{eqnarray}
where the symmetric part of the connection
\begin{eqnarray}
\nonumber
\Lambda^{\alpha}_{\mu\nu}\!=\!\frac{1}{2}(\Gamma^{\alpha}_{\mu\nu}\!+\!\Gamma^{\alpha}_{\nu\mu})
\end{eqnarray}
is just another connection itself.

Hence, it defines another covariant derivative on its own
\begin{eqnarray}
\nonumber
&\nabla_{\mu}T^{\alpha_{1}...\alpha_{j}}_{\beta_{1}...\beta_{i}}\!=\!
\partial_{\mu}T^{\alpha_{1}...\alpha_{j}}_{\beta_{1}...\beta_{i}}+\\
\nonumber
&+(\Lambda^{\alpha_{1}}_{\theta\mu}T^{\theta...\alpha_{j}}_{\beta_{1}...\beta_{i}}+...
+\Lambda^{\alpha_{j}}_{\theta\mu}T^{\alpha_{1}...\theta}_{\beta_{1}...\beta_{i}})-\\
\nonumber
&-(\Lambda^{\theta}_{\beta_{1}\mu}T^{\alpha_{1}...\alpha_{j}}_{\theta...\beta_{i}}+...
+\Lambda^{\theta}_{\beta_{i}\mu}T^{\alpha_{1}...\alpha_{j}}_{\beta_{1}...\theta}):
\end{eqnarray}
now, the procedure outlined above does not have anything that is specific to the covariant derivative we have used, and reasonably, metric compatibility should be a property of any covariant differentiation. In particular, also the condition $\nabla_{\mu}g_{\alpha\beta}\!=\!0$ should be valid in general.

Insisting on the validity of both $D_{\mu}g_{\alpha\beta}\!=\!0$ and $\nabla_{\mu}g_{\alpha\beta}\!=\!0$ gives
\begin{eqnarray}
\nonumber
&0\!=\!D_{\rho}g_{\alpha\beta}\!=\!\nabla_{\rho}g_{\alpha\beta}
-\frac{1}{2}g_{\alpha\mu}Q^{\mu}_{\beta\rho}-\frac{1}{2}g_{\mu\beta}Q^{\mu}_{\alpha\rho}=\\
\nonumber
&=-\frac{1}{2}(Q_{\alpha\beta\rho}+Q_{\beta\alpha\rho})
\end{eqnarray}
so that $Q_{\beta\alpha\rho}+Q_{\alpha\beta\rho}\!=\!0$ and so torsion acquires an additional antisymmetry with respect to the first pair of indices. But a tensor with three indices and antisymmetric in both first pair and the second pair of indices is necessarily antisymmetric in all three indices. As a consequence of this, torsion turns out to be completely antisymmetric.

Then, writing the compatibility condition explicitly as
\begin{eqnarray}
\nonumber
\partial_{\mu}g_{\alpha\beta}
-g_{\alpha\nu}\Gamma^{\nu}_{\beta\mu}-g_{\nu\beta}\Gamma^{\nu}_{\alpha\mu}=0,
\end{eqnarray}
we can repeat it three times, with different index re-naming, like
\begin{eqnarray}
\nonumber
&\partial_{\mu}g_{\alpha\beta}
-g_{\alpha\nu}\Gamma^{\nu}_{\beta\mu}-g_{\nu\beta}\Gamma^{\nu}_{\alpha\mu}=0\\
\nonumber
&\partial_{\beta}g_{\alpha\mu}
-g_{\alpha\nu}\Gamma^{\nu}_{\mu\beta}-g_{\nu\mu}\Gamma^{\nu}_{\alpha\beta}=0\\
\nonumber
&\partial_{\alpha}g_{\mu\beta}
-g_{\mu\nu}\Gamma^{\nu}_{\beta\alpha}-g_{\nu\beta}\Gamma^{\nu}_{\mu\alpha}=0,
\end{eqnarray}
and we can add the last two subtracting the first, to finally obtain
\begin{eqnarray}
\nonumber
&\Gamma^{\rho}_{\alpha\beta}
=\frac{1}{2}g^{\rho\mu}\left(\partial_{\beta}g_{\alpha\mu}\!+\!\partial_{\alpha}g_{\mu\beta}
\!-\!\partial_{\mu}g_{\alpha\beta}\right)\!+\!\frac{1}{2}Q^{\rho}_{\phantom{\rho}\alpha\beta}
\end{eqnarray}
having used the complete antisymmetry of torsion. So
\begin{eqnarray}
\nonumber
&\Lambda^{\rho}_{\alpha\beta}
=\frac{1}{2}g^{\rho\mu}\left(\partial_{\beta}g_{\alpha\mu}\!+\!\partial_{\alpha}g_{\mu\beta}
\!-\!\partial_{\mu}g_{\alpha\beta}\right)
\end{eqnarray}
as the explicit form of the symmetric connection written in terms of the partial derivatives of the metric tensor alone.

The universality proper of the metric is inherited by the symmetric connection, and so the symmetric connection is universal too.

With these elements, let us go back to the problem we raised at the beginning of the first section, about the possibility to write differential equations whose form is invariant for a general transformation between systems of coordinates. To see this, lets us consider for simplicity the torsionless covariant derivative of a vector
\begin{eqnarray}
\nonumber
&\nabla_{\rho}V^{\alpha}\!=\!\partial_{\rho}V^{\alpha}\!+\!V^{\sigma}\Lambda^{\alpha}_{\sigma\rho}
\end{eqnarray}
where
\begin{eqnarray}
\nonumber
&\Lambda^{\rho}_{\alpha\beta}
=\frac{1}{2}g^{\rho\mu}\left(\partial_{\beta}g_{\alpha\mu}\!+\!\partial_{\alpha}g_{\mu\beta}
\!-\!\partial_{\mu}g_{\alpha\beta}\right)
\end{eqnarray}
which is to be plugged in the equation above. Thus
\begin{eqnarray}
\nonumber
&\nabla_{\rho}V^{\alpha}\!=\!\partial_{\rho}V^{\alpha}\!+\!V^{\sigma}\frac{1}{2}g^{\alpha\mu}\left(\partial_{\rho}g_{\sigma\mu}\!+\!\partial_{\sigma}g_{\mu\rho}
\!-\!\partial_{\mu}g_{\sigma\rho}\right)
\end{eqnarray}
and now we take the contraction of the two indices. When this is done
\begin{eqnarray}
\nonumber
&\nabla_{\alpha}V^{\alpha}\!=\!\partial_{\alpha}V^{\alpha}
\!+\!V^{\sigma}\frac{1}{2}g^{\alpha\mu}\partial_{\sigma}g_{\mu\alpha}
\!\equiv\!\partial_{\alpha}V^{\alpha}
\!+\!V^{\sigma}\partial_{\sigma}\ln{\sqrt{|g|}}
\end{eqnarray}
where $|g|$ is the determinant of the metric tensor. Finally
\begin{eqnarray}
&\nabla_{\alpha}V^{\alpha}=\frac{1}{\sqrt{|g|}}\partial_{\alpha}\left(\sqrt{|g|}V^{\alpha}\right)
\label{auxdiv}
\end{eqnarray}
as the expression for the divergence. If the vector were the derivative of a scalar then
\begin{eqnarray}
&\nabla^{2}\phi\!=\!\frac{1}{\sqrt{|g|}}
\partial_{\alpha}\left(\sqrt{|g|}g^{\alpha\nu}\partial_{\nu}\phi\right)
\label{auxdA}
\end{eqnarray}
as the expression for the d'Alembertian.

Let us see what it gives in different coordinates. In rectilinear coordinates we have that the metric is Minkowskian, so that
\begin{eqnarray}
\nonumber
&\nabla^{2}\phi\!=\!\partial_{t}\partial_{t}\phi\!-\!\partial_{x}\partial_{x}\phi
\!-\!\partial_{y}\partial_{y}\phi\!-\!\partial_{z}\partial_{z}\phi
\end{eqnarray}
with no singular points. In cylindrical coordinates
\begin{eqnarray}
\nonumber
&\nabla^{2}\phi\!=\!\partial_{t}\partial_{t}\phi
\!-\!\frac{1}{r}\partial_{r}\left(r\partial_{r}\phi\right)
\!-\!\frac{1}{r^{2}}\partial_{\theta}\partial_{\theta}\phi
\!-\!\partial_{z}\partial_{z}\phi
\end{eqnarray}
with a singular point in the origin. In spherical coordinates
\begin{eqnarray}
\nonumber
&\nabla^{2}\phi\!=\!\partial_{t}\partial_{t}\phi
\!-\!\frac{1}{r^{2}}\partial_{r}\left(r^{2}\partial_{r}\phi\right)-\\
\nonumber
&-\frac{1}{r^{2}\sin{\theta}}
\partial_{\theta}\left(\sin{\theta}\partial_{\theta}\phi\right)
\!-\!\frac{1}{|r\sin{\theta}|^{2}}\partial_{\varphi}\partial_{\varphi}\phi
\end{eqnarray}
with a singular line all along the polar axis. All these forms are those we know from vector calculus. And as it is clear, they are only different versions of the same equation (\ref{auxdA}) given above.

Therefore, all systems of coordinates generate their own specific expressions, but their form is the same, exactly as we wanted.

Even if the symmetric connection does not have torsion by construction, it can still have a curvature in general. Let us denote it as
\begin{eqnarray}
\nonumber
R^{\sigma}_{\phantom{\sigma}\kappa\alpha\beta}
\!=\!\partial_{\alpha}\Lambda^{\sigma}_{\kappa\beta}
\!-\!\partial_{\beta}\Lambda^{\sigma}_{\kappa\alpha}
\!+\Lambda^{\sigma}_{\rho\alpha}\Lambda^{\rho}_{\kappa\beta}
\!-\!\Lambda^{\sigma}_{\rho\beta}\Lambda^{\rho}_{\kappa\alpha}
\end{eqnarray}
in general.

Then, the commutator of covariant derivatives applied to the special case of a tensor with two indices is
\begin{eqnarray}
\nonumber
[\nabla_{\mu},\nabla_{\nu}]T_{\alpha\beta}\!=\!
-R^{\sigma}_{\phantom{\sigma}\alpha\mu\nu}T_{\sigma\beta}
\!-\!R^{\sigma}_{\phantom{\sigma}\beta\mu\nu}T_{\alpha\sigma}
\end{eqnarray}
which, for the metric tensor, is just
\begin{eqnarray}
\nonumber
-R^{\sigma}_{\phantom{\sigma}\alpha\mu\nu}g_{\sigma\beta}
\!-\!R^{\sigma}_{\phantom{\sigma}\beta\mu\nu}g_{\alpha\sigma}\!=\!0
\end{eqnarray}
because of the metric compatibility. Then
\begin{eqnarray}
\nonumber
R_{\beta\alpha\mu\nu}\!+\!R_{\alpha\beta\mu\nu}\!=\!0
\end{eqnarray}
spelling the antisymmetry in the first two indices of the curvature.

By writing instead the curvature tensor in terms of the symmetric connection and the symmetric connection in terms of the metric, one would obtain
\begin{eqnarray}
\nonumber
&R_{\kappa\rho\alpha\mu}\!=\!\frac{1}{2}(\partial_{\alpha}\partial_{\rho}g_{\mu\kappa}
\!-\!\partial_{\mu}\partial_{\rho}g_{\kappa\alpha}
\!+\!\partial_{\mu}\partial_{\kappa}g_{\alpha\rho}
\!-\!\partial_{\kappa}\partial_{\alpha}g_{\mu\rho})+\\
\nonumber
&+\frac{1}{4}g^{\sigma\nu}[(\partial_{\rho}g_{\alpha\nu}\!+\!\partial_{\alpha}g_{\rho\nu}
\!-\!\partial_{\nu}g_{\rho\alpha})
\!\cdot\!(\partial_{\kappa}g_{\mu\sigma}\!+\!\partial_{\mu}g_{\kappa\sigma}
\!-\!\partial_{\sigma}g_{\kappa\mu})-\\
\nonumber
&-(\partial_{\rho}g_{\mu\nu}\!+\!\partial_{\mu}g_{\rho\nu}
\!-\!\partial_{\nu}g_{\rho\mu})
\!\cdot\!(\partial_{\kappa}g_{\alpha\sigma}\!+\!\partial_{\alpha}g_{\kappa\sigma}
\!-\!\partial_{\sigma}g_{\kappa\alpha})]
\end{eqnarray}
after straightforward manipulations. In this form it is easy to see that
\begin{eqnarray}
\nonumber
R_{\alpha\beta\mu\nu}\!=\!R_{\mu\nu\alpha\beta}
\end{eqnarray}
as a final symmetry property for indices transposition.

We have gathered some material, so it is best, as usual, to summarize. The most general connection can be decomposed as
\begin{eqnarray}
\begin{tabular}{|c|}
\hline\\
\ \ $\Gamma^{\rho}_{\alpha\beta}\!=\!\Lambda^{\rho}_{\alpha\beta}
\!+\!\frac{1}{2}Q^{\rho}_{\phantom{\rho}\alpha\beta}
\label{conn-decomp}$\ \ \ \ \\ \\
\hline
\end{tabular}:
\end{eqnarray}
in it we have that
\begin{eqnarray}
\begin{tabular}{|c|}
\hline\\
\ \ $\Lambda^{\rho}_{\alpha\beta}
\!=\!\frac{1}{2}g^{\rho\mu}\left(\partial_{\beta}g_{\alpha\mu}+\partial_{\alpha}g_{\mu\beta}
-\partial_{\mu}g_{\alpha\beta}\right)\label{metr-conn}$\ \ \ \ \\ \\
\hline
\end{tabular}
\end{eqnarray}
is a connection symmetric in the two lower indices and entirely written in terms of the metric called \emph{metric connection}\index{Metric Connection} and where torsion is restricted to be completely antisymmetric\index{Complete Antisymmetry of Torsion} so that
\begin{eqnarray}
\begin{tabular}{|c|}
\hline\\
\ \ $Q_{\alpha\sigma\nu}\!=\!\frac{1}{6}W^{\mu}\varepsilon_{\mu\alpha\sigma\nu}$\ \ \ \ \\ \\
\hline
\end{tabular}\ \ \ \ 
\begin{tabular}{|c|}
\hline\\
\ \ $W^{\mu}\!=\!Q_{\alpha\sigma\nu}\varepsilon^{\alpha\sigma\nu\mu}$\ \ \ \ \\ \\
\hline
\end{tabular}
\end{eqnarray}
as the dual of an axial-vector\index{Dual Torsion Axial-Vector} called \emph{torsion axial-vector}\index{Torsion Tensor}. The curvature tensor can be decomposed as
\begin{eqnarray}
\begin{tabular}{|c|}
\hline\\
\ \ $G^{\sigma}_{\phantom{\sigma}\kappa\alpha\beta}
\!=\!R^{\sigma}_{\phantom{\sigma}\kappa\alpha\beta}
\!+\!\frac{1}{2}(\nabla_{\alpha}Q^{\sigma}_{\phantom{\sigma}\kappa \beta}
\!-\!\nabla_{\beta}Q^{\sigma}_{\phantom{\sigma}\kappa \alpha})+$\\
$+\frac{1}{4}(Q^{\sigma}_{\phantom{\sigma}\rho \alpha}Q^{\rho}_{\phantom{\rho}\kappa \beta}
\!-\!Q^{\sigma}_{\phantom{\sigma}\rho \beta}Q^{\rho}_{\phantom{\rho}\kappa \alpha})
\label{curv-decomp}$\ \ \ \ \\ \\
\hline
\end{tabular}
\end{eqnarray}
where the tensor
\begin{eqnarray}
\begin{tabular}{|c|}
\hline\\
\ \ $R^{\sigma}_{\phantom{\sigma}\kappa\alpha\beta}
=\partial_{\alpha}\Lambda^{\sigma}_{\kappa \beta}-\partial_{\beta}\Lambda^{\sigma}_{\kappa \alpha}
+\Lambda^{\sigma}_{\rho \alpha}\Lambda^{\rho}_{\kappa \beta}
- \Lambda^{\sigma}_{\rho \beta}\Lambda^{\rho}_{\kappa \alpha}$\ \ \ \ \\ \\
\hline
\end{tabular}
\end{eqnarray}
equivalently written as
\begin{eqnarray}
\begin{tabular}{|c|}
\hline\\
\ \ $R_{\kappa\rho\alpha\mu}\!=\!\frac{1}{2}(\partial_{\alpha}\partial_{\rho}g_{\mu\kappa}
\!-\!\partial_{\mu}\partial_{\rho}g_{\kappa\alpha}+$\\
$+\partial_{\mu}\partial_{\kappa}g_{\alpha\rho}
\!-\!\partial_{\kappa}\partial_{\alpha}g_{\mu\rho})+$\\
$+\frac{1}{4}g^{\sigma\nu}[(\partial_{\rho}g_{\alpha\nu}\!+\!\partial_{\alpha}g_{\rho\nu}
\!-\!\partial_{\nu}g_{\rho\alpha})\cdot$\\
$\cdot(\partial_{\kappa}g_{\mu\sigma}\!+\!\partial_{\mu}g_{\kappa\sigma}
\!-\!\partial_{\sigma}g_{\kappa\mu})-$\\
$-(\partial_{\rho}g_{\mu\nu}\!+\!\partial_{\mu}g_{\rho\nu}
\!-\!\partial_{\nu}g_{\rho\mu})\cdot$\\
$\cdot(\partial_{\kappa}g_{\alpha\sigma}\!+\!\partial_{\alpha}g_{\kappa\sigma}
\!-\!\partial_{\sigma}g_{\kappa\alpha})]
\label{metr-curv}$\ \ \ \ \\ \\
\hline
\end{tabular}
\end{eqnarray}
is such that
\begin{eqnarray}
&\begin{tabular}{|c|}
\hline\\
\ $R_{\sigma\kappa\alpha\nu}\!=\!-R_{\kappa\sigma\alpha\nu}\!=\!R_{\kappa\sigma\nu\alpha}$\ \ \\ \\
\hline
\end{tabular}\ \
\begin{tabular}{|c|}
\hline\\
\ $R_{\pi\kappa\sigma\nu}\!=\!R_{\sigma\nu\pi\kappa}$\ \ \\ \\
\hline
\end{tabular}\\
&\begin{tabular}{|c|}
\hline\\
\ \ $R_{\rho\kappa\nu\mu}\!+\!R_{\rho\mu\kappa\nu}\!+\!R_{\rho\nu\mu\kappa}\!=\!0$\ \ \ \ \\ \\
\hline
\end{tabular}
\end{eqnarray}
and
\begin{eqnarray}
\begin{tabular}{|c|}
\hline\\
\ \ $\nabla_{\mu}R^{\nu}_{\phantom{\nu}\iota \kappa \rho}
\!+\!\nabla_{\kappa}R^{\nu}_{\phantom{\nu}\iota \rho \mu}
\!+\!\nabla_{\rho}R^{\nu}_{\phantom{\nu}\iota \mu \kappa}\!=\!0\label{JB}$\ \ \ \ \\ \\
\hline
\end{tabular}
\end{eqnarray}
and it is called \emph{metric curvature tensor}\index{Metric Curvature Tensor}.

Following the decomposition of the connection we can also split
\begin{eqnarray}
\begin{tabular}{|c|}
\hline\\
\ \ $D_{\mu}T^{\alpha_{1}...\alpha_{j}}_{\beta_{1}...\beta_{i}}
\!=\!\nabla_{\mu}T^{\alpha_{1}...\alpha_{j}}_{\beta_{1}...\beta_{i}}
\!+\!\frac{1}{2}\!\sum_{k=1}^{k=j}Q^{\alpha_{k}}_{\phantom{\alpha_{k}}\sigma\mu}
T^{\alpha_{1}...\sigma...\alpha_{j}}_{\beta_{1}...\beta_{i}}-$\\
$-\frac{1}{2}\!\sum_{k=1}^{k=i}Q^{\sigma}_{\phantom{\sigma}\beta_{k}\mu}
T^{\alpha_{1}...\alpha_{j}}_{\beta_{1}...\sigma...\beta_{i}}
\label{der-decomp}$\ \ \ \ \\ \\
\hline
\end{tabular}
\end{eqnarray}
in terms of
\begin{eqnarray}
\begin{tabular}{|c|}
\hline\\
\ \ $\nabla_{\mu}T^{\alpha_{1}...\alpha_{j}}_{\beta_{1}...\beta_{i}}
\!=\!\partial_{\mu}T^{\alpha_{1}...\alpha_{j}}_{\beta_{1}...\beta_{i}}
\!+\!\sum_{k=1}^{k=j}\Lambda^{\alpha_{k}}_{\sigma\mu}
T^{\alpha_{1}...\sigma...\alpha_{j}}_{\beta_{1}...\beta_{i}}-$\\
$-\sum_{k=1}^{k=i}\Lambda^{\sigma}_{\beta_{k}\mu}
T^{\alpha_{1}...\alpha_{j}}_{\beta_{1}...\sigma...\beta_{i}}
\label{metr-der}$\ \ \ \ \\ \\
\hline
\end{tabular}
\end{eqnarray}
called \emph{metric covariant derivative}\index{Metric Covariant Derivative} of the tensor: it is such that
\begin{eqnarray}
&\begin{tabular}{|c|}
\hline\\
\ \ $D_{\mu}g_{\alpha\beta}\!=\!\nabla_{\mu}g_{\alpha\beta}\!=\!0$\ \ \ \ \\ \\
\hline
\end{tabular}\\
&\begin{tabular}{|c|}
\hline\\
\ \ $D_{\theta}\varepsilon_{\alpha\beta\mu\nu}
\!=\!\nabla_{\theta}\varepsilon_{\alpha\beta\mu\nu}\!=\!0$\ \ \ \ \\ \\
\hline
\end{tabular}
\end{eqnarray}
known as \emph{metric compatibility}\index{Metric Compatibility} conditions. Then
\begin{eqnarray}
\begin{tabular}{|c|}
\hline\\
\ \ $[\nabla_{\mu},\nabla_{\nu}]T^{\alpha_{1}...\alpha_{j}}_{\beta_{1}...\beta_{i}}
\!=\!\sum_{k=1}^{k=j}R^{\alpha_{k}}_{\phantom{\alpha_{k}}\sigma\mu\nu}
T^{\alpha_{1}...\sigma...\alpha_{j}}_{\beta_{1}...\beta_{i}}-$\\
$-\sum_{k=1}^{k=i}R^{\sigma}_{\phantom{\sigma}\beta_{k}\mu\nu}
T^{\alpha_{1}...\alpha_{j}}_{\beta_{1}...\sigma...\beta_{i}}\label{metriccommutator}$\ \ \ \ \\ \\
\hline
\end{tabular}
\end{eqnarray}
is the \emph{commutator}\index{Commutator} of covariant derivatives of tensors from which the symmetries in the indices of the metric curvature tensor are deduced.

Therefore, from the connection to the curvature tensor and covariant derivative, all torsionfull quantities can always be split apart into the corresponding torsionless quantities plus torsional contributions, and because torsion has been restricted to be completely antisymmetric, it can always be written as the dual of an axial-vector. In fact, it is also possible to prove that any theory build in general with torsion can always be written as the corresponding theory without torsion but supplemented with an axial-vector field.\footnote{Luca Fabbri, \textit{Universe} \textbf{7}, 305 (2021).} There is thus no loss of generality in developing the geometry in a spacetime that is torsionless so long as an axial-vector field will be later added to recover generality.

We conclude with a comment about identity (\ref{aae}). The validity of this identity has been proven on the basis of the fact that $A_{\pi\eta}$ is antisymmetric and of course that the product $A_{\pi\eta}A_{\mu\nu}$ admits a switch of the two factors. But there is nothing intrinsic to this factorization: in fact, more generally, any non-factorizable tensor $B_{\pi\eta\mu\nu}$ that is antisymmetric in the first and second pair of indices and symmetric for a switch of the two pairs would have the same symmetry properties and as such it would verify all symmetries needed to prove that also $-4B_{\pi\eta\mu\nu}\varepsilon^{\mu\nu\eta\sigma}\!=\!\delta_{\pi}^{\sigma} B_{\mu\nu\alpha\beta}\varepsilon^{\mu\nu\alpha\beta}$ is an identity. As these are exactly the symmetries of $R_{\pi\eta\mu\nu}$ and since the metric curvature tensor has in addition the cyclic permutation $R_{\pi\eta\mu\nu}\varepsilon^{\mu\nu\eta\xi}\!=\!0$ then
\begin{eqnarray}
&R_{\mu\nu\alpha\beta}\varepsilon^{\mu\nu\alpha\beta}\!=\!0:
\end{eqnarray}
this condition however is simpler since it is a unique scalar condition.
\section{Spin connection}\label{spinconn}
In section (\ref{tetrads}) we have introduced the concept of physical tensor and its transformation law. This was given by the real representation of the active transformation and because the parameters can in general be point-dependent then this Lorentz transformation will in general give rise to a connection. We are not going to repeat here the passages that justify their definitions, which are essentially the same we have seen above. We will merely state the final result.

So if we write the covariant derivative of a physical tensor as
\begin{eqnarray}
\nonumber
&\nabla_{\mu}T^{a_{1}...a_{i}}_{r_{1}...r_{j}}=
\partial_{\mu}T^{a_{1}...a_{i}}_{r_{1}...r_{j}}
\!+\!\sum_{k=1}^{k=i}C^{a_{k}}_{\phantom{a_{k}}p\mu}T^{a_{1}...p...a_{i}}_{r_{1}...r_{j}}-\\
\nonumber
&-\sum_{k=1}^{k=j}C^{p}_{\phantom{p}r_{k}\mu}T^{a_{1}...a_{i}}_{r_{1}...p...r_{j}}
\end{eqnarray}
we have that it is in fact covariant when
\begin{eqnarray}
\nonumber
C'^{a'}_{\phantom{a'}b'\mu}\!=\!(\Lambda)^{a'}_{\phantom{a'}a}
\left[\ C^{a}_{\phantom{a}b\mu}
-(\Lambda^{-1})^{a}_{\phantom{a}k}(\partial_{\mu}\Lambda)^{k}_{\phantom{k}b}\right]
(\Lambda^{-1})^{b}_{\phantom{b}b'}
\end{eqnarray}
where $C^{a}_{\phantom{a}b\mu}$ is called spin connection.

The definition given above of covariant derivative of physical tensors seems to introduce a new form of derivation completely unrelated from the previous one. We will make sure that this does not happen.

By following an argument similar to the one followed for the vertical reconfiguration of indices, we may now demand that the passage from coordinate tensors to physical tensors preserve the information content, even if these tensors are covariant derivatives of other tensors. As for coordinate tensors this requirement gave us metric compatibility\index{Metric Compatibility}, now it gives us the $\nabla_{\mu}\xi^{\alpha}_{a}\!=\!0$ condition. As readers might guess, we also have the $\nabla_{\mu}\eta_{ab}\!=\!0$ condition. These two conditions together ensure that the two covariant derivations, the one for coordinate tensors and the one for physical tensors, are equivalent.

To see that explicitly, we expand $\nabla_{\mu}\xi^{\alpha}_{a}\!=\!0$ as
\begin{eqnarray}
\nonumber
\partial_{\mu}\xi^{\alpha}_{a}\!+\!\xi^{\rho}_{a}\Lambda^{\alpha}_{\rho\mu}
\!-\!\xi^{\alpha}_{k}C^{k}_{\phantom{k}a\mu}\!=\!0
\end{eqnarray}
which can be inverted according to
\begin{eqnarray}
\nonumber
\xi_{\alpha}^{i}\partial_{\mu}\xi^{\alpha}_{a}
\!+\!\xi_{\alpha}^{i}\xi^{\rho}_{a}\Lambda^{\alpha}_{\rho\mu}
\!=\!\xi^{\alpha}_{k}C^{k}_{\phantom{k}a\mu}\xi_{\alpha}^{i}
\!=\!C^{k}_{\phantom{k}a\mu}\delta_{k}^{i}\!=\!C^{i}_{\phantom{i}a\mu}
\end{eqnarray}
and therefore
\begin{eqnarray}
\nonumber
C^{a}_{\phantom{a}b\mu}\!=\!\xi^{\nu}_{b}\xi^{a}_{\rho}
\left(\Lambda^{\rho}_{\nu\mu}\!-\!\xi^{\rho}_{k}\partial_{\mu}\xi_{\nu}^{k}\right)
\end{eqnarray}
thus showing that, given the connection, it is possible to compute the spin connection, and viceversa. Thus, they are equivalent. Instead, by expanding $\nabla_{\mu}\eta_{ab}\!=\!0$ we see that
\begin{eqnarray}
\nonumber
0\!=\!\partial_{\mu}\eta_{ab}\!-\!\eta_{kb}C^{k}_{\phantom{k}a\mu}
\!-\!\eta_{ak}C^{k}_{\phantom{k}b\mu}
\!=\!-(C_{ba\mu}\!+\!C_{ab\mu})
\end{eqnarray}
showing that $C_{ba\mu}\!+\!C_{ab\mu}\!=\!0$ so that the spin connection is antisymmetric in the pair of Latin indices. This will be important next, when we will talk about complex representations and spinor connection.

Notice that the spin connection allows no transposition of indices, and therefore the spin connection does not generate any torsion.

As a last comment, let us re-consider again the problem of defining the physical components of tensors, but now in the perspective of differential equations. We focus on the divergence of a vector as given in (\ref{auxdiv}). If we want to express it in terms of the physical components, we must write it according to
\begin{eqnarray}
&\nabla_{i}V^{i}\!=\!\frac{1}{\sqrt{|g|}}
\partial_{\alpha}\left(\sqrt{|g|}V^{i}\xi^{\alpha}_{i}\right)
\end{eqnarray}
as clear. For static vectors, in spherical coordinates, we get
\begin{eqnarray}
\nonumber
&\nabla_{\alpha}V^{\alpha}\!=\!-\frac{1}{r^{2}}\partial_{r}\left(r^{2}V^{r}\right)
\!-\!\frac{1}{\sin{\theta}}\partial_{\theta}\left(\sin{\theta}V^{\theta}\right)
\!-\!\partial_{\varphi}V^{\varphi}
\end{eqnarray}
for coordinate components while
\begin{eqnarray}
\nonumber
&\nabla_{\alpha}V^{\alpha}\!=\!-\frac{1}{r^{2}}
\partial_{r}\left(r^{2}V^{1}\right)
\!-\!\frac{1}{r\sin{\theta}}
\partial_{\theta}\left(\sin{\theta}V^{2}\right)
-\frac{1}{r\sin{\theta}}\partial_{\varphi}V^{3}
\end{eqnarray}
for physical components. While both expressions are mathematically correct, only the second is the expression of the physical divergence.

So once again, the use of tetrads, as well as their spin connections, is necessary to ensure that to preserve the physical meaning.

In summary, under the real Lorentz transformation $(\Lambda)^{a}_{\phantom{a}b}$ the object $C^{a}_{\phantom{a}b\mu}$ that transforms according to
\begin{eqnarray}
\begin{tabular}{|c|}
\hline\\
\ $C'^{a'}_{\phantom{a'}b'\mu}\!=\!(\Lambda)^{a'}_{\phantom{a'}a}
\left[\ C^{a}_{\phantom{a}b\mu}
-(\Lambda^{-1})^{a}_{\phantom{a}k}(\partial_{\mu}\Lambda)^{k}_{\phantom{k}b}\right]
(\Lambda^{-1})^{b}_{\phantom{b}b'}$\ \ \\ \\
\hline
\end{tabular}
\end{eqnarray}
is the \emph{spin connection}\index{Spin Connection}. The spin connection is given by
\begin{eqnarray}
\begin{tabular}{|c|}
\hline\\
\ \ $C_{ab\mu}\!=\!\eta_{ai}\xi^{\nu}_{b}\xi^{i}_{\rho}\left(\Lambda^{\rho}_{\nu\mu}
\!-\!\xi^{\rho}_{k}\partial_{\mu}\xi_{\nu}^{k}\right)
\label{spin-conn}$\ \ \ \ \\ \\
\hline
\end{tabular}
\end{eqnarray}
with $C_{ab\mu}\!=\!-C_{ba\mu}$ and it equivalently transforms as
\begin{eqnarray}
\begin{tabular}{|c|}
\hline\\
\ $C'^{a'}_{\phantom{a'}b'\mu}\!=\!(\Lambda)^{a'}_{\phantom{a'}a}(C^{a}_{\phantom{a}b\mu}
\!-\!\partial_{\mu}\zeta^{a}_{\phantom{a}b})(\Lambda^{-1})^{b}_{\phantom{b}b'}$\ \ \\ \\
\hline
\end{tabular}
\end{eqnarray}
in terms of
\begin{eqnarray}
\begin{tabular}{|c|}
\hline\\
\ \ $(\partial_{\mu}XZ^{ab}-X\partial_{\mu}Z^{ab})
+\frac{1}{2}(\partial_{\mu}YZ_{ij}-Y\partial_{\mu}Z_{ij})\varepsilon^{ijab}+$\\
$+\partial_{\mu}Z^{ak}Z^{b}_{\phantom{b}k}\!=\!-\partial_{\mu}\zeta^{ab}$\ \ \ \ \\ \\
\hline
\end{tabular}
\end{eqnarray}
where $X$, $Y$, $Z_{ab}$ are the parameters of the explicit real Lorentz transformation. By means of the spin connection alone we can write
\begin{eqnarray}
\begin{tabular}{|c|}
\hline\\
\ $R^{a}_{\phantom{a}b\mu\nu}
\!=\!\partial_{\mu}C^{a}_{\phantom{a}b\nu}\!-\!\partial_{\nu}C^{a}_{\phantom{a}b\mu}
\!+\!C^{a}_{\phantom{a}k\mu}C^{k}_{\phantom{k}b\nu}
\!-\!C^{a}_{\phantom{a}k\nu}C^{k}_{\phantom{k}b\mu}$\ \ \ \\ \\
\hline
\end{tabular}
\end{eqnarray}
although this is obviously
\begin{eqnarray}
\begin{tabular}{|c|}
\hline\\
\ $R^{a}_{\phantom{a}b\mu\nu}\!=\!\xi^{a}_{\rho}\xi_{b}^{\sigma}
R^{\rho}_{\phantom{\rho}\sigma\mu\nu}$\ \ \ \\ \\
\hline
\end{tabular}
\end{eqnarray}
verifying
\begin{eqnarray}
\begin{tabular}{|c|}
\hline\\
\ \ $\nabla_{\mu}R^{a}_{\phantom{a}j\kappa\rho}
\!+\!\nabla_{\kappa}R^{a}_{\phantom{a}j\rho\mu}
\!+\!\nabla_{\rho}R^{a}_{\phantom{a}j\mu\kappa}\!=\!0$\ \ \ \ \\ \\
\hline
\end{tabular}
\end{eqnarray}
as the \emph{Jacobi-Bianchi identity}\index{Jacobi-Bianchi Identities} converted to physical components.

With the spin connection we can write
\begin{eqnarray}
\begin{tabular}{|c|}
\hline\\
\ \ $\nabla_{\mu}T^{a_{1}...a_{i}}_{r_{1}...r_{j}}=
\partial_{\mu}T^{a_{1}...a_{i}}_{r_{1}...r_{j}}
\!+\!\sum_{k=1}^{k=i}C^{a_{k}}_{\phantom{a_{k}}p\mu}T^{a_{1}...p...a_{i}}_{r_{1}...r_{j}}-$\\
$-\sum_{k=1}^{k=j}C^{p}_{\phantom{p}r_{k}\mu}T^{a_{1}...a_{i}}_{r_{1}...p...r_{j}}
\label{spin-der}$\ \ \ \ \\ \\
\hline
\end{tabular}
\end{eqnarray}
as the \emph{covariant derivative}. They are such that
\begin{eqnarray}
&\begin{tabular}{|c|}
\hline\\
\ \ $\nabla_{\mu}\xi^{r}_{\alpha}\!=\!0$\ \ \ \ \\ \\
\hline
\end{tabular}\\
&\begin{tabular}{|c|}
\hline\\
\ \ $\nabla_{\mu}\eta_{ab}\!=\!0$\ \ \ \ \\ \\
\hline
\end{tabular}
\end{eqnarray}
called \emph{soldering}\index{Soldering}. Then it is possible to write
\begin{eqnarray}
\begin{tabular}{|c|}
\hline\\
\ \ $[\nabla_{\mu},\nabla_{\nu}]T^{a_{1}...a_{j}}
\!=\!\sum_{k=1}^{k=j}R^{a_{k}}_{\phantom{a_{k}}\sigma\mu\nu}
T^{a_{1}...\sigma...a_{j}}$\ \ \ \ \\ \\
\hline
\end{tabular}
\end{eqnarray}
as the \emph{commutator}\index{Commutator} of covariant derivatives of physical tensors.
\section{Gauge potential}\label{gaugepot}
In the last sections, we have given the definition of covariant derivative for physical tensors, that is objects transforming according to the real representation of the Lorentz group. To finish the work we have to give the definition of covariant derivative for objects that transform according to the complex representation of the Lorentz group.

Because this type of fields will be naturally complex, thus subject to phase transformations, it is necessary to anticipate some generalities about gauge fields. To make things simpler we will do everything for a complex scalar, knowing that generalizations will be obvious.

Therefore under the complex unitary phase $e^{-iq\alpha}$ (in which $q$ is a label known as charge) the vector $A_{\mu}$ that transforms as
\begin{eqnarray}
\begin{tabular}{|c|}
\hline\\
\ \ $A'_{\mu}\!=\!A_{\mu}\!-\!\partial_{\mu}\alpha\label{Alpha}$\ \ \ \ \\ \\
\hline
\end{tabular}
\end{eqnarray}
is called \emph{gauge potential}\index{Gauge Potential}. With it alone we can define
\begin{eqnarray}
\begin{tabular}{|c|}
\hline\\
\ $F_{\alpha\beta}\!=\!\partial_{\alpha}A_{\beta}\!-\!\partial_{\beta}A_{\alpha}\label{strength}$\ \ \ \ \\ \\
\hline
\end{tabular}
\end{eqnarray}
as the \emph{gauge strength}\index{Gauge Strength} such that
\begin{eqnarray}
\begin{tabular}{|c|}
\hline\\
\ \ $\partial_{\nu}F_{\alpha\sigma}\!+\!\partial_{\sigma}F_{\nu\alpha}
\!+\!\partial_{\alpha}F_{\sigma\nu}\!=\!0\label{cauchy}$\ \ \ \ \\ \\
\hline
\end{tabular}
\end{eqnarray}
known as \emph{Cauchy identities}\index{Cauchy Identities}.

With the gauge potential we can define
\begin{eqnarray}
\begin{tabular}{|c|}
\hline\\
\ \ $\nabla_{\mu}\phi\!=\partial_{\mu}\phi\!+\!iqA_{\mu}\phi$\ \ \ \ \\ \\
\hline
\end{tabular}
\end{eqnarray}
as the \emph{gauge covariant derivative}\index{Gauge Covariant Derivative}. Then
\begin{eqnarray}
\begin{tabular}{|c|}
\hline\\
\ $[\nabla_{\mu},\nabla_{\nu}]\phi\!=\!iqF_{\mu\nu}\phi
\label{gaugecommutator}$\ \ \ \ \\ \\
\hline
\end{tabular}
\end{eqnarray}
is the \emph{commutator}\index{Commutator} of gauge covariant derivatives.
\section{Spinor connection}\label{spinorconn}
We have everything we need to define a derivative that is covariant under complex Lorentz transformations, and merge it with the gauge covariant derivative, into the so-called spinorial covariant derivative.

Readers should already guess where we are heading, so again we do not repeat the justification, stating only the final result.

We can define the covariant derivative of spinor fields as
\begin{eqnarray}
\nonumber
\boldsymbol{\nabla}_{\mu}\psi\!=\partial_{\mu}\psi
\!+\!\boldsymbol{C}_{\mu}\psi
\end{eqnarray}
in terms of a spinor connection transforming as
\begin{eqnarray}
\nonumber
\boldsymbol{C}'_{\mu}=\boldsymbol{S}\left(\boldsymbol{C}_{\mu}
-\boldsymbol{S}^{-1}\partial_{\mu}\boldsymbol{S}\right)\boldsymbol{S}^{-1}
\end{eqnarray}
so to ensure the covariance of the derivative itself. Similarly, the covariant derivative of a spinor matrix is
\begin{eqnarray}
\nonumber
&\boldsymbol{\nabla}_{\mu}\boldsymbol{M}\!=\partial_{\mu}\boldsymbol{M}
\!+\![\boldsymbol{C}_{\mu},\boldsymbol{M}]
\end{eqnarray}
while the covariant derivative of a vector-valued matrix spinor is
\begin{eqnarray}
\nonumber
&\boldsymbol{\nabla}_{\mu}\boldsymbol{M}_{i}\!=\partial_{\mu}\boldsymbol{M}_{i}
\!+\![\boldsymbol{C}_{\mu},\boldsymbol{M}_{i}]\!-\!C^{j}_{i\mu}\boldsymbol{M}_{j}:
\end{eqnarray}
in all these cases, the covariance is ensure by the transformation laws of the connection, spin connection and spinor connection, altogether.

Again, this seems to introduce another covariant derivative, unrelated from those already defined on the manifold. The fact that from spinors it is possible to form tensors suggests that their respective covariant derivatives must somehow be just a single one, simply applied on different cases. This is even more obvious from the fact that real and complex representations may be different but they are defined in terms of the very same parameters. Therefore, if one of these transformation is able to generate an affine connection, so must the other.

In the previous sections we have seen how the assignment of metric compatibility\index{Metric Compatibility} leads to the decomposition of the connection, while the requirement of soldering\index{Soldering} allowed us to have the connection equivalently written in terms of the spin connection. Now, we might take advantage of the analogous assumption $\boldsymbol{\nabla}_{\mu}\boldsymbol{\gamma}_{a}\!=\!0$ hoping that this would provide a link between spin connection and spinor connection.

And it will. Insisting in fact that $\boldsymbol{\nabla}_{\mu}\boldsymbol{\gamma}_{a}\!=\!0$ and expanding it gives
\begin{eqnarray}
\nonumber
-\boldsymbol{\gamma}_{b}C^{b}_{\phantom{b}a\mu}
\!+\![\boldsymbol{C}_{\mu},\boldsymbol{\gamma}_{a}]\!=\!0
\end{eqnarray}
in which we also used the fact that all gamma matrices in Latin indices are constants. By writing a general
\begin{eqnarray}
\nonumber
\boldsymbol{C}_{\mu}\!=\!aC^{ij}_{\phantom{ij}\mu}\boldsymbol{\sigma}_{ij}
\!+\!\boldsymbol{A}_{\mu}
\end{eqnarray}
and plugging it into the above relation, we obtain that
\begin{eqnarray}
\nonumber
-\boldsymbol{\gamma}_{b}C^{b}_{\phantom{b}k\mu}
\!+\!aC^{ij}_{\phantom{ij}\mu}[\boldsymbol{\sigma}_{ij},\boldsymbol{\gamma}_{k}]
\!+\![\boldsymbol{A}_{\mu},\boldsymbol{\gamma}_{k}]\!=\!0
\end{eqnarray}
which with $[\boldsymbol{\sigma}_{ij},\boldsymbol{\gamma}_{k}]
=\eta_{kj}\boldsymbol{\gamma}_{i}\!-\!\eta_{ki}\boldsymbol{\gamma}_{j}$ gives $a\!=\!1/2$ as well as
\begin{eqnarray}
\nonumber
[\boldsymbol{A}_{\mu},\boldsymbol{\gamma}_{s}]\!=\!0
\end{eqnarray}
identically. The fact that $\boldsymbol{A}_{\mu}$ commutes with all gamma matrices, thus with all matrices, implies its proportionality with the identity matrix, so that we may write it as
\begin{eqnarray}
\nonumber
\boldsymbol{A}_{\mu}\!=\!(pC_{\mu}\!+\!iqA_{\mu})\mathbb{I}
\end{eqnarray}
in general. The term $pC_{\mu}$ is related to conformal transformations for objects of conformal weight $p$ and because these are not symmetries in our case, we can set the conformal weight to zero with no loss of generality. The term $qA_{\mu}$ remains. Therefore
\begin{eqnarray}
\nonumber
\boldsymbol{C}_{\mu}
\!=\!\frac{1}{2}C^{ij}_{\phantom{ij}\mu}\boldsymbol{\sigma}_{ij}\!+\!iqA_{\mu}\mathbb{I}
\end{eqnarray}
is the most general decomposition of the spinorial connection.

Before we have proven that conditions $\nabla_{\mu}\eta_{ab}\!=\!0$ are equivalent to have the spin connection $C_{ij\mu}$ antisymmetric in the two Lorentz indices, and we anticipated that this fact would have something to tell us when we would discuss Lorentz transformations applied to spinorial fields. Hence we can finally see that it is precisely the antisymmetry in the two Lorentz indices of the spin connection $C_{ij\mu}$ taken together with the antisymmetry in the two Lorentz indices of the generators of the Lorentz transformation $\boldsymbol{\sigma}_{ij}$ what allows their product $\frac{1}{2}C_{ij\mu}\boldsymbol{\sigma}^{ij}$ to be made with no loss of generality. Then, the inclusion of the additional term $iqA_{\mu}\mathbb{I}$ is what completes the spinorial connection in the most general case consistent with the symmetries of the system.

Let us now see a little more in detail the structure of the transformation and the covariance of the derivative.

Because we know that the spinor transformation is given by (\ref{Sgen}) then we can compute the term $\boldsymbol{S}^{-1}\partial_{\mu}\boldsymbol{S}$ explicitly. Writing
\begin{eqnarray}
\nonumber
\boldsymbol{S}\!=\!e^{iq\alpha}\boldsymbol{\Lambda}
\end{eqnarray}
we have that
\begin{eqnarray}
\nonumber
\boldsymbol{S}^{-1}\partial_{\mu}\boldsymbol{S}\!=\!iq\partial_{\mu}\alpha\mathbb{I}
\!+\!\boldsymbol{\Lambda}^{-1}\partial_{\mu}\boldsymbol{\Lambda}
\end{eqnarray}
where now we have to compute just the second term. As the complex Lorentz transformation (\ref{cL}) expresses $\boldsymbol{\Lambda}$ in terms of the coefficients $X$, $Y$, $Z^{ij}$, we have that we can compute it explicitly as
\begin{eqnarray}
\nonumber
\partial_{\mu}\left(\boldsymbol{\Lambda}^{-1}\right)\boldsymbol{\Lambda}=\\
\nonumber
=\partial_{\mu}\left(X\mathbb{I}\!+\!Yi\boldsymbol{\pi}
-\frac{1}{2}Z^{ab}\boldsymbol{\sigma}_{ab}\right)
\left(X\mathbb{I}\!+\!Yi\boldsymbol{\pi}
+\frac{1}{2}Z^{ij}\boldsymbol{\sigma}_{ij}\right)
\end{eqnarray}
and employing
\begin{eqnarray}
\nonumber
X^{2}\!-\!Y^{2}\!+\!\frac{1}{8}Z^{ab}Z_{ab}\!=\!1\\
\nonumber
2XY\!-\!\frac{1}{16}Z^{ij}Z^{ab}\varepsilon_{ijab}\!=\!0
\end{eqnarray}
we can see that
\begin{eqnarray}
\nonumber
\partial_{\mu}\left(\boldsymbol{\Lambda}^{-1}\right)\boldsymbol{\Lambda}
\!=\!\frac{1}{2}\partial_{\mu}(X^{2}-Y^{2}+\frac{1}{8}Z_{ab}Z^{ab})\mathbb{I}+\\
\nonumber
+\frac{1}{2}\partial_{\mu}(2XY-\frac{1}{16}Z_{ab}Z_{ij}\varepsilon^{abij})i\boldsymbol{\pi}+\\
\nonumber
+\frac{1}{2}\left[(\partial_{\mu}XZ^{ab}-X\partial_{\mu}Z^{ab})+\right.\\
\nonumber
\left.+\frac{1}{2}(\partial_{\mu}YZ_{ij}-Y\partial_{\mu}Z_{ij})\varepsilon^{ijab}
+\partial_{\mu}Z^{ak}Z^{b}_{\phantom{b}k}\right]\boldsymbol{\sigma}_{ab}=\\
\nonumber
=\frac{1}{2}\left[(\partial_{\mu}XZ^{ab}-X\partial_{\mu}Z^{ab})+\right.\\
\nonumber
\left.+\frac{1}{2}(\partial_{\mu}YZ_{ij}-Y\partial_{\mu}Z_{ij})\varepsilon^{ijab}
+\partial_{\mu}Z^{ak}Z^{b}_{\phantom{b}k}\right]\boldsymbol{\sigma}_{ab}
\end{eqnarray}
which is now much simpler. In fact, setting
\begin{eqnarray}
\nonumber
(\partial_{\mu}XZ^{ab}-X\partial_{\mu}Z^{ab})
+\frac{1}{2}(\partial_{\mu}YZ_{ij}-Y\partial_{\mu}Z_{ij})\varepsilon^{ijab}+\\
\nonumber
+\partial_{\mu}Z^{ak}Z^{b}_{\phantom{b}k}\!=\!-\partial_{\mu}\zeta^{ab}
\end{eqnarray}
we can finally write
\begin{eqnarray}
\nonumber
\partial_{\mu}\left(\boldsymbol{\Lambda}^{-1}\right)\boldsymbol{\Lambda}
\!=\!-\frac{1}{2}\partial_{\mu}\zeta^{ab}\boldsymbol{\sigma}_{ab}
\end{eqnarray}
or equivalently
\begin{eqnarray}
\nonumber
\boldsymbol{\Lambda}^{-1}\partial_{\mu}\boldsymbol{\Lambda}
\!=\!\frac{1}{2}\partial_{\mu}\zeta^{ab}\boldsymbol{\sigma}_{ab}
\end{eqnarray}
quite concisely. Eventually
\begin{eqnarray}
\nonumber
\boldsymbol{S}^{-1}\partial_{\mu}\boldsymbol{S}\!=\!iq\partial_{\mu}\alpha\mathbb{I}
\!+\!\frac{1}{2}\partial_{\mu}\zeta^{ab}\boldsymbol{\sigma}_{ab}
\end{eqnarray}
as the explicit expression.

This implies that the explicit transformation law is given as
\begin{eqnarray}
\nonumber
\boldsymbol{C}'_{\mu}=\boldsymbol{\Lambda}\left(\boldsymbol{C}_{\mu}
-iq\partial_{\mu}\alpha\mathbb{I}
\!-\!\frac{1}{2}\partial_{\mu}\zeta^{ab}\boldsymbol{\sigma}_{ab}\right)\boldsymbol{\Lambda}^{-1}
\end{eqnarray}
as is straightforward to check.

Because the decomposition of the spinor connection is given by
\begin{eqnarray}
\nonumber
\boldsymbol{C}_{\mu}
=\frac{1}{2}C_{ab\mu}\boldsymbol{\sigma}^{ab}\!+\!iqA_{\mu}\mathbb{I}
\end{eqnarray}
then we have that the transformation splits as
\begin{eqnarray}
\nonumber
&\left(\frac{1}{2}C_{ij\mu}\boldsymbol{\sigma}^{ij}\right)'\!=\!\boldsymbol{\Lambda}
\left[\frac{1}{2}(C_{ij\mu}\!-\!\partial_{\mu}\zeta_{ij})\boldsymbol{\sigma}^{ij}\right]\boldsymbol{\Lambda}^{-1}\\
\nonumber
&A'_{\mu}\!=\!A_{\mu}\!-\!\partial_{\mu}\alpha
\end{eqnarray}
independently for complex Lorentz transformation and unitary phase.

Therefore we have that for the spinorial transformation $\boldsymbol{S}$ the object $\boldsymbol{C}_{\mu}$ that transforms according to
\begin{eqnarray}
\begin{tabular}{|c|}
\hline\\
\ \ $\boldsymbol{C}'_{\mu}=\boldsymbol{S}\left(\boldsymbol{C}_{\mu}
-\boldsymbol{S}^{-1}\partial_{\mu}\boldsymbol{S}\right)\boldsymbol{S}^{-1}$\ \ \ \ \\ \\
\hline
\end{tabular}
\end{eqnarray}
is called \emph{spinor connection}\index{Spinor Connection}: it is given by
\begin{eqnarray}
\begin{tabular}{|c|}
\hline\\
\ \ $\boldsymbol{C}_{\mu}
=\frac{1}{2}C_{ab\mu}\boldsymbol{\sigma}^{ab}\!+\!iqA_{\mu}\mathbb{I}
\label{spinor-conn}$\ \ \ \ \\ \\
\hline
\end{tabular}
\end{eqnarray}
as the most complete object that transforms as a spinor connection since $A_{\mu}$ is the gauge potential and where we have that
\begin{eqnarray}
\begin{tabular}{|c|}
\hline\\
\ \ $\left(\frac{1}{2}C_{ij\mu}\boldsymbol{\sigma}^{ij}\right)'\!=\!\boldsymbol{\Lambda}
\left[\frac{1}{2}(C_{ij\mu}\!-\!\partial_{\mu}\zeta_{ij})\boldsymbol{\sigma}^{ij}\right]\boldsymbol{\Lambda}^{-1}\label{Zeta}$\ \ \ \ \\ \\
\hline
\end{tabular}
\end{eqnarray}
in terms of
\begin{eqnarray}
\begin{tabular}{|c|}
\hline\\
\ \ $(\partial_{\mu}XZ^{ab}-X\partial_{\mu}Z^{ab})
+\frac{1}{2}(\partial_{\mu}YZ_{ij}-Y\partial_{\mu}Z_{ij})\varepsilon^{ijab}+$\\
$+\partial_{\mu}Z^{ak}Z^{b}_{\phantom{b}k}\!=\!-\partial_{\mu}\zeta^{ab}\label{LdL}$\ \ \ \ \\ \\
\hline
\end{tabular}
\end{eqnarray}
where $X$, $Y$, $Z_{ab}$ are the parameters of the explicit complex Lorentz transformation. With the spinor connection alone we can define
\begin{eqnarray}
\begin{tabular}{|c|}
\hline\\
\ $\boldsymbol{R}_{\alpha\beta}\!=\!\partial_{\alpha}\boldsymbol{C}_{\beta}
\!-\!\partial_{\beta}\boldsymbol{C}_{\alpha}
\!+\![\boldsymbol{C}_{\alpha},\boldsymbol{C}_{\beta}]\label{curvstreng}$\ \ \ \ \\ \\
\hline
\end{tabular}
\end{eqnarray}
which is expressed as
\begin{eqnarray}
\begin{tabular}{|c|}
\hline\\
\ $\boldsymbol{R}_{\mu\nu}\!=\!\frac{1}{2}R_{ab\mu\nu}\boldsymbol{\sigma}^{ab}
\!+\!iqF_{\mu\nu}\mathbb{I}\label{curvstrengdec}$\ \ \ \ \\ \\
\hline
\end{tabular}
\end{eqnarray}
in the most complete decomposition that is possible.

With the spinor connection we can define
\begin{eqnarray}
\begin{tabular}{|c|}
\hline\\
\ \ $\boldsymbol{\nabla}_{\mu}\psi\!=\partial_{\mu}\psi
\!+\!\boldsymbol{C}_{\mu}\psi$\ \ \ \ \\ \\
\hline
\end{tabular}\ \ \ \
\begin{tabular}{|c|}
\hline\\
\ \ $\boldsymbol{\nabla}_{\mu}\overline{\psi}\!=\partial_{\mu}\overline{\psi}
\!-\!\overline{\psi}\boldsymbol{C}_{\mu}$\ \ \ \ \\ \\
\hline
\end{tabular}
\end{eqnarray}
are the \emph{spinorial covariant derivative}\index{Spinorial Covariant Derivative}: they are such that
\begin{eqnarray}
\begin{tabular}{|c|}
\hline\\
\ \ $\boldsymbol{\nabla}_{\mu}\boldsymbol{\gamma}_{a}\!=\!0$\ \ \ \ \\ \\
\hline
\end{tabular}
\end{eqnarray}
called \emph{decomposition conditions}\index{Decomposition Conditions}. Then
\begin{eqnarray}
\begin{tabular}{|c|}
\hline\\
\ $[\boldsymbol{\nabla}_{\mu},\boldsymbol{\nabla}_{\nu}]\psi\!=\!\boldsymbol{R}_{\mu\nu}\psi
\label{spinorcommutator}$\ \ \ \ \\ \\
\hline
\end{tabular}
\end{eqnarray}
is the \emph{commutator}\index{Commutator} of spinorial covariant derivatives.
\section{Tensorial connections}\label{tenconn}
The above definition of covariant derivative can be taken for a spinor field that is in polar form: when this is done, we obtain
\begin{eqnarray}
\nonumber
&\boldsymbol{\nabla}_{\mu}\psi
\!=\![\nabla_{\mu}\ln{\phi}\mathbb{I}\!-\!\frac{i}{2}\nabla_{\mu}\beta\boldsymbol{\pi}
\!+\!\partial_{\mu}\boldsymbol{L}^{-1}\boldsymbol{L}\!+\!iqA_{\mu}\mathbb{I}
\!+\!\frac{1}{2}C_{ij\mu}\boldsymbol{\sigma}^{ij}]\psi
\end{eqnarray}
and by recalling that we can always write
\begin{eqnarray}
\nonumber
\boldsymbol{L}^{-1}\partial_{\mu}\boldsymbol{L}\!=\!iq\partial_{\mu}\xi\mathbb{I}
\!+\!\frac{1}{2}\partial_{\mu}\xi^{ab}\boldsymbol{\sigma}_{ab}
\end{eqnarray}
for some $\partial_{\mu}\xi$ and $\partial_{\mu}\xi^{ab}$ then
\begin{eqnarray}
\nonumber
&\boldsymbol{\nabla}_{\mu}\psi
\!=\![\nabla_{\mu}\ln{\phi}\mathbb{I}\!-\!\frac{i}{2}\nabla_{\mu}\beta\boldsymbol{\pi}-\\
\nonumber
&-iq(\partial_{\mu}\xi\!-\!A_{\mu})\mathbb{I}
\!-\!\frac{1}{2}(\partial_{\mu}\xi_{ij}\!-\!C_{ij\mu})\boldsymbol{\sigma}^{ij}]\psi
\end{eqnarray}
suggesting that the following quantities
\begin{eqnarray}
\nonumber
&\partial_{\mu}\xi_{ij}\!-\!C_{ij\mu}\!\equiv\!R_{ij\mu}\\
\nonumber
&q(\partial_{\mu}\xi\!-\!A_{\mu})\!\equiv\!P_{\mu}
\end{eqnarray}
be introduced. The $R_{ji\mu}$ and $P_{\mu}$ objects are real tensors. To see this it is enough to consider that a generic spinor transformation $\boldsymbol{S}$ acting on the spinor $\psi\!\rightarrow\!\boldsymbol{S}\psi$ for a spinor in polar form is converted into
\begin{eqnarray}
&\phi\ e^{-\frac{i}{2}\beta\boldsymbol{\pi}}
\ \boldsymbol{L}^{-1}\left(\begin{tabular}{c}
$1$\\
$0$\\
$1$\\
$0$
\end{tabular}\right)\!\rightarrow\!\boldsymbol{S}\phi\ e^{-\frac{i}{2}\beta\boldsymbol{\pi}}
\ \boldsymbol{L}^{-1}\left(\begin{tabular}{c}
$1$\\
$0$\\
$1$\\
$0$
\end{tabular}\right)
\end{eqnarray}
and because $\phi$ and $\beta$ are scalars, we have $\phi\!\rightarrow\!\phi$ and $\beta\!\rightarrow\!\beta$: hence
\begin{eqnarray}
\boldsymbol{L}^{-1}\!\rightarrow\!\boldsymbol{S}\boldsymbol{L}^{-1}\label{L}
\end{eqnarray}
as is expected for spinorial transformations. Simultaneously
\begin{eqnarray}
\nonumber
\boldsymbol{C}_{\mu}\!\rightarrow\!\boldsymbol{S}\left(\boldsymbol{C}_{\mu}
-\boldsymbol{S}^{-1}\partial_{\mu}\boldsymbol{S}\right)\boldsymbol{S}^{-1}
\end{eqnarray}
in general situations. Putting things together we get that
\begin{eqnarray}
\nonumber
&\partial_{\mu}\boldsymbol{L}^{-1}\boldsymbol{L}\!+\!\boldsymbol{C}_{\mu}
\!\rightarrow\!\partial_{\mu}(\boldsymbol{L}\boldsymbol{S}^{-1})^{-1}(\boldsymbol{L}\boldsymbol{S}^{-1})+\\
\nonumber
&+\boldsymbol{S}\!\left(\boldsymbol{C}_{\mu}
\!-\!\boldsymbol{S}^{-1}\partial_{\mu}\boldsymbol{S}\right)\!\boldsymbol{S}^{-1}
\!=\!\partial_{\mu}\boldsymbol{S}\boldsymbol{L}^{-1}\boldsymbol{L}\boldsymbol{S}^{-1}+\\
\nonumber
&+\boldsymbol{S}\partial_{\mu}\boldsymbol{L}^{-1}\boldsymbol{L}\boldsymbol{S}^{-1}
\!+\!\boldsymbol{S}\boldsymbol{C}_{\mu}\boldsymbol{S}^{-1}-\\
\nonumber
&-\partial_{\mu}\boldsymbol{S}\boldsymbol{S}^{-1}
\!=\!\boldsymbol{S}\partial_{\mu}\boldsymbol{L}^{-1}\boldsymbol{L}\boldsymbol{S}^{-1}+\\
\nonumber
&+\boldsymbol{S}\boldsymbol{C}_{\mu}\boldsymbol{S}^{-1}
\!=\!\boldsymbol{S}\left(\partial_{\mu}\boldsymbol{L}^{-1}\boldsymbol{L}
\!+\!\boldsymbol{C}_{\mu}\right)\boldsymbol{S}^{-1}
\end{eqnarray}
showing that $\partial_{\mu}\boldsymbol{L}^{-1}\boldsymbol{L}\!+\!\boldsymbol{C}_{\mu}$ transforms as a spinorial matrix. This is decomposed as
\begin{eqnarray}
\nonumber
&\partial_{\mu}\boldsymbol{L}^{-1}\boldsymbol{L}\!+\!\boldsymbol{C}_{\mu}
\!=\!-\left(\frac{1}{2}\partial_{\mu}\xi^{ab}\boldsymbol{\sigma}_{ab}
\!+\!iq\partial_{\mu}\xi\mathbb{I}\right)+\\
\nonumber
&+\left(\frac{1}{2}C_{ab\mu}\boldsymbol{\sigma}^{ab}\!+\!iqA_{\mu}\mathbb{I}\right)
\!=\!-\frac{1}{2}(\partial_{\mu}\xi_{ab}\!-\!C_{ab\mu})\boldsymbol{\sigma}^{ab}-\\
&-iq(\partial_{\mu}\xi\!-\!A_{\mu})\mathbb{I}
\!=\!-\frac{1}{2}R_{ab\mu}\boldsymbol{\sigma}^{ab}\!-\!iP_{\mu}\mathbb{I}
\label{spinorialmatrixdec}
\end{eqnarray}
in terms of the $R_{ab\mu}$ and $P_{\mu}$ defined above. Because of the linear independence of the sigma matrices and the identity matrix, the transformation splits in the separate transformation laws. We can see this more clearly by considering the already-decomposed law of transformation (\ref{Zeta}, \ref{Alpha}), so that the above object transforms as
\begin{eqnarray}
\nonumber
&\frac{1}{2}R_{ab\mu}\boldsymbol{\sigma}^{ab}\!+\!iP_{\mu}\mathbb{I}
\!=\!\frac{1}{2}(\partial_{\mu}\xi_{ab}\!-\!C_{ab\mu})\boldsymbol{\sigma}^{ab}
\!+\!iq(\partial_{\mu}\xi\!-\!A_{\mu})\mathbb{I}\rightarrow\\
\nonumber
&\rightarrow\boldsymbol{\Lambda}
\left[\frac{1}{2}(\partial_{\mu}\xi_{ab}\!-\!\partial_{\mu}\zeta_{ab}
\!-\!C_{ab\mu}\!+\!\partial_{\mu}\zeta_{ab})
\boldsymbol{\sigma}^{ab}\right]\boldsymbol{\Lambda}^{-1}+\\
\nonumber
&+iq(\partial_{\mu}\xi\!-\!\partial_{\mu}\alpha
\!-\!A_{\mu}\!+\!\partial_{\mu}\alpha)\mathbb{I}=\\
\nonumber
&=\boldsymbol{\Lambda}
\left[\frac{1}{2}(\partial_{\mu}\xi_{ab}\!-\!C_{ab\mu})
\boldsymbol{\sigma}^{ab}\right]\boldsymbol{\Lambda}^{-1}+\\
\nonumber
&+iq(\partial_{\mu}\xi\!-\!A_{\mu})\mathbb{I}\!=\!\frac{1}{2}R_{ab\mu}\boldsymbol{\Lambda}\boldsymbol{\sigma}^{ab}\boldsymbol{\Lambda}^{-1}\!+\!iP_{\mu}\mathbb{I}
\end{eqnarray}
or in linearly independent components 
\begin{eqnarray}
\nonumber
&R'_{ab\mu}\boldsymbol{\Lambda}\boldsymbol{\sigma}^{ij}\boldsymbol{\Lambda}^{-1}
(\Lambda)^{a}_{i}(\Lambda)^{b}_{j}\!=\!R_{ab\mu}
\boldsymbol{\Lambda}\boldsymbol{\sigma}^{ab}\boldsymbol{\Lambda}^{-1}\\
\nonumber
&P_{\mu}'\!=\!P_{\mu}
\end{eqnarray}
which finally gives 
\begin{eqnarray}
\nonumber
&R'_{ab\mu}\!=\!R_{ij\mu}(\Lambda^{-1})^{i}_{a}(\Lambda^{-1})^{j}_{b}\\
\nonumber
&P_{\mu}'\!=\!P_{\mu}:
\end{eqnarray}
so $R_{ab\mu}$ and $P_{\mu}$ are a real tensor and a gauge-covariant vector. Then we can finish to decompose the spinorial covariant derivative as
\begin{eqnarray}
\nonumber
&\boldsymbol{\nabla}_{\mu}\psi\!=\!(\nabla_{\mu}\ln{\phi}\mathbb{I}
\!-\!\frac{i}{2}\nabla_{\mu}\beta\boldsymbol{\pi}
\!-\!iP_{\mu}\mathbb{I}\!-\!\frac{1}{2}R_{ij\mu}\boldsymbol{\sigma}^{ij})\psi
\end{eqnarray}
which is indeed a derivative and it is covariant term-by-term.

From this it is possible to deduce that
\begin{eqnarray}
\nonumber
&\overline{\psi}\boldsymbol{\gamma}^{k}\boldsymbol{\nabla}_{\mu}\psi
\!=\!U^{k}\nabla_{\mu}\ln{\phi}\!-\!\frac{i}{2}\nabla_{\mu}\beta S^{k}\!-\!iP_{\mu}U^{k}+\\
\nonumber
&+\frac{i}{4}R_{ij\mu}\varepsilon^{kijq}S_{q}-\frac{1}{2}R_{ij\mu}\eta^{ki}U^{j}
\end{eqnarray}
and thus adding its complex conjugate leads to 
\begin{eqnarray}
\nonumber
&\boldsymbol{\nabla}_{\mu}(\overline{\psi}\boldsymbol{\gamma}_{k}\psi)
\!=\!2U_{k}\nabla_{\mu}\ln{\phi}+U^{j}R_{jk\mu}
\end{eqnarray}
in terms of the vector alone. This can be written as
\begin{eqnarray}
\nonumber
&\boldsymbol{\nabla}_{\mu}(2\phi^{2}u_{k})\!=\!2\phi^{2}u_{k}\nabla_{\mu}\ln{\phi^{2}}
+2\phi^{2}u^{j}R_{jk\mu}
\end{eqnarray}
and so
\begin{eqnarray}
\nonumber
&2\boldsymbol{\nabla}_{\mu}\phi^{2}u_{k}+2\phi^{2}\boldsymbol{\nabla}_{\mu}u_{k}
\!=\!2\phi^{2}u_{k}\nabla_{\mu}\ln{\phi^{2}}+2\phi^{2}u^{j}R_{jk\mu}
\end{eqnarray}
where the derivatives of the module cancel. Eventually
\begin{eqnarray}
\nonumber
&\boldsymbol{\nabla}_{\mu}u_{k}\!=\!u^{j}R_{jk\mu}
\end{eqnarray}
as a general identity. The same is true for the axial-vector. Therefore
\begin{eqnarray}
\nonumber
&\nabla_{\mu}s_{k}\!=\!R_{jk\mu}s^{j}\\
\nonumber
&\nabla_{\mu}u_{k}\!=\!R_{jk\mu}u^{j}
\end{eqnarray}
in the most general case.

Consider now one more time the spinorial matrix (\ref{spinorialmatrixdec}), calling
\begin{eqnarray}
&\partial_{\mu}\boldsymbol{L}^{-1}\boldsymbol{L}\!+\!\boldsymbol{C}_{\mu}
\!=\!-\frac{1}{2}R_{ij\mu}\boldsymbol{\sigma}^{ij}\!-\!iP_{\mu}\mathbb{I}
\!=\!-\boldsymbol{B}_{\mu}\label{Baux}
\end{eqnarray}
to be more compact in the following computations. Because $\boldsymbol{B}_{\mu}$ is a vector-valued spinorial matrix, its covariant derivative is
\begin{eqnarray}
\nonumber
&\boldsymbol{\nabla}_{\mu}\boldsymbol{B}_{\nu}\!=\!\partial_{\mu}\boldsymbol{B}_{\nu}
\!+\![\boldsymbol{C}_{\mu},\boldsymbol{B}_{\nu}]
\!-\!\boldsymbol{B}_{\rho}\Lambda^{\rho}_{\nu\mu}
\end{eqnarray}
as easy to check by using the transformation laws of the connection and the spinorial connection. It is therefore now possible to compute
\begin{eqnarray}
\nonumber
&\boldsymbol{\nabla}_{\mu}\boldsymbol{B}_{\nu}
\!-\!\boldsymbol{\nabla}_{\nu}\boldsymbol{B}_{\mu}
\!+\![\boldsymbol{B}_{\mu},\boldsymbol{B}_{\nu}]
\!=\!\partial_{\mu}\boldsymbol{B}_{\nu}
\!-\!\partial_{\nu}\boldsymbol{B}_{\mu}+\\
\nonumber
&+[\boldsymbol{C}_{\mu},\boldsymbol{B}_{\nu}]
\!-\![\boldsymbol{C}_{\nu},\boldsymbol{B}_{\mu}]
\!+\![\boldsymbol{B}_{\mu},\boldsymbol{B}_{\nu}]=\\
\nonumber
&=-(\partial_{\mu}\boldsymbol{C}_{\nu}\!-\!\partial_{\nu}\boldsymbol{C}_{\mu}
\!+\![\boldsymbol{C}_{\mu},\boldsymbol{C}_{\nu}])-\\
\nonumber
&-\partial_{\mu}(\partial_{\nu}\boldsymbol{L}^{-1}\boldsymbol{L})
\!+\!\partial_{\nu}(\partial_{\mu}\boldsymbol{L}^{-1}\boldsymbol{L})
\!+\![\partial_{\mu}\boldsymbol{L}^{-1}\boldsymbol{L},
\partial_{\nu}\boldsymbol{L}^{-1}\boldsymbol{L}]
\end{eqnarray}
in which the last line can be worked out as
\begin{eqnarray}
\nonumber
&\partial_{\mu}(\boldsymbol{L}^{-1}\partial_{\nu}\boldsymbol{L})
\!-\!\partial_{\nu}(\boldsymbol{L}^{-1}\partial_{\mu}\boldsymbol{L})+\\
\nonumber
&+(\boldsymbol{L}^{-1}\partial_{\mu}\boldsymbol{L})
(\boldsymbol{L}^{-1}\partial_{\nu}\boldsymbol{L})
\!-\!(\boldsymbol{L}^{-1}\partial_{\nu}\boldsymbol{L})
(\boldsymbol{L}^{-1}\partial_{\mu}\boldsymbol{L})=\\
\nonumber
&=\partial_{\mu}\boldsymbol{L}^{-1}\partial_{\nu}\boldsymbol{L}
\!+\!\boldsymbol{L}^{-1}\partial_{\mu}\partial_{\nu}\boldsymbol{L}-\\
\nonumber
&-\partial_{\nu}\boldsymbol{L}^{-1}\partial_{\mu}\boldsymbol{L}
\!-\!\boldsymbol{L}^{-1}\partial_{\nu}\partial_{\mu}\boldsymbol{L}-\\
\nonumber
&-\boldsymbol{L}^{-1}\boldsymbol{L}
\partial_{\mu}\boldsymbol{L}^{-1}\partial_{\nu}\boldsymbol{L}
\!+\!\boldsymbol{L}^{-1}\boldsymbol{L}
\partial_{\nu}\boldsymbol{L}^{-1}\partial_{\mu}\boldsymbol{L}=\\
\nonumber
&=\boldsymbol{L}^{-1}\partial_{\mu}\partial_{\nu}\boldsymbol{L}
\!-\!\boldsymbol{L}^{-1}\partial_{\nu}\partial_{\mu}\boldsymbol{L}\!=\!0:
\end{eqnarray}
so we remain with
\begin{eqnarray}
\nonumber
&\boldsymbol{\nabla}_{\mu}\boldsymbol{B}_{\nu}
\!-\!\boldsymbol{\nabla}_{\nu}\boldsymbol{B}_{\mu}
\!+\![\boldsymbol{B}_{\mu},\boldsymbol{B}_{\nu}]
\!=\!-(\partial_{\mu}\boldsymbol{C}_{\nu}\!-\!\partial_{\nu}\boldsymbol{C}_{\mu}
\!+\![\boldsymbol{C}_{\mu},\boldsymbol{C}_{\nu}])
\end{eqnarray}
as a general identity. Substituting back $\boldsymbol{B}_{\rho}$ with its explicit expression (\ref{Baux}), and employing the definitions (\ref{curvstreng}) and (\ref{curvstrengdec}), we obtain
\begin{eqnarray}
\nonumber
&\frac{1}{2}(\nabla_{\mu}R_{ij\nu}\!-\!\nabla_{\nu}R_{ij\mu}
\!+\!R_{ik\mu}R^{k}_{\phantom{k}j\nu}\!-\!R_{ik\nu}R^{k}_{\phantom{k}j\mu}
\!+\!R_{ij\mu\nu})\boldsymbol{\sigma}^{ij}+\\
\nonumber
&+i(\nabla_{[\mu}P_{\nu]}\!+\!qF_{\mu\nu})\mathbb{I}\!=\!0
\end{eqnarray}
as general decomposition. Due to linear independence, this splits into
\begin{eqnarray}
\nonumber
&R_{ij\mu\nu}\!+\!\nabla_{\mu}R_{ij\nu}\!-\!\nabla_{\nu}R_{ij\mu}
\!+\!R_{ik\mu}R^{k}_{\phantom{k}j\nu}\!-\!R_{ik\nu}R^{k}_{\phantom{k}j\mu}\!=\!0\\
\nonumber
&qF_{\mu\nu}\!+\!\nabla_{[\mu}P_{\nu]}\!=\!0
\end{eqnarray}
and hence
\begin{eqnarray}
\nonumber
&R^{i}_{\phantom{i}j\mu\nu}\!=\!-(\nabla_{\mu}R^{i}_{\phantom{i}j\nu}
\!-\!\nabla_{\nu}R^{i}_{\phantom{i}j\mu}
\!+\!R^{i}_{\phantom{i}k\mu}R^{k}_{\phantom{k}j\nu}
\!-\!R^{i}_{\phantom{i}k\nu}R^{k}_{\phantom{k}j\mu})\\
\nonumber
&qF_{\mu\nu}\!=\!-(\nabla_{\mu}P_{\nu}\!-\!\nabla_{\nu}P_{\mu})
\end{eqnarray}
for the spacetime curvature as well as for the gauge strength.

We can thus summarize. The logarithmic derivative of $\boldsymbol{L}$ belongs to the Lie algebra and so it can always be written as
\begin{eqnarray}
\begin{tabular}{|c|}
\hline\\
\ $\boldsymbol{L}^{-1}\partial_{\mu}\boldsymbol{L}\!=\!
\frac{1}{2}\partial_{\mu}\xi^{ab}\boldsymbol{\sigma}_{ab}
\!+\!iq\partial_{\mu}\xi\mathbb{I}$\ \ \\ \\
\hline
\end{tabular}
\end{eqnarray}
for some $\xi$ and $\xi^{ab}$ called Goldstone fields. Hence, we can form
\begin{eqnarray}
&\begin{tabular}{|c|}
\hline\\
\ $\partial_{\mu}\xi_{ij}\!-\!C_{ij\mu}\!\equiv\!R_{ij\mu}\label{R}$\ \ \\ \\
\hline
\end{tabular}\\
&\begin{tabular}{|c|}
\hline\\
\ $q(\partial_{\mu}\xi\!-\!A_{\mu})\!\equiv\!P_{\mu}\label{P}$\ \ \\ \\
\hline
\end{tabular}
\end{eqnarray}
which are a real tensor called \emph{spacetime tensorial connection} as well as a gauge-covariant vector called \emph{gauge tensorial connection}\index{Tensorial Connection}. Then
\begin{eqnarray}
&\!\!\!\!\!\!\!\!\!\!\!\!\begin{tabular}{|c|}
\hline\\
\ $R^{i}_{\phantom{i}j\mu\nu}\!=\!-(\nabla_{\mu}R^{i}_{\phantom{i}j\nu}
\!-\!\nabla_{\nu}R^{i}_{\phantom{i}j\mu}
\!+\!R^{i}_{\phantom{i}k\mu}R^{k}_{\phantom{k}j\nu}
\!-\!R^{i}_{\phantom{i}k\nu}R^{k}_{\phantom{k}j\mu})\label{Riemann}$\ \ \\ \\
\hline
\end{tabular}\\
&\!\!\!\!\begin{tabular}{|c|}
\hline\\
$qF_{\mu\nu}\!=\!-(\nabla_{\mu}P_{\nu}\!-\!\nabla_{\nu}P_{\mu})\label{Faraday}$\ \ \\ \\
\hline
\end{tabular}
\end{eqnarray}
valid in general.

With them we can write
\begin{eqnarray}
\begin{tabular}{|c|}
\hline\\
\ $\boldsymbol{\nabla}_{\mu}\psi\!=\!\left(\nabla_{\mu}\ln{\phi}\mathbb{I}
\!-\!\frac{i}{2}\nabla_{\mu}\beta\boldsymbol{\pi}
\!-\!\frac{1}{2}R_{ij\mu}\boldsymbol{\sigma}^{ij}\!-\!iP_{\mu}\mathbb{I}\right)\!\psi
\label{decspinder}$\ \ \\ \\
\hline
\end{tabular}
\end{eqnarray}
as covariant derivative of spinor fields in polar form. From it
\begin{eqnarray}
\begin{tabular}{|c|}
\hline\\
\ $\nabla_{\mu}s_{i}\!=\!R_{ji\mu}s^{j}$\ \ \\
\ $\nabla_{\mu}u_{i}\!=\!R_{ji\mu}u^{j}$\ \ \\ \\
\hline
\end{tabular}
\label{ds-du}
\end{eqnarray}
follow as geometric identities.

These identities should be read in connection with what we said about velocity and spin. In the previous section we have commented that rotations around the third axis are unable to have effects on any component of $s_{i}$ and $u_{i}$ in general. This remains true about $\nabla_{\nu}s_{i}$ and $\nabla_{\nu}u_{i}$ and therefore, because of the two above identities, we can deduce that the components of $R_{ab\nu}$ that correspond to rotations around the third axis also remain undetermined. This component is given by $R_{12\mu}$ when the spin is aligned along the third axis in the rest frame, or $R_{ij\mu}\varepsilon^{ijcd}u_{c}s_{d}/2$ in covariant form. The fact that $R_{ij\mu}$ has $4$ undetermined components fits glove-in-hand with the presence of $P_{\mu}$ providing $4$ components. This is just another manifestation of the redundancy between phase and rotation around the spin axis discussed before. More precisely, in the structure of the covariant derivative of spinor fields in polar form, the action of a spacetime tensorial connection given by $R_{ij\mu}\!=\!-2V_{\mu}u^{a}s^{b}\varepsilon_{abij}$ is
\begin{eqnarray}
\nonumber
&\frac{1}{2}R_{ij\mu}\boldsymbol{\sigma}^{ij}\psi
\!=\!-V_{\mu}u^{a}s^{b}\varepsilon_{abij}\boldsymbol{\sigma}^{ij}\psi=\\
\nonumber
&=-2iV_{\mu}u^{a}s^{b}\boldsymbol{\sigma}_{ab}\boldsymbol{\pi}\psi
\!=\!iV_{\mu}\psi
\end{eqnarray}
which is the same as the action of a gauge tensorial connection $P_{\mu}$ (to prove the above (\ref{pi}) and (\ref{Fierzaux}) have been used). This shows that spacetime tensorial connections with components of rotation around the spin axis and gauge tensorial connections are indistinguishable.

In the parallel with the standard model, the tensorial connections $R_{ij\mu}$ and $P_{\mu}$ are just the geometric and electrodynamic analog of the vector bosons $W_{\nu}^{\pm}$ and $Z_{\nu}$ and the frame in which the spinor field is at rest with spin along the third axis is the analog of the unitary gauge.

This is not a coincidence, since, after that the Goldstone fields are transferred into the frame, they combine with gauge potential and spin connection to become the longitudinal components of the $P_{\mu}$ and $R_{ij\mu}$ objects, which then turn into a real vector and a real tensor.

Before we said that any assigned spinor field can always be seen as the simplest spinor field at rest and having spin aligned along the third axis after a suitable deformation. Now we see that such a deformation $\boldsymbol{L}$ has the structure of a spinorial transformation in which the generator $ij$ has a parameter whose derivative with respect to the $\mu$-th coordinate is given by the component $R_{ij\mu}$ of the tensorial connection. As the deformation $\boldsymbol{L}$ can be interpreted like a strain, similarly the tensorial connection $R_{ij\mu}$ is interpretable like the strain-rate tensor. This analogy is strong if we consider that $R_{ij\mu}$ is written in terms of derivatives of spin and velocity, and that the derivative of the velocity is precisely the strain-rate tensor in continuum mechanics.
\chapter{Dynamics: Equations}
\section{Fundamental characters of geometric tensors}\label{funchargeoten}
From the point of view of geometry, the metric tensor, tensorial connection and curvature tensor are the most important objects. For tensorial connection and curvature tensor we have given the basic properties, but it is now essential to provide some additional features that will be fundamental characters for the dynamical equations.

To begin, because the spacetime tensorial connection is antisymmetric in its first two indices, we define its dual according to
\begin{eqnarray}
\nonumber
F^{ab}_{\phantom{ab}\mu}\!=\!\frac{1}{2}R_{ij\mu}\varepsilon^{ijab}
\end{eqnarray}
with antidual
\begin{eqnarray}
\nonumber
&R_{ij\mu}\!=\!-\frac{1}{2}F^{ab}_{\phantom{ab}\mu}\varepsilon_{abij}
\end{eqnarray}
in general.

Similarly, the curvature tensor is also antisymmetric in its first and second pair of indices and so two dualizations are allowed. However, because of the fact that the curvature is symmetric under the switch between first and second pair of indices, only one dualization is actually independent: it is given according to
\begin{eqnarray}
\nonumber
&F_{ab\mu\nu}\!=\!\frac{1}{2}\varepsilon_{ijab}R^{ij}_{\phantom{ij}\mu\nu}
\end{eqnarray}
with antidual
\begin{eqnarray}
\nonumber
&R^{ij}_{\phantom{ij}\mu\nu}\!=\!-\frac{1}{2}\varepsilon^{ijab}F_{ab\mu\nu}
\end{eqnarray}
also in general.

Due to its symmetry properties for indices permutations, the curvature tensor has only one independent contraction, given by
\begin{eqnarray}
\nonumber
R^{\pi}_{\phantom{\pi}\nu\pi\sigma}\!=\!R_{\nu\sigma}
\end{eqnarray}
which is symmetric. It has one contraction
\begin{eqnarray}
\nonumber
R_{\nu\sigma}g^{\nu\sigma}\!=\!R
\end{eqnarray}
which is a scalar and thus irreducible. Once that its contractions are given, it is possible to obtain a corresponding curvature tensor having the same indices symmetries but fully irreducible: to build it, try
\begin{eqnarray}
\nonumber
&C_{\alpha\nu\pi\sigma}\!=\!R_{\alpha\nu\pi\sigma}-\\
\nonumber
&-A(R_{\alpha\pi}g_{\nu\sigma}\!-\!R_{\alpha\sigma}g_{\nu\pi}
\!+\!R_{\nu\sigma}g_{\alpha\pi}\!-\!R_{\nu\pi}g_{\alpha\sigma})-\\
\nonumber
&-BR(g_{\alpha\pi}g_{\nu\sigma}\!-\!g_{\alpha\sigma}g_{\nu\pi})
\end{eqnarray}
which clearly is antisymmetric in both the first and the second pair of indices. Interested readers may go on to check all other symmetries as well. Our next task is that of adjusting the coefficients $A$ and $B$ so to make its contraction equal to zero. For that we have
\begin{eqnarray}
\nonumber
&0\!=\!(1\!-\!2A)R_{\alpha\pi}\!-\!(A\!+\!3B)Rg_{\alpha\pi}
\end{eqnarray}
which are solved by
\begin{eqnarray}
\nonumber
&A\!=\!\frac{1}{2}\\
\nonumber
&B\!=\!-\frac{1}{6}:
\end{eqnarray}
eventually
\begin{eqnarray}
\nonumber
&C_{\alpha\nu\pi\sigma}\!=\!R_{\alpha\nu\pi\sigma}-\\
\nonumber
&-\frac{1}{2}(R_{\alpha\pi}g_{\nu\sigma}\!-\!R_{\alpha\sigma}g_{\nu\pi}
\!+\!R_{\nu\sigma}g_{\alpha\pi}\!-\!R_{\nu\pi}g_{\alpha\sigma})+\\
\nonumber
&+\frac{1}{6}R(g_{\alpha\pi}g_{\nu\sigma}\!-\!g_{\alpha\sigma}g_{\nu\pi})
\end{eqnarray}
is the wanted curvature tensor.

We then summarize. The spacetime tensorial connection has dual
\begin{eqnarray}
\begin{tabular}{|c|}
\hline\\
\ \ $F^{ab}_{\phantom{ab}\mu}\!=\!\frac{1}{2}R_{ij\mu}\varepsilon^{ijab}$\ \ \\ \\
\hline
\end{tabular}\ \ \ \ \begin{tabular}{|c|}
\hline\\
\ \ $R_{ij\mu}\!=\!-\frac{1}{2}F^{ab}_{\phantom{ab}\mu}\varepsilon_{abij}$\ \ \\ \\
\hline
\end{tabular}
\label{F}
\end{eqnarray}
with contractions given by
\begin{eqnarray}
&\begin{tabular}{|c|}
\hline\\
$R_{\mu}\!=\!R_{\mu\nu}^{\phantom{\mu\nu}\nu}$\\ \\
\hline
\end{tabular}\ \ \ \ \begin{tabular}{|c|}
\hline\\
$B_{\mu}\!=\!\frac{1}{2}\varepsilon_{\mu\alpha\nu\iota}R^{\alpha\nu\iota}\label{contrR}$\\ \\
\hline
\end{tabular}
\end{eqnarray}
in general. The curvature has a single independent dual
\begin{eqnarray}
\begin{tabular}{|c|}
\hline\\
\ \ $F_{ab\mu\nu}\!=\!\frac{1}{2}\varepsilon_{ijab}R^{ij}_{\phantom{ij}\mu\nu}$\ \ \\ \\
\hline
\end{tabular}\ \ \ \
\begin{tabular}{|c|}
\hline\\
\ \ $R^{ij}_{\phantom{ij}\mu\nu}\!=\!-\frac{1}{2}\varepsilon^{ijab}F_{ab\mu\nu}$\ \ \\ \\
\hline
\end{tabular}
\label{Fcurv}
\end{eqnarray}
and it also has the single independent contraction
\begin{eqnarray}
\begin{tabular}{|c|}
\hline\\
\ \ $R^{\pi}_{\phantom{\pi}\nu\pi\sigma}\!=\!R_{\nu\sigma}$\ \ \ \ \\ \\
\hline
\end{tabular}
\end{eqnarray}
which is symmetric and itself with one contraction
\begin{eqnarray}
\begin{tabular}{|c|}
\hline\\
\ \ $R_{\nu\sigma}g^{\nu\sigma}\!=\!R$\ \ \ \ \\ \\
\hline
\end{tabular}
\end{eqnarray}
called \emph{Ricci metric curvature tensor and scalar} with which it is possible to see that the tensor
\begin{eqnarray}
\begin{tabular}{|c|}
\hline\\
$C_{\alpha\nu\pi\sigma}\!=\!R_{\alpha\nu\pi\sigma}-$\\
$-\frac{1}{2}(R_{\alpha\pi}g_{\nu\sigma}\!-\!R_{\alpha\sigma}g_{\nu\pi}
\!+\!R_{\nu\sigma}g_{\alpha\pi}\!-\!R_{\nu\pi}g_{\alpha\sigma})+$\\
$+\frac{1}{6}R(g_{\alpha\pi}g_{\nu\sigma}\!-\!g_{\alpha\sigma}g_{\nu\pi})
\label{conformal}$\\ \\
\hline
\end{tabular}
\end{eqnarray}
has the same indices symmetries of the curvature tensor while being irreducible called \emph{Weyl irreducible metric curvature tensor}: under the conformal transformation $g_{\alpha\nu}\!\rightarrow\!g_{\alpha\nu} e^{2\sigma}$ it transforms as
\begin{eqnarray}
\begin{tabular}{|c|}
\hline\\
$C_{\alpha\nu\pi\sigma}\!\rightarrow\!C_{\alpha\nu\pi\sigma}e^{2\sigma}$\\ \\
\hline
\end{tabular}
\end{eqnarray}
showing that the irreducible curvature is conformally covariant.
\section{Topological invariants}\label{topolinv}
In the past chapters, we set the geometric foundations for all kinematic quantities we will couple to each other later in the dynamics.

However, before doing this, we would like to treat the preliminary concepts of characteristic classes and topological currents.

Equipped with the objects defined in the previous section, we start by demonstrating some fundamental identity. To begin, let us define the pseudo-scalar
\begin{eqnarray}
\nonumber
&B\!=\!\varepsilon^{\mu\nu\rho\sigma}
R^{b}_{\phantom{b}a\mu}R^{a}_{\phantom{a}k\nu}R^{k}_{\phantom{k}j\rho}R^{j}_{\phantom{j}b\sigma}
\end{eqnarray}
for which we would like to prove that it vanishes. To see that, let us make a permutation of the $R_{kj\rho}$ tensor from last to first as
\begin{eqnarray}
\nonumber
&B\!=\!\varepsilon^{\mu\nu\rho\sigma}R^{j}_{\phantom{j}b\sigma}
R^{b}_{\phantom{b}a\mu}R^{a}_{\phantom{a}k\nu}R^{k}_{\phantom{k}j\rho}:
\end{eqnarray}
making a cyclic re-naming of the first two indices in all four tensorial connections we get
\begin{eqnarray}
\nonumber
&B\!=\!\varepsilon^{\mu\nu\rho\sigma}
R^{b}_{\phantom{b}a\sigma}R^{a}_{\phantom{a}k\mu}R^{k}_{\phantom{k}j\nu}R^{j}_{\phantom{j}b\rho}
\end{eqnarray}
and with another renaming of indices of the Levi-Civita pseudo-tensor we obtain
\begin{eqnarray}
\nonumber
&B\!=\!\varepsilon^{\nu\rho\sigma\mu}
R^{b}_{\phantom{b}a\mu}R^{a}_{\phantom{a}k\nu}R^{k}_{\phantom{k}j\rho}R^{j}_{\phantom{j}b\sigma}=\\
\nonumber
&=-\varepsilon^{\mu\nu\rho\sigma}
R^{b}_{\phantom{b}a\mu}R^{a}_{\phantom{a}k\nu}R^{k}_{\phantom{k}j\rho}R^{j}_{\phantom{j}b\sigma}=-B
\end{eqnarray}
showing that $B\!=\!0$ and thus
\begin{eqnarray}
&\varepsilon^{\mu\nu\rho\sigma}R^{b}_{\phantom{b}a\mu}
R^{a}_{\phantom{a}k\nu}R^{k}_{\phantom{k}j\rho}R^{j}_{\phantom{j}b\sigma}\!=\!0\label{tca1}
\end{eqnarray}
as a general identity. Similarly, one can call
\begin{eqnarray}
\nonumber
&E\!=\!\varepsilon^{\eta\pi\tau\omega}\varepsilon^{\mu\nu\rho\sigma}R^{k}_{\phantom{k}\eta\mu}R_{k\pi\nu}R^{j}_{\phantom{j}\tau\rho}R_{j\omega\sigma}
\end{eqnarray}
and substitute the tensorial connection with its dual getting
\begin{eqnarray}
\nonumber
&E\!=\!\frac{1}{16}\varepsilon_{\eta\pi\tau\omega}\varepsilon^{\mu\nu\rho\sigma}
\varepsilon^{abh\eta}\varepsilon^{cdk\pi}g_{kh}
\varepsilon^{pqi\tau}\varepsilon^{rsj\omega}g_{ij}\cdot\\
\nonumber
&\cdot F_{ab\mu}F_{cd\nu}F_{pq\rho}F_{rs\sigma}:
\end{eqnarray}
the product $\varepsilon^{pqi\tau}\varepsilon^{rsj\omega}g_{ij}$ can be substituted with
\begin{eqnarray}
\nonumber
&\varepsilon^{pqi\tau}\varepsilon_{rsi\omega}
\!=\!\delta_{r}^{q}\delta_{s}^{p}\delta_{\omega}^{\tau}
\!+\!\delta_{r}^{\tau}\delta_{s}^{q}\delta_{\omega}^{p}
\!+\!\delta_{r}^{p}\delta_{s}^{\tau}\delta_{\omega}^{q}-\\
\nonumber
&-\delta_{r}^{p}\delta_{s}^{q}\delta_{\omega}^{\tau}
\!-\!\delta_{r}^{q}\delta_{s}^{\tau}\delta_{\omega}^{p}
\!-\!\delta_{r}^{\tau}\delta_{s}^{p}\delta_{\omega}^{q}
\end{eqnarray}
leaving us with
\begin{eqnarray}
\nonumber
&E\!=\!\frac{1}{4}\varepsilon_{\eta\pi\tau\omega}\varepsilon^{abh\eta}
\varepsilon^{cdk\pi}g_{kh}\varepsilon^{\mu\nu\rho\sigma}
F_{ab\mu}F_{cd\nu}F^{\omega i}_{\phantom{\omega i}\rho}F^{\tau}_{\phantom{\tau}i\sigma}
\end{eqnarray}
and the process can be repeated by having the product $\varepsilon_{\eta\pi\tau\omega}\varepsilon^{abh\eta}$ substituted with
\begin{eqnarray}
\nonumber
&\varepsilon_{\eta\pi\tau\omega}\varepsilon^{abh\eta}
\!=\!\delta_{\pi}^{a}\delta_{\tau}^{b}\delta_{\omega}^{h}
\!+\!\delta_{\pi}^{h}\delta_{\tau}^{a}\delta_{\omega}^{b}
\!+\!\delta_{\pi}^{b}\delta_{\tau}^{h}\delta_{\omega}^{a}-\\
\nonumber
&-\delta_{\pi}^{b}\delta_{\tau}^{a}\delta_{\omega}^{h}
\!-\!\delta_{\pi}^{a}\delta_{\tau}^{h}\delta_{\omega}^{b}
\!-\!\delta_{\pi}^{h}\delta_{\tau}^{b}\delta_{\omega}^{a}
\end{eqnarray}
yielding
\begin{eqnarray}
\nonumber
&E\!=\!\varepsilon^{\nu\rho\mu\sigma}\varepsilon^{cdab}
F_{cd\nu}F_{ji\rho}F^{j}_{\phantom{j}a\mu}F^{i}_{\phantom{i}b\sigma}
\end{eqnarray}
in general. In this expression, we can next invert the last two factors and make a re-naming of indices according to
\begin{eqnarray}
\nonumber
&E\!=\!-\varepsilon^{\nu\rho\mu\sigma}\varepsilon^{cdab}
F_{cd\nu}F_{ji\rho}F^{j}_{\phantom{j}a\mu}F^{i}_{\phantom{i}b\sigma}\!=\!-E
\end{eqnarray}
showing that $E\!=\!0$ and therefore
\begin{eqnarray}
&\varepsilon^{\eta\pi\tau\omega}\varepsilon^{\mu\nu\rho\sigma}R^{k}_{\phantom{k}\eta\mu}R_{k\pi\nu}R^{j}_{\phantom{j}\tau\rho}R_{j\omega\sigma}\!=\!0\label{tca2}
\end{eqnarray}
as another general identity. At the differential level, we have that
\begin{eqnarray}
\nonumber
&\nabla_{\mu}(\varepsilon^{\mu\nu\eta\pi}
R^{\alpha}_{\phantom{\alpha}\sigma\nu}
R^{\sigma}_{\phantom{\sigma}\kappa\eta}R^{\kappa}_{\phantom{\kappa}\alpha\pi})
\!=\!\varepsilon^{\mu\nu\eta\pi}(\nabla_{\mu}R^{\alpha}_{\phantom{\alpha}\sigma\nu}
R^{\sigma}_{\phantom{\sigma}\kappa\eta}R^{\kappa}_{\phantom{\kappa}\alpha\pi}+\\
\nonumber
&+R^{\alpha}_{\phantom{\alpha}\sigma\nu}
\nabla_{\mu}R^{\sigma}_{\phantom{\sigma}\kappa\eta}R^{\kappa}_{\phantom{\kappa}\alpha\pi}
\!+\!R^{\alpha}_{\phantom{\alpha}\sigma\nu}
R^{\sigma}_{\phantom{\sigma}\kappa\eta}\nabla_{\mu}R^{\kappa}_{\phantom{\kappa}\alpha\pi})=\\
\nonumber
&=3\varepsilon^{\mu\nu\eta\pi}\nabla_{\mu}R^{\alpha}_{\phantom{\alpha}\sigma\nu}
R^{\sigma}_{\phantom{\sigma}\kappa\eta}R^{\kappa}_{\phantom{\kappa}\alpha\pi}:
\end{eqnarray}
hence
\begin{eqnarray}
\nonumber
&\nabla_{\mu}(\varepsilon^{\mu\nu\eta\pi}R^{\alpha}_{\phantom{\alpha}\sigma\nu}
R^{\sigma}_{\phantom{\sigma}\kappa\eta}R^{\kappa}_{\phantom{\kappa}\alpha\pi})=\\
&=3\varepsilon^{\mu\nu\eta\pi}\nabla_{\mu}R^{\alpha}_{\phantom{\alpha}\sigma\nu}
R^{\sigma}_{\phantom{\sigma}\kappa\eta}R^{\kappa}_{\phantom{\kappa}\alpha\pi}\label{tcd1}
\end{eqnarray}
as a third general identity. The above expression has been obtained for the tensorial connection, but since all we have used was the property of being antisymmetric in the first two indices, the identical expression can also be obtained for the dual, so that we can write
\begin{eqnarray}
\nonumber
&\nabla_{\mu}(\varepsilon^{\mu\nu\eta\pi}F^{\alpha}_{\phantom{\alpha}\sigma\nu}
F^{\sigma}_{\phantom{\sigma}\kappa\eta}F^{\kappa}_{\phantom{\kappa}\alpha\pi})
\!=\!3\varepsilon^{\mu\nu\eta\pi}\nabla_{\mu}F^{\alpha}_{\phantom{\alpha}\sigma\nu}
F^{\sigma}_{\phantom{\sigma}\kappa\eta}F^{\kappa}_{\phantom{\kappa}\alpha\pi}:
\end{eqnarray}
substituting the dual of the tensorial connection back with the tensorial connection and using the same identity used above on the product $\varepsilon_{pq\sigma\kappa}\varepsilon^{ij\kappa\alpha}$ we eventually get
\begin{eqnarray}
\nonumber
&\nabla_{\mu}(\varepsilon^{ijab}\varepsilon^{\mu\nu\eta\pi}
R_{ij\nu}R_{ak\eta}R^{k}_{\phantom{k}b\pi})=\\
&=3\varepsilon^{ijab}\varepsilon^{\mu\nu\eta\pi}
\nabla_{\mu}R_{ij\nu}R_{ak\eta}R^{k}_{\phantom{k}b\pi}\label{tcd2}
\end{eqnarray}
as a fourth identity.

Let us now find the topological currents. We have that
\begin{eqnarray}
\nonumber
&\frac{1}{2}\varepsilon^{\mu\nu\pi\eta}
R^{\alpha\sigma}_{\phantom{\alpha\sigma}\mu\nu}
R_{\alpha\sigma\pi\eta}=\\
\nonumber
&=\varepsilon^{\mu\nu\pi\eta}
R_{\alpha\sigma\pi\eta}(\nabla_{\nu}R^{\alpha\sigma}_{\phantom{\alpha\sigma}\mu}
\!+\!R^{\alpha}_{\phantom{\alpha}\rho\nu}R^{\rho\sigma}_{\phantom{\rho\sigma}\mu})=\\
\nonumber
&=\varepsilon^{\mu\nu\pi\eta}R_{\alpha\sigma\pi\eta}
\nabla_{\nu}R^{\alpha\sigma}_{\phantom{\alpha\sigma}\mu}
\!+\!\varepsilon^{\mu\nu\pi\eta}R_{\alpha\sigma\pi\eta}
R^{\alpha}_{\phantom{\alpha}\rho\nu}R^{\rho\sigma}_{\phantom{\rho\sigma}\mu}=\\
\nonumber
&=\varepsilon^{\mu\nu\pi\eta}R_{\alpha\sigma\pi\eta}
\nabla_{\nu}R^{\alpha\sigma}_{\phantom{\alpha\sigma}\mu}+\\
\nonumber
&+2\varepsilon^{\mu\nu\pi\eta}(\nabla_{\eta}R_{\alpha\sigma\pi}
\!+\!R_{\alpha\kappa\eta}R^{\kappa}_{\phantom{\kappa}\sigma\pi})
R^{\alpha}_{\phantom{\alpha}\rho\nu}R^{\rho\sigma}_{\phantom{\rho\sigma}\mu}=\\
\nonumber
&=\varepsilon^{\mu\nu\pi\eta}R_{\alpha\sigma\pi\eta}
\nabla_{\nu}R^{\alpha\sigma}_{\phantom{\alpha\sigma}\mu}+\\
\nonumber
&+2\varepsilon^{\mu\nu\pi\eta}\nabla_{\eta}R_{\alpha\sigma\pi}
R^{\alpha}_{\phantom{\alpha}\rho\nu}R^{\rho\sigma}_{\phantom{\rho\sigma}\mu}=\\
\nonumber
&=\nabla_{\nu}(\varepsilon^{\mu\nu\pi\eta}R_{\alpha\sigma\pi\eta}
R^{\alpha\sigma}_{\phantom{\alpha\sigma}\mu})
\!-\!\frac{2}{3}\nabla_{\mu}(\varepsilon^{\mu\nu\eta\pi}R^{\alpha}_{\phantom{\alpha}\sigma\nu}
R^{\sigma}_{\phantom{\sigma}\kappa\eta}R^{\kappa}_{\phantom{\kappa}\alpha\pi})
\end{eqnarray}
where (\ref{tca1}, \ref{tcd1}) and $\varepsilon^{\mu\nu\pi\eta}\nabla_{\nu}R_{\alpha\sigma\pi\eta}$ were used. Consequently
\begin{eqnarray}
\nonumber
&\!\!\!\!\frac{1}{2}\varepsilon^{\mu\nu\pi\eta}
R^{\alpha\sigma}_{\phantom{\alpha\sigma}\mu\nu}
R_{\alpha\sigma\pi\eta}=\\
\nonumber
&=\nabla_{\mu}[\varepsilon^{\mu\nu\eta\pi}R^{\alpha\sigma}_{\phantom{\alpha\sigma}\nu}
(R_{\sigma\alpha\eta\pi}
\!-\!\frac{2}{3}R_{\sigma\kappa\eta}R^{\kappa}_{\phantom{\kappa}\alpha\pi})]
\end{eqnarray}
showing that such a specific combination of curvatures can always be written as the divergence of some vector. Analogously, we have
\begin{eqnarray}
\nonumber
&-\frac{1}{8}\varepsilon^{\alpha\sigma\pi\tau}\varepsilon^{\rho\omega\mu\nu}
R_{\alpha\sigma\mu\nu}R_{\pi\tau\rho\omega}=\\
\nonumber
&=\frac{1}{4}\varepsilon^{\alpha\sigma\pi\tau}\varepsilon^{\rho\omega\mu\nu}
(\nabla_{\mu}R_{\alpha\sigma\nu}
\!+\!R_{\alpha k\mu}R^{k}_{\phantom{k}\sigma\nu})R_{\pi\tau\rho\omega}=\\
\nonumber
&=\frac{1}{4}\varepsilon^{\alpha\sigma\pi\tau}\varepsilon^{\rho\omega\mu\nu}
\nabla_{\mu}R_{\alpha\sigma\nu}R_{\pi\tau\rho\omega}-\\
\nonumber
&-\frac{1}{2}\varepsilon^{\alpha\sigma\pi\tau}\varepsilon^{\rho\omega\mu\nu}
R_{\alpha k\mu}R^{k}_{\phantom{k}\sigma\nu}(\nabla_{\rho}R_{\pi\tau\omega}
\!+\!R_{\pi i\rho}R^{i}_{\phantom{i}\tau\omega})=\\
\nonumber
&=\frac{1}{4}\varepsilon^{\alpha\sigma\pi\tau}\varepsilon^{\rho\omega\mu\nu}
\nabla_{\mu}R_{\alpha\sigma\nu}R_{\pi\tau\rho\omega}-\\
\nonumber
&-\frac{1}{2}\varepsilon^{\alpha\sigma\pi\tau}\varepsilon^{\rho\omega\mu\nu}
R_{\alpha k\mu}R^{k}_{\phantom{k}\sigma\nu}\nabla_{\rho}R_{\pi\tau\omega}=\\
\nonumber
&=\frac{1}{4}\nabla_{\mu}(\varepsilon^{\alpha\sigma\pi\tau}\varepsilon^{\rho\omega\mu\nu}
R_{\alpha\sigma\nu}R_{\pi\tau\rho\omega})-\\
\nonumber
&-\frac{1}{6}\nabla_{\mu}(\varepsilon^{ijab}\varepsilon^{\mu\nu\eta\pi}
R_{ij\nu}R_{ak\eta}R^{k}_{\phantom{k}b\pi})
\end{eqnarray}
in which (\ref{tca2}, \ref{tcd2}) and the Jacobi-Bianchi identity were used. Hence
\begin{eqnarray}
\nonumber
&-\frac{1}{8}\varepsilon^{\alpha\sigma\pi\tau}\varepsilon^{\rho\omega\mu\nu}
R_{\alpha\sigma\mu\nu}R_{\pi\tau\rho\omega}=\\
\nonumber
&=\nabla_{\mu}[\frac{1}{4}\varepsilon^{\mu\nu\rho\omega}\varepsilon^{\alpha\sigma\pi\tau}
R_{\alpha\sigma\nu}(R_{\pi\tau\rho\omega}
\!-\!\frac{2}{3}R_{\pi k\rho}R^{k}_{\phantom{k}\tau\omega})]
\end{eqnarray}
also being a combination of curvatures written as a vector divergence.

When a combination of curvatures can be written as the divergence of a vector, that combination of curvature is called characteristic class and that vector is said to be its topological current.

In summary, the Euler characteristic class
\begin{eqnarray}
\begin{tabular}{|c|}
\hline\\
\ \ $-\frac{1}{4}\varepsilon^{\rho\omega\mu\nu}R_{\alpha\sigma\mu\nu}
F^{\alpha\sigma}_{\phantom{\alpha\sigma}\rho\omega}\!=\!\nabla_{\mu}G^{\mu}
\label{divvecG}$\ \ \ \ \\ \\
\hline
\end{tabular}
\end{eqnarray}
has the topological current
\begin{eqnarray}
\begin{tabular}{|c|}
\hline\\
\ \ $G^{\mu}\!=\!-\frac{1}{2}\varepsilon^{\mu\nu\eta\pi}F^{\alpha}_{\phantom{\alpha}\sigma\nu}
(R^{\sigma}_{\phantom{\sigma}\alpha\eta\pi}\!+\!\frac{2}{3}F^{\sigma}_{\phantom{\sigma}\kappa\eta}
F^{\kappa}_{\phantom{\kappa}\alpha\pi})\label{vecG}$\ \ \ \ \\ \\
\hline
\end{tabular}
\end{eqnarray}
while the Pontryagin characteristic class
\begin{eqnarray}
\begin{tabular}{|c|}
\hline\\
\ \ $\frac{1}{4}\varepsilon^{\mu\nu\pi\eta}R^{\alpha\sigma}_{\phantom{\alpha\sigma}\mu\nu}
R_{\alpha\sigma\pi\eta}\!=\!\nabla_{\mu}K^{\mu}\label{divvecK}$\ \ \ \ \\ \\
\hline
\end{tabular}
\end{eqnarray}
has the topological current
\begin{eqnarray}
\begin{tabular}{|c|}
\hline\\
\ \ $K^{\mu}\!=\!\frac{1}{2}\varepsilon^{\mu\nu\eta\pi}R^{\alpha}_{\phantom{\alpha}\sigma\nu}
(R^{\sigma}_{\phantom{\sigma}\alpha\eta\pi}\!-\!\frac{2}{3}R^{\sigma}_{\phantom{\sigma}\kappa\eta}
R^{\kappa}_{\phantom{\kappa}\alpha\pi})\label{vecK}$\ \ \ \ \\ \\
\hline
\end{tabular}
\end{eqnarray}
and these are valid as general geometric constructions.

The importance of the topological currents is in the fact that they enter through a divergence in the volume integral that would constitute an action, and as such the variational derivative of a characteristic class is always a surface term. Therefore, it is a topological invariant.

It is possible to demonstrate, by using identity (\ref{ee}), that the Euler characteristic class is equivalently given by
\begin{eqnarray}
\begin{tabular}{|c|}
\hline\\
\ \ $\frac{1}{2}\left(R^{\alpha\nu\mu\rho}R_{\alpha\nu\mu\rho}
\!-\!4R^{\alpha\mu}R_{\alpha\mu}\!+\!R^{2}\right)\!\equiv\!\nabla_{\mu}G^{\mu}
\label{GBid}$\ \ \ \ \\ \\
\hline
\end{tabular}
\end{eqnarray}
called \emph{Gauss-Bonnet identity}.

This form will be particularly important for the dynamics.

Also important for the dynamics are the contractions of (\ref{JB}): in a first contraction we get
\begin{eqnarray}
\begin{tabular}{|c|}
\hline\\
\ \ $\nabla_{\alpha}C^{\alpha\nu\pi\sigma}\!=\!\frac{1}{2}\nabla^{[\pi}R^{\sigma]\nu}
\!+\!\frac{1}{12}\nabla^{[\sigma}Rg^{\pi]\nu}\label{JBconf}$\ \ \ \ \\ \\
\hline
\end{tabular}
\end{eqnarray}
where in fully-contracted form
\begin{eqnarray}
\begin{tabular}{|c|}
\hline\\
\ \ $\nabla_{\mu}(R^{\mu\nu}-\frac{1}{2}Rg^{\mu\nu})\!\equiv\!0\label{JBfull}$\ \ \ \ \\ \\
\hline
\end{tabular}
\end{eqnarray}
valid as general identities.

We now have all we need to develop the dynamical content.
\section{Re-normalizable field equations}\label{FE}
From a purely physical point of view, one can assume several principles to guide the setting of the dynamical action.

One that is very important is that field equations should be taken at the least-order differential that is allowed: this is because the higher is the order of derivatives in a field equation the higher is the number of integrations needed to get its solutions, then the larger is the number of integration constants necessary to have the solution fixed, with consequent weakening of predictive strength. Maximal prediction is therefore ensured by least-order differential field equations.

However, when this principle is implemented, the Lagrangian for the spacetime metric is not necessarily the correct one.

In fact, in considering the spacetime as a dynamical object, that is building the Lagrangian with derivatives of the metric tensor, the first problem is that the the covariant derivatives of the metric tensor are zero identically. Taking instead partial derivatives of the metric tensor results in taking the symmetric connection, which is not a tensor. The first possible object is the curvature tensor.

At the minimal order, the Lagrangian would be
\begin{eqnarray}
&\mathscr{L}_{\mathrm{metric}}\!=\!2\Lambda\!+\!R
\label{leastorddiff}
\end{eqnarray}
where $\Lambda$ is a constant: this is the well known Einstein theory. It results into a theory of gravity that explains all effects in the universe that we have observed, at least so far. Nevertheless, from a purely theoretical perspective, this theory breaks another principle that seems very much confirmed experimentally, that is re-normalizability.

We will not discuss re-normalizability here because it is a concept well explained in all field theory books.

What we will say is that if this principle is implemented, then the Lagrangian needs to be written in such a way that the leading dynamical term must have the inverse dimension of the spacetime, so in our case it must be of order of a length to the power of minus four.

Lagrangian (\ref{leastorddiff}) being of order $l^{-2}$ is not re-normalizable.

The re-normalizable Lagrangian must have terms of order $l^{-4}$ and so it has to have two curvatures: such a Lagrangian is therefore
\begin{eqnarray}
&\!\!\!\!\!\!\!\!\mathscr{L}_{\mathrm{metric}}\!=\!2\Lambda\!+\!R\!+\!\frac{1}{2}aR^{2}\!+\! \frac{1}{2}bR^{\alpha\nu}R_{\alpha\nu}\!+\!\frac{1}{2}cR^{\alpha\nu\pi\sigma}R_{\alpha\nu\pi\sigma}
\label{renorm}
\end{eqnarray}
and it is indeed re-normalizable.\footnote{K. S. Stelle, \textit{Phys. Rev. D} \textbf{16}, 953 (1977).}

Now, it is straightforward to see that
\begin{eqnarray}
\nonumber
&C_{\alpha\nu\pi\sigma}C^{\alpha\nu\pi\sigma}\!=\!R_{\alpha\nu\pi\sigma}R^{\alpha\nu\pi\sigma}
\!-\!2R_{\alpha\nu}R^{\alpha\nu}\!+\!\frac{1}{3}R^{2}
\end{eqnarray}
and because of (\ref{GBid}) the above becomes
\begin{eqnarray}
\nonumber
&C_{\alpha\nu\pi\sigma}C^{\alpha\nu\pi\sigma}\!=\!2R^{\alpha\mu}R_{\alpha\mu}
\!-\!\frac{2}{3}R^{2}\!+\!2\nabla_{\mu}G^{\mu}
\end{eqnarray}
so that
\begin{eqnarray}
\nonumber
&\mathscr{L}_{\mathrm{metric}}\!=\!2\Lambda\!+\!R\!+\!\frac{1}{6}(3a\!+\!b\!+\!c)R^{2}
\!+\!\frac{1}{4}(b\!+\!4c)C_{\alpha\nu\pi\sigma}C^{\alpha\nu\pi\sigma}
\end{eqnarray}
up to the term $\nabla_{\mu}G^{\mu}$ which is irrelevant in the Lagrangian. Because all constants are still undetermined, we re-scale them to
\begin{eqnarray}
&\mathscr{L}_{\mathrm{metric}}\!=\!2\Lambda\!+\!R\!+\!\frac{1}{2}aR^{2}
\!+\!\frac{1}{2}bC_{\alpha\nu\pi\sigma}C^{\alpha\nu\pi\sigma}
\label{contin}
\end{eqnarray}
as the re-normalizable Lagrangian. Notice that arguments of continuity would have led to the very same Lagrangian.\footnote{Luca Fabbri, \textit{Int. J. Geom. Meth. Mod. Phys.} \textbf{12}, 1550099 (2015).}

So, what is the principle that determines the fundamental structure of the Lagrangian? Could it be at the least-order derivative or must it be re-normalizable (i.e. continuous)? We do not know. But what we can do is to assume it be re-normalizable, because in this case, if the dynamics of nature is recognized to be set at the least-order derivative after all, it will suffice to set the constants $a$ and $b$ to zero.

In view of this, we will therefore fix the Lagrangian to be
\begin{eqnarray}
\begin{tabular}{|c|}
\hline\\
$\mathscr{L}_{\mathrm{metric}}\!=\!2\Lambda\!+\!R\!+\!\frac{1}{2}aR^{2}
\!+\!\frac{1}{2}bC_{\alpha\nu\pi\sigma}C^{\alpha\nu\pi\sigma}$\\ \\
\hline
\end{tabular}
\end{eqnarray}
where the term $\Lambda$ is known as cosmological constant, the term $R$ gives rise to the minimal Einstein theory, the term in $a$ would give rise to the re-normalizable completion of Einstein theory, while the term in $b$ would instead give rise to re-normalizable tidal effects that are found only in conformal theories to be related to the shear of the geometry.

For torsion least-order derivative or re-normalizability would lead to the same Lagrangian. Setting $\nabla_{[\mu}W_{\nu]}\!\equiv\!\partial_{[\mu}W_{\nu]}\!:=\!(\partial W)_{\mu\nu}$ it is
\begin{eqnarray}
\begin{tabular}{|c|}
\hline\\
$\mathscr{L}_{\mathrm{torsion}}\!=\!-\frac{1}{2}M^{2}W^{\nu}W_{\nu}
\!+\!\frac{1}{4}(\partial W)_{\alpha\nu}(\partial W)^{\alpha\nu}$\\ \\
\hline
\end{tabular}
\end{eqnarray}
where $M$ is the mass of the torsion axial-vector.

For the gauge field we have the well known
\begin{eqnarray}
\begin{tabular}{|c|}
\hline\\
$\mathscr{L}_{\mathrm{gauge}}\!=\!\frac{1}{4}F_{\alpha\nu}F^{\alpha\nu}$\\ \\
\hline
\end{tabular}
\end{eqnarray}
as the most general compatible with gauge invariance.

The geometric Lagrangian is therefore
\begin{eqnarray}
\begin{tabular}{|c|}
\hline\\
$\mathscr{L}_{\mathrm{geometry}}\!=\!\frac{1}{2}bC^{2}\!+\!\frac{1}{2}aR^{2}\!+\!R\!+\!2\Lambda+$\\
$+\frac{1}{4}(\partial W)^{2}\!-\!\frac{1}{2}M^{2}W^{2}\!+\!\frac{1}{4}F^{2}$\\ \\
\hline
\end{tabular}
\end{eqnarray}
where we shorted the notation with squares having evident meaning.

The material Lagrangian is
\begin{eqnarray}
\begin{tabular}{|c|}
\hline\\
$\mathscr{L}_{\mathrm{spinor}}\!=\!\mathscr{L}_{\mathrm{matter}}\!=\!
-\frac{i}{2}(\overline{\psi}\boldsymbol{\gamma}^{\mu}\boldsymbol{\nabla}_{\mu}\psi
\!-\!\boldsymbol{\nabla}_{\mu}\overline{\psi}\boldsymbol{\gamma}^{\mu}\psi)+$\\
$+XW_{\mu}\overline{\psi}\boldsymbol{\gamma}^{\mu}\boldsymbol{\pi}\psi
\!+\!m\overline{\psi}\psi$\\ \\
\hline
\end{tabular}
\end{eqnarray}
where $X$ is the spin-torsion coupling constant and $m$ the mass of the spinor field. This is the most complete Lagrangian that is at the same time least-order derivative and re-normalizable.

Finally, the full Lagrangian is
\begin{eqnarray}
\!\!\!\!\begin{tabular}{|c|}
\hline\\
$\mathscr{L}\!=\!\frac{1}{2}bC^{2}\!+\!\frac{1}{2}aR^{2}\!+\!R\!+\!2\Lambda
\!+\!\frac{1}{4}(\partial W)^{2}\!-\!\frac{1}{2}M^{2}W^{2}\!+\!\frac{1}{4}F^{2}-$\\
$-\frac{i}{2}(\overline{\psi}\boldsymbol{\gamma}^{\mu}\boldsymbol{\nabla}_{\mu}\psi
\!-\!\boldsymbol{\nabla}_{\mu}\overline{\psi}\boldsymbol{\gamma}^{\mu}\psi)
\!+\!XW_{\mu}S^{\mu}\!+\!m\Phi$\\ \\
\hline
\end{tabular}
\end{eqnarray}
where spinor bilinears have been used.

The above Lagrangian can now undergo variation.

Varying the different fields to obtain the corresponding field equations, however, is a process that is well known, found in several textbooks, so we are not going to repeat it here. We will give the result.

After this variation, we obtain the \emph{metric field equations}
\begin{eqnarray}
\begin{tabular}{|c|}
\hline\\
$b(2\nabla_{\alpha}\nabla_{\pi}C^{\alpha\mu\pi\nu}\!+\!R_{\alpha\pi}C^{\alpha\mu\pi\nu})+$\\
$+a(g^{\mu\nu}\nabla^{2}R\!-\!\nabla^{\mu}\nabla^{\nu}R
\!+\!RR^{\mu\nu}\!-\!\frac{1}{4}R^{2}g^{\mu\nu})+$\\
$+R^{\mu\nu}\!-\!\frac{1}{2}Rg^{\mu\nu}\!-\!\Lambda g^{\mu\nu}=\frac{1}{2}T^{\mu\nu}\label{metricfe}$\\ \\
\hline
\end{tabular}
\end{eqnarray}
as well as the \emph{torsion field equations}
\begin{eqnarray}
\begin{tabular}{|c|}
\hline\\
\ \ $\nabla_{\rho}(\partial W)^{\rho\mu}\!+\!M^{2}W^{\mu}\!=\!XS^{\mu}
\label{torsionfe}$\ \ \ \ \\ \\
\hline
\end{tabular}
\end{eqnarray}
together with the \emph{gauge field equations}
\begin{eqnarray}
\begin{tabular}{|c|}
\hline\\
$\nabla_{\sigma}F^{\sigma\mu}\!=\!J^{\mu}
\label{gaugefe}$\\ \\
\hline
\end{tabular},
\end{eqnarray}
where the \emph{symmetric energy density tensor}\index{Energy} is
\begin{eqnarray}
\begin{tabular}{|c|}
\hline\\
\ $T^{\mu\nu}\!=\!\frac{1}{4}F^{2}g^{\mu\nu}\!-\!F^{\mu\alpha}\!F^{\nu}_{\phantom{\nu}\alpha}+$\\
$+\frac{1}{4}(\partial W)^{2}g^{\mu\nu}
\!-\!(\partial W)^{\nu\alpha}(\partial W)^{\mu}_{\phantom{\mu}\alpha}+$\\
$+M^{2}(W^{\mu}W^{\nu}\!-\!\frac{1}{2}W^{2}g^{\mu\nu})+$\\
$+\frac{i}{4}(\overline{\psi}\boldsymbol{\gamma}^{\mu}\boldsymbol{\nabla}^{\nu}\psi
\!-\!\boldsymbol{\nabla}^{\nu}\overline{\psi}\boldsymbol{\gamma}^{\mu}\psi+$\\
$+\overline{\psi}\boldsymbol{\gamma}^{\nu}\boldsymbol{\nabla}^{\mu}\psi
\!-\!\boldsymbol{\nabla}^{\mu}\overline{\psi}\boldsymbol{\gamma}^{\nu}\psi)-$\\
$-\frac{1}{2}X(W^{\nu}S^{\mu}\!+\!W^{\mu}S^{\nu})
\label{spinorenergy}$\ \ \\ \\
\hline
\end{tabular}
\end{eqnarray}
while the \emph{spin density axial-vector}\index{Spin} is
\begin{eqnarray}
\begin{tabular}{|c|}
\hline\\
\ $S^{\mu}\!=\!\overline{\psi}\boldsymbol{\gamma}^{\mu}\boldsymbol{\pi}\psi
\label{spinorspin}$\ \ \\ \\
\hline
\end{tabular}
\end{eqnarray}
and the \emph{current density vector}\index{Current} is
\begin{eqnarray}
\begin{tabular}{|c|}
\hline\\
\ $J^{\mu}\!=\!q\overline{\psi}\boldsymbol{\gamma}^{\mu}\psi
\label{spinorcurrent}$\ \ \\ \\
\hline
\end{tabular}:
\end{eqnarray}
they come alongside to the \emph{spinor field equations}\index{Spinor Equations}
\begin{eqnarray}
\begin{tabular}{|c|}
\hline\\
\ $i\boldsymbol{\gamma}^{\mu}\boldsymbol{\nabla}_{\mu}\psi
\!-\!XW_{\mu}\boldsymbol{\gamma}^{\mu}\boldsymbol{\pi}\psi\!-\!m\psi\!=\!0
\label{spinorfe}$\ \ \\ \\
\hline
\end{tabular}
\end{eqnarray}
as the full system of field equations.

We must notice that the discrete operation of charge conjugation given by $q\!\rightarrow\!-q$ and $\psi\!\rightarrow\!i\boldsymbol{\gamma}^{2}\psi^{\ast}$ is not a symmetry: this is clear from the fact that if, beside $J^{a}\!\rightarrow\!-J^{a}$, we have also the two transformations $S^{\alpha\nu\sigma}\!\rightarrow\!-S^{\alpha\nu\sigma}$ and $T^{\alpha\nu}\!\rightarrow\!-T^{\alpha\nu}$, then torsion and metric field equations will not be invariant. Hence, charge conjugation might well happen to be a symmetry for the spinorial field equation in presence of gauge fields alone, but when the full system of field equations is in consideration then such a symmetry fails. However, we also recall to the reader that, in section (\ref{polarform}), we saw that $\psi\!\rightarrow\!\boldsymbol{\pi}\psi$ is also a possible discrete transformation. On the other hand, the spinor field equation is linear in the mass term, so that one may wonder what would happen if the switch $m\!\rightarrow\!-m$ were imposed. The fact is that the combined $m\!\rightarrow\!-m$ and $\psi\!\rightarrow\!\boldsymbol{\pi}\psi$ discrete transformation is indeed a symmetry for the whole system of field equations. This invariance was discussed by Barut and Ziino\footnote{A. O. Barut, G. Ziino, \textit{Mod. Phys. Lett. A} \textbf{8}, 1011 (1993).} as a possible matter/antimatter duality.

It is fundamental to notice that the spinorial covariant derivative of the spinor field, whose index is a coordinate index, would never have been linked to the gamma matrix, whose index is a Lorentz index, if it were not for the existence of the tetrad fields, which we could exploit due to the fact that they have both types of indices. Such a role of the tetrads, linking spinorial covariant derivative of the spinor field and gamma matrices, is the reason why in some contexts the tetrads are said to constitute the soldering between geometry and matter.
\section{Conservation laws}\label{conlaw}
In the previous section we have given the field equations connecting the various elements of the geometry to their material counterparts, obtained by varying the Lagrangian with respect to the fundamental fields. In particular, the metric field equations were obtained by varying with respect to the metric, and this is the reason why they resulted in a form that was symmetric in the two indices. However, the previous section also ended with a comment about the necessity of tetrads, which can be thought of square roots of the metric, so that one might be led to ask what would have happened if we varied the Lagrangian with respect to the tetrads fields. The answer is that we would have obtained the same field equations, but in non-symmetric form. These two forms, on the other hand, must be equivalent, if physical fields are to be dynamically well-defined. What this means is that the antisymmetric part of the non-symmetric field equations must be redundant, encoded somehow in some other field equation. This field equation is that of spin. What we are going to show in this section is that the antisymmetric part of the energy density is indeed the divergence of some object that can be tied to the spin density.

We start defining the \emph{completely antisymmetric spin density tensor}
\begin{eqnarray}
\begin{tabular}{|c|}
\hline\\
\ \ $S^{\rho\alpha\sigma}\!=\!\frac{i}{4}\overline{\psi}\{\boldsymbol{\gamma}^{\rho},\boldsymbol{\sigma}^{\alpha\sigma}\}\psi$\ \ \ \ \\ \\
\hline
\end{tabular}
\end{eqnarray}
and the \emph{non-symmetric energy density tensor}
\begin{eqnarray}
\begin{tabular}{|c|}
\hline\\
\ \ $E^{\mu\nu}\!=\!\frac{1}{4}F^{2}g^{\mu\nu}\!-\!F^{\mu\alpha}\!F^{\nu}_{\phantom{\nu}\alpha}+$\\
$+\frac{1}{4}(\partial W)^{2}g^{\mu\nu}
\!-\!(\partial W)^{\nu\alpha}(\partial W)^{\mu}_{\phantom{\mu}\alpha}+$\\
$+M^{2}(W^{\mu}W^{\nu}\!-\!\frac{1}{2}W^{2}g^{\mu\nu})+$\\
$+\frac{i}{2}(\overline{\psi}\boldsymbol{\gamma}^{\mu}\boldsymbol{\nabla}^{\nu}\psi
\!-\!\boldsymbol{\nabla}^{\nu}\overline{\psi}\boldsymbol{\gamma}^{\mu}\psi)\!-\!XW^{\nu}S^{\mu}$\ \ \ \ \\ \\
\hline
\end{tabular}:
\end{eqnarray}
these two definitions are those we would have obtained if we varied with respect to connection and tetrads kept as independent fields, but we have $S^{\rho\alpha\sigma}\!=\!-\frac{1}{4}S_{\mu}\varepsilon^{\mu\rho\alpha\sigma}$ and $T^{\mu\nu}\!=\!\frac{1}{2}(E^{\mu\nu}+E^{\nu\mu})$ so that some tie is expected. Because the two definitions of spin are just the dual of one another we have used the same letter with no confusion. For the energy, the letter $T$ is symmetric left-right while the letter $E$ is not, and they were chosen like this as a mnemonic tool to help the reader remember that $T$ is symmetric in its indices while $E$ is not.

With these definitions, we can easily see that
\begin{eqnarray}
\nonumber
&\nabla_{\rho}S^{\rho\alpha\sigma}\!=\!\frac{i}{4}\boldsymbol{\nabla}_{\rho}\overline{\psi}\{\boldsymbol{\gamma}^{\rho},\boldsymbol{\sigma}^{\alpha\sigma}\}\psi
\!+\!\frac{i}{4}\overline{\psi}\{\boldsymbol{\gamma}^{\rho},\boldsymbol{\sigma}^{\alpha\sigma}\}\boldsymbol{\nabla}_{\rho}\psi=\\
\nonumber
&=\frac{i}{2}\boldsymbol{\nabla}_{\rho}\overline{\psi}\boldsymbol{\gamma}^{\rho}\boldsymbol{\sigma}^{\alpha\sigma}\psi
\!+\!\frac{i}{4}\boldsymbol{\nabla}_{\rho}\overline{\psi}[\boldsymbol{\sigma}^{\alpha\sigma},\boldsymbol{\gamma}^{\rho}]\psi+\\
\nonumber
&+\frac{i}{4}\overline{\psi}[\boldsymbol{\gamma}^{\rho},\boldsymbol{\sigma}^{\alpha\sigma}]\boldsymbol{\nabla}_{\rho}\psi
\!+\!\frac{i}{2}\overline{\psi}\boldsymbol{\sigma}^{\alpha\sigma}\boldsymbol{\gamma}^{\rho}\boldsymbol{\nabla}_{\rho}\psi
\end{eqnarray}
after having re-arranged the anticommutator into a commutator. With identity (\ref{comm3}), and employing (\ref{spinorfe}), we reach
\begin{eqnarray}
\nonumber
&\!\!\!\!\nabla_{\rho}S^{\rho\alpha\sigma}\!=\!
\frac{i}{4}(\overline{\psi}\boldsymbol{\gamma}^{\sigma}\boldsymbol{\nabla}^{\alpha}\psi
\!-\!\boldsymbol{\nabla}^{\alpha}\overline{\psi}\boldsymbol{\gamma}^{\sigma}\psi
\!+\!\boldsymbol{\nabla}^{\sigma}\overline{\psi}\boldsymbol{\gamma}^{\alpha}\psi
\!-\!\overline{\psi}\boldsymbol{\gamma}^{\alpha}\boldsymbol{\nabla}^{\sigma}\psi)+\\
\nonumber
&+\frac{1}{2}X(W^{\sigma}S^{\alpha}\!-\!W^{\alpha}S^{\sigma})
\end{eqnarray}
which is just
\begin{eqnarray}
\nonumber
&\nabla_{\rho}S^{\rho\alpha\sigma}\!=\!\frac{1}{2}E^{[\sigma\alpha]}
\end{eqnarray}
as the link between the antisymmetric part of the energy density and the divergence of the dual of the spin density we talked about.

Then, we can write
\begin{eqnarray}
\nonumber
&E^{\mu\nu}\!\equiv\!\frac{1}{2}(E^{\mu\nu}\!+\!E^{\nu\mu})
\!+\!\frac{1}{2}(E^{\mu\nu}\!-\!E^{\nu\mu})
\!=\!T^{\mu\nu}\!-\!\nabla_{\rho}S^{\rho\mu\nu}
\end{eqnarray}
and therefore
\begin{eqnarray}
\nonumber
&T^{\mu\nu}\!=\!E^{\mu\nu}\!+\!\nabla_{\rho}S^{\rho\mu\nu}
\end{eqnarray}
after a little re-arrangement. Taking the divergence of both sides gives
\begin{eqnarray}
\nonumber
&\nabla_{\mu}T^{\mu\nu}\!=\!\nabla_{\mu}E^{\mu\nu}\!+\!\nabla_{\mu}\nabla_{\rho}S^{\rho\mu\nu}
\end{eqnarray}
and considering that
\begin{eqnarray}
\nonumber
&\nabla_{\mu}\nabla_{\rho}S^{\rho\mu\nu}
\!=\!-\frac{1}{2}[\nabla_{\rho},\nabla_{\mu}]S^{\rho\mu\nu}\!\equiv\!0
\end{eqnarray}
because of (\ref{metriccommutator}), we conclude that
\begin{eqnarray}
\nonumber
&\nabla_{\mu}T^{\mu\nu}\!=\!\nabla_{\mu}E^{\mu\nu}
\end{eqnarray}
showing that the validity of a conservation law for one energy would ensure that of the other. This is called Belinfante mechanism: when the energy is not symmetric adding the divergence of the spin makes it symmetric, while maintaining the validity of the conservation law.

To check the conservation law of the energy density, it is enough to check it for only one of the two forms. Surprisingly, it is easiest to check it for the less simple object, the non-symmetric energy density tensor. This is done straightforwardly by taking $E^{\mu\nu}$ and computing its divergence with respect to the first index, getting
\begin{eqnarray}
\nonumber
&\nabla_{\mu}E^{\mu\nu}\!=\!\frac{1}{2}(\nabla^{\nu}F^{\alpha\pi}
\!+\!\nabla^{\pi}F^{\nu\alpha}\!+\!\nabla^{\alpha}F^{\pi\nu})F_{\alpha\pi}
\!-\!\nabla_{\mu}F^{\mu\alpha}\!F^{\nu}_{\phantom{\nu}\alpha}+\\
\nonumber
&+\frac{1}{2}[\nabla^{\nu}(\partial W)^{\mu\alpha}\!+\!\nabla^{\mu}(\partial W)^{\alpha\nu}
\!+\!\nabla^{\alpha}(\partial W)^{\nu\mu}](\partial W)_{\mu\alpha}-\\
\nonumber
&-(\partial W)^{\nu\alpha}[\nabla_{\mu}(\partial W)^{\mu}_{\phantom{\mu}\alpha}
\!+\!M^{2}W_{\alpha}]\!+\!M^{2}\nabla_{\mu}W^{\mu}W^{\nu}+\\
\nonumber
&+\frac{1}{2}(i\boldsymbol{\nabla}_{\mu}\overline{\psi}
\boldsymbol{\gamma}^{\mu}\boldsymbol{\nabla}^{\nu}\psi
\!+\!i\overline{\psi}
\boldsymbol{\gamma}_{\mu}\boldsymbol{\nabla}^{\nu}\boldsymbol{\nabla}^{\mu}\psi
\!+\!i\overline{\psi}\boldsymbol{\gamma}_{\mu}
[\boldsymbol{\nabla}^{\mu},\boldsymbol{\nabla}^{\nu}]\psi-\\
\nonumber
&-i[\boldsymbol{\nabla}^{\mu},\boldsymbol{\nabla}^{\nu}]\overline{\psi}
\boldsymbol{\gamma}_{\mu}\psi
\!-\!i\boldsymbol{\nabla}^{\nu}\boldsymbol{\nabla}^{\mu}\overline{\psi}
\boldsymbol{\gamma}_{\mu}\psi
\!-\!\boldsymbol{\nabla}^{\nu}\overline{\psi}
i\boldsymbol{\gamma}^{\mu}\boldsymbol{\nabla}_{\mu}\psi)-\\
\nonumber
&-X\nabla_{\mu}W^{\nu}S^{\mu}
\!-\!XW^{\nu}\nabla_{\mu}S^{\mu}
\end{eqnarray}
after a few algebraic re-arrangements and having re-built the commutators. Using now for $F_{\mu\nu}$ the Cauchy identity (\ref{cauchy}) and for $(\partial W)_{\mu\nu}$ the analogous identity, as well as the commutator (\ref{spinorcommutator}) with (\ref{curvstrengdec}), we get the simplifications
\begin{eqnarray}
\nonumber
&\nabla_{\mu}E^{\mu\nu}
\!=\!(\nabla_{\mu}F^{\mu}_{\phantom{\mu}\alpha}\!-\!J_{\alpha})F^{\alpha\nu}-\\
\nonumber
&-(\partial W)^{\nu\alpha}[\nabla_{\mu}(\partial W)^{\mu}_{\phantom{\mu}\alpha}
\!+\!M^{2}W_{\alpha}]+\\
\nonumber
&+(M^{2}\nabla_{\mu}W^{\mu}\!-\!X\nabla_{\mu}S^{\mu})W^{\nu}+\\
\nonumber
&+\frac{1}{2}(i\boldsymbol{\nabla}_{\mu}\overline{\psi}
\boldsymbol{\gamma}^{\mu}\boldsymbol{\nabla}^{\nu}\psi
\!+\!i\overline{\psi}
\boldsymbol{\gamma}_{\mu}\boldsymbol{\nabla}^{\nu}\boldsymbol{\nabla}^{\mu}\psi-\\
\nonumber
&-i\boldsymbol{\nabla}^{\nu}\boldsymbol{\nabla}^{\mu}\overline{\psi}
\boldsymbol{\gamma}_{\mu}\psi
\!-\!\boldsymbol{\nabla}^{\nu}\overline{\psi}
i\boldsymbol{\gamma}^{\mu}\boldsymbol{\nabla}_{\mu}\psi)
\!-\!X\nabla_{\mu}W^{\nu}S^{\mu}
\end{eqnarray}
having also used the fact that $R^{\rho\pi\mu\nu}S_{\rho\pi\mu}\!=\!0$: using the torsion and gauge field equations (\ref{torsionfe}-\ref{gaugefe}), as well as the spinor field equations (\ref{spinorfe}), we eventually arrive at
\begin{eqnarray}
\nonumber
&\nabla_{\mu}E^{\mu\nu}\!=\!0
\end{eqnarray}
showing that the energy conservation law is in fact satisfied.

With analogous manipulations, one can see that
\begin{eqnarray}
\nonumber
&\nabla_{\rho}J^{\rho}\!=\!q\boldsymbol{\nabla}_{\rho}\overline{\psi}\boldsymbol{\gamma}^{\rho}\psi
\!+\!q\overline{\psi}\boldsymbol{\gamma}^{\rho}\boldsymbol{\nabla}_{\rho}\psi=\\
\nonumber
&=iqXW_{\mu}\overline{\psi}\boldsymbol{\gamma}^{\mu}\boldsymbol{\pi}\psi
\!+\!iqm\overline{\psi}\psi
\!-\!iqXW_{\mu}\overline{\psi}\boldsymbol{\gamma}^{\mu}\boldsymbol{\pi}\psi
\!-\!iqm\overline{\psi}\psi\!=\!0
\end{eqnarray}
where the spinor field equations (\ref{spinorfe}) were again used. Thus
\begin{eqnarray}
\nonumber
&\nabla_{\rho}J^{\rho}\!=\!0
\end{eqnarray}
showing that also the current conservation law is satisfied.

This conservation law, here above inferred from the spinor field equations, can also be obtained from the gauge field equations due to the fact that the divergence of (\ref{gaugefe}) reads
\begin{eqnarray}
\nonumber
&\nabla_{\mu}J^{\mu}\!=\!\nabla_{\mu}\nabla_{\sigma}F^{\sigma\mu}
\!\equiv\!\frac{1}{2}[\nabla_{\mu},\nabla_{\sigma}]F^{\sigma\mu}:
\end{eqnarray}
because of (\ref{metriccommutator}), one can see that $[\nabla_{\mu},\nabla_{\sigma}]F^{\sigma\mu}\!=\!0$ and therefore
\begin{eqnarray}
\nonumber
&\nabla_{\mu}J^{\mu}\!=\!0
\end{eqnarray}
which is the conservation law above.

An analogous compatibility between matter and geometry follows from recovering the conservation law of the energy density from the metric field equations: taking the divergence of (\ref{metricfe}) gives
\begin{eqnarray}
\nonumber
&b(2\nabla_{\mu}\nabla_{\alpha}\nabla_{\pi}C^{\alpha\mu\pi\nu}
\!+\!\nabla_{\mu}R_{\alpha\pi}C^{\alpha\mu\pi\nu}
\!+\!R_{\alpha\pi}\nabla_{\mu}C^{\alpha\mu\pi\nu})+\\
\nonumber
&+a(\nabla^{\nu}\nabla^{2}R\!-\!\nabla^{2}\nabla^{\nu}R
\!+\!\nabla_{\mu}RR^{\mu\nu}\!+\!R\nabla_{\mu}R^{\mu\nu}
\!-\!\frac{1}{4}\nabla^{\nu}R^{2})+\\
\nonumber
&+\nabla_{\mu}(R^{\mu\nu}\!-\!\frac{1}{2}Rg^{\mu\nu})=\frac{1}{2}\nabla_{\mu}T^{\mu\nu}
\end{eqnarray}
so that using now (\ref{JBfull}) we get
\begin{eqnarray}
\nonumber
&\!\!b(2\nabla_{\mu}\nabla_{\alpha}\nabla_{\pi}C^{\alpha\mu\pi\nu}
\!+\!\nabla_{\mu}R_{\alpha\pi}C^{\alpha\mu\pi\nu}
\!-\!R_{\alpha\pi}\nabla_{\mu}C^{\mu\alpha\pi\nu})+\\
\nonumber
&+a(\nabla^{\nu}\nabla^{2}R\!-\!\nabla^{2}\nabla^{\nu}R
\!+\!\nabla_{\mu}RR^{\mu\nu})=\frac{1}{2}\nabla_{\mu}T^{\mu\nu}
\end{eqnarray}
in which many terms can be collected into commutators. After this is done, and the commutators computed with (\ref{metriccommutator}), we get
\begin{eqnarray}
\nonumber
&\!\!\!\!b(\nabla_{\rho}C^{\rho\sigma\alpha\mu}R^{\nu}_{\phantom{\nu}\sigma\mu\alpha}
\!-\!R_{\sigma\mu}\nabla_{\rho}C^{\rho\sigma\mu\nu}
\!+\!\nabla_{\mu}R_{\alpha\pi}C^{\alpha\mu\pi\nu})\!=\!\frac{1}{2}\nabla_{\mu}T^{\mu\nu}
\end{eqnarray}
and employing (\ref{JBconf}) gives
\begin{eqnarray}
\nonumber
&0\!=\!\nabla_{\mu}T^{\mu\nu}
\end{eqnarray}
where also (\ref{conformal}) was used. Therefore
\begin{eqnarray}
\nonumber
&\nabla_{\mu}E^{\mu\nu}\!=\!\nabla_{\mu}T^{\mu\nu}\!=\!0
\end{eqnarray}
as the conservation law seen above.

Summarizing, the torsion-spin, metric-energy and gauge-current field equations (\ref{torsionfe}, \ref{spinorspin}), (\ref{metricfe}, \ref{spinorenergy}) and (\ref{gaugefe}, \ref{spinorcurrent}) are compatible with the spinor field equations (\ref{spinorfe}) in the sense that they imply the validity of the conditions
\begin{eqnarray}
&\begin{tabular}{|c|}
\hline\\
\ \ $\nabla_{\rho}S^{\rho\mu\nu}\!+\!\frac{1}{2}E^{[\mu\nu]}\!=\!0$\ \ \ \ \\ \\
\hline
\end{tabular}
\end{eqnarray}
\begin{eqnarray}
&\begin{tabular}{|c|}
\hline\\
\ \ $\nabla_{\mu}T^{\mu\nu}\!=\!\nabla_{\mu}E^{\mu\nu}\!=\!0$\ \ \ \ \\ \\
\hline
\end{tabular}\\
&\begin{tabular}{|c|}
\hline\\
\ \ $\nabla_{\rho}J^{\rho}\!=\!0$\ \ \ \ \\ \\
\hline
\end{tabular}
\end{eqnarray}
known as \emph{conservation laws}\index{Conservation Laws}.

We recall that in the derivation of the conservation law of the energy density tensor we found that $S_{\mu\kappa\sigma}R^{\mu\kappa\sigma\nu}\!=\!0$ identically because of the complete antisymmetry of the spin of the spinor field. We conclude that such spinor field cannot feel effects of the metric curvature of the spacetime. This is just the Einstein equivalence principle\index{Einstein Equivalence Principle}.

Therefore, there are in fact two definitions for the energy density since there are two manners in which one can vary the Lagrangian according to whether we do it with respect to metric or tetrads: because the metric is symmetric while the tetrads are not, the former variation would yield $T_{\mu\nu}$ (the symmetric one) while the latter variation would yield $E_{\mu}^{a}$ and hence $E_{\mu\nu}$ (the non-symmetric one). Nevertheless, $T_{\mu\nu}$ is the symmetric part of $E_{\mu\nu}$, whose antisymmetric part instead turns out to be the divergence of the spin. When the spin-torsion field equations are taken, then either form of the energy-curvature field equation encodes the same amount of dynamical information.

We notice that the variational method is not the only one available: on a purely geometric basis, we would have obtained the same system of field equations as the most general ones that are possible under the restriction of satisfying the above conservation laws.\footnote{Luca Fabbri, \textit{Universe} \textbf{7}, 305 (2021).} Indeed, it might be worth pointing out that it was without any reference to underlying symmetries that these conservation laws were obtained.
\section{Polar form of the spinor equations}\label{polarspinoreq}
In establishing the system of field equations we settled the dynamical character of the theory, but nothing we have done in the two previous sections is fundamentally new. Our goal next is that of re-expressing everything in terms of the polar decomposition.

We start by focusing on the spinor equations. By contracting with the adjoint spinor on the left, we obtain
\begin{eqnarray}
\nonumber
&i\overline{\psi}\boldsymbol{\gamma}^{\mu}\boldsymbol{\nabla}_{\mu}\psi
\!-\!XW_{\sigma}\overline{\psi}\boldsymbol{\gamma}^{\sigma}\boldsymbol{\pi}\psi\!-\!m\overline{\psi}\psi\!=\!0
\end{eqnarray}
which is complex. Splitting real and imaginary parts yields
\begin{eqnarray}
\nonumber
&\frac{i}{2}(\overline{\psi}\boldsymbol{\gamma}^{\mu}\boldsymbol{\nabla}_{\mu}\psi
-\boldsymbol{\nabla}_{\mu}\overline{\psi}\boldsymbol{\gamma}^{\mu}\psi)
\!-\!XW_{\sigma}S^{\sigma}\!-\!m\Phi\!=\!0\\
\nonumber
&\nabla_{\mu}U^{\mu}\!=\!0
\end{eqnarray}
as is straightforward to see. More in general, if the spinor field equation is multiplied on the left by the matrices $\boldsymbol{\pi}$, $\boldsymbol{\gamma}^{a}$, $\boldsymbol{\gamma}^{a} \boldsymbol{\pi}$, $\boldsymbol{\sigma}^{ab}$ before the adjoint spinor, one obtains other four equations which, after being split real and imaginary parts, yield eight equations: with the two obtained just above, the full list of ten equations is
\begin{eqnarray}
\nonumber
&\frac{i}{2}(\overline{\psi}\boldsymbol{\gamma}^{\mu}\boldsymbol{\nabla}_{\mu}\psi
\!-\!\boldsymbol{\nabla}_{\mu}\overline{\psi}\boldsymbol{\gamma}^{\mu}\psi)
\!-\!XW_{\sigma}S^{\sigma}\!-\!m\Phi\!=\!0\\
\nonumber
&\nabla_{\mu}U^{\mu}\!=\!0
\end{eqnarray}
as two scalar equations with
\begin{eqnarray}
\nonumber
&\frac{i}{2}(\overline{\psi}\boldsymbol{\gamma}^{\mu}\boldsymbol{\pi}\boldsymbol{\nabla}_{\mu}\psi
\!-\!\boldsymbol{\nabla}_{\mu}\overline{\psi}\boldsymbol{\gamma}^{\mu}\boldsymbol{\pi}\psi)
\!-\!XW_{\sigma}U^{\sigma}\!=\!0\\
\nonumber
&\nabla_{\mu}S^{\mu}\!-\!2m\Theta\!=\!0
\end{eqnarray}
and two pseudo-scalar equations, together with
\begin{eqnarray}
\nonumber
&i(\overline{\psi}\boldsymbol{\nabla}^{\alpha}\psi
\!-\!\boldsymbol{\nabla}^{\alpha}\overline{\psi}\psi)
\!-\!\nabla_{\mu}M^{\mu\alpha}
\!+\!2XW_{\sigma}\Sigma^{\sigma\alpha}\!-\!2mU^{\alpha}\!=\!0\\
\nonumber
&\nabla_{\alpha}\Phi
\!-\!2(\overline{\psi}\boldsymbol{\sigma}_{\mu\alpha}\boldsymbol{\nabla}^{\mu}\psi
\!-\!\boldsymbol{\nabla}^{\mu}\overline{\psi}\boldsymbol{\sigma}_{\mu\alpha}\psi)
\!+\!2X\Theta W_{\alpha}\!=\!0
\end{eqnarray}
as two vector equations and
\begin{eqnarray}
\nonumber
&\nabla_{\nu}\Theta
\!-\!2i(\overline{\psi}\boldsymbol{\sigma}_{\mu\nu}\boldsymbol{\pi}\boldsymbol{\nabla}^{\mu}\psi
\!-\!\boldsymbol{\nabla}^{\mu}\overline{\psi}\boldsymbol{\sigma}_{\mu\nu}\boldsymbol{\pi}\psi)-\\
\nonumber
&-2X\Phi W_{\nu}\!+\!2mS_{\nu}\!=\!0\\
\nonumber
&(\boldsymbol{\nabla}_{\alpha}\overline{\psi}\boldsymbol{\pi}\psi
\!-\!\overline{\psi}\boldsymbol{\pi}\boldsymbol{\nabla}_{\alpha}\psi)
\!+\!\nabla^{\mu}\Sigma_{\mu\alpha}\!+\!2XW^{\mu}M_{\mu\alpha}\!=\!0
\end{eqnarray}
as two axial-vector equations, and finally
\begin{eqnarray}
\nonumber
&\nabla^{\mu}S^{\rho}\varepsilon_{\mu\rho\alpha\nu}
\!+\!i(\overline{\psi}\boldsymbol{\gamma}_{[\alpha}\!\boldsymbol{\nabla}_{\nu]}\psi
\!-\!\boldsymbol{\nabla}_{[\nu}\overline{\psi}\boldsymbol{\gamma}_{\alpha]}\psi)
\!+\!2XW_{[\alpha}S_{\nu]}\!=\!0\\
\nonumber
&\nabla^{[\alpha}U^{\nu]}
\!-\!i\varepsilon^{\alpha\nu\mu\rho}
(\boldsymbol{\nabla}_{\mu}\overline{\psi}\boldsymbol{\gamma}_{\rho}\boldsymbol{\pi}\psi
\!-\!\overline{\psi}\boldsymbol{\gamma}_{\rho}\boldsymbol{\pi}\boldsymbol{\nabla}_{\mu}\psi)-\\
\nonumber
&-2XW_{\sigma}U_{\rho}\varepsilon^{\alpha\nu\sigma\rho}\!-\!2mM^{\alpha\nu}\!=\!0
\end{eqnarray}
as two tensor equations.

In these, we now substitute all expressions of the covariant derivatives of the spinor field in polar form (\ref{decspinder}): we get
\begin{eqnarray}
&\nabla_{\mu}U^{\mu}\!=\!0\label{divU}\\
&(\nabla_{\mu}\beta\!-\!2XW_{\mu}
\!+\!\frac{1}{2}\varepsilon_{\mu\alpha\nu\rho}R^{\alpha\nu\rho})U^{\mu}
\!+\!2P_{\mu}S^{\mu}\!=\!0\label{Lodd}\\
\nonumber
&\nabla^{[\alpha}U^{\nu]}
\!+\!\varepsilon^{\alpha\nu\mu\rho}(\nabla_{\mu}\beta\!-\!2XW_{\mu})U_{\rho}-\\
&-\frac{1}{2}R^{ij}_{\phantom{ij}\mu}\varepsilon_{ij\rho\kappa}
U^{\kappa}\varepsilon^{\alpha\nu\mu\rho}
\!+\!2\varepsilon^{\alpha\nu\mu\rho}P_{\mu}S_{\rho}\!-\!2mM^{\alpha\nu}\!=\!0\label{curlU}
\end{eqnarray}
as well as
\begin{eqnarray}
&\nabla_{\mu}S^{\mu}\!-\!2m\Theta\!=\!0\label{divS}\\
&\!\!\!\!(\nabla_{\mu}\beta\!-\!2XW_{\mu}
\!+\!\frac{1}{2}\varepsilon_{\mu\alpha\nu\rho}R^{\alpha\nu\rho})S^{\mu}
\!+\!2P_{\mu}U^{\mu}\!-\!2m\Phi\!=\!0\label{Leven}\\
\nonumber
&\nabla^{[\alpha}S^{\nu]}
\!+\!\varepsilon^{\alpha\nu\mu\rho}(\nabla_{\mu}\beta\!-\!2XW_{\mu})S_{\rho}-\\
&-\frac{1}{2}R^{ij}_{\phantom{ij}\mu}\varepsilon_{ij\rho\kappa}
S^{\kappa}\varepsilon^{\alpha\nu\mu\rho}
\!+\!2\varepsilon^{\alpha\nu\mu\rho}P_{\mu}U_{\rho}\!=\!0\label{curlS}
\end{eqnarray}
together with
\begin{eqnarray}
&\!\!\!\!\!\!\!\!\nabla_{\mu}M^{\mu\alpha}\!-\!2XW_{\sigma}\Sigma^{\sigma\alpha}
\!+\!\frac{1}{2}R^{ij\alpha}M_{ij}\!-\!2P^{\alpha}\Phi
\!+\!2mU^{\alpha}\!=\!0\label{vr}\\
&\!\!\!\!\nabla^{\mu}\Sigma_{\mu\alpha}\!+\!2XW^{\mu}M_{\mu\alpha}
\!+\!\frac{1}{2}R_{ij\alpha}\Sigma^{ij}\!+\!2P_{\alpha}\Theta\!=\!0\label{ai}
\end{eqnarray}
and
\begin{eqnarray}
\nonumber
&\nabla_{\alpha}\Phi\!+\!(2XW_{\alpha}
\!-\!\frac{1}{2}\varepsilon_{\alpha\mu\nu\rho}R^{\mu\nu\rho})\Theta+\\
&+R_{\alpha\sigma}^{\phantom{\alpha\sigma}\sigma}\Phi\!+\!2P^{\mu}M_{\mu\alpha}\!=\!0\label{vi}\\
\nonumber
&\nabla_{\nu}\Theta\!-\!(2XW_{\nu}
\!-\!\frac{1}{2}\varepsilon_{\nu\mu\sigma\rho}R^{\mu\sigma\rho})\Phi+\\
&+R_{\nu\sigma}^{\phantom{\nu\sigma}\sigma}\Theta\!-\!2P^{\mu}\Sigma_{\mu\nu}
\!+\!2mS_{\nu}\!=\!0\label{ar}
\end{eqnarray}
in which they have also been re-ordered into four groups.

As a last step, we employ (\ref{M}), getting respectively
\begin{eqnarray}
&F_{\mu}u^{\mu}\!=\!0\label{A1}\\
&E_{\mu}u^{\mu}\!+\!P_{\mu}s^{\mu}\!=\!0\label{A2}\\
&\varepsilon^{\alpha\nu\mu\rho}E_{\mu}u_{\rho}\!+\!F^{[\alpha}u^{\nu]}
\!+\!\varepsilon^{\alpha\nu\mu\rho}P_{\mu}s_{\rho}\!=\!0\label{A3}
\end{eqnarray}
as well as
\begin{eqnarray}
&F_{\mu}s^{\mu}\!=\!0\label{B1}\\
&E_{\mu}s^{\mu}\!+\!P_{\mu}u^{\mu}\!=\!0\label{B2}\\
&\varepsilon^{\alpha\nu\mu\rho}E_{\mu}s_{\rho}\!+\!F^{[\alpha}s^{\nu]}
\!+\!\varepsilon^{\alpha\nu\mu\rho}P_{\mu}u_{\rho}\!=\!0\label{B3}
\end{eqnarray}
together with
\begin{eqnarray}
&F_{\mu}u_{j}s_{k}\varepsilon^{jk\mu\alpha}\!+\!E_{\mu}u^{[\mu}s^{\alpha]}\!-\!P^{\alpha}\!=\!0
\label{forwardmomentum}\\
&F_{\mu}u^{[\mu}s^{\alpha]}\!-\!E_{\mu}u_{j}s_{k}\varepsilon^{jk\mu\alpha}\!=\!0
\label{complmomentum}
\end{eqnarray}
and
\begin{eqnarray}
&F_{\mu}\!-\!P^{\rho}u^{\nu}s^{\alpha}\varepsilon_{\mu\rho\nu\alpha}\!=\!0\label{auxF}\\
&E_{\mu}\!-\!P^{\iota}u_{[\iota}s_{\mu]}\!=\!0\label{auxE}
\end{eqnarray}
having defined
\begin{eqnarray}
&\nabla_{\alpha}\ln{\phi^{2}}\!+\!R_{\alpha\sigma}^{\phantom{\alpha\sigma}\sigma}\!+\!2m\sin{\beta}s_{\alpha}\!=\!2F_{\alpha}\label{2F}\\
&\nabla_{\mu}\beta\!-\!2XW_{\mu}\!+\!\frac{1}{2}\varepsilon_{\mu\alpha\nu\rho}R^{\alpha\nu\rho}\!+\!2m\cos{\beta}s_{\mu}\!=\!2E_{\mu}\label{2E}
\end{eqnarray}
for simplicity.

These four groups are all equivalent to one another. For instance, take (\ref{auxE}-\ref{auxF}) and plug them in (\ref{complmomentum}-\ref{forwardmomentum}): the result is
\begin{eqnarray}
\nonumber
&P^{\rho}u^{\nu}s^{\sigma}\varepsilon_{\mu\rho\nu\sigma}u^{[\mu}s^{\alpha]}
\!-\!P^{\iota}u_{[\iota}s_{\mu]}u_{j}s_{k}\varepsilon^{jk\mu\alpha}\!=\!0\\
\nonumber
&P^{\rho}u^{\nu}s^{\sigma}\varepsilon_{\mu\rho\nu\sigma}u_{j}s_{k}\varepsilon^{jk\mu\alpha}
\!+\!P^{\iota}u_{[\iota}s_{\mu]}u^{[\mu}s^{\alpha]}\!-\!P^{\alpha}\!=\!0
\end{eqnarray}
where we immediately see that the first one is verified. In the second we can perform a little algebra to write it as
\begin{eqnarray}
\nonumber
&P^{\rho}u^{\nu}s^{\sigma}u_{j}s_{k}\varepsilon_{\mu\rho\nu\sigma}\varepsilon^{jk\mu\alpha}
\!+\!P^{\iota}(u^{\alpha}u_{\iota}\!-\!s_{\iota}s^{\alpha})\!-\!P^{\alpha}\!=\!0
\end{eqnarray}
having used $s^{\mu}u_{\mu}\!=\!0$ and $u^{\mu}u_{\mu}\!=\!-s^{\mu}s_{\mu}\!=\!1$ in the second term. The first term can also be expanded with (\ref{ee}) yielding
\begin{eqnarray}
\nonumber
&P^{\alpha}\!+\!P^{k}s^{\alpha}s_{k}\!-\!P^{\rho}u^{\alpha}u_{\rho}
\!+\!P^{\iota}(u^{\alpha}u_{\iota}\!-\!s_{\iota}s^{\alpha})\!-\!P^{\alpha}\!=\!0
\end{eqnarray}
in which we used (\ref{Fierzorthonormaux}). Hence, also the second is verified. Therefore we proved that (\ref{auxE}-\ref{auxF}) imply (\ref{complmomentum}-\ref{forwardmomentum}). Analogous algebraic manipulations can be made to see that any group implies any other.

Consider now the last group (\ref{auxF}-\ref{auxE}) with (\ref{2F}-\ref{2E}) plugged in, resulting in the explicit
\begin{eqnarray}
&B_{\mu}\!-\!2P^{\iota}u_{[\iota}s_{\mu]}\!-\!2XW_{\mu}\!+\!\nabla_{\mu}\beta
\!+\!2s_{\mu}m\cos{\beta}\!=\!0\label{pol1}\\
&R_{\mu}\!-\!2P^{\rho}u^{\nu}s^{\alpha}\varepsilon_{\mu\rho\nu\alpha}
\!+\!2s_{\mu}m\sin{\beta}\!+\!\nabla_{\mu}\ln{\phi^{2}}\!=\!0\label{pol2}
\end{eqnarray}
where $R_{\mu}\!=\!R_{\mu a}^{\phantom{\mu a}a}$ and $B_{\mu}\!=\!\varepsilon_{\mu\alpha\nu\iota}R^{\alpha\nu\iota}/2$ are introduced as in (\ref{contrR}).

These two equations can be used in the computation of expression
\begin{eqnarray}
\nonumber
&i\boldsymbol{\gamma}^{\mu}\boldsymbol{\nabla}_{\mu}\psi
\!-\!XW_{\sigma}\boldsymbol{\gamma}^{\sigma}\boldsymbol{\pi}\psi\!-\!m\psi=\\
\nonumber
&=-(-i\boldsymbol{\gamma}^{\mu}P^{\rho}u^{\nu}s^{\alpha}\varepsilon_{\mu\rho\nu\alpha}
\!-\!P^{\iota}u_{[\iota}s_{\mu]}\boldsymbol{\gamma}^{\mu}\boldsymbol{\pi}-\\
\nonumber
&-P_{\mu}\boldsymbol{\gamma}^{\mu}
\!+\!is_{\mu}\boldsymbol{\gamma}^{\mu}m\sin{\beta}
\!+\!s_{\mu}\boldsymbol{\gamma}^{\mu}\boldsymbol{\pi}m\cos{\beta}\!+\!m\mathbb{I})\psi
\end{eqnarray}
in which both torsion and spacetime tensorial connection cancel precisely because of (\ref{pol1}-\ref{pol2}). Eventually, from (\ref{Fierzaux}) we get the final
\begin{eqnarray}
\nonumber
&i\boldsymbol{\gamma}^{\mu}\boldsymbol{\nabla}_{\mu}\psi
\!-\!XW_{\sigma}\boldsymbol{\gamma}^{\sigma}\boldsymbol{\pi}\psi\!-\!m\psi\!=\!0
\end{eqnarray}
showing that the spinor field equation (\ref{spinorfe}) is verified. Therefore we have that (\ref{auxF}-\ref{auxE}) imply the spinor field equations. In conclusion (\ref{A1}-\ref{A2}-\ref{A3}), (\ref{B1}-\ref{B2}-\ref{B3}), (\ref{forwardmomentum}-\ref{complmomentum}), (\ref{auxF}-\ref{auxE}) are fully equivalent to one another and each to the spinor field equations (\ref{spinorfe}).

These groups are the spinor equations in polar form: for spinors in polar form, such polar variables are the module $\phi^{2}$, which is seen to play the role of the density of the material distribution, and the chiral angle $\beta$, the phase opposition between the two irreducible chiral parts of the spinor field itself; the vectors $u_{i}$ and $s_{i}$ are the velocity and the spin. Because density and velocity are the fundamental variables for fluid dynamics, the spinor theory can be seen as a special type of fluid dynamics extended to include chiral angle and spin. For this reason, an alternatively, more suggestive name for the above field equations can also be \emph{spinor differential field equations in hydrodynamic form}.\footnote{Luca Fabbri, \textit{Found. Phys.} \textbf{53}, 54 (2023).}

We are now ready for the summary. By means of the contractions of the spacetime tensorial connection and its dual we define
\begin{eqnarray}
&\begin{tabular}{|c|}
\hline\\
$F_{\rho}\!=\!\frac{1}{2}R_{\rho}\!+\!\nabla_{\rho}\ln{\phi}\!+\!ms_{\rho}\sin{\beta}$\\ \\
\hline
\end{tabular}\\
&\begin{tabular}{|c|}
\hline\\
$E_{\rho}\!=\!\frac{1}{2}B_{\rho}\!-\!XW_{\rho}\!+\!\nabla_{\rho}\beta/2\!+\!ms_{\rho}\cos{\beta}$\\ \\
\hline
\end{tabular}
\end{eqnarray}
as a vector and an axial-vector. With them, the spinor differential field equations are equivalent to all of the four groups
\begin{eqnarray}
\begin{tabular}{|c|}
\hline\\
$F_{\mu}u^{\mu}\!=\!0$\\
$E_{\mu}u^{\mu}\!+\!P_{\mu}s^{\mu}\!=\!0$\\
$\varepsilon^{\alpha\nu\mu\rho}E_{\mu}u_{\rho}\!+\!F^{[\alpha}u^{\nu]}
\!+\!\varepsilon^{\alpha\nu\mu\rho}P_{\mu}s_{\rho}\!=\!0\label{G1}$\\ \\
\hline
\end{tabular}
\end{eqnarray}
\begin{eqnarray}
\begin{tabular}{|c|}
\hline\\
$F_{\mu}s^{\mu}\!=\!0$\\
$E_{\mu}s^{\mu}\!+\!P_{\mu}u^{\mu}\!=\!0$\\
$\varepsilon^{\alpha\nu\mu\rho}E_{\mu}s_{\rho}\!+\!F^{[\alpha}s^{\nu]}
\!+\!\varepsilon^{\alpha\nu\mu\rho}P_{\mu}u_{\rho}\!=\!0\label{G2}$\\ \\
\hline
\end{tabular}
\end{eqnarray}
\begin{eqnarray}
\begin{tabular}{|c|}
\hline\\
$F_{\mu}u_{j}s_{k}\varepsilon^{jk\mu\alpha}\!+\!E_{\mu}u^{[\mu}s^{\alpha]}\!-\!P^{\alpha}\!=\!0$\\
$F_{\mu}u^{[\mu}s^{\alpha]}\!-\!E_{\mu}u_{j}s_{k}\varepsilon^{jk\mu\alpha}\!=\!0\label{Gmomenta}$\\ \\
\hline
\end{tabular}
\end{eqnarray}
\begin{eqnarray}
\begin{tabular}{|c|}
\hline\\
$F_{\mu}\!-\!P^{\rho}u^{\nu}s^{\alpha}\varepsilon_{\mu\rho\nu\alpha}\!=\!0$\\
$E_{\mu}\!-\!P^{\iota}u_{[\iota}s_{\mu]}\!=\!0\label{Gnormal}$\\ \\
\hline
\end{tabular}
\end{eqnarray}
which are called \emph{polar form of the differential spinor field equations}\index{Polar Spinor Field Equations}.

Of these four groups, one that is particularly interesting is the last one (\ref{Gnormal}), which in terms of $F_{\mu}$ and $E_{\mu}$ is explicitly given as
\begin{eqnarray}
\begin{tabular}{|c|}
\hline\\
$\nabla_{\mu}\ln{\phi^{2}}\!+\!R_{\mu}\!-\!2P^{\rho}u^{\nu}s^{\alpha}\varepsilon_{\mu\rho\nu\alpha}
\!+\!2ms_{\mu}\sin{\beta}\!=\!0$\\
$\nabla_{\mu}\beta\!-\!2XW_{\mu}\!+\!B_{\mu}\!-\!2P^{\iota}u_{[\iota}s_{\mu]}
\!+\!2ms_{\mu}\cos{\beta}\!=\!0$\\ \\
\hline
\end{tabular}
\label{polarspinorfe}
\end{eqnarray}
called \emph{polar spinor field equations in normal form}, because it provides the derivatives of the two degrees of freedom of the spinor.

The spinorial field equations (\ref{spinorfe}) is also equivalent to the group formed by the first and third equations of (\ref{G1}) and the first equation of (\ref{Gmomenta}), explicitly given as
\begin{eqnarray}
&\!\!\!\!\!\!\!\!\!\!\!\!\!\!\!\!\begin{tabular}{|c|}
\hline\\
$\nabla_{\mu}U^{\mu}\!=\!0\label{M1}$\\ \\
$\nabla^{[\alpha}U^{\nu]}\!+\!R^{[\alpha}U^{\nu]}\!-\!R^{\alpha\nu\rho}U_{\rho}
\!+\!\varepsilon^{\alpha\nu\mu\rho}(\nabla_{\mu}\beta\!-\!2XW_{\mu})U_{\rho}+$\\
$+2\varepsilon^{\alpha\nu\mu\rho}P_{\mu}S_{\rho}\!-\!2mM^{\alpha\nu}\!=\!0\label{M2}$\\ \\
\hline
\end{tabular}\\
&\begin{tabular}{|c|}
\hline\\
$P^{\alpha}\!=\!m\cos{\beta}u^{\alpha}
\!+\!\frac{1}{2}(\nabla_{\mu}\beta\!-\!2XW_{\mu}\!+\!B_{\mu})u^{[\mu}s^{\alpha]}+$\\
$+\frac{1}{2}(\nabla_{\mu}\ln{\phi^{2}}\!+\!R_{\mu})u_{j}s_{k}\varepsilon^{jk\mu\alpha}
\label{momentum}$\\ \\
\hline
\end{tabular}
\end{eqnarray}
although in this group there are $3$ equations repeated twice, so that the equivalence is obtained only up to $3$ redundant equations. Such group is important, however, from a perspective of interpretation, because it is constituted only by field equations that are classical in form: in the literature, its equations are the \emph{spinor equations in Madelung form}.\footnote{Luca Fabbri, \textit{J. Phys. A} \textbf{58}, 195301 (2025).}

The third equation is particularly significant because it shows that the gauge tensorial connection $P_{\alpha}$ is in fact the \emph{momentum}\index{Momentum}: the term $m\cos{\beta}u^{\alpha}$ is the kinetic momentum; the other terms involve products of velocity and spin with the quantities
\begin{eqnarray}
&\frac{1}{2}(\nabla_{\mu}\beta\!-\!2XW_{\mu}\!+\!B_{\mu})\!:=\!Y_{\mu}\label{Y}\\
&-\frac{1}{2}(\nabla_{\mu}\ln{\phi^{2}}\!+\!R_{\mu})\!:=\!Z_{\mu}\label{Z}
\end{eqnarray}
where $W_{\iota}$, $B_{\iota}$ and $R_{\iota}$ are external potentials while $\nabla_{\mu}\beta$ and $\nabla_{\mu}\ln{\phi^{2}}$, being the derivatives of the degrees of freedom, are the \emph{quantum potentials}. Equation (\ref{momentum}), tying the momentum to the product of mass and velocity, can be seen as a \emph{guidance equation}, and in the presence of the quantum potentials, it can also be seen as the \emph{Hamilton-Jacobi equation}. That both guidance and Hamilton-Jacobi equations be encoded within the same equation is possible since the Hamilton-Jacobi equation is a linear dispersion relation, in the case of spinor fields.

Notice also that the discrete transformation $\psi\!\rightarrow\!\boldsymbol{\pi}\psi$ in polar form is just $\beta\!\rightarrow\!\beta\!+\!\pi$: then the combined $\beta\!\rightarrow\!\beta\!+\!\pi$ with $m\!\rightarrow\!-m$ yields $m\cos{\beta}\!\rightarrow\!m\cos{\beta}$ and therefore the momentum is an invariant.

We remark that in hydrodynamic form the spinor equations have only real quantities, and they are independent on the representation of the gamma matrices. The soldering\index{Soldering} played by the tetrads is no longer to be chosen as tetrads are in the spacetime tensorial connection.

The reader who is attentive about history will not fail to catch the fact that the Madelung form of quantum mechanics is not given by the Hamilton-Jacobi equation, but by the Newton equation. In mechanics the two are equivalent since the Newton equation is just the total time derivative of the Hamilton-Jacobi equation, but this equivalence fails when the derivative is replaced by a $(1\!+\!3)$-dimensional gradient, and even more so when this is computed in curved spacetimes.

Still, one can deduce some form of Newton equation, specifically the Navier-Stokes equation, as we are going to discuss next.
\section{Polar form of the conserved quantities}\label{polarspinorcons}
With the polar form of the spinor equations, it becomes easy to prove a fundamental fact: that the conservation law of the current is implied by the conservation law of the spin. To see this, start by considering
\begin{eqnarray}
\nonumber
&\nabla_{\rho}S^{\rho\mu\nu}\!+\!\frac{1}{2}E^{[\mu\nu]}\!=\!0
\end{eqnarray}
with $-S_{\alpha}\varepsilon^{\alpha\rho\mu\nu}\!=\!4S^{\rho\mu\nu}$ resulting into
\begin{eqnarray}
\nonumber
&\nabla_{\alpha}S_{\nu}\varepsilon^{\alpha\nu\rho\sigma}\!+\!2E^{[\rho\sigma]}\!=\!0
\end{eqnarray}
in terms of the curl of the spin density axial-vector. Easily, substituting (\ref{decspinder}) into the non-symmetric energy density tensor yields
\begin{eqnarray}
\nonumber
&E^{\rho\sigma}\!=\!\frac{1}{4}F^{2}g^{\rho\sigma}
\!-\!F^{\rho\alpha}\!F^{\sigma}_{\phantom{\sigma}\alpha}+\\
\nonumber
&+\frac{1}{4}(\partial W)^{2}g^{\rho\sigma}
\!-\!(\partial W)^{\sigma\alpha}(\partial W)^{\rho}_{\phantom{\rho}\alpha}+\\
\nonumber
&+M^{2}(W^{\rho}W^{\sigma}\!-\!\frac{1}{2}W^{2}g^{\rho\sigma})+\\
&+2\phi^{2}\left[P^{\sigma}u^{\rho}
\!+\!(\nabla^{\sigma}\beta/2\!-\!XW^{\sigma})s^{\rho}
\!-\!\frac{1}{4}R_{\alpha\nu}^{\phantom{\alpha\nu}\sigma}s_{\kappa}
\varepsilon^{\rho\alpha\nu\kappa}\right]
\label{energypolaraux}
\end{eqnarray}
so that
\begin{eqnarray}
\nonumber
&E^{[\rho\sigma]}\!=\!2\phi^{2}[P^{[\sigma}u^{\rho]}
\!+\!(\nabla\beta/2\!-\!XW)^{[\sigma}s^{\rho]}
\!-\!\frac{1}{4}R_{\alpha\nu}^{\phantom{\alpha\nu}[\sigma}
\varepsilon^{\rho]\alpha\nu\kappa}s_{\kappa}]:
\end{eqnarray}
plugging this into the spin conservation law gives
\begin{eqnarray}
\nonumber
&\nabla_{\alpha}S_{\nu}\varepsilon^{\alpha\nu\rho\sigma}
\!=\!-2P^{[\sigma}U^{\rho]}
\!-\!(\nabla\beta\!-\!2XW)^{[\sigma}S^{\rho]}+\\
\nonumber
&+\frac{1}{2}R_{\alpha\nu}^{\phantom{\alpha\nu}[\sigma}
\varepsilon^{\rho]\alpha\nu\kappa}S_{\kappa}
\end{eqnarray}
whose dual is
\begin{eqnarray}
\nonumber
&\nabla_{[\mu}S_{\pi]}
\!=\!2P^{\sigma}U^{\rho}\varepsilon_{\rho\sigma\mu\pi}
\!+\!(\nabla\beta\!-\!2XW)^{\sigma}S^{\rho}\varepsilon_{\rho\sigma\mu\pi}-\\
\nonumber
&-\frac{1}{2}R_{\alpha\nu}^{\phantom{\alpha\nu}\sigma}
\varepsilon^{\rho\alpha\nu\kappa}S_{\kappa}\varepsilon_{\rho\sigma\mu\pi}
\end{eqnarray}
which is just (\ref{curlS}). Writing it with (\ref{2F}-\ref{2E}) it is (\ref{B3}), that is
\begin{eqnarray}
\nonumber
&\varepsilon^{\alpha\nu\mu\rho}E_{\mu}s_{\rho}\!+\!F^{[\alpha}s^{\nu]}
\!+\!\varepsilon^{\alpha\nu\mu\rho}P_{\mu}u_{\rho}\!=\!0:
\end{eqnarray}
tracing it with $u_{\alpha}s_{\nu}$ gives
\begin{eqnarray}
\nonumber
&F^{\alpha}u_{\alpha}\!=\!0
\end{eqnarray}
which is (\ref{A1}). But this is just (\ref{divU}) as
\begin{eqnarray}
\nonumber
&\nabla_{\mu}U^{\mu}\!=\!0
\end{eqnarray}
and because $q$ is a constant then
\begin{eqnarray}
\nonumber
&\nabla_{\mu}J^{\mu}\!=\!0
\end{eqnarray}
which is the current conservation law. In conclusion, the conservation law of the current is implied by the conservation law of the spin.

However, in this way we have also seen that the spin conservation itself is just one of the hydrodynamic forms of the spinor equations.

Only the energy conservation law is not at the same level with the spinor equations, since it is second-order differential. To see what is its structure in polar form, start by the energy density tensor in polar form, which we have already seen above to be (\ref{energypolaraux}), so that by taking its divergence with respect to the first index, and re-doing some of the manipulations done in section (\ref{conlaw}), we get
\begin{eqnarray}
\nonumber
&0\!=\!\nabla_{\rho}E^{\rho\sigma}
\!=\!-\nabla_{\rho}F^{\rho\alpha}F^{\sigma}_{\phantom{\sigma}\alpha}-\\
\nonumber
&-(\partial W)^{\sigma\alpha}[\nabla_{\rho}(\partial W)^{\rho}_{\phantom{\rho}\alpha}
\!+\!M^{2}W_{\alpha}]\!+\!M^{2}\nabla_{\rho}W^{\rho}W^{\sigma}+\\
\nonumber
&+\nabla_{\rho}\left[P^{\sigma}U^{\rho}
\!+\!(\nabla^{\sigma}\beta/2\!-\!XW^{\sigma})S^{\rho}
\!-\!\frac{1}{4}R_{\alpha\nu}^{\phantom{\alpha\nu}\sigma}S_{\kappa}
\varepsilon^{\rho\alpha\nu\kappa}\right]:
\end{eqnarray}
by employing now (\ref{torsionfe}) and (\ref{gaugefe}) we reach
\begin{eqnarray}
\nonumber
&U^{\rho}\nabla_{\rho}P^{\sigma}\!=\!qF^{\sigma\alpha}U_{\alpha}
\!+\!X\nabla^{\sigma}W^{\alpha}S_{\alpha}+\\
\nonumber
&+\nabla^{\rho}\left[-\frac{1}{2}\nabla^{\sigma}\beta S_{\rho}
\!+\!R^{\alpha\nu\sigma}S_{\alpha\nu\rho}\right]
\end{eqnarray}
in which also (\ref{divU}) was used.

Notice that this equation is always verified. To see that, compute the derivative in the last term and employ (\ref{Faraday}) to expand the term in the gauge strength $qF^{\sigma\alpha}$ obtaining, after the due simplifications, that
\begin{eqnarray}
\nonumber
&0\!=\!-\nabla^{\sigma}P^{\alpha}U_{\alpha}
\!+\!X\nabla^{\sigma}W^{\alpha}S_{\alpha}
\!-\!\frac{1}{2}\nabla^{\rho}\nabla^{\sigma}\beta S_{\rho}
\!-\!m\nabla^{\sigma}\beta\Theta+\\
\nonumber
&+\nabla^{\rho}R^{\alpha\nu\sigma}S_{\alpha\nu\rho}
\!+\!R^{\alpha\nu\sigma}\nabla^{\rho}S_{\rho\alpha\nu}
\end{eqnarray}
in which we also used (\ref{divS}). Instead (\ref{curlS}) after dualization is
\begin{eqnarray}
\nonumber
&\!\!\!\!8\nabla^{\rho}S_{\rho\alpha\nu}
\!-\!2(\nabla\beta\!-\!2XW)_{[\alpha}S_{\nu]}
\!+\!R^{\omega\pi}_{\phantom{\omega\pi}[\alpha}\varepsilon_{\nu]\omega\pi\kappa}S^{\kappa}
\!-\!4P_{[\alpha}U_{\nu]}\!=\!0
\end{eqnarray}
which can be contracted with $R^{\alpha\nu\sigma}$ to yield
\begin{eqnarray}
\nonumber
&R^{\alpha\nu\sigma}\nabla^{\rho}S_{\rho\alpha\nu}
\!=\!\frac{1}{2}(\nabla\beta\!-\!2XW)_{\alpha}S_{\nu}R^{\alpha\nu\sigma}-\\
\nonumber
&-\frac{1}{4}R^{\alpha\nu\sigma}R^{\omega\pi}_{\phantom{\omega\pi}\alpha}\varepsilon_{\nu\omega\pi\kappa}S^{\kappa}
\!+\!R^{\alpha\nu\sigma}P_{\alpha}U_{\nu}
\end{eqnarray}
then used to replace $R^{\alpha\nu\sigma}\nabla^{\rho}S_{\rho\alpha\nu}$ in the above equation leaving it as
\begin{eqnarray}
\nonumber
&0\!=\!-\nabla^{\sigma}P^{\alpha}U_{\alpha}
\!+\!X\nabla^{\sigma}W^{\alpha}S_{\alpha}
\!-\!\frac{1}{2}\nabla^{\rho}\nabla^{\sigma}\beta S_{\rho}
\!-\!m\nabla^{\sigma}\beta\Theta+\\
\nonumber
&+\nabla^{\rho}R^{\alpha\nu\sigma}S_{\alpha\nu\rho}
\!+\!\frac{1}{2}(\nabla\beta\!-\!2XW)_{\alpha}S_{\nu}R^{\alpha\nu\sigma}-\\
\nonumber
&-\frac{1}{4}R^{\alpha\nu\sigma}R^{\omega\pi}_{\phantom{\omega\pi}\alpha}\varepsilon_{\nu\omega\pi\kappa}S^{\kappa}
\!+\!R^{\alpha\nu\sigma}P_{\alpha}U_{\nu}
\end{eqnarray}
or equivalently
\begin{eqnarray}
\nonumber
&0\!=\!-\nabla^{\sigma}P^{\alpha}u_{\alpha}
\!+\!X\nabla^{\sigma}W^{\alpha}s_{\alpha}
\!-\!\frac{1}{2}\nabla^{\rho}\nabla^{\sigma}\beta s_{\rho}
\!-\!m\nabla^{\sigma}\beta\sin{\beta}-\\
\nonumber
&-\frac{1}{4}\nabla^{\rho}R^{\alpha\nu\sigma}s^{\mu}\varepsilon_{\mu\alpha\nu\rho}
\!+\!\frac{1}{2}(\nabla\beta\!-\!2XW)_{\alpha}s_{\nu}R^{\alpha\nu\sigma}-\\
\nonumber
&-\frac{1}{4}R^{\alpha\nu\sigma}R^{\omega\pi}_{\phantom{\omega\pi}\alpha}\varepsilon_{\nu\omega\pi\kappa}s^{\kappa}
\!+\!R^{\alpha\nu\sigma}P_{\alpha}u_{\nu}
\end{eqnarray}
after having simplified the module away. Due to (\ref{ds-du}) we can collect
\begin{eqnarray}
\nonumber
&0\!=\!-\nabla^{\sigma}[P^{\alpha}u_{\alpha}\!-\!m\cos{\beta}
\!+\!\frac{1}{2}(\nabla\beta\!-\!2XW)^{\alpha}s_{\alpha}]-\\
\nonumber
&-\frac{1}{4}\nabla^{\rho}R^{\alpha\nu\sigma}s^{\mu}\varepsilon_{\mu\alpha\nu\rho}
\!-\!\frac{1}{4}R^{\alpha\nu\sigma}R^{\omega\pi}_{\phantom{\omega\pi}\alpha}\varepsilon_{\nu\omega\pi\kappa}s^{\kappa}
\end{eqnarray}
and taking advantage of (\ref{Leven}) in the form
\begin{eqnarray}
\nonumber
&P_{\mu}u^{\mu}\!-\!m\cos{\beta}
\!+\!\frac{1}{2}(\nabla_{\mu}\beta\!-\!2XW_{\mu})s^{\mu}
\!=\!-\frac{1}{2}B_{\mu}s^{\mu}
\end{eqnarray}
we can write
\begin{eqnarray}
\nonumber
&\!\!\!\!0\!=\!(2\nabla^{\sigma}B_{\mu}\!+\!2B^{\nu}R_{\mu\nu}^{\phantom{\mu\nu}\sigma}
\!-\!\nabla^{\rho}R^{\alpha\nu\sigma}\varepsilon_{\mu\alpha\nu\rho}
\!-\!R^{\alpha\nu\sigma}R^{\omega\pi}_{\phantom{\omega\pi}\alpha}\varepsilon_{\nu\omega\pi\mu})
s^{\mu}
\end{eqnarray}
where (\ref{ds-du}) was used again. This is ensured if the stronger condition
\begin{eqnarray}
\nonumber
&2\nabla^{\sigma}B_{\mu}\!+\!2B^{\nu}R_{\mu\nu}^{\phantom{\mu\nu}\sigma}
\!-\!\nabla^{\rho}R^{\alpha\nu\sigma}\varepsilon_{\mu\alpha\nu\rho}
\!-\!R^{\alpha\nu\sigma}R^{\omega\pi}_{\phantom{\omega\pi}\alpha}\varepsilon_{\nu\omega\pi\mu}
\!=\!0
\end{eqnarray}
is true, and so all that remains to do is to prove the above. To do that, we begin by recalling that when (\ref{Riemann}) is contracted with $\varepsilon$ it gives
\begin{eqnarray}
\nonumber
&0\!=\!R_{\alpha\eta\sigma\nu}\varepsilon^{\alpha\eta\nu\mu}\!=\!2\nabla_{\sigma}B^{\mu}
\!-\!\nabla_{\rho}R_{\alpha\nu\sigma}\varepsilon^{\mu\alpha\nu\rho}-\\
\nonumber
&-R_{\alpha\kappa\sigma}R^{\kappa}_{\phantom{\kappa}\eta\nu}\varepsilon^{\alpha\eta\nu\mu}
\!+\!R_{\alpha\kappa\nu}R^{\kappa}_{\phantom{\kappa}\eta\sigma}\varepsilon^{\alpha\eta\nu\mu}
\end{eqnarray}
so that after substitution all we have to prove is that
\begin{eqnarray}
\nonumber
&2B_{\nu}R^{\mu\nu\sigma}
\!+\!(R^{\kappa\eta\nu}\!+\!R^{\nu\kappa\eta}\!+\!R^{\eta\nu\kappa})R_{\alpha\kappa\sigma}\varepsilon^{\alpha\eta\nu\mu}\!=\!0:
\end{eqnarray}
this, however, is always true, given the definition of the $B_{\nu}$ vector.

The non-symmetric energy density tensor in polar form is
\begin{eqnarray}
\begin{tabular}{|c|}
\hline\\
\ \ $E^{\rho\sigma}\!=\!\frac{1}{4}F^{2}g^{\rho\sigma}
\!-\!F^{\rho\alpha}\!F^{\sigma}_{\phantom{\sigma}\alpha}+$\ \ \ \ \\
$+\frac{1}{4}(\partial W)^{2}g^{\rho\sigma}
\!-\!(\partial W)^{\sigma\alpha}(\partial W)^{\rho}_{\phantom{\rho}\alpha}+$\\
$+M^{2}(W^{\rho}W^{\sigma}\!-\!\frac{1}{2}W^{2}g^{\rho\sigma})+$\\
$+2\phi^{2}\left[P^{\sigma}u^{\rho}
\!+\!(\nabla^{\sigma}\beta/2\!-\!XW^{\sigma})s^{\rho}
\!-\!\frac{1}{4}R_{\alpha\nu}^{\phantom{\alpha\nu}\sigma}s_{\kappa}
\varepsilon^{\rho\alpha\nu\kappa}\right]$\\ \\
\hline
\end{tabular}:
\end{eqnarray}
then its conservation law in polar form becomes
\begin{eqnarray}
\begin{tabular}{|c|}
\hline\\
\ \ $U^{\rho}\nabla_{\rho}P^{\sigma}\!=\!qF^{\sigma\alpha}U_{\alpha}
\!+\!X\nabla^{\sigma}W^{\alpha}S_{\alpha}+$\\
$+\nabla^{\rho}\left[-\frac{1}{2}\nabla^{\sigma}\beta S_{\rho}
\!+\!R^{\alpha\nu\sigma}S_{\alpha\nu\rho}\right]\label{NS}$\\ \\
\hline
\end{tabular}
\end{eqnarray}
which is the \emph{Navier-Stokes equation of motion for material fluids}.\footnote{Luca Fabbri, \textit{Class. Quant. Grav.} \textbf{41}, 245005 (2024).}

However, as we have just proven, it is always true given the set of field equations (\ref{divS}-\ref{curlS}). Nevertheless, it will be important for the discussion about the classical limit in section (\ref{motion}).
\section{Higher-order differential equations}\label{hode}
If we are interested also in field equations that might not be equivalent to the initial ones, we could also move to a higher-order of derivation.

We begin by considering the gauge field equations to compute the curl of the current, getting
\begin{eqnarray}
\nonumber
&\nabla^{[\nu}J^{\mu]}\!=\!\nabla^{\nu}\nabla_{\alpha}F^{\alpha\mu}
\!-\!\nabla^{\mu}\nabla_{\alpha}F^{\alpha\nu}=\\
\nonumber
&=\nabla_{\alpha}\nabla^{\nu}F^{\alpha\mu}
\!-\!\nabla_{\alpha}\nabla^{\mu}F^{\alpha\nu}
\!+\![\nabla^{\nu}\nabla_{\alpha}]F^{\alpha\mu}
\!-\![\nabla^{\mu}\nabla_{\alpha}]F^{\alpha\nu}=\\
\nonumber
&=\nabla_{\alpha}\nabla^{\alpha}F^{\nu\mu}
\!+\!F^{\alpha\rho}R_{\nu\mu\rho\alpha}
\!+\!F^{\rho\mu}R_{\rho\nu}\!-\!F^{\rho\nu}R_{\rho\mu}
\end{eqnarray}
in which (\ref{cauchy}) and $R_{[\rho\mu\nu]\alpha}\!=\!0$ were used. In terms of the irreducible curvature the above is just
\begin{eqnarray}
\nonumber
&\nabla_{\alpha}\nabla^{\alpha}F^{\mu\nu}
\!-\!C_{\mu\nu\alpha\rho}F^{\alpha\rho}\!+\!\frac{1}{3}RF^{\mu\nu}\!=\!\nabla^{[\mu}J^{\nu]}
\end{eqnarray}
which are valid in general.

We can do a similar derivation for the spinor equations. To such a purpose, let us consider (\ref{spinorfe}) in the form
\begin{eqnarray}
i\boldsymbol{\gamma}^{\mu}\boldsymbol{\nabla}_{\mu}\psi
\!=\!XW_{\sigma}\boldsymbol{\gamma}^{\sigma}\boldsymbol{\pi}\psi\!+\!m\psi
\label{auxspinor}
\end{eqnarray}
and compute its squared form
\begin{eqnarray}
\nonumber
i\boldsymbol{\gamma}^{\alpha}\boldsymbol{\nabla}_{\alpha}(i\boldsymbol{\gamma}^{\mu}\boldsymbol{\nabla}_{\mu}\psi)
\!=\!i\boldsymbol{\gamma}^{\alpha}\boldsymbol{\nabla}_{\alpha}(XW_{\sigma}\boldsymbol{\gamma}^{\sigma}\boldsymbol{\pi}\psi\!+\!m\psi):
\end{eqnarray}
applying (\ref{auxspinor}) on the right-hand side one more time gives
\begin{eqnarray}
\nonumber
&-\boldsymbol{\nabla}^{\mu}\boldsymbol{\nabla}_{\mu}\psi
\!-\!\boldsymbol{\sigma}^{\alpha\mu}[\boldsymbol{\nabla}_{\alpha},\!\boldsymbol{\nabla}_{\mu}]\psi
\!=\!iX\nabla_{\alpha}W_{\sigma}
\boldsymbol{\gamma}^{\alpha}\boldsymbol{\gamma}^{\sigma}\boldsymbol{\pi}\psi+\\
\nonumber
&+iXW_{\sigma}\boldsymbol{\gamma}^{\alpha}\boldsymbol{\gamma}^{\sigma}\boldsymbol{\pi}
\boldsymbol{\nabla}_{\alpha}\psi
\!+\!mXW_{\sigma}\boldsymbol{\gamma}^{\sigma}\boldsymbol{\pi}\psi\!+\!m^{2}\psi
\end{eqnarray}
where in the left-hand side identity (\ref{gamma2}) has been used. After simple re-arrangements we get
\begin{eqnarray}
\nonumber
&\boldsymbol{\nabla}^{2}\psi\!-\!\frac{1}{4}R\psi
\!+\!iqF_{\alpha\mu}\boldsymbol{\sigma}^{\alpha\mu}\psi
\!+\!iX(\partial W)_{\alpha\nu}\boldsymbol{\sigma}^{\alpha\nu}\boldsymbol{\pi}\psi+\\
\nonumber
&+iX\nabla_{\alpha}W^{\alpha}\boldsymbol{\pi}\psi
\!+\!iXW_{\sigma}\boldsymbol{\gamma}^{\alpha}\boldsymbol{\gamma}^{\sigma}\boldsymbol{\pi}
\boldsymbol{\nabla}_{\alpha}\psi+\\
\nonumber
&+mXW_{\sigma}\boldsymbol{\gamma}^{\sigma}\boldsymbol{\pi}\psi\!+\!m^{2}\psi\!=\!0
\end{eqnarray}
and using again (\ref{auxspinor}) gives
\begin{eqnarray}
\nonumber
&\boldsymbol{\nabla}^{2}\psi\!-\!\frac{1}{4}R\psi
\!+\!iqF_{\alpha\mu}\boldsymbol{\sigma}^{\alpha\mu}\psi
\!+\!iX(\partial W)_{\alpha\nu}\boldsymbol{\sigma}^{\alpha\nu}\boldsymbol{\pi}\psi+\\
\nonumber
&+iX\nabla_{\alpha}W^{\alpha}\boldsymbol{\pi}\psi
\!-\!4iXW_{\rho}\boldsymbol{\sigma}^{\rho\alpha}\boldsymbol{\pi}
\boldsymbol{\nabla}_{\alpha}\psi\!+\!X^{2}W^{2}\psi\!+\!m^{2}\psi\!=\!0
\end{eqnarray}
as our final result.

An analogous derivation can be done also for the polar spinor field equations. For this, we begin by introducing two new objects
\begin{eqnarray}
\nonumber
&\Sigma_{ij\mu}\!=\!R_{ij\mu}\!-\!2P_{\mu}u^{a}s^{b}\varepsilon_{abij}\\
\nonumber
&M^{ab}_{\phantom{ab}\mu}\!=\!\frac{1}{2}R_{ij\mu}\varepsilon^{ijab}
\!+\!2P_{\mu}u^{[a}s^{b]}
\end{eqnarray}
and in particular their contractions
\begin{eqnarray}
\nonumber
&\Sigma_{\alpha}\!=\!\Sigma_{\alpha\pi\mu}g^{\pi\mu}
\!=\!R_{\alpha\pi\mu}g^{\pi\mu}\!-\!2P^{\pi}u^{\nu}s^{\sigma}\varepsilon_{\alpha\pi\nu\sigma}\\
\nonumber
&M_{\alpha}\!=\!M_{\alpha\pi\mu}g^{\pi\mu}
\!=\!\frac{1}{2}R^{\nu\sigma\pi}\varepsilon_{\alpha\nu\sigma\pi}\!-\!2P^{\pi}u_{[\pi}s_{\alpha]}
\end{eqnarray}
in terms of which the polar spinor field equations (\ref{polarspinorfe}) become
\begin{eqnarray}
\nonumber
&\nabla_{\mu}\ln{\phi^{2}}\!+\!\Sigma_{\mu}\!+\!2ms_{\mu}\sin{\beta}\!=\!0\\
\nonumber
&\nabla_{\mu}\beta\!-\!2XW_{\mu}\!+\!M_{\mu}\!+\!2ms_{\mu}\cos{\beta}\!=\!0:
\end{eqnarray}
these can be re-written as
\begin{eqnarray}
&\nabla_{\mu}\phi^{2}\!=\!-\Sigma_{\mu}\phi^{2}\!-\!2m\phi^{2}s_{\mu}\sin{\beta}\label{auxSM1}\\
&\nabla_{\mu}\beta\!=\!2XW_{\mu}\!-\!M_{\mu}\!-\!2ms_{\mu}\cos{\beta}\label{auxSM2}
\end{eqnarray}
so that we can take their derivatives. We get respectively that
\begin{eqnarray}
\nonumber
&\nabla^{2}\phi^{2}\!=\!-\nabla_{\mu}\Sigma^{\mu}\phi^{2}
\!-\!\Sigma^{\mu}\nabla_{\mu}\phi^{2}
\!-\!2m\nabla_{\mu}\phi^{2}s^{\mu}\sin{\beta}-\\
\nonumber
&-2m\phi^{2}\nabla_{\mu}s^{\mu}\sin{\beta}
\!-\!2m\phi^{2}s^{\mu}\cos{\beta}\nabla_{\mu}\beta\\
\nonumber
&\nabla^{2}\beta\!=\!2X\nabla_{\mu}W^{\mu}\!-\!\nabla_{\mu}M^{\mu}
\!-\!2m\nabla_{\mu}s^{\mu}\cos{\beta}\!+\!2ms^{\mu}\sin{\beta}\nabla_{\mu}\beta
\end{eqnarray}
to which we can apply again (\ref{auxSM1}-\ref{auxSM2}) getting
\begin{eqnarray}
\nonumber
&\nabla^{2}\phi^{2}\!+\!(2m)^{2}\phi^{2}\!+\!\nabla_{\mu}\Sigma^{\mu}\phi^{2}
\!-\!\Sigma^{\mu}\Sigma_{\mu}\phi^{2}-\\
&\!\!\!\!\!\!\!\!-2ms^{\mu}(\Sigma_{\mu}\sin{\beta}\!+\!M_{\mu}\cos{\beta})\phi^{2}
\!+\!4m\phi^{2}XW_{\mu}s^{\mu}\cos{\beta}\!=\!0\label{Gord}\\
\nonumber
&\nabla^{2}\beta\!-\!(2m)^{2}\sin{\beta}\cos{\beta}\!-\!2X\nabla_{\mu}W^{\mu}-\\
&\!\!\!\!\!\!\!\!\!\!\!\!\!\!\!\!-4mXW_{\mu}s^{\mu}\sin{\beta}
\!+\!2ms^{\mu}(\Sigma_{\mu}\cos{\beta}\!+\!M_{\mu}\sin{\beta})
\!+\!\nabla_{\mu}M^{\mu}\!=\!0\label{sinGord}
\end{eqnarray}
as general equations, although with $\sin{\beta}$ and $\cos{\beta}$ dependencies. To remove them, observe that the d'Alembertian for the squared-module
\begin{eqnarray}
\nonumber
&\nabla^{2}\phi^{2}\!=\!\nabla_{\mu}\nabla^{\mu}\phi^{2}
\!=\!\nabla_{\mu}(2\phi\nabla^{\mu}\phi)
\!=\!2\nabla_{\mu}\phi\nabla^{\mu}\phi\!+\!2\phi\nabla^{2}\phi
\end{eqnarray}
is expanded as
\begin{eqnarray}
\nonumber
&2\phi\nabla^{2}\phi\!=\!\nabla^{2}\phi^{2}\!-\!2\nabla_{\mu}\phi\nabla^{\mu}\phi=\\
\nonumber
&=\nabla^{2}\phi^{2}\!-\frac{1}{2}\phi^{2}\Sigma^{\mu}\Sigma_{\mu}
\!+\!2m^{2}\phi^{2}|\sin{\beta}|^2\!-\!2m\phi^{2}s_{\mu}\Sigma^{\mu}\sin{\beta}
\end{eqnarray}
having used (\ref{auxSM1}). Employing now (\ref{Gord}) we obtain
\begin{eqnarray}
\nonumber
&\nabla^{2}\phi
\!+\!\frac{1}{2}(\nabla_{\mu}\Sigma^{\mu}\!-\!\frac{1}{2}\Sigma^{\mu}\Sigma_{\mu})\phi
\!=\!-2m^{2}\phi\!-\!2XmW^{\mu}s_{\mu}\cos{\beta}\phi+\\
\nonumber
&+ms^{\mu}M_{\mu}\cos{\beta}\phi\!+\!m^{2}|\sin{\beta}|^2\phi
\end{eqnarray}
where $ms_{\mu}\Sigma^{\mu}\sin{\beta}$ has been cancelled. For a further simplification, we can notice that by squaring (\ref{auxSM2}) we get instead
\begin{eqnarray}
\nonumber
&|\nabla\beta/2|^{2}=X^{2}W^{\mu}W_{\mu}\!-\!XM_{\mu}W^{\mu}\!-\!2Xms_{\mu}W^{\mu}\cos{\beta}+\\
\nonumber
&+\frac{1}{4}M_{\mu}M^{\mu}\!+\!ms_{\mu}M^{\mu}\cos{\beta}\!-\!m^{2}|\cos{\beta}|^{2}
\end{eqnarray}
where now $ms_{\mu}M^{\mu}\cos{\beta}$ appears with the opposite sign. Therefore, subtracting the two last equations gives
\begin{eqnarray}
\nonumber
&\nabla^{2}\phi\!+\!m^{2}\phi\!-\!|\nabla\beta/2|^{2}\phi
\!+\!\frac{1}{2}(\nabla_{\mu}\Sigma^{\mu}\!-\!\frac{1}{2}\Sigma^{\mu}\Sigma_{\mu}
\!+\!\frac{1}{2}M_{\mu}M^{\mu})\phi=\\
\nonumber
&=-X^{2}W^{\mu}W_{\mu}\phi\!+\!XM_{\mu}W^{\mu}\phi
\end{eqnarray}
or better still
\begin{eqnarray}
\nonumber
&\left|\nabla\beta/2\right|^{2}\!-\!m^{2}\!-\!\phi^{-1}\nabla^{2}\phi
\!+\!\frac{1}{2}(-\nabla_{\mu}\Sigma^{\mu}
\!+\!\frac{1}{2}\Sigma^{\mu}\Sigma_{\mu}\!-\!\frac{1}{2}M_{\mu}M^{\mu}-\\
\nonumber
&-2X^{2}W^{\mu}W_{\mu}\!+\!2XM_{\mu}W^{\mu})\!=\!0
\end{eqnarray}
in which $\phi$ has been isolated. With very similar techniques, and using (\ref{sinGord}), one could have proven also that
\begin{eqnarray}
\nonumber
&\nabla^{\mu}\left(\phi^{2}\nabla_{\mu}\beta\right)
\!-\!(2X\nabla_{\nu}W^{\nu}-\\
\nonumber
&-2XW^{\mu}\Sigma_{\mu}\!-\!\nabla_{\mu}M^{\mu}
\!+\!M_{\mu}\Sigma^{\mu})\phi^{2}\!=\!0
\end{eqnarray}
in which the gradient of $\beta$ is isolated.

In summary, from the gauge field equations we can obtain
\begin{eqnarray}
&\begin{tabular}{|c|}
\hline\\
$\nabla_{\alpha}\nabla^{\alpha}F^{\mu\nu}
\!-\!C_{\mu\nu\alpha\rho}F^{\alpha\rho}\!+\!\frac{1}{3}RF^{\mu\nu}\!=\!\nabla^{[\mu}J^{\nu]}
\label{higherMax}$\\ \\
\hline
\end{tabular}
\end{eqnarray}
as a higher-order gauge field equation.

From the spinor field equations we can obtain
\begin{eqnarray}
&\!\!\!\!\!\!\!\!\!\!\!\!\!\!\!\begin{tabular}{|c|}
\hline\\
$\boldsymbol{\nabla}^{2}\psi
\!-\!4iXW_{\rho}\boldsymbol{\sigma}^{\rho\alpha}\boldsymbol{\pi}\boldsymbol{\nabla}_{\alpha}\psi
\!+\![iX(\partial W)_{\alpha\nu}\boldsymbol{\sigma}^{\alpha\nu}\boldsymbol{\pi}+$\\
$+iX\nabla_{\alpha}W^{\alpha}\boldsymbol{\pi}
\!+\!X^{2}W^{2}\mathbb{I}
\!+\!iqF_{\alpha\mu}\boldsymbol{\sigma}^{\alpha\mu}
\!-\!\frac{1}{4}R\mathbb{I}
\!+\!m^{2}\mathbb{I}]\psi\!=\!0\label{Lich}$\\ \\
\hline
\end{tabular}
\end{eqnarray}
as a higher-order spinor field equation called \emph{Lichnerowicz equation}\index{Lichnerowicz Equation}.

We define the combined tensor and its dual
\begin{eqnarray}
&\begin{tabular}{|c|}
\hline\\
\ \ $\Sigma_{ij\mu}\!=\!R_{ij\mu}\!-\!2P_{\mu}u^{a}s^{b}\varepsilon_{abij}$\ \ \\ \\
\hline
\end{tabular}\\
&\begin{tabular}{|c|}
\hline\\
\ \ $M^{ab}_{\phantom{ab}\mu}\!=\!\frac{1}{2}R_{ij\mu}\varepsilon^{ijab}
\!+\!2P_{\mu}u^{[a}s^{b]}$\ \ \\ \\
\hline
\end{tabular}
\label{Sigma}
\end{eqnarray}
with contractions
\begin{eqnarray}
&\begin{tabular}{|c|}
\hline\\
\ \ $\Sigma_{\alpha}\!=\!\Sigma_{\alpha\pi\mu}g^{\pi\mu}
\!=\!R_{\alpha\pi\mu}g^{\pi\mu}\!-\!2P^{\pi}u^{\nu}s^{\sigma}\varepsilon_{\alpha\pi\nu\sigma}$\ \ \\ \\
\hline
\end{tabular}\\
&\begin{tabular}{|c|}
\hline\\
\ \ $M_{\alpha}\!=\!M_{\alpha\pi\mu}g^{\pi\mu}
\!=\!\frac{1}{2}R^{\nu\sigma\pi}\varepsilon_{\alpha\nu\sigma\pi}\!-\!2P^{\pi}u_{[\pi}s_{\alpha]}$\ \ \\ \\
\hline
\end{tabular}:
\end{eqnarray}
with these, from the polar spinor field equations we can obtain
\begin{eqnarray}
&\!\!\!\!\!\!\!\!\begin{tabular}{|c|}
\hline\\
\ \ $\nabla^{\mu}\left(\phi^{2}\nabla_{\mu}\beta\right)
\!-\!(2X\nabla_{\nu}W^{\nu}\!-\!2XW^{\mu}\Sigma_{\mu}-$\\
$-\nabla_{\mu}M^{\mu}
\!+\!M_{\mu}\Sigma^{\mu})\phi^{2}\!=\!0\label{cont}$\ \ \\ \\
\hline
\end{tabular}\\
&\!\!\!\!\!\!\!\!\!\!\!\!\!\!\!\!\begin{tabular}{|c|}
\hline\\
\ \ $\left|\nabla\beta/2\right|^{2}\!-\!m^{2}\!-\!\phi^{-1}\nabla^{2}\phi
\!+\!\frac{1}{2}(-2X^{2}W^{2}\!+\!2XM_{\mu}W^{\mu}-$\\
$-\nabla_{\mu}\Sigma^{\mu}\!+\!\frac{1}{2}\Sigma^{\mu}\Sigma_{\mu}
\!-\!\frac{1}{2}M_{\mu}M^{\mu})\!=\!0\label{HJII}$\ \ \\ \\
\hline
\end{tabular}
\end{eqnarray}
as higher-order polar spinor field equations.
\chapter{Dynamics: Solutions}
\section{The gravitational field}\label{grav}
Everything done so far is general. From now on, we shall proceed to investigate the characters of specific situations.

We begin with some remarks about the metric of the spacetime.

Despite developing a theory about the dynamics of the spacetime metric, we never mentioned this to be the gravitational field. This was to show that such a theory can be developed on general grounds, with no regard for interpretations. Hence, with appropriate limits, the metric field equations acquire a form similar to the one we already know from Newton gravity, and the parallel would eventually lead to interpreting the spacetime metric as gravitation.

Yet, it is interesting to discuss this interpretation by using the principle of equivalence, as well as some mathematical tools.

We begin by defining the transformation of coordinates
\begin{eqnarray}
\nonumber
&x'^{\beta}\!=\!x^{\beta}\!+\!\frac{1}{2}\Lambda^{\beta}_{\mu\nu}|_{x=0}x^{\mu}x^{\nu}
\end{eqnarray}
for a system having the zero in the origin. We can write the transformation Jacobian according to
\begin{eqnarray}
\nonumber
&\frac{\partial x'^{\beta}}{\partial x^{\rho}}\!=\!\delta^{\beta}_{\rho}
\!+\!\Lambda^{\beta}_{\rho\nu}|_{x=0}x^{\nu}
\end{eqnarray}
from which we eventually get
\begin{eqnarray}
\nonumber
&\frac{\partial}{\partial x^{\nu}}\frac{\partial x'^{\beta}}{\partial x^{\mu}}
\!=\!\Lambda^{\beta}_{\mu\nu}|_{x=0}
\end{eqnarray}
and finally
\begin{eqnarray}
\nonumber
&\Lambda'^{\alpha'}_{\mu'\nu'}|_{x=0}=\\
\nonumber
&=\frac{\partial x^{\nu}}{\partial x'^{\nu'}}
\frac{\partial x'^{\alpha'}}{\partial x^{\alpha}}\!
\left[\Lambda^{\alpha}_{\mu\nu}
\!-\!\frac{\partial }{\partial x^{\nu}}\frac{\partial x'^{\beta'}}{\partial x^{\mu}}
\frac{\partial x^{\alpha}}{\partial x'^{\beta'}}\!\right]
\!\frac{\partial x^{\mu}}{\partial x'^{\mu'}}|_{x=0}\!=\\
\nonumber
&=\left[\Lambda^{\alpha}_{\mu\nu}-\Lambda^{\alpha}_{\mu\nu}\right]|_{x=0}=0
\end{eqnarray}
which is always valid provided that the neighborhood about the origin be small enough to allow $\Lambda^{\alpha}_{\mu\nu}|_{x=0}$ to be nearly constant.

We can state the \emph{Weyl theorem}\index{Weyl Theorem} by saying that \emph{it is always possible to find a system of coordinates in which it is always possible to find points around which the symmetric connection vanishes}.

On the other hand, we have \emph{Einstein equivalence principle}\index{Einstein Equivalence Principle} saying that \emph{it is always possible to find a system of reference in which locally the effects of the gravitational field can be vanished}.

The former is a mathematical fact; the latter is a physical principle: together, they concur to suggest that the ``symmetric connection'' is where the ``gravitational field'' is encoded. Or in other words, \emph{the gravitational field is encoded by the metric of the spacetime}.

At this point one may ask, given that the gravitational information is contained beside the inertial information in the metric and metric connection, how we can distinguish them. The answer is that gravity and inertia are indistinguishable only locally. Globally there is always a way to tell them apart. To enlarge the treatment so to include global considerations, one must take into account the metric curvature, because this is the derivative of the metric connection, the second-order derivative of the metric. Let us then study how to achieve the global extension of the local vanishing theorem.

We know as a general result, the Frobenius theorem, that whenever the integrability conditions
\begin{eqnarray}
\nonumber
\frac{\partial F_{j i}(x)}{\partial x^{k}}-\frac{\partial F_{j k}(x)}{\partial x^{i}}=0
\end{eqnarray}
are valid, then a given set of differential equations
\begin{eqnarray}
\nonumber
\frac{\partial y_{j}}{\partial x^{i}}=F_{j i}(x,y)
\end{eqnarray}
has a unique solution. For our purposes, it will be helpful to consider a particular form of the integrability conditions given according to
\begin{eqnarray}
\nonumber
\frac{\partial F_{j i}(x,y)}{\partial x^{k}}+
\sum_{r} \frac{\partial F_{j i}(x,y)}{\partial y_{r}}F_{r k}(x,y)-\\
\nonumber
-\frac{\partial F_{j k}(x,y)}{\partial x^{i}}-
\sum_{r} \frac{\partial F_{j k}(x,y)}{\partial y_{r}}F_{r i}(x,y)=0
\end{eqnarray}
after having used the fact that
\begin{eqnarray}
\nonumber
\frac{\partial F_{j i}(x)}{\partial x^{k}}
=\frac{\partial F_{j i}(x, y(x))}{\partial x^{k}}
+\sum_{r} \frac{\partial F_{j i}(x,y(x))}{\partial y_{r}}\frac{\partial y_{r}}{\partial x^{k}}=\\
\nonumber
=\frac{\partial F_{j i}(x, y)}{\partial x^{k}}
+\sum_{r} \frac{\partial F_{j i}(x,y)}{\partial y_{r}}F_{r k}(x,y).
\end{eqnarray}
Let us now take this theorem in two specific forms: one is the linear case, for which
\begin{eqnarray}
\nonumber
\frac{\partial F^{a}_{j i}(x)}{\partial x^{k}}\!-\!\frac{\partial F^{a}_{j k}(x)}{\partial x^{i}}
\!+\!F^{a}_{r k}(x)F^{r}_{j i}(x)\!-\!F^{a}_{r i}(x)F^{r}_{j k}(x)\!=\!0
\end{eqnarray}
imply that the differential equations
\begin{eqnarray}
\nonumber
\frac{\partial y_{j}}{\partial x^{i}}=\sum_{k} F^{k}_{ji}(x)y_{k}
\end{eqnarray}
admit a unique solution; another is the case for which if
\begin{eqnarray}
\nonumber
\frac{\partial y_{i}(x)}{\partial x^{k}}-\frac{\partial y_{k}(x)}{\partial x^{i}}=0
\end{eqnarray}
then we can find a solution for the differential equations
\begin{eqnarray}
\nonumber
\frac{\partial x'}{\partial x^{i}}=y_{i}(x,x').
\end{eqnarray}
By taking the specific form given by
\begin{eqnarray}
\nonumber
\frac{\partial y_{j}}{\partial x^{i}}=\sum_{k} F^{k}_{ji}(x)y_{k}
\end{eqnarray}
when it is also given that
\begin{eqnarray}
\nonumber
F^{a}_{rk}(x)-F^{a}_{kr}(x)=0
\end{eqnarray}
we obtain that
\begin{eqnarray}
\nonumber
\frac{\partial x'}{\partial x^{i}}=y_{i}(x,x')
\end{eqnarray}
as general results. The two conditions
\begin{eqnarray}
\nonumber
\frac{\partial y_{j}}{\partial x^{i}}=\sum_{k} F^{k}_{ji}(x)y_{k}\ \ \ \ \ \ \ \ \mathrm{and}
\ \ \ \ \ \ \ \ \nonumber
\frac{\partial x'}{\partial x^{i}}=y_{i}(x,x')
\end{eqnarray}
together give
\begin{eqnarray}
\nonumber
\frac{\partial }{\partial x^{i}}\frac{\partial x'}{\partial x^{j}}
-\sum_{k} F^{k}_{ji}\frac{\partial x'}{\partial x^{k}}=0
\end{eqnarray}
which hold also in general. By interpreting $F^{k}_{ji}$ as the connection, we may read the above result as the fact that if the connection is such that
\begin{eqnarray}
\nonumber
F^{a}_{rk}(x)-F^{a}_{kr}(x)=0
\end{eqnarray}
and if it is also such that
\begin{eqnarray}
\nonumber
\frac{\partial F^{a}_{j i}(x)}{\partial x^{k}}\!-\!\frac{\partial F^{a}_{j k}(x)}{\partial x^{i}}
\!+\!F^{a}_{r k}(x)F^{r}_{j i}(x)\!-\!F^{a}_{r i}(x)F^{r}_{j k}(x)\!=\!0
\end{eqnarray}
then the connection can be transformed as
\begin{eqnarray}
\nonumber
\frac{\partial }{\partial x^{i}}\frac{\partial x'}{\partial x^{j}}
-\sum_{k} F^{k}_{ji}\frac{\partial x'}{\partial x^{k}}=0
\end{eqnarray}
showing that there exists a global coordinate system in which everywhere the connection is equal to zero. The converse is also true. If there is a coordinate system in which everywhere the connection vanishes then in that coordinate system the metric curvature is identically zero. And if there exists a coordinate system in which we get the vanishing of some tensor, then we can be sure that in every coordinate system we have the vanishing of that tensor, and consequently the result is general. Having proven both directions of the implication, we may therefore conclude that the two conditions are equivalent.

Therefore, we may say that \emph{it is always possible to find a system of coordinates in which it is always possible to find a region where globally the metric connection vanishes if and only if everywhere in that region the metric curvature vanishes identically}.

As a consequence \emph{the gravitational field is encoded by the metric, metric connection and metric curvature tensor of the spacetime}.

Because we have seen that the gravitational degrees of freedom are encoded by the metric and the metric connection then they are also encoded by the metric curvature of the spacetime. However, the metric is a tensor that can never be zero (since it is not degenerate), while the metric connection is not a tensor (by construction), and hence they both always contain also inertial information beside the gravitational information, while the metric curvature is a tensor (which could also vanish), and as such the inertial information is filtered out. Therefore, if the connection is equal to zero, then we cannot know whether this is the case because gravity is absent or because gravity is present but locally compensated by non-inertial accelerations; and if the connection is not zero, then we cannot know whether this is the case because gravity is present or because gravity is absent but locally simulated by non-inertial accelerations. But if the curvature is zero then we know it is because gravity is absent, and if the curvature is not zero then we know it is because gravity is present. This statement is covariant.

Finally \emph{the metric curvature tensor of the spacetime contains all and only the gravitational information of a given system}.

Finally, we have to clarify a common misconception around this principle in the relationship between its so-called strong version and weak version. According to the weak version we have that the gravitational mass, that is the source of the gravitational field, is equal to the inertial mass, the resistance of a body to variations of its state of motion. The misconception is that it is believed that the strong version implies the weak version. This is true, indeed, but only when the Newton equation of motion is taken into account. On the other hand, for general situations in which the Newton law is not valid, such as for instance in quantum systems when the Schr\"{o}dinger equation, or the Dirac equations, hold, it is not possible to derive the weak form from the strong form. In the Schr\"{o}dinger equation, as well as in the Dirac equations, the mass of the particle is explicitly present, so the weak version cannot be valid, but the strong version, that is the equivalence spacetime curvature and gravitation, is still valid in general.
\section{Examples of flat non-zero tensorial connection}\label{fnztensconn}
In the previous section we have seen that if the curvature is non-zero there can be no zero metric connection, and conversely that if the curvature is zero then it is always possible to find a system of coordinates in which the metric connection is zero.

The situation is different for the tensorial connection because it is a tensor: because of (\ref{Riemann}) it is clear that non-zero curvature possesses a non-zero $R_{ab\nu}$ necessarily, but the zero curvature condition
\begin{eqnarray}
&\nabla_{\mu}R^{i}_{\phantom{i}j\nu}\!-\!\nabla_{\nu}R^{i}_{\phantom{i}j\mu}
\!+\!R^{i}_{\phantom{i}k\mu}R^{k}_{\phantom{k}j\nu}
\!-\!R^{i}_{\phantom{i}k\nu}R^{k}_{\phantom{k}j\mu}\!=\!0\label{zc}
\end{eqnarray}
can have solutions in the form of non-zero $R_{ab\nu}$, apart from having the solution $R_{ab\nu}\!=\!0$ as is obvious. To show that there exists such an intermediate case, we will build an explicit example.

An example of non-zero tensorial connection solution of (\ref{zc}) is found in spherical coordinates, with the metric given by
\begin{eqnarray}
\nonumber
&g_{tt}\!=\!1\ \ \ \ \ \ \ \ g_{rr}\!=\!-1\\
\nonumber
&g_{\theta\theta}\!=\!-r^{2}\ \ \ \ \ \ \ \ g_{\varphi\varphi}\!=\!-r^{2}|\!\sin{\theta}|^{2}
\end{eqnarray}
and the connection
\begin{eqnarray}
\nonumber
&\Lambda^{\theta}_{\theta r}\!=\!\Lambda^{\varphi}_{\varphi r}\!=\!\frac{1}{r}\ \ \ \ \ \ \ \
\Lambda^{r}_{\theta\theta}\!=\!-r\ \ \ \ \ \ \ \
\Lambda^{\varphi}_{\varphi\theta}\!=\!\cot{\theta}\\
\nonumber
&\Lambda^{r}_{\varphi\varphi}\!=\!-r|\!\sin{\theta}|^{2}\ \ \ \
\Lambda^{\theta}_{\varphi\varphi}\!=\!-\cos{\theta}\sin{\theta}
\end{eqnarray}
resulting in zero curvature as wanted.

Let us then look for the tensorial connection that can be generated by the specific type of velocity
\begin{eqnarray}
&u_{t}\!=\!\cosh{\alpha}\ \ \ \ \ \ \ \ \ \ \ \ \ \ \ \
u_{\varphi}\!=\!r\sin{\theta}\sinh{\alpha}\label{u}
\end{eqnarray}
with $\alpha\!=\!\alpha(r,\theta)$ generic function. Orthogonality between vectors $u_{k}$ and $s_{k}$ indicates that we may take $s_{k}$ having the radial and elevational components solely, so that due to normalization, we can take
\begin{eqnarray}
&s_{r}\!=\!\cos{\gamma}\ \ \ \ \ \ \ \ \ \ \ \ \ \ \ \
s_{\theta}\!=\!r\sin{\gamma}\label{s}
\end{eqnarray}
with $\gamma\!=\!\gamma(r,\theta)$ another generic function.

This choice gives the tetrads
\begin{eqnarray}
&\!\!\!\!\xi^{0}_{t}\!=\!\cosh{\alpha}\ \ \ \
\xi^{2}_{t}\!=\!\sinh{\alpha}\\
&\!\!\!\!\xi^{1}_{r}\!=\!\sin{\gamma}\ \ \ \
\xi^{3}_{r}\!=\!-\cos{\gamma}\\
&\!\!\!\!\xi^{1}_{\theta}\!=\!-r\cos{\gamma}\ \ \ \
\xi^{3}_{\theta}\!=\!-r\sin{\gamma}\\
&\!\!\!\!\xi^{0}_{\varphi}\!=\!r\sin{\theta}\sinh{\alpha}\ \ \ \
\xi^{2}_{\varphi}\!=\!r\sin{\theta}\cosh{\alpha}
\end{eqnarray}
and dual tetrads
\begin{eqnarray}
&\!\!\!\!\xi_{0}^{t}\!=\!\cosh{\alpha}\ \ \ \ \xi_{2}^{t}\!=\!-\sinh{\alpha}\\
&\!\!\!\!\xi_{1}^{r}\!=\!\sin{\gamma}\ \ \ \ \xi_{3}^{r}\!=\!-\cos{\gamma}\\
&\!\!\!\!\xi_{1}^{\theta}\!=\!-\frac{1}{r}\cos{\gamma}\ \ \ \
\xi_{3}^{\theta}\!=\!-\frac{1}{r}\sin{\gamma}\\
&\!\!\!\!\xi_{0}^{\varphi}\!=\!-\frac{1}{r\sin{\theta}}\sinh{\alpha}\ \ \ \
\xi_{2}^{\varphi}\!=\!\frac{1}{r\sin{\theta}}\cosh{\alpha}
\end{eqnarray}
from which the spin connection is
\begin{eqnarray}
&C_{02r}\!=\!-\partial_{r}\alpha\\
&C_{13r}\!=\!-\partial_{r}(\theta\!+\!\gamma)\\
&C_{02\theta}\!=\!-\partial_{\theta}\alpha\\
&C_{13\theta}\!=\!-\partial_{\theta}(\theta\!+\!\gamma)\\
&C_{01\varphi}\!=\!-\cos{(\theta\!+\!\gamma)}\sinh{\alpha}\\
&C_{03\varphi}\!=\!-\sin{(\theta\!+\!\gamma)}\sinh{\alpha}\\
&C_{23\varphi}\!=\!\sin{(\theta\!+\!\gamma)}\cosh{\alpha}\\
&C_{12\varphi}\!=\!-\cos{(\theta\!+\!\gamma)}\cosh{\alpha}
\end{eqnarray}
which again gives a zero curvature tensor.

Let us now try to employ (\ref{ds-du}) to solve for $R_{ijk}$: as a first step
\begin{eqnarray}
&r\sin{\theta}\partial_{\theta}\alpha\!=\!R_{t\varphi\theta}\\
&r\sin{\theta}\partial_{r}\alpha\!=\!R_{t\varphi r}\\
&-r(1\!+\!\partial_{\theta}\gamma)\!=\!R_{r\theta\theta}\\
&r\partial_{r}\gamma\!=\!R_{\theta rr}
\end{eqnarray}
linking the derivatives of the two functions to four of the components of the $R_{ijk}$ tensor. Then
\begin{eqnarray}
&\!rR_{rt\varphi}\!=\!R_{t\theta\varphi}\tan{\gamma}\\
&\!\!r\sin{\theta}R_{t\theta\varphi}\!=\!(R_{\varphi\theta\varphi}
\!-\!r^{2}\cos{\theta}\sin{\theta})\tanh{\alpha}\\
&\!\!\!\!(R_{\varphi\theta\varphi}\!-\!r^{2}\sin{\theta}\cos{\theta})\tan{\gamma}\!=\!
r(R_{r\varphi\varphi}\!+\!r|\!\sin{\theta}|^{2})\\
&\!\!(R_{r\varphi\varphi}\!+\!r|\!\sin{\theta}|^{2})\tanh{\alpha}
\!=\!r\sin{\theta}R_{rt\varphi}
\end{eqnarray}
as well as
\begin{eqnarray}
&rR_{rtt}\!=\!R_{t\theta t}\tan{\gamma}\\
&r\sin{\theta}R_{t\theta t}\!=\!R_{\varphi\theta t}\tanh{\alpha}\\
&R_{\varphi\theta t}\tan{\gamma}\!=\!rR_{r\varphi t}\\
&R_{r\varphi t}\tanh{\alpha}\!=\!r\sin{\theta}R_{rtt}
\end{eqnarray}
and
\begin{eqnarray}
&rR_{rtr}\!=\!R_{t\theta r}\tan{\gamma}\\
&r\sin{\theta}R_{t\theta r}\!=\!R_{\varphi\theta r}\tanh{\alpha}\\
&R_{\varphi\theta r}\tan{\gamma}\!=\!rR_{r\varphi r}\\
&R_{r\varphi r}\tanh{\alpha}\!=\!r\sin{\theta}R_{rtr}
\end{eqnarray}
with
\begin{eqnarray}
&rR_{rt\theta}\!=\!R_{t\theta\theta}\tan{\gamma}\\
&r\sin{\theta}R_{t\theta\theta}\!=\!R_{\varphi\theta\theta}\tanh{\alpha}\\
&R_{\varphi\theta\theta}\tan{\gamma}\!=\!rR_{r\varphi\theta}\\
&R_{r\varphi\theta}\tanh{\alpha}\!=\!r\sin{\theta}R_{rt\theta}
\end{eqnarray}
grouped in four blocks of four relations. In every one of these blocks the four components are mutually related, but all different blocks are independent on one another. Therefore, it is possible to set an entire block to zero while leaving different from zero all others.

As another hypothesis, we choose all components null apart from
\begin{eqnarray}
&R_{r\varphi\varphi}\!=\!-r|\!\sin{\theta}|^{2}\\
&R_{\theta\varphi\varphi}\!=\!-r^{2}\cos{\theta}\sin{\theta}
\end{eqnarray}
as well as
\begin{eqnarray}
&r\sin{\theta}\partial_{\theta}\alpha\!=\!R_{t\varphi\theta}\\
&r\sin{\theta}\partial_{r}\alpha\!=\!R_{t\varphi r}\\
&-r(1\!+\!\partial_{\theta}\gamma)\!=\!R_{r\theta\theta}\\
&r\partial_{r}\gamma\!=\!R_{\theta rr}
\end{eqnarray}
which has identically vanishing curvature tensor.

This is an example of tensorial connection that is clearly non-zero, although its curvature is zero, as we intended to show.

The complementary case of the gauge tensorial connection is very much easier: $P_{\mu}\!=\!\nabla_{\mu}S$ for some scalar $S$ is a generally non-zero gauge tensorial connection, with zero gauge strength, as well known.

These two cases are explicit example of tensorial connections that are clearly not zero but whose corresponding curvatures vanish identically. Non-zero solutions of the zero curvature tensor mean that the tensorial connection describes some form of inertial acceleration in terms of some covariant object. The fact that we can no longer define inertial accelerations as what can be vanished with a choice of frame does not mean that inertial accelerations cannot be defined, and in fact we can still define them as those accelerations that have no curvature and which cannot therefore be due to any external source.

In the case of the gauge tensorial connection, that is the momentum, such a circumstance is well known: the Aharonov-Bohm effect\index{Aharonov-Bohm Effect}.

These tensorial connections will also be employed in applications in the next sections, so we better sum them up as
\begin{eqnarray}
&R_{t\varphi\theta}\!=\!r\sin{\theta}\partial_{\theta}\alpha
\ \ \ \ \ \ \ \ R_{t\varphi r}\!=\!r\sin{\theta}\partial_{r}\alpha\label{physboost}\\
&R_{r\theta\theta}\!=\!-r(1\!+\!\partial_{\theta}\gamma)
\ \ \ \ \ \ \ \ R_{\theta rr}\!=\!r\partial_{r}\gamma\label{physrot}
\end{eqnarray}
\begin{eqnarray}
&R_{r\varphi\varphi}\!=\!-r|\!\sin{\theta}|^{2}\label{geom1}\\
&R_{\theta\varphi\varphi}\!=\!-r^{2}\cos{\theta}\sin{\theta}\label{geom2}
\end{eqnarray}
for the spacetime tensorial connection and
\begin{eqnarray}
&P_{t}\!=\!E\ \ \ \ \ \ \ \ \ \ \ \ \ \ \ \ P_{\varphi}\!=\!L
\label{EL}
\end{eqnarray}
for the momentum with $E$ and $L$ as energy and angular momentum.

We will now see an application looking for exact solutions.
\section{Spherically-symmetric static potentials}\label{ssspot}
Let us now try to see in what manner the results found in the previous section can be used to look for exact solutions.

To test the ground, we begin by recovering known solutions, such as those obtained for the spinor in an external electrostatic field. This will be done in two steps, first seeing what happens for general spherically symmetric potentials, then specifying to the Coulomb one.

We will therefore assume that in (\ref{EL}) we have
\begin{eqnarray}
&P_{t}\!=\!E\!+\!V\ \ \ \ \ \ \ \ \ \ \ \ \ \ \ \ P_{\varphi}\!=\!-1/2
\end{eqnarray}
where $V\!=\!V(r)$ is a \emph{generalized Coulomb-like potential}.

As for the tensorial connection, (\ref{geom1}-\ref{geom2}) are fixed, but for the components (\ref{physboost}-\ref{physrot}) the rapidity and the angle are chosen so that
\begin{eqnarray}
&\!\!\!\!\!\!\!\!\sinh{\alpha}\!=\!-\frac{\sin{\theta}}{\sqrt{\Omega^{2}+|\cos{\theta}|^{2}}}
\ \ \ \ \ \ \ \ \cosh{\alpha}\!=\!\frac{\sqrt{\Omega^{2}+1}}{\sqrt{\Omega^{2}+|\cos{\theta}|^{2}}}
\label{rapidity}\\
&\!\!\!\!\!\!\!\!\sin{\gamma}\!=\!\frac{\Omega\sin{\theta}}{\sqrt{\Omega^{2}+|\cos{\theta}|^{2}}}
\ \ \ \ \ \ \ \ \cos{\gamma}\!=\!-\frac{\sqrt{\Omega^{2}+1}\cos{\theta}}{\sqrt{\Omega^{2}+|\cos{\theta}|^{2}}}\label{angle}
\end{eqnarray}
in terms of $\Omega\!=\!\Omega(r)$ unknown function.

With the additional assumption for which
\begin{eqnarray}
&\!\!\!\!\!\!\!\!\sin{\beta}\!=\!-\frac{\cos{\theta}}{\sqrt{\Omega^{2}+|\cos{\theta}|^{2}}}
\ \ \ \ \ \ \ \ \cos{\beta}\!=\!\frac{\Omega}{\sqrt{\Omega^{2}+|\cos{\theta}|^{2}}}
\end{eqnarray}
we get that the polar spinor field equations (\ref{polarspinorfe}) will exhibit variable separability: in fact, upon substitution, one would get
\begin{eqnarray}
\phi^{2}\!=\!Ke^{-G}r^{-2}\sqrt{\Omega^{2}\!+\!|\!\cos{\theta}|^{2}}
\end{eqnarray}
with $K$ integration constant and $G\!=\!G(r)$ such that
\begin{eqnarray}
&G'\!=\!2[m\sqrt{\Omega^{2}+1}\!-\!\Omega(E+V)]\label{BETA}
\end{eqnarray}
in terms of
\begin{eqnarray}
&\!\!\!\!\!\!\!\!\!\!\!\!\!\!\!\!r\Omega'\!=\!
-2\sqrt{\Omega^{2}+1}[(E+V)r\sqrt{\Omega^{2}\!+\!1}\!-\!1\!-\!mr\Omega]\label{ALPHA}
\end{eqnarray}
depending only on the potential.

Setting now $\Omega\!=\!-\sinh{(\ln{Z})}$ gives
\begin{eqnarray}
&Z'=(E\!+\!V\!+\!m)Z^{2}\!-\!(2/r)Z\!+\!(E\!+\!V\!-\!m)\label{Zi}\\
&G'\!=\![(E\!+\!V\!+\!m)Z^{2}\!-\!(E\!+\!V\!-\!m)]/Z\label{Gi}
\end{eqnarray}
which are treated by solving the first for $Z$, and hence plugging the result into the second and performing the integration.

Because (\ref{Zi}) is a Riccati equation it always admits solutions.

We will now go forward to face an important case.
\section{The hydrogen atom}\label{H}
Let us consider equations (\ref{Zi}-\ref{Gi}) and see what happens when we require variable separability in the module. Since this means that $\Omega$ must be a constant, $Z$ has to be constant, and so
\begin{eqnarray}
(E+V+m)Z^{2}\!-\!(2/r)Z\!+\!(E+V-m)\!=\!0
\end{eqnarray}
meaning that
\begin{eqnarray}
&V\!=\!-E\!-\!m\frac{Z^{2}-1}{Z^{2}+1}\!+\!\frac{1}{r}\frac{2Z}{Z^{2}+1}
\end{eqnarray}
which is just the (shifted and re-scaled) Coulomb potential. Setting
\begin{eqnarray}
V\!=\!\alpha/r
\end{eqnarray}
where $q^{2}\!\equiv\!\alpha$ is the fine-structure constant, we must then have
\begin{eqnarray}
&\alpha\!=\!\frac{2Z}{Z^{2}+1}\ \ \ \ \ \ \ \ \mathrm{and}
\ \ \ \ \ \ \ \ -E\!-\!m\frac{Z^{2}-1}{Z^{2}+1}\!=\!0
\end{eqnarray}
which can be inverted: solving the system gives
\begin{eqnarray}
&Z\!=\!\frac{1-\sqrt{1-\alpha^{2}}}{\alpha}\ \ \ \ \ \ \ \ \mathrm{and}
\ \ \ \ \ \ \ \ E\!=\!m\sqrt{1-\alpha^{2}}
\end{eqnarray}
explicitly. Therefore, we may call
\begin{eqnarray}
&\Gamma^{2}\!=\!1\!-\!\alpha^{2}\ \ \ \ \ \ \ \ \mathrm{and}
\ \ \ \ \ \ \ \ E\!=\!m\Gamma
\end{eqnarray}
for the energy spectrum (the other root is $E\!=\!-m\Gamma$ and whereas a negative energy is allowed for bound states, this is still unacceptable for the reason we will explain next).

For convenience, we also set the constant
\begin{eqnarray}
&C\!=\!m\alpha
\end{eqnarray}
and introduce the function
\begin{eqnarray}
\Delta\!=\!\Delta(\theta)\!=\!\frac{1}{\sqrt{1-\alpha^{2}|\!\sin{\theta}|^{2}}}
\end{eqnarray}
in terms of which
\begin{eqnarray}
\phi^{2}\!=\!K^{2}r^{-2(1-\Gamma)}e^{-2Cr}/\Delta
\end{eqnarray}
for the module (the root giving a negative energy would give a module whose square does not converge in the origin). The chiral angle is
\begin{eqnarray}
&\beta\!=\!-\arctan{\left(\frac{\alpha}{\Gamma}\cos{\theta}\right)}
\end{eqnarray}
while spin and velocity are
\begin{eqnarray}
&\!\!\!\!s_{r}\!=\!-\Delta\cos{\theta}\ \ \ \ \ \ \ \ s_{\theta}\!=\!\Gamma\Delta r\sin{\theta}\\
&\!\!\!\!u_{t}\!=\!\Delta\ \ \ \ \ \ \ \ u_{\varphi}\!=\!-\alpha\Delta r(\sin{\theta})^{2}
\end{eqnarray}
obtained after having substituted (\ref{rapidity}-\ref{angle}) into (\ref{u}-\ref{s}). Then the tensorial connection is
\begin{eqnarray}
R_{t\varphi\theta}\!=\!-\alpha r \sin{\theta}\cos{\theta}\Delta^{2}\ \ \ \ \ \ \ \
\ \ \ \ R_{r\theta\theta}\!=\!-r(1\!-\!\Gamma\Delta^{2})
\end{eqnarray}
and
\begin{eqnarray}
R_{r\varphi\varphi}\!=\!-r|\!\sin{\theta}|^{2}\ \ \ \ \ \ \ \
\ \ \ \ R_{\theta\varphi\varphi}\!=\!-r^{2}\sin{\theta}\cos{\theta}
\end{eqnarray}
quite straightforwardly.

This solution, in the usual form, is given according to
\begin{eqnarray}
&\psi\!=\!\frac{1}{\sqrt{1+\Gamma}}e^{-iEt}\phi\sqrt{\Delta}\left(\begin{array}{c}
\!1\!+\!\Gamma\!\\
\!0\!\\
\!i\alpha\cos{\theta}\!\\
\!i\alpha\sin{\theta}e^{i\varphi}\!
\end{array}\right)
\end{eqnarray}
for the spinor, in standard representation, and
\begin{eqnarray}
&\!\!\!\!\xi_{0}^{t}\!=\!1\\
&\!\!\!\!\xi_{1}^{r}\!=\!\sin{\theta}\cos{\varphi}\ \ \ \
\xi_{2}^{r}\!=\!\sin{\theta}\sin{\varphi}\ \ \ \
\xi_{3}^{r}\!=\!\cos{\theta}\\
&\!\!\!\!\xi_{1}^{\theta}\!=\!\frac{1}{r}\cos{\theta}\cos{\varphi}\ \ \
\xi_{2}^{\theta}\!=\!\frac{1}{r}\cos{\theta}\sin{\varphi}\ \ \
\xi_{3}^{\theta}\!=\!-\frac{1}{r}\sin{\theta}\\
&\!\!\!\!\xi_{1}^{\varphi}\!=\!-\frac{1}{r\sin{\theta}}\sin{\varphi}\ \ \ \
\xi_{2}^{\varphi}\!=\!\frac{1}{r\sin{\theta}}\cos{\varphi}
\end{eqnarray}
for the tetrads, as can be found in textbooks.

This is the $1S$ orbital of the hydrogen atom in the relativistic cases with spin, where not even the ground state is spherically symmetric.

Even less spherically symmetric are the orbitals of higher energy: with the same $\Gamma$, we now set
\begin{eqnarray}
&E\!=\!m\sqrt{\frac{1+\Gamma}{2}}
\end{eqnarray}
as the energy spectrum. We also define
\begin{eqnarray}
&A\!=\!A(r)\!=\!(1\!+\!\Gamma)(\Gamma\!+\!E/m)-\alpha r(E\!+\!m)\\
&B\!=\!B(r)\!=\!\alpha(\Gamma\!+\!E/m-rC)
\end{eqnarray}
for later convenience.

Calling now the constant
\begin{eqnarray}
&C\!=\!m\sqrt{\frac{1-\Gamma}{2}}
\end{eqnarray}
and introducing the function
\begin{eqnarray}
\Delta\!=\!\Delta(r,\theta)
\!=\![A^{4}\!+\!B^{4}\!+\!2A^{2}B^{2}\cos{(2\theta)}]^{-1/2}
\end{eqnarray}
we can see that
\begin{eqnarray}
\phi^{2}\!=\!K^{2}r^{-2(1-\Gamma)}e^{-2Cr}/\Delta
\end{eqnarray}
is the solution for the module. The chiral angle is
\begin{eqnarray}
&\beta\!=\!-\arctan{\left(\frac{2AB}{A^{2}-B^{2}}\cos{\theta}\right)}
\end{eqnarray}
while spin and velocity are
\begin{eqnarray}
&\!\!\!\!s_{r}\!=\!-\Delta(A^{2}\!+\!B^{2})\cos{\theta}\ \ \ \ \ \ \ \
s_{\theta}\!=\!\Delta(A^{2}\!-\!B^{2})r\sin{\theta}\\
&\!\!\!\!u_{t}\!=\!\Delta(A^{2}\!+\!B^{2})\ \ \ \ \ \ \ \
u_{\varphi}\!=\!-2AB\Delta r(\sin{\theta})^{2}
\end{eqnarray}
with tensorial connection
\begin{eqnarray}
&R_{t\varphi r}\!=\!-2\Delta^{2}r(A^{2}\!-\!B^{2})|\sin{\theta}|^{2}
\alpha^{2}(E\!+\!m\Gamma)\label{tcH1}\\
&R_{t\varphi\theta}\!=\!-\Delta^{2}rAB\sin{(2\theta)}(A^{2}\!+\!B^{2})\\
&R_{\theta rr}\!=\!2\Delta^{2}rAB\sin{(2\theta)}\alpha^{2}(E\!+\!m\Gamma)\label{tcH2}\\
&R_{r\theta\theta}\!=\!-2\Delta^{2}rB^{2}[B^{2}\!+\!A^{2}\cos{(2\theta)}]
\end{eqnarray}
and
\begin{eqnarray}
&R_{r\varphi\varphi}\!=\!-r|\!\sin{\theta}|^{2}\ \ \ \ \ \ \ \
R_{\theta\varphi\varphi}\!=\!-r^{2}\sin{\theta}\cos{\theta}
\end{eqnarray}
where two new components (\ref{tcH1}, \ref{tcH2}) have appeared. This fact is due to the radial dependence that is now present for the rapidity and angle (\ref{rapidity}-\ref{angle}) as well as for the chiral angle itself. This solution is thus richer than the one before, as expected for an excited state.

Once again, this solution in the usual form is given by
\begin{eqnarray}
&\psi\!=\!\sqrt{2}Ke^{-iEt}r^{\Gamma-1}e^{-rC}\left(\begin{array}{c}
A\\
0\\
iB\cos{\theta}\\
iB\sin{\theta}e^{i\varphi}
\end{array}\right)
\end{eqnarray}
with the exact same choice of tetrads of the previous case.

This is the $2S$ orbital in relativistic cases with spin, being even less spherically symmetric, despite still having no angular momentum.

With the introduction of angular momentum, spherical symmetry is now completely lost: defining $E$ and $C$ as above, we now introduce
\begin{eqnarray}
&Y\!=\!Y(r)\!=\!(1\!+\!\Gamma)(\Gamma\!-\!E/m)-\alpha r(E\!-\!m)\\
&Z\!=\!Z(r)\!=\!\alpha(\Gamma\!-\!E/m-rC)
\end{eqnarray}
so that
\begin{eqnarray}
\Delta\!=\!\Delta(r,\theta)
\!=\![Y^{4}\!+\!Z^{4}\!+\!2Y^{2}Z^{2}\cos{(2\theta)}]^{-1/2}
\end{eqnarray}
in terms of which
\begin{eqnarray}
\phi^{2}\!=\!K^{2}r^{-2(1-\Gamma)}e^{-2Cr}/\Delta
\end{eqnarray}
is the solution for the module. The chiral angle is
\begin{eqnarray}
&\beta\!=\!-\arctan{\left(\frac{2YZ}{Y^{2}-Z^{2}}\cos{\theta}\right)}
\end{eqnarray}
with spin and velocity
\begin{eqnarray}
&\!\!\!\!s_{r}\!=\!-\Delta(Y^{2}\!+\!Z^{2})\cos{\theta}\ \ \ \ \ \ \ \
s_{\theta}\!=\!\Delta(Y^{2}\!-\!Z^{2})r\sin{\theta}\\
&\!\!\!\!u_{t}\!=\!\Delta(Y^{2}\!+\!Z^{2})\ \ \ \ \ \ \ \
u_{\varphi}\!=\!-2YZ\Delta r(\sin{\theta})^{2}
\end{eqnarray}
and tensorial connection
\begin{eqnarray}
&R_{t\varphi r}\!=\!-2\Delta^{2}r(Y^{2}\!-\!Z^{2})|\sin{\theta}|^{2}
\alpha^{2}(E\!-\!m\Gamma)\\
&R_{t\varphi\theta}\!=\!-\Delta^{2}rYZ\sin{(2\theta)}(Y^{2}\!+\!Z^{2})\\
&R_{\theta rr}\!=\!2\Delta^{2}rYZ\sin{(2\theta)}\alpha^{2}(E\!-\!m\Gamma)\\
&R_{r\theta\theta}\!=\!-2\Delta^{2}rZ^{2}[Z^{2}\!+\!Y^{2}\cos{(2\theta)}]
\end{eqnarray}
and
\begin{eqnarray}
&R_{r\varphi\varphi}\!=\!-r|\!\sin{\theta}|^{2}\ \ \ \ \ \ \ \
R_{\theta\varphi\varphi}\!=\!-r^{2}\sin{\theta}\cos{\theta}
\end{eqnarray}
very similar to the one of the previous case.

One last time, this solution in usual form is
\begin{eqnarray}
&\psi\!=\!\sqrt{2}Ke^{-iEt}r^{\Gamma-1}e^{-rC}\left(\begin{array}{c}
iZ\cos{\theta}\\
iZ\sin{\theta}e^{i\varphi}\\
Y\\
0
\end{array}\right)
\end{eqnarray}
again with a remarkable similarity with the previous case.

This is the relativistic $2P$ orbital with spin, with no symmetry.

We can continue the list of orbitals, but these suffice.

The lesson to take from these examples is that there are physically relevant cases where the tensorial connection, like the chiral angle, are not zero. Therefore, they can not be set to zero in general.

Having seen that the polar formalism can recover known results with ease, we will next move to find exact solutions never seen before.
\section{An exact solution}\label{exact}
From now on we neglect the external electrostatic field, and in fact all electrodynamics altogether will be left aside.

We shall focus instead on the presence of torsion: because we are interested in exact solutions of the full system of field equations, one must take both
\begin{eqnarray}
&\nabla_{\rho}(\partial W)^{\rho\mu}\!+\!M^{2}W^{\mu}\!=\!2X\phi^{2}s^{\mu}
\end{eqnarray}
and
\begin{eqnarray}
&\nabla_{\mu}\ln{\phi^{2}}\!+\!R_{\mu}\!-\!2P^{\rho}u^{\nu}s^{\alpha}\varepsilon_{\mu\rho\nu\alpha}
\!+\!2ms_{\mu}\sin{\beta}\!=\!0\\
&\nabla_{\mu}\beta\!-\!2XW_{\mu}\!+\!B_{\mu}\!-\!2P^{\iota}u_{[\iota}s_{\mu]}
\!+\!2ms_{\mu}\cos{\beta}\!=\!0
\end{eqnarray}
which are both solved once $W^{\mu}$, $\phi^{2}$ and $\beta$ are found. We will require cylindrical symmetry, implemented by
\begin{gather}
XW_{r}\!=\!B\ \ \ \ \ \ \ \ \ \ \ \ \ \ \ \ XW_{\theta}\!=\!C
\end{gather}
with $B\!=\!B(r,\theta)$ and $C\!=\!C(r,\theta)$, and we shall also require that the scalar fields be such that $\beta\!=\!\beta(r,\theta)$ and $\phi\!=\!\phi(r,\theta)$ in general.

However, we also need the background, which is given by assigning tensorial connection and momentum: these will be chosen in the form presented in section (\ref{fnztensconn}), with (\ref{EL}) as
\begin{eqnarray}
&P_{t}\!=\!m\ \ \ \ \ \ \ \ \ \ \ \ \ \ \ \ P_{\varphi}\!=\!1/2
\end{eqnarray}
and (\ref{physboost}-\ref{geom2}) with (\ref{u}-\ref{s}). Then, the field equations are
\begin{eqnarray}
\nonumber
&\partial_{\theta}(\sin{\theta}\partial_{\theta}B)\!-\!M^{2}Br^{2}\sin{\theta}
\!=\!\partial_{r}\partial_{\theta}(C\sin{\theta})-\\
&-2X^{2}\phi^{2}r^{2}\cos{\gamma}\sin{\theta}\\
\nonumber
&\partial_{r}\partial_{r}C\!-\!M^{2}C
\!=\!\partial_{r}\partial_{\theta}B-\\
&-2X^{2}\phi^{2}r\sin{\gamma}
\end{eqnarray}
for torsion and
\begin{gather}
\nonumber
r\partial_{r}\beta\!-\!2Br\!+\!\partial_{\theta}\alpha+\\
+\left(-2mr\cosh{\alpha}\!+\!\frac{\sinh{\alpha}}{\sin{\theta}}\!+\!2mr\cos{\beta}\right)\cos{\gamma}\!=\!0\label{s1}\\
\nonumber
\partial_{\theta}\beta\!-\!2C\!-\!r\partial_{r}\alpha+\\
+\left(-2mr\cosh{\alpha}\!+\!\frac{\sinh{\alpha}}{\sin{\theta}}\!+\!2mr\cos{\beta}\right)\sin{\gamma}\!=\!0\label{s2}
\end{gather}
\begin{gather}
\nonumber
r\partial_{r}\ln{\phi^{2}}\!+\!2\!+\!2mr\sin{\beta}\cos{\gamma}+\\
+\partial_{\theta}\gamma\!-\!\left(2mr\sinh{\alpha}\!-\!\frac{\cosh{\alpha}}{\sin{\theta}}\right)\sin{\gamma}\!=\!0\label{s3}\\
\nonumber
\partial_{\theta}\ln{\phi^{2}}\!+\!\cot{\theta}\!+\!2mr\sin{\beta}\sin{\gamma}-\\
-r\partial_{r}\gamma\!+\!\left(2mr\sinh{\alpha}\!-\!\frac{\cosh{\alpha}}{\sin{\theta}}\right)\cos{\gamma}\!=\!0\label{s4}
\end{gather}
for the spinor.

Separation of variables comes with the additional assumptions
\begin{eqnarray}
&B\!=\!\frac{1}{r}\frac{\sqrt{\Omega^{2}+1}\cos{\theta}}{\Omega^{2}+(\cos{\theta})^{2}}\\
&C\!=\!\frac{\Omega\sin{\theta}}{\Omega^{2}+(\cos{\theta})^{2}}
\end{eqnarray}
together with
\begin{eqnarray}
&\!\!\!\!\!\!\!\!\sin{\beta}\!=\!-\frac{\cos{\theta}}{\sqrt{\Omega^{2}+(\cos{\theta})^{2}}}
\ \ \ \ \ \ \ \ \cos{\beta}\!=\!\frac{\Omega}{\sqrt{\Omega^{2}+(\cos{\theta})^{2}}}
\end{eqnarray}
and
\begin{eqnarray}
&\!\!\!\!\!\!\!\!\sinh{\alpha}\!=\!\frac{\sin{\theta}}{\sqrt{\Omega^{2}+(\cos{\theta})^{2}}}
\ \ \ \ \ \ \cosh{\alpha}\!=\!\frac{\sqrt{\Omega^{2}+1}}{\sqrt{\Omega^{2}+(\cos{\theta})^{2}}}\\
&\!\!\!\!\!\!\!\!\sin{\gamma}\!=\!\frac{\Omega\sin{\theta}}{\sqrt{\Omega^{2}+(\cos{\theta})^{2}}}
\ \ \ \ \ \ \cos{\gamma}\!=\!\frac{\sqrt{\Omega^{2}+1}\cos{\theta}}{\sqrt{\Omega^{2}+(\cos{\theta})^{2}}}
\end{eqnarray}
where $\Omega\!=\!\Omega(r)$ alone. Upon insertion into the field equations, we get that the only possible solution is given with
\begin{eqnarray}
\Omega\!=\!\frac{1}{2}\left(2mr\!-\!\frac{1}{2mr}\right)
\label{solution}
\end{eqnarray}
by
\begin{eqnarray}
\phi^{2}\!=\!\frac{2mM^{2}}{X^{2}\sqrt{16m^{4}r^{4}\!+\!8m^{2}r^{2}\cos{(2\theta)}\!+\!1}}
\label{Module}
\end{eqnarray}
for the module. Notice the singularity with the shape of a ring with a radius $R$ such that $2mR\!=\!1$ lying on the equatorial plane. To remark also that the size of the singular region has the order of magnitude of the Compton length, regardless of the strength of torsion. With larger strength in the coupling between torsion and the spinor, the material distribution will not tend to become smaller in size, but only more and more indistinguishable from the ring singularity. In other words, for small $X$ the matter distribution is spread everywhere, albeit having a ring singularity at $2mR\!=\!1$, while for large $X$ it will be everywhere nearly zero, except on the ring singularity itself.

At large distances from the origin, the ring singularity tends to isotropize and then approximate down to
\begin{eqnarray}
\phi^{2}\!=\!\frac{M^{2}}{2mX^{2}r^{2}}:
\end{eqnarray}
this drop is not sufficient to grant square-integrable quantities.
\section{The free case}\label{free}
The exact solution we found in the section (\ref{exact}) is such that $\beta\!\rightarrow\!0$, with $\alpha\!\rightarrow\!0$ and $\gamma\!\rightarrow\!\theta$, in the limit of large radial coordinate. In this approximation, also the torsional interaction drops away.

It is therefore interesting to see what happens in free case when
\begin{eqnarray}
&\alpha\!=\!0\ \ \ \ \ \ \ \ \ \ \ \ \ \ \ \ \gamma\!=\!\theta\\
&\beta\!=\!0
\end{eqnarray}
exactly, while still having $E\!=\!m$ and $L=1/2$ for mass and spin.

It is a straightforward check to see that equations (\ref{s1}-\ref{s2}) are verified, and that (\ref{s3}-\ref{s4}) become
\begin{eqnarray}
&r\partial_{r}\ln{\phi^{2}}\!+\!4\!=\!0\ \ \ \ \ \ \ \
&\partial_{\theta}\ln{\phi^{2}}\!=\!0
\end{eqnarray}
easily integrated by
\begin{eqnarray}
&\phi^{2}\!=\!K^{2}/r^{4}
\end{eqnarray}
with $K$ constant. This free solution drops fast enough at infinity.

We conclude with a remark that is philosophical. In the past, especially at the beginning of quantum mechanics, many authors, from de Broglie to Schr\"{o}dinger and Einstein, were favourable to think at the wave function as a real object, encoding the character of the material field as a physical entity. Most of the momentum of this interpretation was lost, soon after, because solutions to the wave equations seemed to indicate that it was never possible to obtain a behaviour that would not spread, in time, to infinity. The solution presented in this section does not display such a spreading, remaining localized at all times.

It is quite tempting to think at this temporally-stable and spatially-localized matter distribution as the manifestation of a particle.
\chapter{Applications: Limits}
\section{Internal triviality and low speed}\label{nonrelbetau}
In the $(1\!+\!3)$-dimensional physical spacetime, spinor transformations have $6$ parameters while spinor fields have $8$ real components. These $6$ components, that is the Goldstone fields, can always be transferred into the frame and the gauge, leaving the spinor with just the $2$ physical degrees of freedom. This was the polar form of physical spinors.

If we were to ask, instead, what would happen if we were to re-do the same analysis keeping time frozen, in $3$-dimensional space, with no boosts, and considering only rotations, we would find something similar, but not identical. In this situation, the spinor transformation would have $3$ parameters, the spinor field $4$ real components. Removing $3$ Goldstone fields, we remain with $1$ physical degree of freedom.

Thus in polar form spinor fields must lose one degree of freedom, when going from the relativistic to the non-relativistic case.

Let us see how. In $3$-dimensions the gamma matrices are the Pauli matrices given according to
\begin{eqnarray}
&\boldsymbol{\gamma}^{A}\!=\!i\boldsymbol{\sigma}^{A}
\end{eqnarray}
so that
\begin{eqnarray}
&\{\boldsymbol{\gamma}^{A},\boldsymbol{\gamma}^{B}\}\!=\!2\eta^{AB}\mathbb{I}
\end{eqnarray}
where $\eta^{AB}\!=\!-\delta^{AB}$ and $\mathbb{I}$ is the $3\times3$ identity. We would still have
\begin{eqnarray}
&\boldsymbol{\sigma}^{AB}\!=\!\frac{1}{4}[\boldsymbol{\gamma}^{A},\boldsymbol{\gamma}^{B}]
\end{eqnarray}
but now this would also be
\begin{eqnarray}
&\boldsymbol{\sigma}^{AB}\!=\!-\frac{1}{2}\varepsilon^{ABC}\boldsymbol{\gamma}_{C}
\end{eqnarray}
where $\varepsilon_{123}\!=\!1$ in our notation. There is no $\boldsymbol{\pi}$ matrix in $3$-dimensional spaces. As for the basic identities we have that
\begin{eqnarray}
\boldsymbol{\gamma}_{A}\boldsymbol{\gamma}_{B}
\!=\!\eta_{AB}\mathbb{I}\!-\!\varepsilon_{ABC}\boldsymbol{\gamma}^{C}
\end{eqnarray}
for products of two gamma matrices. Then
\begin{eqnarray}
\boldsymbol{\gamma}_{A}\boldsymbol{\gamma}_{B}\boldsymbol{\gamma}_{C}
=\boldsymbol{\gamma}_{A}\eta_{BC}-\boldsymbol{\gamma}_{B}\eta_{AC}+\boldsymbol{\gamma}_{C}\eta_{AB}
-\varepsilon_{ABC}\mathbb{I}
\end{eqnarray}
is the product of three gamma matrices.

The spinor field in this case has $2$ complex components, or $4$ real components. Given $\psi$ its adjoint is $\overline{\psi}\!=\!\psi^{\dagger}$ since all transformations are unitary. Basic bilinear spinor quantities are
\begin{eqnarray}
&-i\overline{\psi}\boldsymbol{\gamma}^{A}\psi\!=\!S^{A}\\
&\overline{\psi}\psi\!=\!\Phi
\end{eqnarray}
both real and covariant under rotations. We also have
\begin{eqnarray}
&S^{A}S_{A}\!=\!-\Phi^{2}
\end{eqnarray}
as the basic Fierz identity.

Now if $\Phi$ is not identically equal to zero then we can always write
\begin{eqnarray}
&\!\psi\!=\!\phi e^{-iq\alpha}\boldsymbol{R}\left(\!\begin{tabular}{c}
$1$\\
$0$
\end{tabular}\!\right)
\end{eqnarray}
for some rotation $\boldsymbol{R}$ and up to the reversal of the third axis. The spinor bilinears are given by
\begin{eqnarray}
&S^{A}\!=\!\phi^{2}s^{A}\\
&\Phi\!=\!\phi^{2}
\end{eqnarray}
both real and covariant under rotations.

And eventually
\begin{eqnarray}
&s^{A}s_{A}\!=\!-1
\end{eqnarray}
as the basic Fierz identity.

We can compute the spinorial covariant derivative as above and see that it is always possible to find a $P_{A}$ and an $R_{AB}$ such that
\begin{eqnarray}
&\boldsymbol{\nabla}_{A}\psi\!=\!(\nabla_{A}\ln{\phi}
\!-\!iP_{A}\!+\!\frac{1}{2}R_{BA}\boldsymbol{\gamma}^{B})\psi
\end{eqnarray}
as a general identity.

Notice that
\begin{eqnarray}
&\nabla_{A}s^{K}\!=\!s_{C}R_{BA}\varepsilon^{CBK}
\end{eqnarray}
also follows on general grounds.

As promised, we can now see that the spinor field only has one degree of freedom, that is the module. Therefore, in going from the relativistic to the non-relativistic spinor field the chiral angle vanishes.

Since even in the rest-frame, if the chiral angle is not zero, we could not obtain the non-relativistic limit, we conclude that \emph{the chiral angle describes some form of internal dynamics}.

Therefore we have that the \emph{internal-triviality condition}
\begin{eqnarray}
\beta\!\rightarrow\!0\label{inttriv}
\end{eqnarray}
and the \emph{low-speed condition}
\begin{eqnarray}
\vec{u}\!\rightarrow\!0\label{lowspeed}
\end{eqnarray}
together form the \emph{non-relativistic limit}\index{Non-Relativistic Limit}.

Of these two sub-conditions, the internal triviality is the covariant one. Let us then try to see some of its consequences.

When (\ref{inttriv}) is taken into account, Fierz identities (\ref{products}) give
\begin{eqnarray}
&\frac{1}{2}\varepsilon^{kiab}u_{i}M_{ab}\!=\!2\phi^{2}s^{k}
\ \ \ \ \ \ \ \ \ \ \ \ \ \ \ \ M_{ik}u^{i}\!=\!0
\end{eqnarray}
equivalently re-written as
\begin{eqnarray}
&\!\!\!\!\!\!\!\!u_{p}M_{rq}\!+\!u_{r}M_{qp}\!+\!u_{q}M_{pr}\!=\!-4S_{pqr}
\ \ \ \ \ \ \ \ S^{i}_{\phantom{i}ik}\!=\!0
\end{eqnarray}
after that $2\phi^{2}s^{k}\varepsilon_{kpqr}\!=\!-4S_{pqr}$ was used. These are the expression of the spin and its consistency condition for the \emph{Weyssenhoff spin fluid}.

We find also remarkable that the formal definition of temperature given in (\ref{Temp}) tends to zero in the full non-relativistic limit.

Consider now the dynamics. The spinor equation is
\begin{eqnarray}
&\boldsymbol{\gamma}^{A}\boldsymbol{\nabla}_{A}\psi-m\psi\!=\!0
\end{eqnarray}
in which we took torsion out for simplicity.

The polar form results into
\begin{eqnarray}
&\nabla_{A}\ln{\phi^{2}}\!-\!2P^{B}s^{K}\varepsilon_{BKA}\!+\!R^{BK}\varepsilon_{BKA}\!=\!0\\
&2P^{A}s_{A}\!+\!R\!-\!2m\!=\!0
\end{eqnarray}
together equivalent to the initial one.

Nevertheless, there is now something odd in the polar spinor field equations. While one is a true field equation, the other is a constraint, independent on the field equation and not generally verified. Hence, the spinor field equations in $3$ dimensions are not well-defined. Such a fact is known and it is the reason why in the non-relativistic cases we have no first-order differential field equations. This circumstance is not peculiar to the non-relativistic case, but it depends only on the dimension of the space in general. It is in fact possible to prove that only in dimensions $4$ and $8$ are the polar spinor field equations well-defined, in the sense that they are as many independent equations as the number of physical degrees of freedom that appear in the theory.\footnote{L. Fabbri, \textit{Eur. Phys. J. Plus} \textbf{134}, 185 (2019).}

Thus, given that in non-relativistic limit the spinor field equations cannot be at first-order derivative, one may think to consider second-order derivative forms. These forms are (\ref{HJII}), or (\ref{hopseff}): by neglecting torsion, and implementing internal triviality, we get
\begin{eqnarray}
&\nabla^{2}\phi\!+\!(\frac{1}{2}\nabla_{\mu}\Sigma^{\mu}\!-\!\frac{1}{4}\Sigma^{\mu}\Sigma_{\mu}
\!+\!\frac{1}{4}M_{\mu}M^{\mu}\!+\!m^{2})\phi\!=\!0
\end{eqnarray}
and by assuming for the sake of simplification that no spacetime tensorial connection be present then (\ref{Sigma}) give
\begin{eqnarray}
&\Sigma_{i}\!=\!-2P^{j}u^{a}s^{b}\varepsilon_{ijab}\\
&M^{a}\!=\!-2P_{b}u^{[b}s^{a]}
\end{eqnarray}
so that
\begin{eqnarray}
&M^{i}M_{i}\!=\!4|P_{i}s^{i}|^{2}\!-\!4|P_{i}u^{i}|^{2}\\
&\Sigma_{i}\Sigma^{i}\!=\!4P^{i}P_{i}\!-\!4|P^{i}u_{i}|^{2}\!+\!4|P^{i}s_{i}|^{2}\\
&\nabla_{i}\Sigma^{i}\!=\!-\nabla_{[i}P_{j]}u_{a}s_{b}\varepsilon^{ijab}
\end{eqnarray}
since $\nabla_{i}s_{j}\!=\!\nabla_{i}u_{j}\!=\!0$ with no spacetime tensorial connection: then
\begin{eqnarray}
&-\nabla_{i}\Sigma^{i}\!+\!\frac{1}{2}\Sigma_{i}\Sigma^{i}\!-\!\frac{1}{2}M^{i}M_{i}
\!=\!2P^{2}\!-\!qF_{ij}u_{a}s_{b}\varepsilon^{ijab}
\end{eqnarray}
having used (\ref{Faraday}), and finally
\begin{eqnarray}
&\nabla^{2}\phi\!-\!(P^{2}\!-\!m^{2})\phi\!+\!\frac{1}{2}qF_{ij}u_{a}s_{b}\varepsilon^{ijab}\phi\!=\!0.
\end{eqnarray}

Implementing also the low-speed condition, we find
\begin{eqnarray}
H\phi\!+\!\frac{1}{2m}\vec{\nabla}\!\cdot\!\vec{\nabla}\phi
\!+\!\frac{q}{m}\vec{B}\!\cdot\!\vec{\frac{s}{2}}\phi\!=\!0
\end{eqnarray}
having assumed $\partial_{t}\phi\!=\!0$ as well as $\vec{P}\!\rightarrow\!0$ with $P_{0}\!\rightarrow\!m$ and having called $P_{0}\!-\!m\!=\!H$ and $F^{IJ}\varepsilon_{IJK}\!=\!2B_{K}$ as usual. This equation is a spin-eigenstate (specifically the spin-up state) of the equation (\ref{Pauli}), which we are going to derive in the following section (\ref{nonrelsmallcomp}).

Notice that we have not proven that conditions $\vec{P}\!\rightarrow\!0$ and $P_{0}\!\rightarrow\!m$ are indeed justified yet. This will be done in section (\ref{nonrelsmallmomentum}).
\section{Zero components in standard representation}\label{nonrelsmallcomp}
Let us next consider the problem of tying the above definition of non-relativistic limit to the known ones. To this purpose, we first introduce the possibility to switch the representation from chiral, the one we have use all along discriminating left-handed and right-handed spinor fields, to the standard, one where the temporal gamma matrix is different from the spatial gamma matrices. The passage from the chiral to the standard representation also has the advantage of converting the chiral angle dependence from complex exponentials to real circular trigonometric functions. Let us see in what manner.

Consider the spinor in polar form, in the rest-frame and with spin aligned along the third axis, so that $\boldsymbol{L}\!=\!\mathbb{I}$ identically. In this case
\begin{eqnarray}
\psi_{\mathrm{ch}}\!=\!\phi e^{-\frac{i}{2}\beta\boldsymbol{\pi}}
\!\left(\!\begin{tabular}{c}
$1$\\
$0$\\
$1$\\
$0$
\end{tabular}\!\right)
\end{eqnarray}
or
\begin{eqnarray}
\psi_{\mathrm{ch}}\!=\!\phi\!\left(\!\begin{tabular}{c}
$e^{+i\beta/2}$\\
$0$\\
$e^{-i\beta/2}$\\
$0$
\end{tabular}\!\right)
\end{eqnarray}
component-by-component. This can be written as
\begin{eqnarray}
\psi_{\mathrm{ch}}\!=\!\phi\!\left(\!\begin{tabular}{c}
$\cos{\beta/2}\!+\!i\sin{\beta/2}$\\
$0$\\
$\cos{\beta/2}\!-\!i\sin{\beta/2}$\\
$0$
\end{tabular}\!\right)
\end{eqnarray}
which is just
\begin{eqnarray}
\psi_{\mathrm{st}}\!=\!\phi\sqrt{2}\left(\!\begin{tabular}{c}
$\cos{\beta/2}$\\
$0$\\
$-i\sin{\beta/2}$\\
$0$
\end{tabular}\!\right)
\end{eqnarray}
after we define
\begin{eqnarray}
\psi_{\mathrm{st}}\!=\!\boldsymbol{U}\psi_{\mathrm{ch}}
\end{eqnarray}
where
\begin{eqnarray}
&\boldsymbol{U}\!=\!\frac{1}{\sqrt{2}}\left(\begin{array}{cc}
\!\mathbb{I} &\! \mathbb{I}\!\\
\!-\mathbb{I} &\! \mathbb{I}\!
\end{array}\right)
\end{eqnarray}
is a unitary matrix. This procedure, done here for spinor fields in the rest-frame and spin-eigenstate, is, however, completely general.

The unitary matrix $\boldsymbol{U}$ acts on the gamma matrices as
\begin{eqnarray}
&\boldsymbol{\gamma}^{0}\!=\!\left(\begin{array}{cc}
\mathbb{I} \!&\! 0\!\\
0\!&\! -\mathbb{I}\!
\end{array}\right)\ \ \ \ \ \ \ \
\boldsymbol{\gamma}^{K}\!=\!\left(\begin{array}{cc}
\!0 \!&\! \boldsymbol{\sigma}^{K}\!\\
\!-\boldsymbol{\sigma}^{K} \!&\! 0\!\\
\end{array}\right)
\end{eqnarray}
so that
\begin{eqnarray}
&\!\!\!\!\!\!\!\!\boldsymbol{\sigma}_{0A}\!=\!\frac{1}{2}\!\left(\begin{array}{cc}
\!0 \!&\! \boldsymbol{\sigma}_{A}\!\\
\!\boldsymbol{\sigma}_{A} \!&\! 0\!\\
\end{array}\right)\ \ \ \
\boldsymbol{\sigma}_{AB}\!=\!-\frac{i}{2}\varepsilon_{ABC}\!\left(\begin{array}{cc}
\!\boldsymbol{\sigma}^{C} \!&\! 0\!\\
\!0 \!&\! \boldsymbol{\sigma}^{C}\!\\
\end{array}\right)
\end{eqnarray}
and
\begin{eqnarray}
&\boldsymbol{\pi}\!=\!\left(\begin{array}{cc}
 \!0 \!&\! \mathbb{I}\!\\
\!\mathbb{I} \!&\! 0\!\\
\end{array}\right):
\end{eqnarray}
with this transformation the spinor field in chiral representation
\begin{eqnarray}
&\psi_{\mathrm{ch}}\!=\!\left(\!\begin{tabular}{c}
$L$\\
$R$
\end{tabular}\!\right)
\end{eqnarray}
is converted into the spinor field in standard representation
\begin{eqnarray}
&\psi_{\mathrm{st}}\!=\!\frac{1}{\sqrt{2}}\left(\!\begin{tabular}{c}
$R\!+\!L$\\
$R\!-\!L$
\end{tabular}\!\right)
\end{eqnarray}
while after the discrete transformation $\psi\!\rightarrow\!\boldsymbol{\pi}\psi$ we have that the spinor field in chiral representation
\begin{eqnarray}
&\psi_{\mathrm{ch}}\!=\!\left(\!\begin{tabular}{c}
$-L$\\
$R$
\end{tabular}\!\right)
\end{eqnarray}
is converted into the spinor field in standard representation
\begin{eqnarray}
&\psi_{\mathrm{st}}\!=\!\frac{1}{\sqrt{2}}\left(\!\begin{tabular}{c}
$R\!-\!L$\\
$R\!+\!L$
\end{tabular}\!\right)
\end{eqnarray}
since of course the $\boldsymbol{\pi}$ matrix must be taken in chiral representation in the first case and in standard representation in the second case.

As we already discussed, in the rest-frame the two chiral components have the same module and with zero chiral angle the two chiral components have the same phase. Hence, the non-relativistic limit, and in particular internal triviality, is implemented by requiring that the two chiral components be the same. In standard representation
\begin{eqnarray}
&\psi_{\mathrm{st}}\!\approx\!\sqrt{2}\!\left(\!\begin{tabular}{c}
$\xi$\\
$0$
\end{tabular}\!\right)\label{stnonrel1}
\end{eqnarray}
or
\begin{eqnarray}
&\psi_{\mathrm{st}}\!\approx\!\sqrt{2}\!\left(\!\begin{tabular}{c}
$0$\\
$\xi$
\end{tabular}\!\right)\label{stnonrel2}
\end{eqnarray}
showing that the lower/upper part vanishes.

Consequently, we may say that \emph{the non-relativistic limit is equivalently implemented by asking that the spinor field in standard representation has one of the two parts equal to zero}.

At the end of the previous section we have discussed how in the non-relativistic limit the spinor field equations should be considered at the second-order derivative. Let us consider this fact from the point of view of the present section. For this purpose, take the Lichnerowicz equation (\ref{Lich}) with no torsion
\begin{eqnarray}
&\boldsymbol{\nabla}^{2}\psi\!+\!iqF_{\alpha\mu}\boldsymbol{\sigma}^{\alpha\mu}\psi
\!-\!\frac{1}{4}R\psi\!+\!m^{2}\psi\!=\!0:
\end{eqnarray}
neglecting also the curvature, in the non-relativistic case, and standard representation, the spinor is given, for example, by (\ref{stnonrel1}), so that
\begin{eqnarray}
(E\!-\!m)\xi\!+\!\frac{1}{2m}\vec{\boldsymbol{\nabla}}\!\cdot\!\vec{\boldsymbol{\nabla}}\xi
\!+\!\frac{q}{m}\vec{B}\!\cdot\!\vec{\frac{\boldsymbol{\sigma}}{2}}\xi\!=\!0
\end{eqnarray}
where we have taken $i\partial_{t}\xi\!=\!E\xi$ as stationary condition with an energy that for $E\!\rightarrow\!m$ verifies $E^{2}\!-\!m^{2}\!=\!(E\!+\!m)(E\!-\!m)\!\approx\!2m(E\!-\!m)$ and in which we have written $F^{IJ}\varepsilon_{IJK}\!=\!2B_{K}$ and assumed $F^{0A}\!\approx\!0$ for consistency reasons. Calling $E\!-\!m\!=\!H$ we finally get
\begin{eqnarray}
H\xi\!+\!\frac{1}{2m}\vec{\boldsymbol{\nabla}}\!\cdot\!\vec{\boldsymbol{\nabla}}\xi
\!+\!\frac{q}{m}\vec{B}\!\cdot\!\vec{\frac{\boldsymbol{\sigma}}{2}}\xi\!=\!0
\label{Pauli}
\end{eqnarray}
which is the \emph{Pauli equation} for the non-relativistic spinor field with a spin-magnetic interaction having the $g\!=\!2$ gyromagnetic factor.

In the case in which no rotation are permitted and for a vanishing $\vec{B}$ the above field equation has a further splitting, hence reducing to the \emph{Schr\"{o}dinger equation} for a non-relativistic spinless field.

In order to get (\ref{Pauli}) we have assumed $E\!\rightarrow\!m$ for an energy that is given by $i\partial_{t}\xi\!=\!E\xi$ as a stationary condition. These two conditions will receive a thorough justification in section (\ref{nonrelsmallmomentum}).
\section{Spinless approximation}\label{motion}
We consider now the limit $s_{j}\!\rightarrow\!0$: since $\nabla_{i}S^{i}\!=\!4\phi^{2}m\sin{\beta}$ this limit implies that also $\beta\!\rightarrow\!0$ in the same approximation.

In this limit, the Navier-Stokes equation (\ref{NS}) becomes
\begin{eqnarray}
u^{\nu}\nabla_{\nu}P^{\sigma}\!=\!qF^{\sigma\nu}u_{\nu}\label{Newton}
\end{eqnarray}
after having simplified the module. This is just the \emph{Newton equation of motion for material points with Lorentz force}.

Therefore, the condition
\begin{eqnarray}
s_{i}\!\rightarrow\!0
\end{eqnarray}
is what implements the \emph{classical limit}.

This is after all well expected. In fact, if we did not normalize the Planck constant $\hbar$ to unity, then we would have that the spin would be proportional to it. The classical limit, that is the circumstance where all quantum effects vanish, is implemented by asking that $\hbar\!\rightarrow\!0$, and consequently by demanding that the spin axial-vector be negligible.

In the derivation of the classical equation of motion, we never use any requirement on the localization of the module: this means that all points of the matter distribution, and not only its peak, follow classical trajectories, in spinless limit. We see this as an improvement when it is compared with the Ehrenfest theorem, in which the classical motion is followed only by the peak of the distribution.
\section{Small momentum as non-relativistic limit}\label{nonrelsmallmomentum}
We end this section by presenting a final condition of non-relativistic limit, the one that is usually considered in theoretical physics. It consists in requiring that the spatial part of the momentum be zero.

As the attentive reader may have noticed, we have never used any definition of momentum when dealing with the non-relativistic limit in the previous section. If however we do so, the momentum, in the case of no torsion, is given by
\begin{eqnarray}
P^{\rho}\!=\!m\cos{\beta}u^{\rho}\!+\!Y_{\nu}u^{[\nu}s^{\rho]}
\!+\!Z_{\mu}s_{\alpha}u_{\nu}\varepsilon^{\mu\alpha\nu\rho}
\end{eqnarray}
and in the non-relativistic limit it becomes
\begin{eqnarray}
&P^{0}\!=\!m\!+\!\frac{1}{2}\vec{B}\!\cdot\!\vec{s}\\
&\vec{P}\!=\!\frac{1}{2}B^{0}\vec{s}
\!-\!\frac{1}{2}(\vec{\nabla}\ln{\phi^{2}}\!-\!\vec{R})\!\times\!\vec{s}
\end{eqnarray}
showing that the spatial part of the momentum still does not vanish.

However, in spinless limit, we would have
\begin{eqnarray}
&P^{0}\!=\!m\ \ \ \ \ \ \ \ \vec{P}\!=0
\end{eqnarray}
as expected.

Hence we have that \emph{if the spin vanishes, then the non-relativistic limit is also implemented by requiring that}
\begin{eqnarray}
P_{a}\!\rightarrow\!(m,\vec{0})\label{nonrelsmallP}
\end{eqnarray}
as a general condition.

By identifying $P_{0}$ with $E$ we can finally have the justification of conditions $E\!\rightarrow\!m$ and $i\partial_{t}\xi\!=\!E\xi$ in section (\ref{nonrelbetau}).

The non-relativistic limit that is usually seen as the reduction of the momentum as given in (\ref{nonrelsmallP}) is therefore subject to a restriction of spinlessness that makes it less general than the condition we have seen in sections (\ref{nonrelbetau}) and (\ref{nonrelsmallcomp}). The condition in section (\ref{nonrelsmallcomp}) is the vanishing of the small component of the spinor in standard representation encompassing in a single condition the non-relativistic limit, although we believe that the condition seen in section (\ref{nonrelbetau}) is more instructive because it splits down in two further sub-conditions. These are given by (\ref{lowspeed}) and (\ref{inttriv}) and they clearly show that non-relativistic limits necessitate both low speed and internal triviality.

Because of this, one may even take a regime that is somewhat between the relativistic and the non-relativistic by considering only one of the two conditions. Hence, assuming $\beta\!\rightarrow\!0$ one would consider no internal structure although its velocity could still be non-zero.

The case of $\beta\!\rightarrow\!0$ is instructive because it basically gives the approximation that makes the most general field theory reduce to quantum mechanics (in non-relativistic or relativistic form, according to whether one also assumes $\vec{u}\!\rightarrow\!0$ or not). Then the case $s_{a}\!\rightarrow\!0$ is the one for which the quantum theory of mechanical motion reduces to the non-quantum theory of mechanical motion (in the form of material points, or ensemble of points or incompressible fluids, according to whether one also assumes the module to be localized or not).

It is important to comment about the subordination of these different limits. As we have remarked above, the condition of spinlessness, because of (\ref{divS}), implies that the chiral angle vanishes, and therefore that the internal structure be trivial. This is a necessary condition for the non-relativistic limit. Consequently, in classical situations, we are always in the condition in which the non-relativistic limit can be taken. The reciprocal is not true and thus \emph{if the treatment is intrinsically relativistic then we must expect quantum effects}.
\chapter{Applications: Approximations}
\section{Spinor non-linearity}\label{nonlin}
Everything developed up to now has been general: we determined the most general field equations and of these we found analytic solutions.

In this chapter we will deal, instead, with a simplifying hypothesis of notable consequences: the effective approximation of torsion.

While the metric and gauge potential arise as the consequence of transformations that have to be made covariant in the derivatives, this is not so for the torsion, which is not a gauge field. In kinematics this is manifested in the fact that, in all quantities, torsion could be separated away as an independent field. In dynamics this is manifested in the fact that, in the field equations, such an independent field can be characterized by a massive term. Additionally, from a phenomenological perspective, the fact that we have never so far detected a particle associated to torsion means that the torsion mass might be large.

What this means for the torsion field equations is that there may be conditions, and many of them, under which the torsional dynamics may become irrelevant compared to the mass term.

When the torsion kinetic term is negligible compared to the mass the torsional field equations (\ref{torsionfe}) become
\begin{eqnarray}
\begin{tabular}{|c|}
\hline\\
\ \ $M^{2}W^{\mu}\!=\!2X\phi^{2}s^{\mu}\label{effective}$\ \ \\ \\
\hline
\end{tabular}
\end{eqnarray}
with the advantage that now we can use the above to have the torsion axial-vector substituted in terms of the spin: whenever this happens, we will say we are implementing the \emph{effective approximation}\index{Effective Approximation}.

In effective approximation, the full Lagrangian becomes
\begin{eqnarray}
\begin{tabular}{|c|}
\hline\\
\ \ $\mathscr{L}\!=\!\frac{1}{2}bC^{2}\!+\!\frac{1}{2}aR^{2}\!+\!R\!+\!2\Lambda
\!+\!\frac{1}{4}F^{2}-$\\
$-\frac{i}{2}(\overline{\psi}\boldsymbol{\gamma}^{\mu}\boldsymbol{\nabla}_{\mu}\psi
\!-\!\boldsymbol{\nabla}_{\mu}\overline{\psi}\boldsymbol{\gamma}^{\mu}\psi)-$\\
$-\frac{1}{2}X^{2}/M^{2}(\Theta^{2}\!+\!\Phi^{2})\!+\!m\Phi$\ \ \\ \\
\hline
\end{tabular}
\end{eqnarray}
where the Fierz identities (\ref{norm}) were used. For the spinor equations
\begin{eqnarray}
\begin{tabular}{|c|}
\hline\\
\ $i\boldsymbol{\gamma}^{\mu}\boldsymbol{\nabla}_{\mu}\psi
\!+\!X^{2}/M^{2}(\Phi\mathbb{I}\!+\!i\Theta\boldsymbol{\pi})\psi\!-\!m\psi\!=\!0$\ \ \\ \\
\hline
\end{tabular}
\end{eqnarray}
where (\ref{spid3}) were used. For the spinorial equations in polar form the effective approximation is implemented straightforwardly.

As for the non-symmetric energy in polar form we have
\begin{eqnarray}
\begin{tabular}{|c|}
\hline\\
\ \ $E^{\rho\sigma}\!=\!\frac{1}{4}F^{2}g^{\rho\sigma}
\!-\!F^{\rho\alpha}\!F^{\sigma}_{\phantom{\sigma}\alpha}
\!+\!2\phi^{2}(P^{\sigma}u^{\rho}+$\\
$+\nabla^{\sigma}\beta/2 s^{\rho}
\!-\!\frac{1}{4}R_{\alpha\nu}^{\phantom{\alpha\nu}\sigma}s_{\kappa}
\varepsilon^{\rho\alpha\nu\kappa}
\!+\!X^{2}/M^{2}\phi^{2}g^{\rho\sigma})\label{nonsymmenergypolareff}$\\ \\
\hline
\end{tabular}
\end{eqnarray}
with Navier-Stokes equation
\begin{eqnarray}
\begin{tabular}{|c|}
\hline\\
\ \ $U^{\rho}\nabla_{\rho}P^{\sigma}\!=\!qF^{\sigma\alpha}U_{\alpha}
\!+\!\nabla^{\rho}(-\frac{1}{2}\nabla^{\sigma}\beta S_{\rho}+$\\
$+R^{\alpha\nu\sigma}S_{\alpha\nu\rho}
\!-\!2X^{2}/M^{2}\phi^{4}\delta^{\sigma}_{\rho})\label{NSeff}$\\ \\
\hline
\end{tabular}
\end{eqnarray}
showing that torsion behaves as a negative pressure.

Finally, we have that
\begin{eqnarray}
&\!\!\!\!\!\!\!\!\!\!\!\!\!\!\begin{tabular}{|c|}
\hline\\
\ \ $\nabla^{2}\phi\!-\!4X^{4}/M^{4}\phi^{5}\!-\!2X^{2}/M^{2}\phi^{3}M_{\mu}s^{\mu}
\!+\!(-\left|\nabla\beta/2\right|^{2}+$\\
$+\frac{1}{2}\nabla_{\mu}\Sigma^{\mu}\!-\!\frac{1}{4}\Sigma^{\mu}\Sigma_{\mu}
\!+\!\frac{1}{4}M_{\mu}M^{\mu}\!+\!m^{2})\phi\!=\!0\label{hopseff}$\ \ \\ \\
\hline
\end{tabular}
\end{eqnarray}
which will be useful in the following chapter.

Notice that in effective approximation all field equations go back to those of the original Sciama-Kibble\footnote{D. W. Sciama, in \textit{Recent Developments in General Relativity} (Oxford, 1962);\\ T. W. Kibble, \textit{J.Math.Phys.} \textbf{2}, 212 (1961).} extension of Einsteinian gravitation, or even those of the most general Sciama-Kibble\footnote{L. Fabbri, S. Vignolo, \textit{Int. J. Theor. Phys.} \textbf{51}, 3186 (2012).} completion of Einstein gravity, but with an essential difference: in fact, the effective contact self-interaction of the spinor, that is the non-linear contribution, has a coupling constant given by $3/16$ in the original Sciama-Kibble theory, unspecified in the most general Sciama-Kibble theory, and given by $-X^{2}/M^{2}$ in the propagating torsion theory when the effective approximation is taken. In this latest case, the reason of the negative sign comes from the fact that for propagating torsion both energy density and mass must be positive, and these two constraints together fix all relative sign of all terms of the field equations.

Apart from the coupling constant, the structure of the potential is also interesting. Isolating it as
\begin{eqnarray}
&\mathscr{V}\!=\!\frac{1}{2}X^{2}/M^{2}\Theta^{2}\!+\!\frac{1}{2}X^{2}/M^{2}\Phi^{2}\!-\!\Phi m
\label{effpotscalars}
\end{eqnarray}
one can easily see that this is the potential of the \emph{Nambu--Jona-Lasinio model\index{Nambu--Jona-Lasinio Model}: as a consequence, we know that torsion, at least in its effective approximation, is an attractive self-interaction of the spinor field}.\footnote{Y. Nambu, G. Jona-Lasinio, \textit{Phys. Rev.} \textbf{122}, 345 (1961).}

It may perhaps be interesting to notice that if we took the effective approximation of the Higgs field in the Standard Model, we would get similar results. In fact, consider the Standard Model Lagrangian after symmetry breaking, isolating the Higgs sector, as
\begin{eqnarray}
\mathscr{L}^{\mathrm{SM}}_{H}\!=\!\nabla_{\mu}H\nabla^{\mu}H\!-\!m_{H}^{2}H^{2}
\!-\!\frac{m_{e}}{v}H\overline{e}e
\end{eqnarray}
where higher-order self-interaction of the Higgs have been neglected for the sake of simplicity. Its variation gives
\begin{eqnarray}
\nabla^{2}H\!+\!m_{H}^{2}H\!+\!\frac{m_{e}}{2v}\overline{e}e\!=\!0
\end{eqnarray}
as field equation for the Higgs field. In effective approximation
\begin{eqnarray}
m_{H}^{2}H\!=\!-\frac{m_{e}}{2v}\overline{e}e
\end{eqnarray}
which can be substituted into the Lagrangian to give
\begin{eqnarray}
\mathscr{V}^{\mathrm{SM}}_{H}\!=\!-\frac{m_{e}^{2}}{4m_{H}^{2}v^{2}}\overline{e}e\overline{e}e
\!=\!-\frac{1}{4}\left(\frac{Y_{e}}{m_{H}}\right)^{2}\!\!\overline{e}e\overline{e}e
\end{eqnarray}
as effective potential. As is clear upon direct comparison between this and (\ref{effpotscalars}), \emph{the contribution of the Higgs is that of a spinless torsion}.
\section{Van der Waals analogy}\label{VdW}
In the previous section we have seen that with effective approximation of torsion the Lagrangian of the spinorial sector is that of the Nambu--Jona-Lasinio model. And with effective approximation of the Higgs field in the Lagrangian of the Standard Model we would obtain a very similar result, aside from the fact that the effective Higgs potential is spin-independent (that is, there would be no pseudo-scalar term).

However, there is also another analogy that can be drawn, and one that is quite unexpected. For this, we start by recalling that, given $u_{i}$ a time-like vector, we can introduce the projector $h_{ij}\!=\!\eta_{ij}\!-\!u_{i}u_{j}$ with which the symmetric energy density tensor can be decomposed as
\begin{eqnarray}
\Xi_{ij}\!=\!Eu_{i}u_{j}\!+\!(\varepsilon_{i}u_{j}\!+\!\varepsilon_{j}u_{i})
\!+\!\Pi_{ij}\!-\!ph_{ij}
\end{eqnarray}
in which
\begin{eqnarray}
&E\!=\!\Xi^{ij}u_{i}u_{j}\\
&\varepsilon_{k}\!=\!\Xi^{ab}u_{b}h_{ak}\\
&\Pi_{ij}\!=\!\Xi^{ab}(h_{ia}h_{jb}\!-\!\frac{1}{3}h_{ab}h_{ij})\\
&p\!=\!-\frac{1}{3}\Xi^{ij}h_{ij}
\end{eqnarray}
as the energy density scalar, energy flux vector, symmetric irreducible momentum flux tensor, and the pressure scalar.

Let us now consider (\ref{nonsymmenergypolareff}) symmetrized, and isolating the spinor contributions: we get a tensor that we will call
\begin{eqnarray}
\nonumber
&\Xi^{\rho\sigma}\!=\!\phi^{2}(P^{\sigma}u^{\rho}\!+\!P^{\rho}u^{\sigma}
\!+\!\nabla^{\sigma}\beta/2 s^{\rho}\!+\!\nabla^{\rho}\beta/2 s^{\sigma}-\\
&\!-\frac{1}{4}R_{\alpha\nu}^{\phantom{\alpha\nu}\sigma}s_{\kappa}
\varepsilon^{\rho\alpha\nu\kappa}
\!-\!\frac{1}{4}R_{\alpha\nu}^{\phantom{\alpha\nu}\rho}s_{\kappa}
\varepsilon^{\sigma\alpha\nu\kappa}
\!+\!2X^{2}/M^{2}\phi^{2}g^{\rho\sigma})
\label{xi}
\end{eqnarray}
and onto which the above decomposition will apply.

Taking in particular the definitions of the two scalars we get
\begin{eqnarray}
&\!\!E\!=\!\phi^{2}(2u^{\sigma}P_{\sigma}
\!-\!\frac{1}{2}R_{\alpha\nu}^{\phantom{\alpha\nu}\sigma}s_{\kappa}
\varepsilon^{\rho\alpha\nu\kappa}u_{\rho}u_{\sigma}
\!+\!2X^{2}/M^{2}\phi^{2})\\
&\!\!\!\!p\!=\!-\frac{1}{3}\phi^{2}(s^{\sigma}\nabla_{\sigma}\beta
\!-\!\frac{1}{2}R_{\alpha\nu}^{\phantom{\alpha\nu}\sigma}s_{\kappa}
\varepsilon^{\rho\alpha\nu\kappa}h_{\rho\sigma}
\!+\!6X^{2}/M^{2}\phi^{2})
\end{eqnarray}
in need of further work.

To this purpose, we employ the momentum (\ref{momentum}) which, within the effective approximation, gives rise to
\begin{eqnarray}
&\!\!2u^{\sigma}P_{\sigma}\!=\!2m\cos{\beta}
\!-\!(\nabla_{\mu}\beta\!+\!B_{\mu})s^{\mu}\!-\!4X^{2}/M^{2}\phi^{2}\label{Pu}
\end{eqnarray}
and substituting this into the two last equations they become
\begin{eqnarray}
&\!\!\!\!E\!=\!\phi^{2}(2m\cos{\beta}\!-\!s^{\sigma}\nabla_{\sigma}\beta
\!-\!F_{\mu\rho\sigma}s^{\mu}h^{\sigma\rho}\!-\!2X^{2}/M^{2}\phi^{2})\label{intenergy}\\
&\!\!\!\!p\!=\!\frac{1}{3}\phi^{2}(-s^{\sigma}\nabla_{\sigma}\beta
\!-\!F_{\mu\rho\sigma}s^{\mu}h^{\sigma\rho}\!-\!6X^{2}/M^{2}\phi^{2})\label{pressure}
\end{eqnarray}
in which (\ref{F}) was introduced.

Calling $2\phi^{2}\!=\!1/V$ and $EV\!=\!U$ gives
\begin{eqnarray}
U\!=\!m\cos{\beta}
\!-\!\frac{1}{2}(s^{\sigma}\nabla_{\sigma}\beta\!+\!F_{\mu\rho\sigma}s^{\mu}h^{\sigma\rho})
\!-\!\frac{X^{2}}{2M^{2}}\frac{1}{V}\\
\left(p\!+\!\frac{X^{2}}{2M^{2}}\frac{1}{V^{2}}\right)V
\!=\!-\frac{1}{6}(s^{\sigma}\nabla_{\sigma}\beta\!+\!F_{\mu\rho\sigma}s^{\mu}h^{\sigma\rho}):
\end{eqnarray}
if we now set
\begin{eqnarray}
&6RT\!=\!-(s^{\sigma}\nabla_{\sigma}\beta\!+\!F_{\mu\rho\sigma}s^{\mu}h^{\sigma\rho})
\label{T}
\end{eqnarray}
we arrive at the final
\begin{eqnarray}
U\!=\!m\cos{\beta}\!+\!3RT\!-\!\frac{X^{2}}{2M^{2}}\frac{1}{V}\\
\left(p\!+\!\frac{X^{2}}{2M^{2}}\frac{1}{V^{2}}\right)V\!=\!RT\label{vdW}
\end{eqnarray}
where $U$ is formally the internal energy of the van der Waals gas while (\ref{vdW}) is formally the equation of state for a var der Waals gas having $b\!=\!0$ and $2a\!=\!X^{2}/M^{2}$ as constants. In this sense, we can see that \emph{the torsionally-induced effective interaction generates negative pressure, as expected for attractive self-interactions}. The formal analogy stands whenever (\ref{T}) is reliable as definition of temperature.

It is possible to see that such a definition can be re-expressed as
\begin{eqnarray}
&6RT\!=\!-s^{\mu}\nabla_{\mu}\beta
\!+\!\varepsilon^{\rho\sigma\mu\alpha}s_{\rho}u_{\sigma}\nabla_{\mu}u_{\alpha}
\label{Temp}
\end{eqnarray}
showing that this temperature is related to the chiral angle as well as to the antisymmetric derivative of the velocity, that is the vorticity.

It is important to notice, however, that this analogy is only formal.
\section{Singularity avoidance}\label{singavoid}
One of the problems that any theory of gravitation has to face is singularity formation. This problem is physically determined by the fact that if the energy density is positive defined, and it entails gravity to be attractive, then the gravitational pull will condense the energy in even smaller regions increasing its density, which would then increase the pull, until a singularity is formed. This mechanism is encoded by the Hawking-Penrose theorem\index{Hawking-Penrose Theorem}, stating that if some energy conditions are met then the formation of singularities is inevitable. To avoid this outcome, one must see if these energy conditions can be violated.

In the following, we focus on two energy conditions, both given for a time-like vector $X^{\alpha}$: the weak energy condition stipulates that
\begin{eqnarray}
&T_{ab}X^{a}X^{b}\!\geqslant\!0
\end{eqnarray}
for every $X$ while the strong energy condition stipulates that
\begin{eqnarray}
&(T_{ab}\!-\!\frac{1}{2}Tg_{ab})X^{a}X^{b}\!\geqslant\!0
\end{eqnarray}
for every $X$: we notice that the strong energy condition does not imply the weak energy condition, in general.

The question, now, is whether it is possible to find some time-like vector for which the last two inequalities fail.

The natural choice for this time-like vector is the velocity $u^{\alpha}$: we shall use this to see what happens for the energy of the spinor field.

The energy, once symmetrized, and considered only for the spinor contribution, is given by $\Xi^{\rho\sigma}$ as in (\ref{xi}): the energy conditions read
\begin{eqnarray}
&\Xi_{\rho\sigma}u^{\rho}u^{\sigma}\!\geqslant\!0\\
&(\Xi_{\rho\sigma}\!-\!\frac{1}{2}\Xi g_{\rho\sigma})u^{\rho}u^{\sigma}\!\geqslant\!0:
\end{eqnarray}
substituting (\ref{xi}) we get
\begin{eqnarray}
&2m\cos{\beta}\!+\!6RT\!-\!2X^{2}/M^{2}\phi^{2}\!\geqslant\!0\\
&m\cos{\beta}\!+\!6RT\!-\!4X^{2}/M^{2}\phi^{2}\!\geqslant\!0
\end{eqnarray}
where (\ref{Pu}) and (\ref{T}) were used. These expressions are general.

In them, a simple dimensional analysis shows that while the term $\cos{\beta}$ does not scale, the term $T$ scales as $1/l$ and $\phi^{2}$ scales as $1/l^{3}$ ($l$ being the typical length). As a consequence, as the density increases (or as $l$ decreases), we would approximate down to
\begin{eqnarray}
&3RT\!-\!X^{2}/M^{2}\phi^{2}\!\geqslant\!0\\
&3RT\!-\!2X^{2}/M^{2}\phi^{2}\!\geqslant\!0
\end{eqnarray}
showing that for spinors, the strong energy condition implies the weak energy condition. Further increasing the density eventually leads to
\begin{eqnarray}
&-X^{2}/M^{2}\phi^{2}\!\geqslant\!0
\end{eqnarray}
showing that both conditions are violated.

Therefore \emph{at high densities the conditions of gravitational singularity formation do not necessarily occur in presence of torsion}.

The singularity formation that is unavoidable in Einstein theory, might become avoidable in presence of torsion although this alone is not enough. In fact, attempts to do so in the Sciama-Kibble completion would give rise to a condition similar to the above but with the constant $-4X^{2}/M^{2}$ replaced by the constant $3/4$ as we discussed in the previous section. In this case then the singularity formation will be increased.\footnote{G. D. Kerlick, \textit{Phys. Rev. D} \textbf{12}, 3004 (1975).} In a more general theory things may look better since the constant would not necessarily be positive, although one would still have to require restrictions on its sign to ensure singularity avoidance. Only a theory in which torsion can be propagating in general is able, after the effective approximation is enforced, to guarantee the negative sign of the constant, and therefore singularity avoidance.
\section{Plane-wave condition}\label{pw}
Let us next turn our attention to another approximation, the one that makes the general theory reduce to quantum field theory. In QFT one of the first, fundamental, and most important assumptions is that of expanding all fields in plane waves.

A planar wave is given by the condition
\begin{eqnarray}
i\boldsymbol{\nabla}_{\mu}\psi\!=\!P_{\mu}\psi:
\end{eqnarray}
upon comparison with the general expression (\ref{decspinder}), we see that
\begin{eqnarray}
\nonumber
&\left(\nabla_{\mu}\ln{\phi}\mathbb{I}
\!-\!\frac{i}{2}\nabla_{\mu}\beta\boldsymbol{\pi}
\!-\!\frac{1}{2}R_{ij\mu}\boldsymbol{\sigma}^{ij}\right)\psi\!=\!0
\end{eqnarray}
for any spinor field. Then
\begin{eqnarray}
\nonumber
&\nabla_{\mu}\ln{\phi}\mathbb{I}
\!-\!\frac{i}{2}\nabla_{\mu}\beta\boldsymbol{\pi}
\!-\!\frac{1}{2}R_{ij\mu}\boldsymbol{\sigma}^{ij}\!=\!0
\end{eqnarray}
and because all those matrices are linearly independent
\begin{eqnarray}
\nonumber
&\nabla_{\mu}\ln{\phi}\!=\!0\ \ \ \ \ \ \ \ \nabla_{\mu}\beta\!=\!0\ \ \ \ \ \ \ \ R_{ij\mu}\!=\!0:
\end{eqnarray}
condition $\nabla_{\mu}\beta\!=\!0$ means that the chiral angle is constant and because any pseudo-scalar constant must necessarily vanish then
\begin{eqnarray}
&\nabla_{\mu}\phi\!=\!0\ \ \ \ \ \ \ \ \beta\!=\!0\ \ \ \ \ \ \ \ R_{ij\mu}\!=\!0
\end{eqnarray}
are the conditions that condense plane waves in polar form.

When this condition is implemented onto the dynamics, the field equations (\ref{polarspinorfe}) reduce to the algebraic
\begin{eqnarray}
&P^{\rho}u^{\nu}s^{\alpha}\varepsilon_{\mu\rho\nu\alpha}\!=\!0\\
&XW_{\mu}\!+\!P^{\iota}u_{[\iota}s_{\mu]}\!-\!ms_{\mu}\!=\!0:
\end{eqnarray}
the momentum (\ref{momentum}) is instead
\begin{eqnarray}
P^{\alpha}\!=\!mu^{\alpha}\!-\!XW_{\mu}u^{[\mu}s^{\alpha]}
\end{eqnarray}
which can be substituted back into the above field equations so to give the first identically verified and the second as
\begin{eqnarray}
&W_{\kappa}(\delta^{\kappa}_{\mu}\!-\!u^{\kappa}u_{\mu}\!+\!s^{\kappa}s_{\mu})\!=\!0
\end{eqnarray}
telling that torsion cannot have any projection in the plane orthogonal to the vectors. Or, in other words, if the spinor is in plane wave form torsion can only have one component along the velocity and one along the spin. This is compatible with torsion in effective approximation.

In this case, the field equations are equivalent to
\begin{eqnarray}
P^{\alpha}\!=\!(m\!-\!2X^{2}/M^{2}\phi^{2})u^{\alpha}
\label{moment}
\end{eqnarray}
alone. The above is $4$ real independent conditions. The halving of the field equations comes as the direct consequence of the halving of the components that the spinor field suffer when the two chiral parts are locked together, as in the plane wave approximation.

We conclude this section by discussing the discrete transformation $\psi\!\rightarrow\!\boldsymbol{\pi}\psi$ and $m\!\rightarrow\!-m$ which we recall to be a symmetry of the full system of field equations. In particular, the spinor field equation (\ref{spinorfe}) is given for the spinors $\psi$ and $\chi\!=\!\boldsymbol{\pi}\psi$ as
\begin{eqnarray}
&i\boldsymbol{\gamma}^{\mu}\boldsymbol{\nabla}_{\mu}\psi
\!-\!XW_{\mu}\boldsymbol{\gamma}^{\mu}\boldsymbol{\pi}\psi\!-\!m\psi\!=\!0\\
&i\boldsymbol{\gamma}^{\mu}\boldsymbol{\nabla}_{\mu}\chi
\!-\!XW_{\mu}\boldsymbol{\gamma}^{\mu}\boldsymbol{\pi}\chi\!+\!m\chi\!=\!0
\end{eqnarray}
as easy to verify. The plane wave condition reduces them to
\begin{eqnarray}
&(P_{a}\boldsymbol{\gamma}^{a}
\!-\!XW_{a}\boldsymbol{\gamma}^{a}\boldsymbol{\pi}\!-\!m\mathbb{I})\psi\!=\!0\\
&(P_{a}\boldsymbol{\gamma}^{a}
\!-\!XW_{a}\boldsymbol{\gamma}^{a}\boldsymbol{\pi}\!+\!m\mathbb{I})\chi\!=\!0.
\end{eqnarray}

With torsion in effective approximation
\begin{eqnarray}
&(u_{a}\boldsymbol{\gamma}^{a}\!-\!\mathbb{I})\psi\!=\!0\label{auxmomentum1}\\
&(u_{a}\boldsymbol{\gamma}^{a}\!+\!\mathbb{I})\chi\!=\!0\label{auxmomentum2}
\end{eqnarray}
in which (\ref{Fierzaux}) was used, then (\ref{moment}) implemented.

For now we recall that, as already discussed, the discrete transformation $m\!\rightarrow\!-m$ and $\beta\!\rightarrow\!\beta+\pi$ is a symmetry first discussed by Barut and Ziino as one possible new definition of the matter/antimatter duality. Let us reconsider it in the context of planar waves. To begin, it is important to notice that because of such a transformation on $\beta$ the plane wave condition must now be $\beta\!=\!\pi$: this is what changes $\psi\!\rightarrow\!\chi$ in general. The swap of the spinors is compensated by the reversal of the sign of the mass. Not by the reversal of the momentum. As such, this definition of matter/antimatter duality entails no problem related to the positivity of the energy in quantum field treatments.
\section{Completeness relations}\label{completeness}
Let us consider a fundamental object in QFT, namely the completeness relations given by (\ref{Fierz}), or in polar form by (\ref{Fierzpolar}). Performing the discrete transformation $\psi\!\rightarrow\!\boldsymbol{\pi}\psi$, or in polar form $\beta\!\rightarrow\!\beta\!+\!\pi$, gives
\begin{eqnarray}
&\psi\overline{\psi}\!=\!\frac{1}{2}\phi^{2}e^{-i\beta\boldsymbol{\pi}}
(e^{i\beta\boldsymbol{\pi}}\!+\!u_{a}\boldsymbol{\gamma}^{a})
(e^{-i\beta\boldsymbol{\pi}}\!-\!s_{a}\boldsymbol{\gamma}^{a}\boldsymbol{\pi})\\
&\chi\overline{\chi}\!=\!\frac{1}{2}\phi^{2}e^{-i\beta\boldsymbol{\pi}}
(-e^{i\beta\boldsymbol{\pi}}\!+\!u_{a}\boldsymbol{\gamma}^{a})
(e^{-i\beta\boldsymbol{\pi}}\!+\!s_{a}\boldsymbol{\gamma}^{a}\boldsymbol{\pi})
\end{eqnarray}
having called $\boldsymbol{\pi}\psi\!=\!\chi$ as before. For plane waves $\beta\!=\!0$ and so
\begin{eqnarray}
&\psi\overline{\psi}\!=\!\frac{1}{2}\phi^{2}(\mathbb{I}\!+\!u_{a}\boldsymbol{\gamma}^{a})
(\mathbb{I}\!-\!s_{a}\boldsymbol{\gamma}^{a}\boldsymbol{\pi})\label{MWm}\\
&\chi\overline{\chi}\!=\!\frac{1}{2}\phi^{2}(-\mathbb{I}\!+\!u_{a}\boldsymbol{\gamma}^{a})
(\mathbb{I}\!+\!s_{a}\boldsymbol{\gamma}^{a}\boldsymbol{\pi})\label{MWa}
\end{eqnarray}
which are the known Michel-Wightman relations.\footnote{L. Michel, A. S. Wightman, \textit{Phys. Rev.} \textbf{98}, 1190 (1955).}

Usual QFT computations are done in terms of the so-called spin-sums, that is when the completeness relations are considered in spin average. In this case the Michel-Wightman relations are
\begin{eqnarray}
\sum_{\mathrm{spin}}\psi\overline{\psi}\!=\!\phi^{2}(\mathbb{I}\!+\!u_{a}\boldsymbol{\gamma}^{a})\\
\sum_{\mathrm{spin}}\chi\overline{\chi}\!=\!\phi^{2}(-\mathbb{I}\!+\!u_{a}\boldsymbol{\gamma}^{a}):
\end{eqnarray}
because of (\ref{moment}), we get
\begin{eqnarray}
\sum_{\mathrm{spin}}\psi\overline{\psi}\!=\!\frac{P_{a}\boldsymbol{\gamma}^{a}}{1\!-\!2X^{2}/M^{2}}\!+\!m\mathbb{I}\\
\sum_{\mathrm{spin}}\chi\overline{\chi}\!=\!\frac{P_{a}\boldsymbol{\gamma}^{a}}{1\!-\!2X^{2}/M^{2}}\!-\!m\mathbb{I}
\end{eqnarray}
when the usual normalization $\phi^{2}\!=\!m$ is chosen. Notice the effects of torsion in shifting the normalization of the momentum.

With no torsion, we get
\begin{eqnarray}
\sum_{\mathrm{spin}}\psi\overline{\psi}\!=\!P_{a}\boldsymbol{\gamma}^{a}\!+\!m\mathbb{I}\\
\sum_{\mathrm{spin}}\chi\overline{\chi}\!=\!P_{a}\boldsymbol{\gamma}^{a}\!-\!m\mathbb{I}
\end{eqnarray}
as the spin-sum relations of QFT.

From these spin-sum relations it is now easy to construct the propagators we need for QFT computations: it is enough to integrate the spin-sum relations over all possible values of the momentum. For the pair of matter/antimatter solutions in plane waves
\begin{eqnarray}
&\psi(x)\!=\!u\ e^{-iP\cdot x}\\
&\chi(x)\!=\!v\ e^{-iP\cdot x},
\end{eqnarray}
with $u$ and $v$ constant spinors such that $v\!=\!\boldsymbol{\pi}u$, we have
\begin{eqnarray}
&\psi(x)\overline{\psi}(y)\!=\!(P\!\!\!\!/\!+\!m\mathbb{I})e^{-iP\cdot(x-y)}\\
&\chi(x)\overline{\chi}(y)\!=\!(P\!\!\!\!/\!-\!m\mathbb{I})e^{-iP\cdot(x-y)},
\end{eqnarray}
and eventually
\begin{eqnarray}
S_{\psi}(x\!-\!y)\!=\!\int\!\frac{d^{4}P}{P^{2}\!-\!m^{2}}
(P\!\!\!\!/\!+\!m\mathbb{I})
e^{-iP\cdot(x-y)}\\
S_{\chi}(x\!-\!y)\!=\!\int\!\frac{d^{4}P}{P^{2}\!-\!m^{2}}
(P\!\!\!\!/\!-\!m\mathbb{I})
e^{-iP\cdot(x-y)}
\end{eqnarray}
where $P_{a}\boldsymbol{\gamma}^{a}\!=\!P\!\!\!\!/$ is the slashed notation. The former is the propagator of $\psi$ while the latter is the propagator of $\chi$ and, in both cases, they provide the amplitude to travel from $x$ to $y$ in the spacetime. Notice that after a change of variable $P\!\rightarrow\!-P$ in the second integral we get
\begin{eqnarray}
\!\!\!\!S_{\chi}(x\!-\!y)\!=\!-\!\int\!\!\frac{d^{4}P}{P^{2}\!-\!m^{2}}
(P\!\!\!\!/\!+\!m\mathbb{I})
e^{iP\cdot(x-y)}\!=\!-S_{\psi}(y\!-\!x)
\end{eqnarray}
and therefore
\begin{eqnarray}
S_{\chi}(x\!-\!y)\!=\!-S_{\psi}(y\!-\!x)
\end{eqnarray}
showing that the amplitude of propagation of matter in a direction is opposite to the amplitude of propagation of antimatter in the opposite direction. Notice that with this definition of matter and antimatter, the positivity of the energy, and so the momentum, maintains the correct temporal orientation, with no need for time-ordering procedures.

Remark that the conditions of plane waves in absence of torsion and the classical limit are intrinsically different, but they have in common the fact that in both circumstances the momentum reduces to the pure kinematic momentum $P_{a}\!=\!mu_{a}$ as if in absence of any internal structure: this is not a coincidence, since the spin information lost in the classical limit must have the same effect of having it concealed within point-like matter distributions as those used in QFT.
\section{Superconductivity}\label{super}
In sections (\ref{singavoid}) and (\ref{completeness}) we have seen that the condition of spinlessness might be due to the fact that there are several spinors statistically distributed so to have the spin, randomly poiting in all directions, averaged to zero. Yet, another way in which spins sum to zero is when two spinors superpose while in opposite helicity states (bosonization).

This is conceptually different from vanishing the spin as the result of the classical limit seen in section (\ref{motion}), but mathematically the conclusion are similar: when $s_{j}\!\rightarrow\!0$, the equation $\nabla_{i}S^{i}\!=\!4\phi^{2}m\sin{\beta}$ results into $\sin{\beta}\!\rightarrow\!0$, yielding considerable simplifications.

After bosonization all spinor pairs will also behave collectively as a single entity known as quasiparticle (condensation).

In materials, the electronic quasiparticle is in a geometry with no torsion or curvature: then, from (\ref{Riemann}) we take the simplest $R_{ab\sigma}\!=\!0$ solution. Also, the electronic density can be assumed constant, so we indicate $2\phi^{2}\!:=\!\rho$ as the definition of density.

The momentum (\ref{momentum}) then becomes
\begin{eqnarray}
&P^{\nu}\!=\!mu^{\nu},
\end{eqnarray}
and so
\begin{eqnarray}
&q\rho P^{\nu}\!=\!mJ^{\nu}\label{ce1};
\end{eqnarray}
hence, because of (\ref{Faraday}) and the constant electron density
\begin{eqnarray}
&-\rho q^{2}F_{\mu\nu}\!=\!m\nabla_{[\mu}J_{\nu]}\label{ce2}:
\end{eqnarray}
(\ref{ce1}) and (\ref{ce1}) are constitutive relations called London equations.

The first London equation, using (\ref{P}), can be written as
\begin{eqnarray}
\frac{m}{\rho q^{2}}J_{\mu}\!=\!\partial_{\mu}\xi\!-\!A_{\mu}
\end{eqnarray}
and then integrated to give
\begin{eqnarray}
\frac{m}{\rho q^{2}}\!\oint_{\partial S}\!\!\!J_{\mu}dx^{\mu}
\!=\!2\pi n\!-\!\int\!\!\!\!\int_{S}F_{ij}dS^{ij}
\end{eqnarray}
where on the right-hand side we have used the Stokes theorem and the fact that the difference of the phase on a closed circuit is an integer $n$ times $2\pi$ (called the winding number). For no current circulation
\begin{eqnarray}
\int\!\!\!\!\int_{S}F_{ij}dS^{ij}\!=\!2\pi n
\end{eqnarray}
showing that the electromagnetic flux is quantized.

As for the dynamics, in flat spacetimes equations (\ref{higherMax}) reduce to
\begin{eqnarray}
&\nabla_{\alpha}\nabla^{\alpha}F^{\mu\nu}\!=\!\nabla^{[\mu}J^{\nu]}\label{gaugefeII}
\end{eqnarray}
so we can use the second London equation to get
\begin{eqnarray}
\nabla^{2}F^{\mu\nu}\!+\!\left(\sqrt{\frac{\rho q^{2}}{m}}\right)^{2}F^{\mu\nu}\!=\!0
\end{eqnarray}
showing that the gauge strength propagates like a wave with an effective mass, which is just the inverse of the London penetration depth.

This is the most characteristic feature of the Meissner effect.
\part{(1+2)-DIMENSIONS}
\chapter{Kinematics}
\section{Transformations and metrics}
So far, our treatment focused on the special $(1\!+\!3)$-dimensional case, but also the study of lower-dimensional situations is of interest due to its potential technological applications, as we will see.

Even in the $(1\!+\!2)$-dimensional case, our starting point will be the Principle of Covariance\index{Principle of Covariance}, and that is the requirement to work with tensor or pseudo-tensor\index{Tensor} quantities, with the only difference that now indices will run over three values. Pay attention to the difference that, compared to the last chapter of the previous part, when dealing with the non-relativistic limit, now we are in $(1\!+\!2)$-dimensions, and not in $3$-dimensions, and consequently we will keep the notation of indices with non-capitalized letters, and not capital letters.

As readers might well expect, most of the tensorial properties seen before (transposition, symmetry/antisymmetry, contraction and irreducibility, sum, multiplication) also apply now. The two metric tensors are also postulated as usual, and we have to reach the completely antisymmetric pseudo-tensor to witness the first instance of an object that is sensitive to the dimensionality of the space: in fact, because all its indices must take different values, it is clear that such an object cannot have four indices in three dimensions. In $(1\!+\!2)$-dimensional cases, the completely antisymmetric pseudo-tensor has three indices only. All subsequent properties will be adapted consequently.

We summarize by saying that with the unity tensor we can build
\begin{eqnarray}
\begin{tabular}{|c|}
\hline\\
\ \ $\delta^{\alpha\beta\sigma}_{\mu\nu\eta}
\!=\!\delta^{\alpha}_{\mu}\delta^{\beta}_{\nu}\delta^{\sigma}_{\eta}
\!-\!\delta^{\alpha}_{\nu}\delta^{\beta}_{\mu}\delta^{\sigma}_{\eta}
\!+\!\delta^{\alpha}_{\eta}\delta^{\beta}_{\mu}\delta^{\sigma}_{\nu}-$\\
$-\delta^{\alpha}_{\mu}\delta^{\beta}_{\eta}\delta^{\sigma}_{\nu}
\!+\!\delta^{\alpha}_{\nu}\delta^{\beta}_{\eta}\delta^{\sigma}_{\mu}
\!-\!\delta^{\alpha}_{\eta}\delta^{\beta}_{\nu}\delta^{\sigma}_{\mu}$\ \ \ \
\\ \\
\hline
\end{tabular}
\end{eqnarray}
called \emph{antisymmetric unity tensor}\index{Antisymmetric Unity Tensor}. It is postulated that there exist two symmetric tensors such that
\begin{eqnarray}
\begin{tabular}{|c|}
\hline\\
\ \ $g^{\sigma\mu}g_{\kappa\sigma}\!=\!\delta^{\mu}_{\kappa}$\ \ \ \ \\ \\
\hline
\end{tabular}
\end{eqnarray}
called \emph{metric tensors}\index{Metric Tensor}. We introduce the quantity $\epsilon_{i_{0}i_{1}i_{2}}$ that is equal to the unity, minus unity, or zero according to whether the array $(i_{0}i_{1}i_{2})$ is an even, odd, or no permutation of the array $(012)$, and then
\begin{eqnarray}
\begin{tabular}{|c|}
\hline\\
\ \ $\varepsilon^{\alpha\nu\sigma}
\!=\!\epsilon^{\alpha\nu\sigma}|g|^{-\frac{1}{2}}$\ \ \ \ \\ \\
\hline
\end{tabular}\\
\begin{tabular}{|c|}
\hline\\
\ \ $\varepsilon_{\alpha\nu\sigma}
\!=\!\epsilon_{\alpha\nu\sigma}|g|^{\frac{1}{2}}$\ \ \ \ \\ \\
\hline
\end{tabular}
\end{eqnarray}
which are completely antisymmetric pseudo-tensors such that
\begin{eqnarray}
\begin{tabular}{|c|}
\hline\\
\ \ $\varepsilon^{\alpha\beta\sigma}\varepsilon_{\mu\nu\eta}
=\delta^{\alpha\beta\sigma}_{\mu\nu\eta}$\ \ \ \ \\ \\
\hline
\end{tabular}
\end{eqnarray}
called \emph{completely antisymmetric pseudo-tensors}\index{Completely Antisymmetric Pseudo-\\ Tensor}. Notice the change of sign compared to the analogous expression (\ref{ee}).

Both vertical reconfiguration\index{Vertical Reconfiguration} and duality\index{Dual} are unchanged.

The covariant definition of the trace is also identical while that of the determinant becomes
\begin{eqnarray}
&\mathrm{det}\ T\!:=\!\frac{1}{6}T_{\alpha\mu}T_{\beta\nu}T_{\sigma\eta} \varepsilon^{\alpha\beta\sigma}\varepsilon^{\mu\nu\eta}
\end{eqnarray}
so that expanding the product of two Levi-Civita pseudo-tensors gives
\begin{eqnarray}
\nonumber
&\mathrm{det}\ T\!\equiv\!\frac{1}{6}(\mathrm{tr}\ T)^{3}
\!-\!\frac{1}{2}(\mathrm{tr}\ T)(\mathrm{tr}\ T^{2})
\!+\!\frac{1}{3}(\mathrm{tr}\ T^{3})
\end{eqnarray}
expressing the determinant in terms of the trace of the initial matrix.

The tetradic structure of the theory is unchanged too, although we have to perform one obvious adaptation to the Minkowskian matrix.

So, we can introduce two bases of dual vectors
\begin{eqnarray}
\begin{tabular}{|c|}
\hline\\
\ \ $\xi^{a}_{\mu}\xi_{r}^{\mu}=\delta_{r}^{a}$\ \ \ \ \\
\ \ $\xi^{a}_{\mu}\xi_{a}^{\rho}=\delta^{\rho}_{\mu}$\ \ \ \ \\ \\
\hline
\end{tabular}
\end{eqnarray}
verifying the orthonormality conditions
\begin{eqnarray}
\begin{tabular}{|c|}
\hline\\
\ \ $g^{\alpha\beta}\xi_{\alpha}^{a}\xi_{\beta}^{b}=\eta^{ab}$\ \ \ \ \\
\ \ $g_{\alpha\beta}\xi^{\alpha}_{a}\xi^{\beta}_{b}=\eta_{ab}$\ \ \ \ \\ \\
\hline
\end{tabular}
\end{eqnarray}
and with
\begin{eqnarray}
\begin{tabular}{|c|}
\hline\\
\ \ $\eta\!=\!\eta^{T}\!=\!\eta^{-1}\!=\!\left(\begin{array}{c|cc}
\!1&0\!&\!0\!\\
\hline
\!0&-1\!&\!0\!\\
\!0&0\!&\!-1\!
\end{array}\right)$\ \ \ \ \\ \\
\hline
\end{tabular}
\end{eqnarray}
where $\xi^{a}_{\sigma}$ and $\xi_{a}^{\sigma}$ are called \emph{tetrads}\index{Tetrads} and $\eta$ is the \emph{Minkowski matrix}\index{Minkowskian Metric}.

Conversion to physical components is always possible, and hence the vertical reconfiguration of indices in physical components is done with the Minkowskian matrix, as expected.

In $(1\!+\!2)$-dimensions the Lorentz transformations are a total of $3$, and they are given by
\begin{eqnarray}
\nonumber
&B^{1}\!=\!\left(\begin{array}{c|cc}
\!0&1\!&\!0\!\\
\hline
\!1&0\!&\!0\!\\
\!0&0\!&\!0\!
\end{array}\right)\\
\nonumber
&B^{2}\!=\!\left(\begin{array}{c|cc}
\!0&0\!&\!1\!\\
\hline
\!0&0\!&\!0\!\\
\!1&0\!&\!0\!
\end{array}\right)
\end{eqnarray}
as the generators of the two boosts and
\begin{eqnarray}
\nonumber
&R\!=\!\!\left(\!\begin{array}{c|cc}
\!0&0\!&\!0\!\\
\hline
\!0&0\!&\!1\!\\
\!0&-1\!&\!0\!
\end{array}\!\right)
\end{eqnarray}
as the generator of the rotation. It is possible to see that they verify
\begin{eqnarray}
\nonumber
&[B^{1},B^{2}]\!=\!R\\
\nonumber
&[B^{2},R]=-B^{1}\ \ \ \ \ \ \ \
\ \ \ \ \ \ \ \ [B^{1},R]=B^{2}
\end{eqnarray}
between different boosts and rotations. It is to be remarked that in the $(1\!+\!2)$-dimensional case we do not have as many boosts as rotations.

They can still be written in a compact form as
\begin{eqnarray}
\nonumber
(\sigma_{ab})^{i}_{\phantom{i}j}\!=\!\delta^{i}_{a}\eta_{jb} \!-\!\delta^{i}_{b}\eta_{ja}
\end{eqnarray}
with commutation relations
\begin{eqnarray}
\nonumber
[\sigma_{ab},\sigma_{cd}]\!=\!\eta_{ad}\sigma_{bc}\!-\!\eta_{ac}\sigma_{bd}
\!+\!\eta_{bc}\sigma_{ad}\!-\!\eta_{bd}\sigma_{ac}
\end{eqnarray}
if we define $\sigma_{12}\!=\!-R$, $\sigma_{01}\!=\!B_{1}$ and $\sigma_{02}\!=\!B_{2}$ as easy to check.

The corresponding full Lorentz transformations are
\begin{eqnarray}
\nonumber
\Lambda_{B1}\!=\!\left(\begin{array}{c|cc}
\!\cosh{\varphi_{1}}&\sinh{\varphi_{1}}\!&\!0\!\\
\hline
\!\sinh{\varphi_{1}}&\cosh{\varphi_{1}}\!&\!0\!\\
\!0&0\!&\!1\!
\end{array}\right)
\end{eqnarray}
\begin{eqnarray}
\nonumber
\Lambda_{B2}\!=\!\left(\begin{array}{c|cc}
\!\cosh{\varphi_{2}}&0\!&\!\sinh{\varphi_{2}}\!\\
\hline
\!0&1\!&\!0\!\\
\!\sinh{\varphi_{2}}&0\!&\!\cosh{\varphi_{2}}\!
\end{array}\right)
\end{eqnarray}
for the boosts and
\begin{eqnarray}
\nonumber
\Lambda_{R}\!=\!\left(\begin{array}{c|cc}
\!1&0\!&\!0\!\\
\hline
\!0&\cos{\theta}\!&\!\sin{\theta}\!\\
\!0&-\sin{\theta}\!&\!\cos{\theta}\!
\end{array}\right)
\end{eqnarray}
for the rotation.

The different boosts and rotation can be collected together into
\begin{eqnarray}
\nonumber
&(\Lambda)^{a}_{\phantom{a}b}\!=\!(X^{2}\!-\!Z^{i}Z_{i})\delta^{a}_{b}
\!+\!2Z^{a}Z_{b}\!+\!2XZ_{i}\varepsilon^{iak}\eta_{kb}
\end{eqnarray}
in which
\begin{eqnarray}
\nonumber
\cos{(\theta/2)}\!=\!X\\
\nonumber
\sin{(\theta/2)}\theta^{k}/\theta\!=\!Z^{k}
\end{eqnarray}
with
\begin{eqnarray}
\nonumber
\theta_{c}\theta^{c}\!=\!(\theta)^{2}
\end{eqnarray}
and
\begin{eqnarray}
\nonumber
\frac{1}{2}\varepsilon^{abc}\theta_{ab}\!=\!\theta^{c}
\end{eqnarray}
as the dual of the parameters $\theta_{ab}$ of the Lorentz transformation.

In fact, in the special case of the rotation $\theta_{12}\!=\!-\theta$ we have
\begin{eqnarray}
\nonumber
\cos{(\theta/2)}\!=\!X\\
\nonumber
-\sin{(\theta/2)}\!=\!Z^{0}
\end{eqnarray}
and so
\begin{eqnarray}
\nonumber
&(\Lambda)^{a}_{\phantom{a}b}\!=\!\cos{\theta}\delta^{a}_{b}
\!+\!(1\!-\!\cos{\theta})\delta^{a}_{0}\delta^{0}_{b}
\!-\!\sin{\theta}\varepsilon^{0ak}\eta_{kb}
\end{eqnarray}
or explicitly
\begin{eqnarray}
\nonumber
\Lambda\!=\!\left(\begin{array}{c|cc}
\!1&0\!&\!0\!\\
\hline
\!0&\cos{\theta}\!&\!\sin{\theta}\!\\
\!0&-\sin{\theta}\!&\!\cos{\theta}\!
\end{array}\right)
\end{eqnarray}
as expected. For the boost $\theta_{01}\!=\!\varphi$ we have
\begin{eqnarray}
\nonumber
\cosh{(\varphi/2)}\!=\!X\\
\nonumber
\sinh{(\varphi/2)}\!=\!Z^{2}
\end{eqnarray}
so that
\begin{eqnarray}
\nonumber
&(\Lambda)^{a}_{\phantom{a}b}\!=\!\cosh{\varphi}\delta^{a}_{b}
\!+\!(1\!-\!\cosh{\varphi})\delta^{a}_{2}\delta^{2}_{b}
\!-\!\sinh{\varphi}\varepsilon^{2ak}\eta_{kb}
\end{eqnarray}
or explicitly
\begin{eqnarray}
\nonumber
\Lambda\!=\!\left(\begin{array}{c|cc}
\!\cosh{\varphi}&\sinh{\varphi}\!&\!0\!\\
\hline
\!\sinh{\varphi}&\cosh{\varphi}\!&\!0\!\\
\!0&0\!&\!1\!
\end{array}\right)
\end{eqnarray}
also as above. The same for the other boost. Therefore the above formula recovers all individual real Lorentz transformations seen before.

Observe that the inverse is obtained by reverting the sign of $Z_{k}$, and as $Z_{k}$ enters linearly in the antisymmetric term, this corresponds to taking the transposed (up to a rearrangement of indices done with the Minkowski matrix): thus $(\Lambda)^{a}_{\phantom{a}b}$ is a real Lorentz transformation.

So taking the parameters $\theta_{ab}$ in their duals
\begin{eqnarray}
\begin{tabular}{|c|}
\hline\\
\ \ $\frac{1}{2}\varepsilon^{abc}\theta_{ab}\!=\!\theta^{c}$\ \ \ \ \\ \\
\hline
\end{tabular}
\end{eqnarray}
so that
\begin{eqnarray}
\begin{tabular}{|c|}
\hline\\
\ \ $\theta_{c}\theta^{c}\!=\!(\theta)^{2}$\ \ \ \ \\ \\
\hline
\end{tabular}
\end{eqnarray}
we can then define
\begin{eqnarray}
\begin{tabular}{|c|}
\hline\\
\ \ $\cos{(\theta/2)}\!=\!X$\ \ \ \ \\
\ \ $\sin{(\theta/2)}\theta^{k}/\theta\!=\!Z^{k}$\ \ \ \ \\ \\
\hline
\end{tabular}
\end{eqnarray}
verifying
\begin{eqnarray}
\begin{tabular}{|c|}
\hline\\
\ \ $X^{2}\!+\!Z^{a}Z_{a}\!=\!1$\ \ \ \ \\ \\
\hline
\end{tabular}
\end{eqnarray}
in general. Then we have that
\begin{eqnarray}
\begin{tabular}{|c|}
\hline\\
\ \ $(\Lambda)^{a}_{\phantom{a}b}\!=\!(X^{2}\!-\!Z^{i}Z_{i})\delta^{a}_{b}
\!+\!2Z^{a}Z_{b}\!+\!2XZ_{i}\varepsilon^{iak}\eta_{kb}$\ \ \ \ \\ \\
\hline
\end{tabular}
\end{eqnarray}
is the general form of the \emph{real Lorentz transformation}\index{$\mathbb{R}$ represent. of Lorentz Transformation}.

To find the complex representation, following the same argument of the previous part, one would see that in the $(1\!+\!2)$-dimensional case $2\!\times\!2$ complex matrices would be enough: that is, we can pick
\begin{eqnarray}
\nonumber
&\boldsymbol{\gamma}^{0}\!=\!\boldsymbol{\sigma}^{3}\\
\nonumber
&\boldsymbol{\gamma}^{1}\!=\!i\boldsymbol{\sigma}^{1}\ \ \ \ \ \ \ \
\boldsymbol{\gamma}^{2}\!=\!-i\boldsymbol{\sigma}^{2}
\end{eqnarray}
so to verify
\begin{eqnarray}
\nonumber
\{\boldsymbol{\gamma}^{a}\!,\!\boldsymbol{\gamma}^{b}\}\!=\!2\eta^{ab}\mathbb{I}
\end{eqnarray}
with the $(1\!+\!2)$-dimensional Minkowskian matrix. Relations
\begin{eqnarray}
\nonumber
&\boldsymbol{\sigma}^{ab}\!=\!
\frac{1}{4}\!\left[\boldsymbol{\gamma}^{a}\!,\!\boldsymbol{\gamma}^{b}\right]
\end{eqnarray}
would also be verified although now they would simply turn into
\begin{eqnarray}
\nonumber
&2\boldsymbol{\sigma}^{ab}\!=\!i\varepsilon^{abc}\boldsymbol{\gamma}_{c}
\end{eqnarray}
telling that in the $(1\!+\!2)$-dimensional case the generators are just the dual of the Clifford matrices. Additionally, in the $(1\!+\!2)$-dimensional case there is no equivalent of the parity-odd $\boldsymbol{\pi}$ matrix.

What this means is that in $(1\!+\!2)$-dimensions the $4$ matrices
\begin{eqnarray}
\nonumber
&\mathbb{I}\ \ \ \ \ \ \ \ \boldsymbol{\gamma}^{a}
\end{eqnarray}
are a basis of the space of the $2\!\times\!2$-dimensional complex matrices.

So in $(1\!+\!2)$-dimensions the complex representation is irreducible.

Its full expression is of course
\begin{eqnarray}
\nonumber
&\boldsymbol{\Lambda}\!=\!e^{\frac{1}{2}\boldsymbol{\sigma}^{ab}\theta_{ab}}
\end{eqnarray}
which can be made explicit separating the even and odd sums as
\begin{eqnarray}
\nonumber
e^{\frac{1}{2}\boldsymbol{\sigma}^{ab}\theta_{ab}}
\!=\!\sum_{k}\frac{1}{k!}\left(\frac{1}{2}\boldsymbol{\sigma}^{ab}\theta_{ab}\right)^{k}
\!=\!\sum_{k}\frac{1}{(2k)!}\left(\frac{1}{2}\boldsymbol{\sigma}^{ab}\theta_{ab}\right)^{2k}+\\
\nonumber
+\sum_{k}\frac{1}{(2k+1)!}\left(\frac{1}{2}\boldsymbol{\sigma}^{ab}\theta_{ab}\right)^{2k+1}:
\end{eqnarray}
introducing the dual of the parameters
\begin{eqnarray}
\nonumber
\frac{1}{2}\varepsilon^{abc}\theta_{ab}\!=\!\theta^{c}
\end{eqnarray}
and calling its square
\begin{eqnarray}
\nonumber
\theta_{c}\theta^{c}\!=\!(\theta)^{2}
\end{eqnarray}
we can now define
\begin{eqnarray}
\nonumber
\cos{(\theta/2)}\!=\!X\\
\nonumber
\sin{(\theta/2)}\theta^{k}/\theta\!=\!Z^{k}
\end{eqnarray}
verifying
\begin{eqnarray}
\nonumber
X^{2}\!+\!Z^{k}Z_{k}\!=\!1
\end{eqnarray}
in terms of which we can write
\begin{eqnarray}
\nonumber
&\boldsymbol{\Lambda}\!=\!X\mathbb{I}\!+\!iZ^{k}\boldsymbol{\gamma}_{k}
\end{eqnarray}
in the most compact way that is possible.

Individual cases are the rotation given by
\begin{eqnarray}
\nonumber
&\boldsymbol{\Lambda}_{R}\!=\!\cos{(\theta/2)}\mathbb{I}
\!-\!i\sin{(\theta/2)}\boldsymbol{\sigma}^{3}\!=\!\left(\begin{array}{cc}
\!e^{-i\theta/2}\!&\!0\!\\
\!0\!&\!e^{i\theta/2}\!
\end{array}\right)
\end{eqnarray}
and the boosts given by
\begin{eqnarray}
\nonumber
&\boldsymbol{\Lambda}_{B1}\!=\!\cosh{\frac{\varphi_{1}}{2}}\mathbb{I}
\!-\!\sinh{\frac{\varphi_{1}}{2}}\boldsymbol{\sigma}^{1}\!=\!\left(\begin{array}{cc}
\!\cosh{\frac{\varphi_{1}}{2}}\!&\!-\sinh{\frac{\varphi_{1}}{2}}\!\\
\!-\sinh{\frac{\varphi_{1}}{2}}\!&\!\cosh{\frac{\varphi_{1}}{2}}\!
\end{array}\right)
\end{eqnarray}
\begin{eqnarray}
\nonumber
&\boldsymbol{\Lambda}_{B2}\!=\!\cosh{\frac{\varphi_{2}}{2}}\mathbb{I}
\!-\!\sinh{\frac{\varphi_{2}}{2}}\boldsymbol{\sigma}^{2}\!=\!\left(\begin{array}{cc}
\!\cosh{\frac{\varphi_{2}}{2}}\!&\!i\sinh{\frac{\varphi_{2}}{2}}\!\\
\!-i\sinh{\frac{\varphi_{2}}{2}}\!&\!\cosh{\frac{\varphi_{2}}{2}}\!
\end{array}\right)
\end{eqnarray}
forming the full list.

It is now an easy exercise to see that
\begin{eqnarray}
\nonumber
&\boldsymbol{\Lambda}\boldsymbol{\gamma}_{i}\boldsymbol{\Lambda}^{-1}
\!=\!\boldsymbol{\gamma}_{b}(\Lambda)^{b}_{i}
\end{eqnarray}
for each individual complex Lorentz transformation.

Combining complex Lorentz transformation and unitary phase as
\begin{eqnarray}
\nonumber
&e^{iq\alpha}(X\mathbb{I}\!+\!iZ^{k}\boldsymbol{\gamma}_{k})\!=\!\boldsymbol{S}
\end{eqnarray}
we obtain the spinorial transformation.

To summarize, we define the \emph{Clifford algebra}\index{Clifford Algebra} as the set of matrices $\boldsymbol{\gamma}_{a}$ verifying the relations
\begin{eqnarray}
&\begin{tabular}{|c|}
\hline\\
\ \ $\{\boldsymbol{\gamma}_{a},\boldsymbol{\gamma}_{b}\}\!=\!2\eta_{ab}\mathbb{I}$\ \ \ \ \\ \\
\hline
\end{tabular}
\end{eqnarray}
from which the matrices $\boldsymbol{\sigma}_{ab}$ are defined as
\begin{eqnarray}
&\begin{tabular}{|c|}
\hline\\
\ \ $\boldsymbol{\sigma}_{ab}
\!=\!\frac{1}{4}[\boldsymbol{\gamma}_{a},\boldsymbol{\gamma}_{b}]
\!\equiv\!\frac{i}{2}\varepsilon_{abc}\boldsymbol{\gamma}^{c}$\ \ \ \ \\ \\
\hline
\end{tabular}
\end{eqnarray}
so that $\mathbb{I}$ and $\boldsymbol{\gamma}_{a}$ are a basis for the $2\!\times\!2$ complex matrices. We have
\begin{eqnarray}
&\!\!\!\!\!\!\!\!\begin{tabular}{|c|}
\hline\\
\ \ $\boldsymbol{\gamma}_{0}\boldsymbol{\gamma}_{a}^{\dagger}\boldsymbol{\gamma}_{0}
\!=\!\boldsymbol{\gamma}_{a}$\ \ \\ \\
\hline
\end{tabular}
\end{eqnarray}
and
\begin{eqnarray}
&\!\!\!\!\begin{tabular}{|c|}
\hline\\
\ \ $\boldsymbol{\gamma}_{a}\boldsymbol{\gamma}^{a}\!=\!3\mathbb{I}$\ \ \ \ \\ \\
\hline
\end{tabular}
\end{eqnarray}
together with
\begin{eqnarray}
&\begin{tabular}{|c|}
\hline\\
\ \ $\boldsymbol{\gamma}_{i}\boldsymbol{\gamma}_{j}=\eta_{ij}\mathbb{I}
\!+\!i\varepsilon_{ijk}\boldsymbol{\gamma}^{k}$\ \ \ \ \\ \\
\hline
\end{tabular}\\
&\begin{tabular}{|c|}
\hline\\
\ \ $\boldsymbol{\gamma}_{i}\boldsymbol{\gamma}_{j}\boldsymbol{\gamma}_{k}
=\boldsymbol{\gamma}_{i}\eta_{jk}-\boldsymbol{\gamma}_{j}\eta_{ik}+\boldsymbol{\gamma}_{k}\eta_{ij}
+i\varepsilon_{ijk}\mathbb{I}$\ \ \ \ \\ \\
\hline
\end{tabular}
\end{eqnarray}
showing that it is always possible to reduce products of however many gamma matrices to just a single gamma matrix.

With the same definitions given above for
\begin{eqnarray}
\begin{tabular}{|c|}
\hline\\
\ \ $\frac{1}{2}\varepsilon^{abc}\theta_{ab}\!=\!\theta^{c}$\ \ \ \ \\ \\
\hline
\end{tabular}\ \ \ \ \mathrm{with}\ \ \ \
\begin{tabular}{|c|}
\hline\\
\ \ $\theta_{c}\theta^{c}\!=\!(\theta)^{2}$\ \ \ \ \\ \\
\hline
\end{tabular}
\end{eqnarray}
we can set
\begin{eqnarray}
\begin{tabular}{|c|}
\hline\\
\ \ $\cos{(\theta/2)}\!=\!X$\ \ \ \ \\
\ \ $\sin{(\theta/2)}\theta^{k}/\theta\!=\!Z^{k}$\ \ \ \ \\ \\
\hline
\end{tabular}
\end{eqnarray}
verifying
\begin{eqnarray}
\begin{tabular}{|c|}
\hline\\
\ \ $X^{2}\!+\!Z^{a}Z_{a}\!=\!1$\ \ \ \ \\ \\
\hline
\end{tabular}
\end{eqnarray}
in general. Hence, we can write
\begin{eqnarray}
\begin{tabular}{|c|}
\hline\\
\ \ $\boldsymbol{\Lambda}\!=\!X\mathbb{I}\!+\!iZ^{k}\boldsymbol{\gamma}_{k}
\label{cL'}$\ \ \ \ \\ \\
\hline
\end{tabular}
\end{eqnarray}
as the \emph{complex Lorentz transformation}\index{$\mathbb{C}$ represent. of Lorentz Transformation}. And then
\begin{eqnarray}
\begin{tabular}{|c|}
\hline\\
\ \ $\boldsymbol{S}\!=\!e^{iq\alpha}(X\mathbb{I}\!+\!iZ^{k}\boldsymbol{\gamma}_{k})$\ \ \ \ \\ \\
\hline
\end{tabular}
\end{eqnarray}
is the complete \emph{spinorial transformation}\index{Spinorial Transformation}.

Given a spinorial transformation $\boldsymbol{S}$, a column and a row of $2$ complex fields, which are scalars under coordinate transformations, and that transform as
\begin{eqnarray}
\begin{tabular}{|c|}
\hline\\
\ \ $\psi'\!=\!\boldsymbol{S}\psi$\ \ \ \ \\ \\
\hline
\end{tabular}
\ \ \ \ \ \ \ \ \mathrm{and}\ \ \ \ \ \ \ \
\begin{tabular}{|c|}
\hline\\
\ \ $\overline{\psi}'\!=\!\overline{\psi}\boldsymbol{S}^{-1}$\ \ \ \ \\ \\
\hline
\end{tabular}
\end{eqnarray}
under spinorial transformations are a \emph{spinor field}. This definition can be extended to matrices of complex fields. And as before, we have
\begin{eqnarray}
\begin{tabular}{|c|}
\hline\\
\ \ $\boldsymbol{\gamma}_{a}'\!=\!\boldsymbol{\gamma}_{a}$\ \ \ \ \\ \\
\hline
\end{tabular}
\end{eqnarray}
expressing the constance of the Clifford matrices.

The operation of spinorial adjunction is still
\begin{eqnarray}
\nonumber
\overline{\psi}\!=\!\psi^{\dagger}\boldsymbol{\gamma}^{0}
\end{eqnarray}
but now with a pair of adjoint spinors we can form only
\begin{eqnarray}
\nonumber
&U^{a}\!=\!\overline{\psi}\boldsymbol{\gamma}^{a}\psi\\
\nonumber
&\Phi\!=\!\overline{\psi}\psi
\end{eqnarray}
as a vector and a scalar, both real. Fierz identities are found as usual, with proper adjustments to the $(1\!+\!2)$-dimensional case.

Consequently, the \emph{spinor adjunction}\index{Spinor Adjunction} is given by
\begin{eqnarray}
\begin{tabular}{|c|}
\hline\\
\ \ $\overline{\psi}\!=\!\psi^{\dagger}\boldsymbol{\gamma}_{0}$\ \ \ \ \\ \\
\hline
\end{tabular}\ \ \ \
\begin{tabular}{|c|}
\hline\\
\ \ $\boldsymbol{\gamma}_{0}\overline{\psi}^{\dagger}\!=\!\psi$\ \ \ \ \\ \\
\hline
\end{tabular}
\end{eqnarray}
and with the pair of adjoint spinors we form the \emph{spinor bilinears}\index{Spinor Bilinears}
\begin{eqnarray}
&\begin{tabular}{|c|}
\hline\\
\ \ $\overline{\psi}\boldsymbol{\gamma}^{a}\psi\!=\!U^{a}$\ \ \ \ \\ \\
\hline
\end{tabular}\\
&\begin{tabular}{|c|}
\hline\\
\ \ $\overline{\psi}\psi\!=\!\Phi$\ \ \ \ \\ \\
\hline
\end{tabular}
\end{eqnarray}
both real tensors such that
\begin{eqnarray}
\begin{tabular}{|c|}
\hline\\
\ \ $\psi\overline{\psi}\!\equiv\!\frac{1}{2}\Phi\mathbb{I}
\!+\!\frac{1}{2}U_{a}\boldsymbol{\gamma}^{a}$\ \ \ \ \\ \\
\hline
\end{tabular}:
\end{eqnarray}
from this, we can deduce the spinor identities
\begin{eqnarray}
&\begin{tabular}{|c|}
\hline\\
\ \ $U_{a}\boldsymbol{\gamma}^{a}\psi\!-\!\Phi\psi\!=\!0$\ \ \ \ \\ \\
\hline
\end{tabular}
\end{eqnarray}
as well as the orthonormality condition
\begin{eqnarray}
&\begin{tabular}{|c|}
\hline\\
\ \ $U_{a}U^{a}\!=\!\Phi^{2}$\ \ \ \ \\ \\
\hline
\end{tabular}
\end{eqnarray}
known as \emph{Fierz rearrangements}\index{Fierz Rearrangements}.

Equipped with these identities, one can find the polar form of the spinor as above. However, in the $(1\!+\!2)$-dimensional case this procedure is considerably simpler due to the fact that the spinor field has only two complex components. As before we distinguish the \emph{regular} spinor fields ($\Phi\!\neq\!0$ in general) from the \emph{singular} spinor fields ($\Phi\!\equiv\!0$ identically), although we will focus only on the regular case.

In this case, then, we take the parametrization
\begin{eqnarray}
\nonumber
&\!\psi\!=\!\left(\!\begin{tabular}{c}
$ae^{i\alpha}$\\
$be^{i\beta}$
\end{tabular}\!\right)
\end{eqnarray}
where $|a|\!\neq\!|b|$ to ensure we are in the regular case. This form can be written according to
\begin{eqnarray}
\nonumber
&\!\psi\!=\!e^{\frac{i}{2}(\alpha+\beta)}\left(\!\!\begin{tabular}{c}
$ae^{\frac{i}{2}(\alpha-\beta)}$\\
$be^{-\frac{i}{2}(\alpha-\beta)}$
\end{tabular}\!\!\right)
\end{eqnarray}
or with a slight re-naming of parameters
\begin{eqnarray}
\nonumber
&\!\psi\!=\!e^{\frac{i}{2}\omega}\left(\!\!\begin{tabular}{c}
$ae^{\frac{i}{2}\zeta}$\\
$be^{-\frac{i}{2}\zeta}$
\end{tabular}\!\!\right)\!=\!e^{\frac{i}{2}\omega}\left(\!\!\begin{array}{cc}
\!e^{\frac{i}{2}\zeta}\!&\!0\!\\
\!0\!&\!e^{-\frac{i}{2}\zeta}\!
\end{array}\!\!\right)\left(\!\!\begin{tabular}{c}
$a$\\
$b$
\end{tabular}\!\!\right);
\end{eqnarray}
then, because $|a|\!\neq\!|b|$ we have either $|a|\!>\!|b|$, so that we can always see $a$ as the hyperbolic cosine and $b$ as the hyperbolic sine of the same rapidity, or $|a|\!<\!|b|$, and we can always see $b$ as the hyperbolic cosine and $a$ as the hyperbolic sine of the same rapidity, and write
\begin{eqnarray}
\nonumber
&\left(\!\!\begin{tabular}{c}
$a$\\
$b$
\end{tabular}\!\!\right)\!=\!\phi\left(\begin{array}{cc}
\!\cosh{\varphi/2}\!&\!\sinh{\varphi/2}\!\\
\!\sinh{\varphi/2}\!&\!\cosh{\varphi/2}\!
\end{array}\right)\left(\!\!\begin{tabular}{c}
$1$\\
$0$
\end{tabular}\!\!\right)
\end{eqnarray}
or
\begin{eqnarray}
\nonumber
&\left(\!\!\begin{tabular}{c}
$a$\\
$b$
\end{tabular}\!\!\right)\!=\!\phi\left(\begin{array}{cc}
\!\cosh{\varphi/2}\!&\!\sinh{\varphi/2}\!\\
\!\sinh{\varphi/2}\!&\!\cosh{\varphi/2}\!
\end{array}\right)\left(\!\!\begin{tabular}{c}
$0$\\
$1$
\end{tabular}\!\!\right):
\end{eqnarray}
in conclusion, we can always write either
\begin{eqnarray}
\nonumber
&\!\psi\!=\!\phi e^{\frac{i}{2}\omega}\left(\!\!\begin{array}{cc}
\!e^{\frac{i}{2}\zeta}\!&\!0\!\\
\!0\!&\!e^{-\frac{i}{2}\zeta}\!
\end{array}\!\!\right)\left(\begin{array}{cc}
\!\cosh{\varphi/2}\!&\!\sinh{\varphi/2}\!\\
\!\sinh{\varphi/2}\!&\!\cosh{\varphi/2}\!
\end{array}\right)\left(\!\!\begin{tabular}{c}
$1$\\
$0$
\end{tabular}\!\!\right)
\end{eqnarray}
or
\begin{eqnarray}
\nonumber
&\!\psi\!=\!\phi e^{\frac{i}{2}\omega}\left(\!\!\begin{array}{cc}
\!e^{\frac{i}{2}\zeta}\!&\!0\!\\
\!0\!&\!e^{-\frac{i}{2}\zeta}\!
\end{array}\!\!\right)\left(\begin{array}{cc}
\!\cosh{\varphi/2}\!&\!\sinh{\varphi/2}\!\\
\!\sinh{\varphi/2}\!&\!\cosh{\varphi/2}\!
\end{array}\right)\left(\!\!\begin{tabular}{c}
$0$\\
$1$
\end{tabular}\!\!\right)
\end{eqnarray}
meaning that we can always have any spinor written as either
\begin{eqnarray}
\nonumber
&\!\psi\!=\!\phi\boldsymbol{L}^{-1}\left(\!\!\begin{tabular}{c}
$1$\\
$0$
\end{tabular}\!\!\right)
\end{eqnarray}
or
\begin{eqnarray}
\nonumber
&\!\psi\!=\!\phi\boldsymbol{L}^{-1}\left(\!\!\begin{tabular}{c}
$0$\\
$1$
\end{tabular}\!\!\right)
\end{eqnarray}
for some $\boldsymbol{L}$ having the structure of a spinor transformation.

There is now no discrete transformation that can map into into the other because this might only be a reflection along the third axis, and this axis no longer exists in $(1\!+\!2)$-dimensions.

As a consequence, we can always write any spinor field as either
\begin{eqnarray}
\begin{tabular}{|c|}
\hline\\
\ \ $\!\psi\!=\!\phi\boldsymbol{L}^{-1}
\!\left(\!\begin{tabular}{c}
$1$\\
$0$
\end{tabular}\!\right)$\ \ \ \ \\ \\
\hline
\end{tabular}\ \ \ \ \mathrm{or}\ \ \ \
\begin{tabular}{|c|}
\hline\\
\ \ $\!\psi\!=\!\phi\boldsymbol{L}^{-1}
\!\left(\!\begin{tabular}{c}
$0$\\
$1$
\end{tabular}\!\right)$\ \ \ \ \\ \\
\hline
\end{tabular}
\end{eqnarray}
known as \emph{polar form}\index{Polar Form} of the spinor field. In both cases
\begin{eqnarray}
\begin{tabular}{|c|}
\hline\\
\ \ $U^{a}\!=\!\phi^{2}u^{a}$\ \ \ \ \\ \\
\hline
\end{tabular}
\end{eqnarray}
as \emph{velocity}\index{Velocity} vector but the two cases respectively give $k\!=\!\pm1$ in
\begin{eqnarray}
\begin{tabular}{|c|}
\hline\\
\ \ $\Phi\!=\!k\phi^{2}\label{ss}$\ \ \ \ \\ \\
\hline
\end{tabular}
\end{eqnarray}
for the \emph{module}\index{Module} scalar. The spinorial transformation $\boldsymbol{L}$ is the one bringing the spinor to its rest-frame. We have
\begin{eqnarray}
\begin{tabular}{|c|}
\hline\\
\ \ $\psi\overline{\psi}\!=\!\frac{1}{2}\phi^{2}
(u_{a}\boldsymbol{\gamma}^{a}\!+\!k\mathbb{I})$\ \ \ \ \\ \\
\hline
\end{tabular}:
\end{eqnarray}
then
\begin{eqnarray}
&\begin{tabular}{|c|}
\hline\\
\ \ $u_{a}\boldsymbol{\gamma}^{a}\psi\!-\!k\psi\!=\!0\label{Fierzaux'}$\ \ \ \ \\ \\
\hline
\end{tabular}
\end{eqnarray}
and
\begin{eqnarray}
&\begin{tabular}{|c|}
\hline\\
\ \ $u_{a}u^{a}\!=\!1$\ \ \ \ \\ \\
\hline
\end{tabular}
\end{eqnarray}
showing that the velocity $u^{a}$ has $2$ independent components, given by the $2$ components of its spatial part (the constraint $u_{a}u^{a}\!=\!1$ fixes the temporal component). As before, in the frame at rest the rotation has the same effect of the phase, creating one redundancy. Then, these $2$ components of the velocity are the $2\!=\!3\!-\!1$ parameters of the Lorentz transformation after accounting for the redundancy.

So in polar form the spinor $2$ complex components, or $4$ real functions, are rearranged in such a manner that the true degree of freedom (the module) remain isolated from the $3$ parameters that can always be transferred into the frame (two velocities and one phase).
\section{Connections}
As is clear, much of the treatment of the $(1\!+\!3)$-dimensional case can be repeated for the $(1\!+\!2)$-dimensional case too, virtually with very little difference. In fact, in the previous section we only had to recover the properties that were peculiar to the $(1\!+\!2)$-dimensional case, that is the properties of $\varepsilon_{abc}$ and the explicit representation of the Clifford matrices and the spinor fields. The same will happen now,

Indeed, at the differential level, we shall witness even fewer modifications. The most important one is that, if we want to keep assuming torsion to be completely antisymmetric, it shall now be the dual of a pseudo-scalar. We give then the following definition.

The torsion tensor can be written as
\begin{eqnarray}
\begin{tabular}{|c|}
\hline\\
\ \ $Q_{\alpha\sigma\nu}\!=\!\frac{1}{6}W\varepsilon_{\alpha\sigma\nu}$\ \ \ \ \\ \\
\hline
\end{tabular}\ \ \ \
\begin{tabular}{|c|}
\hline\\
\ \ $W\!=\!Q_{\alpha\sigma\nu}\varepsilon^{\alpha\sigma\nu}$\ \ \ \ \\ \\
\hline
\end{tabular}
\end{eqnarray}
as the dual of a pseudo-scalar\index{Dual Torsion Scalar} called \emph{torsion pseudo-scalar}\index{Torsion Tensor}.

The gauge fields are defined in exactly the same way as before.

As for the structure of the background, nothing changes until we reach the tetradic formalism, in which we can introduce the notation
\begin{eqnarray}
\begin{tabular}{|c|}
\hline\\
\ \ $C^{k}_{\phantom{k}\mu}\!=\!\frac{1}{2}C_{ab\mu}\varepsilon^{abk}$\ \ \ \ \\ \\
\hline
\end{tabular}
\end{eqnarray}
for future convenience.

In the tetradic formalism we encounter the first explicit representation of the Lorentz transformation, and with that, a few differences in computations with respect to those of the previous part. However, since similar computations will appear identical in the spinorial formalism, we will perform them directly for the spinor fields. The computations we are talking about are the ones involving the logarithmic derivative of the spinor transformation. Because the gauge fields are treated now as before, we may focus on the Lorentz contribution. So, our aim is to compute $\partial_{\mu}\left(\boldsymbol{\Lambda}^{-1}\right)\boldsymbol{\Lambda}$ with $\boldsymbol{\Lambda}$ given as in (\ref{cL'}). In detail
\begin{eqnarray}
\nonumber
&\partial_{\mu}\left(\boldsymbol{\Lambda}^{-1}\right)\boldsymbol{\Lambda}
\!=\!\partial_{\mu}(X\mathbb{I}\!-\!iZ^{k}\boldsymbol{\gamma}_{k})(X\mathbb{I}\!+\!iZ^{j}\boldsymbol{\gamma}_{j})=\\
\nonumber
&=(\partial_{\mu}X\mathbb{I}\!-\!i\partial_{\mu}Z^{k}\boldsymbol{\gamma}_{k})(X\mathbb{I}\!+\!iZ^{j}\boldsymbol{\gamma}_{j})=\\
\nonumber
&=\partial_{\mu}XX\mathbb{I}
\!-\!iX\partial_{\mu}Z^{k}\boldsymbol{\gamma}_{k}
\!+\!\partial_{\mu}XiZ^{j}\boldsymbol{\gamma}_{j}
\!+\!\partial_{\mu}Z^{k}Z^{j}\boldsymbol{\gamma}_{k}\boldsymbol{\gamma}_{j}=\\
\nonumber
&=\frac{1}{2}\partial_{\mu}(X^{2}\!+\!Z^{k}Z_{k})\mathbb{I}
\!+\!i(\partial_{\mu}XZ^{k}\!-\!X\partial_{\mu}Z^{k})\boldsymbol{\gamma}_{k}+\\
\nonumber
&+i\partial_{\mu}Z^{k}Z^{j}\varepsilon_{kja}\boldsymbol{\gamma}^{a}
\end{eqnarray}
so that using now $X^{2}\!+\!Z^{k}Z_{k}\!=\!1$ we get
\begin{eqnarray}
\nonumber
&\partial_{\mu}\left(\boldsymbol{\Lambda}^{-1}\right)\boldsymbol{\Lambda}
\!=\!i[(\partial_{\mu}XZ_{a}\!-\!X\partial_{\mu}Z_{a})
\!+\!\partial_{\mu}Z^{k}Z^{j}\varepsilon_{kja}]\boldsymbol{\gamma}^{a}:
\end{eqnarray}
calling
\begin{eqnarray}
\nonumber
&(\partial_{\mu}XZ_{a}\!-\!X\partial_{\mu}Z_{a})
\!+\!\partial_{\mu}Z^{k}Z^{j}\varepsilon_{kja}\!=\!-\frac{1}{2}\partial_{\mu}\zeta_{a}
\end{eqnarray}
we finally get
\begin{eqnarray}
\nonumber
&\boldsymbol{\Lambda}^{-1}\partial_{\mu}\boldsymbol{\Lambda}
\!=\!\frac{i}{2}\partial_{\mu}\zeta_{a}\boldsymbol{\gamma}^{a}
\end{eqnarray}
as the expression of the logarithmic derivative.

In summary, the spinor connection can be decomposed as
\begin{eqnarray}
\begin{tabular}{|c|}
\hline\\
\ \ $\boldsymbol{C}_{\mu}
\!=\!\frac{i}{2}C_{k\mu}\boldsymbol{\gamma}^{k}
\!+\!iqA_{\mu}\mathbb{I}$\ \ \ \ \\ \\
\hline
\end{tabular}
\end{eqnarray}
with $A_{\mu}$ the gauge potential and where
\begin{eqnarray}
\begin{tabular}{|c|}
\hline\\
\ \ $(\frac{i}{2}C_{k\mu}\boldsymbol{\gamma}^{k})'=\boldsymbol{\Lambda}[\frac{i}{2}(C_{k\mu}\!-\!\partial_{\mu}\zeta_{k})\boldsymbol{\gamma}^{k}]\boldsymbol{\Lambda}^{-1}$\ \ \ \ \\ \\
\hline
\end{tabular}
\end{eqnarray}
in terms of
\begin{eqnarray}
\begin{tabular}{|c|}
\hline\\
\ \ $(\partial_{\mu}XZ_{a}\!-\!X\partial_{\mu}Z_{a})
\!+\!\partial_{\mu}Z^{k}Z^{j}\varepsilon_{kja}\!=\!-\frac{1}{2}\partial_{\mu}\zeta_{a}$\ \ \ \ \\ \\
\hline
\end{tabular}
\end{eqnarray}
with $X$ and $Z_{a}$ parameters of the complex Lorentz transformation.

With the spinor connection we can define
\begin{eqnarray}
\begin{tabular}{|c|}
\hline\\
\ \ $\boldsymbol{\nabla}_{\mu}\psi\!=\partial_{\mu}\psi
\!+\!\boldsymbol{C}_{\mu}\psi$\ \ \ \ \\ \\
\hline
\end{tabular}\ \ \ \
\begin{tabular}{|c|}
\hline\\
\ \ $\boldsymbol{\nabla}_{\mu}\overline{\psi}\!=\partial_{\mu}\overline{\psi}
\!-\!\overline{\psi}\boldsymbol{C}_{\mu}$\ \ \ \ \\ \\
\hline
\end{tabular}
\end{eqnarray}
are the \emph{spinorial covariant derivative}\index{Spinorial Covariant Derivative}.

The passage to the polar form of the spinor field and its covariant derivative is now straightforward. We have in fact
\begin{eqnarray}
\nonumber
&\boldsymbol{\nabla}_{\mu}\psi\!=\!\partial_{\mu}\psi
\!+\!\frac{i}{2}C_{k\mu}\boldsymbol{\gamma}^{k}\psi
\!+\!iqA_{\mu}\psi=\\
\nonumber
&=[\partial_{\mu}\ln{\phi}\mathbb{I}
\!+\!\partial_{\mu}\boldsymbol{L}^{-1}\boldsymbol{L}
\!+\!\frac{i}{2}C_{k\mu}\boldsymbol{\gamma}^{k}
\!+\!iqA_{\mu}\mathbb{I}]\psi:
\end{eqnarray}
because formally we still have
\begin{eqnarray}
\nonumber
&\boldsymbol{L}^{-1}\partial_{\mu}\boldsymbol{L}
\!=\!iq\partial_{\mu}\xi\mathbb{I}\!+\!\frac{i}{2}\partial_{\mu}\xi_{a}\boldsymbol{\gamma}^{a}
\end{eqnarray}
for some $\partial_{\mu}\xi$ and $\partial_{\mu}\xi_{a}$ then
\begin{eqnarray}
\nonumber
&\boldsymbol{\nabla}_{\mu}\psi\!=\![\nabla_{\mu}\ln{\phi}\mathbb{I}
\!-\!iq(\partial_{\mu}\xi\!-\!A_{\mu})\mathbb{I}
\!-\!\frac{i}{2}(\partial_{\mu}\xi_{k}\!-\!C_{k\mu})\boldsymbol{\gamma}^{k}]\psi
\end{eqnarray}
suggesting that the following quantities
\begin{eqnarray}
\nonumber
&\partial_{\mu}\xi_{k}\!-\!C_{k\mu}\!\equiv\!R_{k\mu}\\
\nonumber
&q(\partial_{\mu}\xi\!-\!A_{\mu})\!\equiv\!P_{\mu}
\end{eqnarray}
be introduced. Again, $R_{ji\mu}$ and $P_{\mu}$ are real tensors. With them
\begin{eqnarray}
\nonumber
&\boldsymbol{\nabla}_{\mu}\psi\!=\!(\nabla_{\mu}\ln{\phi}\mathbb{I}
\!-\!iP_{\mu}\mathbb{I}\!-\!\frac{i}{2}R_{k\mu}\boldsymbol{\gamma}^{k})\psi
\end{eqnarray}
as a derivative that is covariant term-by-term.

It is the same exercise seen above to deduce that
\begin{eqnarray}
\nonumber
&\nabla_{\mu}u^{k}\!=\!R_{i\mu}u_{j}\varepsilon^{ijk}
\end{eqnarray}
as an easy computation would show. This form is very similar, though not identical, to the one that we have obtained in the previous part.

Therefore, the logarithmic derivative of $\boldsymbol{L}$ belongs to the Lie algebra and so it can always be written as
\begin{eqnarray}
\begin{tabular}{|c|}
\hline\\
\ $\boldsymbol{L}^{-1}\partial_{\mu}\boldsymbol{L}
\!=\!\frac{i}{2}\partial_{\mu}\xi_{a}\boldsymbol{\gamma}^{a}
\!+\!iq\partial_{\mu}\xi\mathbb{I}$\ \ \\ \\
\hline
\end{tabular}
\end{eqnarray}
for some $\xi$ and $\xi_{a}$ called Goldstone fields. Hence, we can form
\begin{eqnarray}
&\begin{tabular}{|c|}
\hline\\
\ $\partial_{\mu}\xi_{k}\!-\!C_{k\mu}\!\equiv\!R_{k\mu}$\ \ \\ \\
\hline
\end{tabular}\\
&\begin{tabular}{|c|}
\hline\\
\ $q(\partial_{\mu}\xi\!-\!A_{\mu})\!\equiv\!P_{\mu}$\ \ \\ \\
\hline
\end{tabular}
\end{eqnarray}
which are a real tensor called \emph{spacetime tensorial connection} as well as a gauge-covariant vector called \emph{gauge tensorial connection}\index{Tensorial Connection}.

With them we can write
\begin{eqnarray}
\begin{tabular}{|c|}
\hline\\
\ $\boldsymbol{\nabla}_{\mu}\psi\!=\!(\nabla_{\mu}\ln{\phi}\mathbb{I}
\!-\!\frac{i}{2}R_{k\mu}\boldsymbol{\gamma}^{k}\!-\!iP_{\mu}\mathbb{I})\psi
\label{decspinder'}$\ \ \\ \\
\hline
\end{tabular}
\end{eqnarray}
as covariant derivative of spinor fields in polar form. From it
\begin{eqnarray}
\begin{tabular}{|c|}
\hline\\
\ $\nabla_{\mu}u^{k}\!=\!R_{i\mu}u_{j}\varepsilon^{ijk}\label{du'}$\ \ \\ \\
\hline
\end{tabular}
\end{eqnarray}
follows as a geometric identity.

A quick glance at this last identity shows that it possesses the very same structure of the Poisson equations in mechanics, when the tensor $R_{i\mu}$ is interpreted as a vector-valued angular velocity.
\chapter{Dynamics}
\section{Field equations}
The $(1\!+\!2)$-dimensional geometry is characterized by a tensorial connection $R_{i\mu}$ which has only one Lorentz-valued index, so that no dual can be defined. Just the same, we still define
\begin{eqnarray}
&\begin{tabular}{|c|}
\hline\\
$R_{\mu}\!=\!-\varepsilon_{\mu\alpha\nu}R^{\alpha\nu}$\\ \\
\hline
\end{tabular}\ \ \ \ \begin{tabular}{|c|}
\hline\\
$B\!=\!R^{i}_{\phantom{i}\mu}\xi^{\mu}_{i}$\\ \\
\hline
\end{tabular}
\end{eqnarray}
which will turn out to be important for later reference.

We recall that in $3$ dimensions, the completely antisymmetric torsion is the dual of a scalar: as such, any dynamical theory constructed with torsion is implemented as a theory constructed with a scalar.

In $3$ (and lower) dimensions, the conformally-invariant irreducible curvature is identically zero, so that the structural information about the spacetime is encoded within the contraction $R_{\alpha\nu}$ (or even the full contraction $R$) alone: this makes lower-dimensional spacetime theories somewhat peculiar, and we are not going to consider them either.

The fact that we will not consider dynamical $3$-dimensional theories does not mean that in this dimension the spacetime is trivial. For $(1\!+\!2)$-dimensional geometries in fact, there can be intersting topological features of the background. In detail, while it is true that odd dimensions suport no characteristic class, there can still be topological currents in the sense of vectors whose divergence is zero identically, like for the following case. Take the vector
\begin{eqnarray}
\nonumber
&G^{\mu}\!=\!\varepsilon^{\mu\nu\sigma}\varepsilon^{\omega\alpha\eta}u_{\omega}
(\frac{1}{2}R_{\alpha\eta\nu\sigma}\!+\!u^{\xi}u^{\pi}R_{\xi\alpha\nu}R_{\pi\eta\sigma})
\end{eqnarray}
and compute its divergence after having used (\ref{du'}). We get
\begin{eqnarray}
\nonumber
&\nabla_{\mu}G^{\mu}
\!=\!\varepsilon^{\mu\nu\sigma}\varepsilon^{\omega\alpha\eta}\nabla_{\mu}u_{\omega}
(\frac{1}{2}R_{\alpha\eta\nu\sigma}\!+\!\nabla_{\nu}u_{\alpha}\nabla_{\sigma}u_{\eta})-\\
\nonumber
&-\varepsilon^{\mu\nu\sigma}\varepsilon^{\omega\alpha\eta}
R_{\rho\alpha\mu\nu}u^{\rho}u_{\omega}\nabla_{\sigma}u_{\eta}
\end{eqnarray}
after having used $\varepsilon^{\mu\nu\sigma}\nabla_{\mu}R_{\alpha\eta\nu\sigma}\!\equiv\!0$ and having re-constructed the curvatures from the commutators. Re-collecting as
\begin{eqnarray}
\nonumber
&\nabla_{\mu}G^{\mu}
\!=\!\varepsilon^{\mu\nu\sigma}\varepsilon^{\omega\alpha\eta}
\nabla_{\mu}u_{\omega}\nabla_{\nu}u_{\alpha}\nabla_{\sigma}u_{\eta}+\\
\nonumber
&+\frac{1}{2}\varepsilon^{\mu\nu\sigma}\varepsilon^{\omega\alpha\eta}R_{\alpha\rho\nu\sigma}
(\delta^{\rho}_{\eta}\!-\!2u^{\rho}u_{\eta})\nabla_{\mu}u_{\omega}
\end{eqnarray}
and introducing the projector $h^{\rho}_{\eta}\!=\!\delta^{\rho}_{\eta}\!-\!u^{\rho}u_{\eta}$ we get
\begin{eqnarray}
\nonumber
&\nabla_{\mu}G^{\mu}
\!=\!\varepsilon^{\mu\nu\sigma}\varepsilon^{\omega\alpha\eta}
\nabla_{\mu}u_{\omega}\nabla_{\nu}u_{\alpha}\nabla_{\sigma}u_{\eta}+\\
\nonumber
&+\frac{1}{2}\varepsilon^{\mu\nu\sigma}\varepsilon^{\omega\alpha\eta}R_{\pi\rho\nu\sigma}
h^{\pi}_{\alpha}h^{\rho}_{\eta}\nabla_{\mu}u_{\omega}
\end{eqnarray}
after some algebraic manipulation. Thus we can prove that $\nabla_{\mu}G^{\mu}\!=\!0$ if we are able to show that
\begin{eqnarray}
\nonumber
&\varepsilon^{\omega\alpha\eta}
\nabla_{\mu}u_{\omega}\nabla_{\nu}u_{\alpha}\nabla_{\sigma}u_{\eta}\!=\!0\\
\nonumber
&\varepsilon^{\omega\alpha\eta}h^{\pi}_{\alpha}h^{\rho}_{\eta}\nabla_{\mu}u_{\omega}\!=\!0:
\end{eqnarray}
because $u^{i}u_{i}\!=\!1$, in the first instance we can observe that $u^{k}\nabla_{i}u_{k}\!=\!0$ identically; for the same normalization condition, for the second case we can see that $u^{k}h_{ik}\!=\!0$ identically, too. Therefore, the two tensors $\nabla_{i}u_{k}$ and $h_{ik}$ are both tensors for which the contraction of the second index with $u^{k}$ results into zero. In the frame in which $u^{i}$ has only the temporal component, we have that $\nabla_{i}u_{0}\!=\!0$ and $h_{i0}\!=\!0$ hold. Now, in the two above expressions, because of the presence of $\varepsilon_{ijk}$, the sum will be made of terms in each of which there will be one factor being $\nabla_{i}u_{0}\!=\!0$ or $h_{i0}\!=\!0$, and so it will vanish. As both expressions are in fact tensorial, their vanishing in the frame where $u^{0}\!=\!1$ is equivalent to their being zero identically. So $\nabla_{\mu}G^{\mu}\!=\!0$ identically, too, and
\begin{eqnarray}
\nonumber
&G^{\mu}\!=\!\varepsilon^{\mu\nu\sigma}\varepsilon^{\omega\alpha\eta}u_{\omega}
(\frac{1}{2}R_{\alpha\eta\nu\sigma}\!+\!u^{\xi}u^{\pi}R_{\xi\alpha\nu}R_{\pi\eta\sigma})
\end{eqnarray}
is a type of topological current.\footnote{S. Golkar, M. M. Roberts, D. T. Son, \textit{JHEP} \textbf{04}, 110 (2015).}

It is interesting to notice however, that there can be other topological currents in this case. For example
\begin{eqnarray}
&G^{\mu}\!=\!\varepsilon^{\mu\nu\alpha}\nabla_{\nu}R_{\alpha}
\end{eqnarray}
is also a vector such that $\nabla_{\mu}G^{\mu}\!=\!0$ identically.

Similarly with electrodynamics, one has that
\begin{eqnarray}
&G^{\mu}\!=\!qF_{\nu\sigma}\varepsilon^{\nu\sigma\mu}
\end{eqnarray}
is also conserved identically. This is called Chern-Simons topological current, and it is a feature peculiar to three-dimensional spaces.

Because for all vectors we have $\nabla_{\mu}G^{\mu}\!=\!0$, then terms of the type $G^{\mu}A_{\mu}$ will by construction be gauge-invariant terms. Hence, they can all be added to the Lagrangian as topological terms.

In the following, we focus on the one of electrodynamic origin.

We can take the Lagrangian according to the form
\begin{eqnarray}
\!\!\!\!\begin{tabular}{|c|}
\hline\\
$\mathscr{L}\!=\!\frac{1}{4}F^{\mu\nu}F_{\mu\nu}
\!+\!\frac{K}{2}F_{\nu\sigma}\varepsilon^{\nu\sigma\mu}A_{\mu}-$\\
$-\frac{i}{2}(\overline{\psi}\boldsymbol{\gamma}^{\mu}\boldsymbol{\nabla}_{\mu}\psi
\!-\!\boldsymbol{\nabla}_{\mu}\overline{\psi}\boldsymbol{\gamma}^{\mu}\psi)\!+\!m\Phi$\ \ \ \ \\ \\
\hline
\end{tabular}
\end{eqnarray}
where $K$ is the Chern-Simons constant.

Its variation leads to the \emph{gauge field equations}
\begin{eqnarray}
\!\!\!\!\begin{tabular}{|c|}
\hline\\
$\nabla_{\mu}F^{\mu\nu}\!=\!J^{\nu}$\\ \\
\hline
\end{tabular},
\end{eqnarray}
where the \emph{current density vector} is now
\begin{eqnarray}
\!\!\!\!\begin{tabular}{|c|}
\hline\\
$J^{\nu}\!=\!K\varepsilon^{\nu\mu\rho}F_{\mu\rho}
\!+\!q\overline{\psi}\boldsymbol{\gamma}^{\nu}\psi$\\ \\
\hline
\end{tabular}:
\end{eqnarray}
the \emph{spinor field equations} are
\begin{eqnarray}
\!\!\!\!\begin{tabular}{|c|}
\hline\\
$i\boldsymbol{\gamma}^{\mu}\boldsymbol{\nabla}_{\mu}\psi\!-\!m\psi\!=\!0\label{D'}$\\ \\
\hline
\end{tabular}\ .
\end{eqnarray}

The energy and spin are defined exactly as before. Nevertheless, the current is now built in terms of the usual $qU^{\nu}$ (which is known to be conserved as a consequence of the spinor field equations) plus an additional term that depends only on the gauge fields (with conservation law independent on field equations). Such a topological current is known as Chern-Simons topological current. Its charge is the magnetic flux through the purely spatial part of the space and is quantized.

We now have a look at the polar form. As before, we consider the spinor equations contracting with $\overline{\psi}$ and $\overline{\psi}\boldsymbol{\gamma}_{\nu}$: this gives
\begin{eqnarray}
&\frac{i}{2}(\overline{\psi}\boldsymbol{\gamma}^{\mu}\boldsymbol{\nabla}_{\mu}\psi
\!-\!\boldsymbol{\nabla}_{\mu}\overline{\psi}\boldsymbol{\gamma}^{\mu}\psi)
\!-\!m\Phi\!=\!0\\
&\nabla_{\mu}U^{\mu}\!=\!0
\end{eqnarray}
and
\begin{eqnarray}
&i(\overline{\psi}\boldsymbol{\nabla}^{\nu}\psi\!-\!\boldsymbol{\nabla}^{\nu}\overline{\psi}\psi)
\!-\!\varepsilon^{\nu\mu\rho}\nabla_{\mu}U_{\rho}\!-\!2mU^{\nu}\!=\!0\\
&\nabla^{\nu}\Phi
\!+\!i\varepsilon^{\nu\mu\rho}(\overline{\psi}\boldsymbol{\gamma}_{\rho}\boldsymbol{\nabla}_{\mu}\psi\!-\!\boldsymbol{\nabla}_{\mu}\overline{\psi}\boldsymbol{\gamma}_{\rho}\psi)\!=\!0
\end{eqnarray}
after splitting real and imaginary parts.

Substituting the covariant derivatives of the spinorial field in polar form (\ref{decspinder'}) we eventually get
\begin{eqnarray}
&\nabla_{\mu}U^{\mu}\!=\!0\label{D1s}\\
&\!\!\!\!kP^{\nu}\!=\!(m\!-\!B/2)u^{\nu}
\!+\!\frac{1}{2}\varepsilon^{\nu\mu\rho}(\nabla_{\mu}\ln{\phi^{2}}\!+\!R_{\mu})u_{\rho}
\label{D1v}
\end{eqnarray}
and
\begin{eqnarray}
&2kP_{\mu}u^{\mu}\!+\!B\!-\!2m\!=\!0\label{D2s}\\
&\nabla_{\nu}\ln{\phi^{2}}\!+\!R_{\nu}\!+\!2k\varepsilon_{\nu\mu\rho}P^{\mu}u^{\rho}\!=\!0\label{D2v}
\end{eqnarray}
in which (\ref{ss}) was used, and after a re-ordering of the equations.

With this grouping, it is easy to see that the two systems are equivalent to each other. In fact, take (\ref{D1s}-\ref{D1v}) to be valid. Contracting (\ref{D1v}) on $u_{\nu}$ yields
\begin{eqnarray}
\nonumber
&kP^{\nu}u_{\nu}\!=\!m\!-\!B/2
\end{eqnarray}
which is (\ref{D2s}). Still (\ref{D1v}) contracted with $\varepsilon_{\nu\mu\pi}u^{\pi}$ gives
\begin{eqnarray}
\nonumber
&\!\!\!\!2k\varepsilon_{\nu\mu\pi}P^{\mu}u^{\pi}\!=\!-(\nabla_{\nu}\ln{\phi^{2}}\!+\!R_{\nu})
\!+\!(\nabla_{\pi}\ln{\phi^{2}}\!+\!R_{\pi})u^{\pi}u_{\nu}
\end{eqnarray}
and recalling that (\ref{D1s}) can be written as $(\nabla_{\pi}\ln{\phi^{2}}\!+\!R_{\pi})u^{\pi}\!=\!0$ we are able to reach the final
\begin{eqnarray}
\nonumber
&\!\!\!\!2k\varepsilon_{\nu\mu\pi}P^{\mu}u^{\pi}\!=\!-(\nabla_{\nu}\ln{\phi^{2}}\!+\!R_{\nu})
\end{eqnarray}
which is just (\ref{D2v}). Conversely, let us take (\ref{D2s}-\ref{D2v}) as valid. Having  expression (\ref{D2v}) contracted on $u^{\nu}$ gives
\begin{eqnarray}
\nonumber
&(\nabla_{\nu}\ln{\phi^{2}}\!+\!R_{\nu})u^{\nu}\!=\!0
\end{eqnarray}
which is equivalent to (\ref{D1s}). On the other hand, plugging (\ref{D2s}-\ref{D2v}) in the right-hand side of (\ref{D1v}) lets us see that
\begin{eqnarray}
\nonumber
&(m\!-\!B/2)u^{\nu}
\!+\!\frac{1}{2}\varepsilon^{\nu\mu\rho}(\nabla_{\mu}\ln{\phi^{2}}\!+\!R_{\mu})u_{\rho}=\\
\nonumber
&=kP_{\mu}u^{\mu}u^{\nu}
\!+\!k(\delta^{\nu}_{\alpha}\delta^{\rho}_{\pi}\!-\!\delta^{\nu}_{\pi}\delta^{\rho}_{\alpha})P^{\alpha}u^{\pi}u_{\rho}\!=\!kP^{\nu}
\end{eqnarray}
which is the left-hand side of (\ref{D1v}), and so (\ref{D1v}) is valid too. Therefore (\ref{D1s}-\ref{D1v}) and (\ref{D2s}-\ref{D2v}) are demonstrated to be equivalent.

With the last pair (\ref{D2s}-\ref{D2v}), and (\ref{decspinder'}), one can also see that
\begin{eqnarray}
\nonumber
&i\boldsymbol{\gamma}^{\mu}\boldsymbol{\nabla}_{\mu}\psi\!-\!m\psi=\\
\nonumber
&=(i\boldsymbol{\gamma}^{\mu}\nabla_{\mu}\ln{\phi}
\!+\!\frac{1}{2}R_{ki}\boldsymbol{\gamma}^{i}\boldsymbol{\gamma}^{k}
\!+\!P_{\mu}\boldsymbol{\gamma}^{\mu}\!-\!m)\psi=\\
\nonumber
&=P^{\pi}(ik\varepsilon_{\pi\mu\rho}\boldsymbol{\gamma}^{\mu}u^{\rho}
\!+\!\boldsymbol{\gamma}_{\pi}
\!-\!ku_{\pi})\psi\!=\!0
\end{eqnarray}
because of identity (\ref{Fierzaux'}). Therefore the spinor field equations (\ref{D'}) are verified. And hence, the two systems (\ref{D1s}-\ref{D1v}) and (\ref{D2s}-\ref{D2v}) are equivalent to one another and each to the field equations (\ref{D'}).

We are now ready for the summary. We have that the system
\begin{eqnarray}
\begin{tabular}{|c|}
\hline\\
$\nabla_{\alpha}\ln{\phi^{2}}\!+\!R_{\alpha}
\!+\!2k\varepsilon_{\alpha\nu\rho}P^{\nu}u^{\rho}\!=\!0$\\
$2kP_{\mu}u^{\mu}\!+\!B\!-\!2m\!=\!0$\\ \\
\hline
\end{tabular}
\end{eqnarray}
are the \emph{polar spinor field equations}. Notice that the derivatives of the degrees of freedom appear only in the vectorial equation, whereas the scalar equation has been now converted into a constraint.

This is expected, because of the spinor differential field equations, $4$ real conditions in total, $3$ are used to determine all derivatives of the degree of freedom, and therefore one must lose the character of being a differential field equation, turning into a constraint.

This set of field equations is equivalent to
\begin{eqnarray}
&\begin{tabular}{|c|}
\hline\\
$\nabla_{\mu}U^{\mu}\!=\!0\label{divU'}$\\ \\
\hline
\end{tabular}\\
&\!\!\!\!\!\!\!\!\begin{tabular}{|c|}
\hline\\
$kP^{\alpha}\!=\!(m\!-\!B/2)u^{\alpha}
\!+\!\frac{1}{2}\varepsilon^{\alpha\nu\rho}(\nabla_{\nu}\ln{\phi^{2}}\!+\!R_{\nu})u_{\rho}
\label{momentum'}$\\ \\
\hline
\end{tabular}
\end{eqnarray}
and it is constituted by the same number of equations. Like in section (\ref{polarspinoreq}), this set is formed only with equations that are classical in form and so they are the \emph{spinor equations in Madelung form}.\footnote{Luca Fabbri, \textit{J. Phys. A} \textbf{58}, 195301 (2025).}

In particular, the last equation is the \emph{momentum}\index{Momentum}, and
\begin{eqnarray}
&-\frac{1}{2}(\nabla_{\mu}\ln{\phi^{2}}\!+\!R_{\mu})\!:=\!Z_{\mu}
\end{eqnarray}
the \emph{quantum potential}. Once again, field equation (\ref{momentum'}) is at the same time the \emph{guidance equation} and the \emph{Hamilton-Jacobi equation}.

Notice that in all equations, the spin-parameter $k$ and the momentum $P_{i}$ always appear in concomitance.
\section{Flat non-zero tensorial connection}
The $(1\!+\!2)$-dimensional case is peculiar in many senses: from the fact that its background has no characteristic class to the fact that spinor equations in polar form manifest the existence of a constraint.

On the other hand, the three-dimensional theory is simple enough to allow some study to take place in full generality. For example, in section (\ref{fnztensconn}), when we had to find cases of non-zero but flat tensorial connection, these were found for specific parametrizations of velocity and spin, given by (\ref{u}-\ref{s}), which, while reasonable, were not the most general. Now, instead, we can parametrize the velocity in general while still remaining with a reasonable degree of computational simplicity. Nevertheless, we still need to assign a metric.

The simplest case of that of rectilinear coordinates, with metric
\begin{eqnarray}
&g_{tt}\!=\!1\ \ \ \ \ \ \ \ \ \ \ \ g_{xx}\!=\!-1\ \ \ \ \ \ \ \ \ \ \ \ g_{yy}\!=\!-1
\end{eqnarray}
generating a zero connection and of course no curvature.

The velocity admits the general parametrization
\begin{eqnarray}
&\!\!\!\!\!\!\!\!u_{t}\!=\!\cosh{\alpha}\ \ \ \ \ \ \ \ \ \ \ \ u_{x}\!=\!\sinh{\alpha}\sin{\gamma}
\ \ \ \ \ \ \ \ u_{y}\!=\!\sinh{\alpha}\cos{\gamma}\label{uR'}
\end{eqnarray}
in terms of two generic functions and with which, by means of (\ref{du'}), we can now look for the general tensorial connection with vanishing curvature. It is convenient to introduce the notation
\begin{eqnarray}
&R_{i\mu}\varepsilon^{iab}\!=\!R^{ab}_{\phantom{ab}\mu}
\end{eqnarray}
so to write (\ref{du'}) with the same structure of (\ref{ds-du}). The reason why this is convenient is that, when we will have to check that the curvature is zero, we will use a condition that is analogous to (\ref{Riemann}), and in this case it is the form $R^{ab}_{\phantom{ab}\mu}$ which will be used. Using (\ref{uR'}) in
\begin{eqnarray}
&\nabla_{\mu}u_{k}\!=\!u^{j}R_{jk\mu}\label{duNOW}
\end{eqnarray}
gives us a system of differential conditions that can be inverted as
\begin{gather}
R_{txt}\!=\!\partial_{t}\alpha\sin{\gamma}\!+\!\partial_{t}H\sinh{\alpha}\cos{\gamma}\label{TCgrafprima}\\
R_{tyt}\!=\!\partial_{t}\alpha\cos{\gamma}\!-\!\partial_{t}H\sinh{\alpha}\sin{\gamma}\\
R_{xyt}\!=\!\partial_{t}\gamma\!-\!\partial_{t}H\cosh{\alpha}\\
R_{txx}\!=\!\partial_{x}\alpha\sin{\gamma}\!+\!\partial_{x}H\sinh{\alpha}\cos{\gamma}\\
R_{tyx}\!=\!\partial_{x}\alpha\cos{\gamma}\!-\!\partial_{x}H\sinh{\alpha}\sin{\gamma}\\
R_{xyx}\!=\!\partial_{x}\gamma\!-\!\partial_{x}H\cosh{\alpha}\\
R_{txy}\!=\!\partial_{y}\alpha\sin{\gamma}\!+\!\partial_{y}H\sinh{\alpha}\cos{\gamma}\\
R_{tyy}\!=\partial_{y}\alpha\cos{\gamma}\!-\!\partial_{y}H\sinh{\alpha}\sin{\gamma}\\
R_{xyy}\!=\!\partial_{y}\gamma\!-\!\partial_{y}H\cosh{\alpha}\label{TCgrafultima}
\end{gather}
and this is the most general tensorial connection. In this form it can be used into a condition analogous to (\ref{Riemann}) to see that the zero curvature restriction is verified with the scalar $H$ as integration function.

The following case is that of cylindrical coordinates, with metric
\begin{eqnarray}
&g_{tt}\!=\!1\ \ \ \ \ \ \ \ g_{zz}\!=\!-1\ \ \ \ \ \ \ \ g_{\varphi\varphi}\!=\!-b^{2}
\end{eqnarray}
with $b$ constant, with no connection and no curvature. As $b$ is constant, these coordinates describe a manifold with the shape of a tube.

The velocity can be parametrized in general as
\begin{eqnarray}
&\!\!\!\!\!\!\!\!u_{t}\!=\!\cosh{\alpha}\ \ \ \ \ \ \ \ u_{z}\!=\!\sinh{\alpha}\sin{\gamma}
\ \ \ \ \ \ \ \ u_{\varphi}\!=\!b\sinh{\alpha}\cos{\gamma}
\end{eqnarray}
in terms of two functions, and we have now to find the general tensorial connection that has no curvature. With (\ref{duNOW}) the general tensorial connection is found to be
\begin{gather}
R_{tzt}\!=\!\partial_{t}\alpha\sin{\gamma}\!+\!\partial_{t}H\sinh{\alpha}\cos{\gamma}\label{TCtubeprima}\\
R_{t\varphi t}\!=\!b(\partial_{t}\alpha\cos{\gamma}\!-\!\partial_{t}H\sinh{\alpha}\sin{\gamma})\\
R_{z\varphi t}\!=\!b(\partial_{t}\gamma\!-\!\partial_{t}H\cosh{\alpha})\\
R_{tzz}\!=\!\partial_{z}\alpha\sin{\gamma}\!+\!\partial_{z}H\sinh{\alpha}\cos{\gamma}\\
R_{t\varphi z}\!=\!b(\partial_{z}\alpha\cos{\gamma}\!-\!\partial_{z}H\sinh{\alpha}\sin{\gamma})\\
R_{z\varphi z}\!=\!b(\partial_{z}\gamma\!-\!\partial_{z}H\cosh{\alpha})\\
R_{tz\varphi}\!=\!\partial_{\varphi}\alpha\sin{\gamma}\!+\!\partial_{\varphi}H\sinh{\alpha}\cos{\gamma}\\
R_{t\varphi\varphi}\!=b(\partial_{\varphi}\alpha\cos{\gamma}\!-\!\partial_{\varphi}H\sinh{\alpha}\sin{\gamma})\\
R_{z\varphi\varphi}\!=\!b(\partial_{\varphi}\gamma\!-\!\partial_{\varphi}H\cosh{\alpha})\label{TCtubeultima}
\end{gather}
and the restriction of zero curvature is verified identically.

In spherical coordinates, the metric is
\begin{eqnarray}
&g_{tt}\!=\!1\ \ \ \ \ \ \ \ g_{\theta\theta}\!=\!-\kappa^{2}\ \ \ \ \ \ \ \
g_{\varphi\varphi}\!=\!-(\kappa\sin{\theta})^{2}
\end{eqnarray}
generating the connection
\begin{eqnarray}
&\Lambda^{\varphi}_{\varphi\theta}\!=\!\cot{\theta}\ \ \ \ \ \ \ \ \ \ \ \ \ \ \ \
\Lambda^{\theta}_{\varphi\varphi}\!=\!-\sin{\theta}\cos{\theta}
\label{connSHPERE}
\end{eqnarray}
and $R_{\theta\varphi\theta\varphi}=-(\kappa\sin{\theta})^{2}$ as curvature. Because $\kappa$ is a constant, the background manifold is a sphere (with radius $\kappa$).

The velocity is parametrized in general by
\begin{eqnarray}
&\!\!\!\!\!\!\!\!u_{t}\!=\!\cosh{\alpha}\\
&u_{\theta}\!=\!\kappa\sinh{\alpha}\sin{\gamma}\ \ \ \ \ \ \ \ \ \ \ \ \ \ \ \
u_{\varphi}\!=\!\kappa\sin{\theta}\sinh{\alpha}\cos{\gamma}
\end{eqnarray}
and because of (\ref{duNOW}), as well as the connection (\ref{connSHPERE}), we find that the most general tensorial connection is given by
\begin{gather}
R_{t\theta t}\!=\!\kappa A\sinh{\alpha}\cos{\gamma}\label{TCspheprima}\\
R_{t\varphi t}=\kappa\sin{\theta}(\partial_{t}\alpha/\cos{\gamma}
\!-\!A\sinh{\alpha}\sin{\gamma})\\
R_{\theta\varphi t}=\kappa^{2}\sin{\theta}(\coth{\alpha}\tan{\gamma}\partial_{t}\alpha
\!+\!\partial_{t}\gamma\!-\!A\cosh{\alpha})\\
R_{t\theta\theta}\!=\!\kappa B\sinh{\alpha}\cos{\gamma}\\
R_{t\varphi\theta}\!=\!\kappa\sin{\theta}(\partial_{\theta}\alpha/\cos{\gamma}
\!-\!B\sinh{\alpha}\sin{\gamma})\\
R_{\theta\varphi\theta}\!=\!\kappa^{2}\sin{\theta}(\coth{\alpha}\tan{\gamma}\partial_{\theta}\alpha
\!+\!\partial_{\theta}\gamma
\!-\!B\cosh{\alpha})\\
R_{t\theta\varphi}\!=\!\kappa C\sinh{\alpha}\cos{\gamma}\\
R_{t\varphi\varphi}\!=\!\kappa\sin{\theta}(\partial_{\varphi}\alpha/\cos{\gamma}\!-\!C\sinh{\alpha}\sin{\gamma})\\
R_{\theta\varphi\varphi}\!=\!\kappa^{2}\sin{\theta}(\coth{\alpha}\tan{\gamma}\partial_{\varphi}\alpha\!+\!\partial_{\varphi}\gamma
\!-\!C\cosh{\alpha}\!-\!\cos{\theta})\label{TCspheultima}
\end{gather}
in which $A$, $B$, $C$ must verify
\begin{gather}
(\partial_{t}B\!-\!\partial_{\theta}A)(\cos{\gamma})^{2}\sinh{\alpha}
\!+\!\partial_{t}\alpha\partial_{\theta}\gamma
\!-\!\partial_{\theta}\alpha\partial_{t}\gamma\!=\!0
\label{int1}\\
(\partial_{\theta}C\!-\!\partial_{\varphi}B)(\cos{\gamma})^{2}\sinh{\alpha}
\!+\!\partial_{\theta}\alpha\partial_{\varphi}\gamma
\!-\!\partial_{\varphi}\alpha\partial_{\theta}\gamma\!=\!0
\label{int2}\\
(\partial_{\varphi}A\!-\!\partial_{t}C)(\cos{\gamma})^{2}\sinh{\alpha}
\!+\!\partial_{\varphi}\alpha\partial_{t}\gamma
\!-\!\partial_{t}\alpha\partial_{\varphi}\gamma\!=\!0
\label{int3}
\end{gather}
as integrability conditions coming from (\ref{Riemann}). These reduce the undetermined functions from nine to $\partial_{t}A$, $\partial_{\theta}B$ and $\partial_{\varphi}C$ alone.

The examples seen in this section are not only cases of general flat tensorial connections written for different spaces, but also the basis on which to develop the theory of motion of the electronic cloud in important materials: in fact, the backgrounds given by the plane, the cylinder, and the sphere, can also be respectively seen as the matter distributions representing graphene, nanotubes, or fullerene balls.
\section{Graphene}
Let us start with the simplest situation, that is rectilinear coordinates, representing graphene: the electronic cloud will be the solution of the spinor equations for the tensorial connection (\ref{TCgrafprima}-\ref{TCgrafultima}), given by
\begin{gather}
\nonumber
-\partial_{x}\alpha\sin{\gamma}
-\partial_{y}\alpha\cos{\gamma}
\!+\!(2P_{x}\!-\!\partial_{x}H)\sinh{\alpha}\cos{\gamma}-\\
-(2P_{y}\!-\!\partial_{y}H)\sinh{\alpha}\sin{\gamma}
\!+\!\partial_{t}\ln{\phi^{2}}\!=\!0\\
\nonumber
-\partial_{t}\alpha\sin{\gamma}
-\partial_{y}\gamma
\!+\!(2P_{t}\!-\!\partial_{t}H)\sinh{\alpha}\cos{\gamma}-\\
-(2P_{y}\!-\!\partial_{y}H)\cosh{\alpha}
\!+\!\partial_{x}\ln{\phi^{2}}\!=\!0\\
\nonumber
-\partial_{t}\alpha\cos{\gamma}
\!+\!\partial_{x}\gamma
\!-\!(2P_{t}\!-\!\partial_{t}H)\sinh{\alpha}\sin{\gamma}+\\
+(2P_{x}\!-\!\partial_{x}H)\cosh{\alpha}
\!+\!\partial_{y}\ln{\phi^{2}}\!=\!0
\end{gather}
with constraint
\begin{gather}
\nonumber
-2m\!+\!\partial_{t}\gamma\!-\!\partial_{x}\alpha\cos{\gamma}
\!+\!\partial_{y}\alpha\sin{\gamma}
\!+\!(2P_{t}\!-\!\partial_{t}H)\cosh{\alpha}-\\
-(2P_{x}\!-\!\partial_{x}H)\sinh{\alpha}\sin{\gamma}
\!-\!(2P_{y}\!-\!\partial_{y}H)\sinh{\alpha}\cos{\gamma}\!=\!0
\end{gather}
where the gradient of $H$ and $P_{a}$ always appear grouped.

\newpage

\section{Nanotube}
The case of cylindrical coordinates represents a nanotube: electronic clouds are solutions of the spinor equations for the tensorial connection (\ref{TCtubeprima}-\ref{TCtubeultima}), given by
\begin{gather}
\nonumber
-\sin{\gamma}\partial_{z}\alpha\!-\!\cos{\gamma}\partial_{\varphi}\alpha/b
\!+\!(2P_{z}\!-\!\partial_{z}H)\sinh{\alpha}\cos{\gamma}-\\
-(2P_{\varphi}\!-\!\partial_{\varphi}H)\sinh{\alpha}\sin{\gamma}/b
\!+\!\partial_{t}\ln{\phi^{2}}\!=\!0\\
\nonumber
-\partial_{\varphi}\gamma/b\!-\!\partial_{t}\alpha\sin{\gamma}
\!+\!(2P_{t}\!-\!\partial_{t}H)\sinh{\alpha}\cos{\gamma}-\\
-(2P_{\varphi}\!-\!\partial_{\varphi}H)\cosh{\alpha}/b
\!+\!\partial_{z}\ln{\phi^{2}}\!=\!0\\
\nonumber
b(\partial_{z}\gamma\!-\!\partial_{t}\alpha\cos{\gamma}
\!-\!(2P_{t}\!-\!\partial_{t}H)\sinh{\alpha}\sin{\gamma}+\\
+(2P_{z}\!-\!\partial_{z}H)\cosh{\alpha})
\!+\!\partial_{\varphi}\ln{\phi^{2}}\!=\!0
\end{gather}
with constraint
\begin{gather}
\nonumber
-2m\!+\!\partial_{t}\gamma\!-\!\cos{\gamma}\partial_{z}\alpha
\!+\!\sin{\gamma}\partial_{\varphi}\alpha/b
\!+\!(2P_{t}\!-\!\partial_{t}H)\cosh{\alpha}-\\
-(2P_{z}\!-\!\partial_{z}H)\sinh{\alpha}\sin{\gamma}
\!-\!(2P_{\varphi}\!-\!\partial_{\varphi}H)\sinh{\alpha}\cos{\gamma}/b\!=\!0
\end{gather}
where again the gradient of $H$ and $P_{a}$ are grouped.

\newpage

\section{Fullerene}
Spherical coordinates represent a fullerene ball: electronic clouds are solutions of the spinor equations with (\ref{TCspheprima}-\ref{TCspheultima}), as
\begin{gather}
\nonumber
-\kappa\partial_{\varphi}\alpha\sin{\theta}/\cos{\gamma}
\!+\!(2P_{\theta}\!-\!B)\sinh{\alpha}\cos{\gamma}\sin{\theta}-\\
-(2P_{\varphi}\!-\!C)\sinh{\alpha}\sin{\gamma}
\!+\!\kappa\sin{\theta}\partial_{t}\ln{|\phi^{2}\sin{\theta}|}\!=\!0\\
\nonumber
-(\partial_{\varphi}\gamma
\!+\!\coth{\alpha}\tan{\gamma}\partial_{\varphi}\alpha)
\!+\!(2P_{t}\!-\!A)\kappa\sinh{\alpha}\cos{\gamma}\sin{\theta}-\\
-(2P_{\varphi}\!-\!C)\cosh{\alpha}
\!+\!\sin{\theta}\partial_{\theta}\ln{|\phi^{2}\sin{\theta}|}\!=\!0\\
\nonumber
\sin{\theta}(\partial_{\theta}\gamma
\!+\!\coth{\alpha}\tan{\gamma}\partial_{\theta}\alpha
\!-\!\kappa\partial_{t}\alpha/\cos{\gamma})-\\
\nonumber
-(2P_{t}\!-\!A)\kappa\sinh{\alpha}\sin{\gamma}\sin{\theta}+\\
+(2P_{\theta}\!-\!B)\cosh{\alpha}\sin{\theta}
\!+\!\partial_{\varphi}\ln{|\phi^{2}\sin{\theta}|}\!=\!0
\end{gather}
with constraint
\begin{gather}
\nonumber
-2m\kappa\!+\!\kappa\partial_{t}\gamma
\!+\!\kappa\coth{\alpha}\tan{\gamma}\partial_{t}\alpha
\!-\!\partial_{\theta}\alpha/\cos{\gamma}+\\
\nonumber
+(2P_{t}\!-\!A)\kappa\cosh{\alpha}
\!-\!(2P_{\theta}\!-\!B)\sinh{\alpha}\sin{\gamma}-\\
-(2P_{\varphi}\!-\!C)\sinh{\alpha}\cos{\gamma}/\sin{\theta}\!=\!0
\end{gather}
in which, one more time, the momentum and the integration functions expressed as $A$, $B$, $C$ are grouped together in similar terms.

As an example of solvability of the field equations seen in the previous section, let us consider fullerene.

Because $A$, $B$, $C$ and the momentum always appear grouped, we may just pick $A\!=\!B\!=\!C\!=\!0$ since we have not defined the momentum yet. The momentum itself is picked to have only the time component $P_{t}\!=\!E$ (remember that here we are interested in the mathematical solvability of the field equations, not in the fact that the solutions be physical). Conditions (\ref{int1}-\ref{int3}) become
\begin{gather}
\partial_{t}\alpha\partial_{\theta}\gamma
\!-\!\partial_{\theta}\alpha\partial_{t}\gamma\!=\!0\\
\partial_{\theta}\alpha\partial_{\varphi}\gamma
\!-\!\partial_{\varphi}\alpha\partial_{\theta}\gamma\!=\!0\\
\partial_{\varphi}\alpha\partial_{t}\gamma
\!-\!\partial_{t}\alpha\partial_{\varphi}\gamma\!=\!0
\end{gather}
and are verified if we choose temporal and azimuthal independence.

Also, electronic clouds in these materials are always assumed to be massless, and we will do the same here. Then the polar spinor field equations and constraint are given according to
\begin{gather}
-\alpha'/\cos{\gamma}\!+\!2\kappa E\cosh{\alpha}\!=\!0\\
\gamma'\!+\!\coth{\alpha}\tan{\gamma}\alpha'
\!-\!2E\kappa\sinh{\alpha}\sin{\gamma}\!=\!0\\
2E\kappa\sinh{\alpha}\cos{\gamma}
\!+\!\left(\ln{|\phi^{2}\sin{\theta}|}\right)'\!=\!0
\end{gather}
where the prime denotes derivation along the elevation angle, the only variable that is left at this point.

Choosing $\cos{\gamma}\!=\!-1$ gives
\begin{gather}
\alpha'\!+\!2E\kappa\cosh{\alpha}\!=\!0\\
-2E\kappa\sinh{\alpha}\!+\!\left(\ln{|\phi^{2}\sin{\theta}|}\right)'\!=\!0:
\end{gather}
these are solved for
\begin{gather}
\tanh{\frac{\alpha}{2}}\!=\!-\tan{\left(E\kappa\theta\right)}\\
\phi^{2}\sin{\theta}=K\cos{\left(2E\kappa\theta\right)}
\end{gather}
with $K$ a generic integration constant. In case such a constant is chosen to be positive, we have that
\begin{gather}
\cos{\left(2E\kappa\theta\right)}\!>\!0
\end{gather}
for all angles. However, this is not always true. For angles for which the above does not hold, the module must vanish. Thus no electron is allowed in specific bands for certain values of the energy spectrum.

For example, values of the energy $E$ such that $E\kappa\!=\!3$ would give $\cos{\left(6\theta\right)}\!>\!0$ and ultimately the fact that in the interval $[0, \pi]$ there will be three zones in which the module would be ill-defined. If $K$ were to be negative, such zones would be reversed, resulting in the fact that at the two poles and in two regions between them the module would be ill-defined. This is curious, because it means that the electronic cloud would display four bands with zero density, the \emph{desertic} regions.

As a consequence, the other three would be \emph{tropical} regions.

\cleardoublepage
\addcontentsline{toc}{chapter}{Index}
\pagestyle{index}
\small
\printindex
\end{document}